\documentclass[11pt, a4paper]{article}
\usepackage{amsmath, bm, amssymb, mathrsfs}
\usepackage{amsthm}
\usepackage{dsfont}
\usepackage{cite}
\usepackage{braket}
\usepackage{bigints}
\usepackage{empheq}
\usepackage{slashed}
\usepackage{graphicx}
\usepackage{enumitem}
\usepackage{xcolor}
\usepackage{tikz}
\usetikzlibrary{decorations.pathmorphing}
\definecolor{internationalorange}{rgb}{1.0, 0.31, 0.0}
\tikzset{
  gluon/.style={decorate, decoration={coil, amplitude=1.8pt, segment length=2.8pt, aspect=0.9},
    line width=0.6pt, color=internationalorange}
}
\usepackage{extarrows}
\usepackage{setspace}
\usepackage{longtable, array, booktabs, pdflscape}
\usepackage{placeins}
\usepackage{needspace}

\usepackage[top=25mm, bottom=25mm, left=25mm, right=25mm]{geometry}
\usepackage{titlesec}
\titlespacing*{\section}{0pt}{1ex}{-0.1ex}
\titlespacing*{\subsection}{0pt}{1ex}{-0.1ex}
\titlespacing*{\subsubsection}{0pt}{0ex}{-0.2ex}

\usepackage[colorlinks=true, linkcolor=blue, urlcolor=blue, citecolor=blue]{hyperref}

\numberwithin{equation}{section}
\allowdisplaybreaks

\newtheorem{theorem}{Theorem}[section]
\newtheorem{lemma}[theorem]{Lemma}

\newtheorem{corollary}[theorem]{Corollary}
\theoremstyle{definition}

\theoremstyle{remark}

\theoremstyle{plain}

\newcommand{\Sym}{\operatorname{Sym}}
\newcommand{\bT}{\mathbf{T}}

\newcommand{\bJ}{\mathbf{J}}
\newcommand{\bK}{\mathbf{K}}

\newcommand{\red}{{\rm red}}

\newcommand\newcdot{\!\cdot\!}

\providecommand{\noteref}[2]{#2}
\providecommand{\paperref}[2]{#2}

\begin{document}
\thispagestyle{empty}

\vskip 30pt
\begin{center}
{\LARGE\sffamily\bfseries Multiple Soft-Gluon Emission in QCD: Non-Abelian Exponentiation at Tree Level\par}
\vskip 30pt

{\large\sc Aiwen Liu$^{\,\omega,\beta}$, Zhengwen Liu$^{\,\omega,\beta}$ and Jia Zhang$^{\,\omega}$}
\\
\vskip 10pt
{\it $^\omega$School of Physics and Shing-Tung Yau Center, Southeast University, Nanjing 210096, China}\\
{\it $^\beta$Chien-Shiung Wu College, Southeast University, Nanjing 211102, China}
\end{center}

\vskip 12mm
\begin{quote}
Correlations among soft gluons reveal the non-abelian structure of QCD amplitudes and enter precision calculations through the subtraction of infrared singularities. Isolating these correlations becomes increasingly difficult as the number of Feynman diagrams grows factorially with the gluon multiplicity. We construct the universal tree-level current for simultaneous soft-gluon emission at leading power in any space-time dimension, allowing for arbitrary numbers of soft gluons and of massive or massless hard partons. We show that the full current exponentiates in terms of kernels, each linear in the color charge of a single hard parton. In a basis of nested commutators, one universal weight encodes the eikonal propagators for each number of soft subtrees attached to a hard line. We determine the analytic structure of these weights and obtain the kernels in closed form. Given the soft subtrees, our recursion evaluates the kernels for all nonempty subsets of $m$ gluons using $m(3^{m-1}-2^{m-1})$ commutators per hard line. This construction reproduces the known two- and three-gluon currents and yields explicit color-space currents for four to seven soft gluons. On color-singlet hard states, a reduced form of the current satisfies a Ward identity in each Lorentz index with the others open, allowing each polarization sum to be replaced by $-g^{\mu\nu}$. We also establish the conditions for collinear merging at the leading pole of the exponent with open Lorentz indices and for factorization of the current in energy-ordered limits.

\vskip 15mm
\noindent{\sc\today}
\end{quote}

\newpage
\tableofcontents
\newpage

\section{Introduction}\label{sec-A1}

\label{sec-intro}

When one or more gluons emitted in a hard scattering become {\it soft}, the amplitude factorizes at leading power into the product of a universal {\it soft current} and the amplitude from which the soft gluons have been removed~\cite{Bassetto:1983mvz,Berends:1988zn}. The soft current is an operator on the color space of the hard partons~\cite{Catani:1996jh,Catani:1996vz} and depends only on their momenta and charges and on the momenta, colors and polarizations of the soft gluons. For one soft gluon at tree level, it is the eikonal current of the soft theorems~\cite{Low:1958sn,Yennie:1961ad,Weinberg:1964ew,Weinberg:1965nx,Burnett:1967km,Jackiw:1968zza,McLoughlin:2022ljp}, a sum of independent emissions from the hard partons. When several gluons become soft simultaneously, the current also resolves their self-interactions~\cite{Berends:1987me} and contains correlations that no product of single-emission factors reproduces~\cite{Catani:1999ss,Catani:2019nqv}. Soft currents govern the infrared-singular limits used in subtraction schemes to cancel singularities between real and virtual contributions to fixed-order cross sections~\cite{Frixione:1995ms,Catani:1996vz}. Squared soft currents enter the double-unresolved counterterms of next-to-next-to-leading order (NNLO) subtraction schemes~\cite{Somogyi:2005xz,Gehrmann-DeRidder:2005btv,Somogyi:2006da,Czakon:2010td,DelDuca:2016csb,Caola:2017dug,Magnea:2018hab,Bertolotti:2022aih,Braun-White:2023sgd,Devoto:2023rpv,Gehrmann:2023dxm,DelDuca:2024ovc,DelDuca:2025yph}, local subtraction at N${}^3$LO~\cite{DelDuca:2019ctm,Jakubcik:2022zdi,Chen:2023fba,Chen:2023egx,Chen:2025kez,Chen:2025ojp}, the triple-real parts of the N${}^3$LO soft functions~\cite{Caola:2022ayt,Anastasiou:2013srw,Anastasiou:2014vaa,Li:2014afw,Zhu:2014fma,Li:2016ctv,Moult:2018jzp,Bruser:2019yjk,Liu:2020wmp,Baranowski:2022khd,Moult:2022xzt,Duhr:2022cob,Baranowski:2024vxg,Baranowski:2024ysi,Abreu:2026oxj,Buonocore:2026tsu} and the double-real parts of NNLO soft functions, for $N$-jettiness and with massive emitters~\cite{Boughezal:2015eha,Liu:2024hfa,Liu:2025ldi,Agarwal:2026dnj}. Tree-level currents for four soft partons are among the ingredients of N${}^4$LO calculations~\cite{Chen:2024hvp,Banik:2026zsf}.

\vskip 5pt
The tree-level current and its square are known for two and three soft partons and for two soft quark--antiquark pairs~\cite{Proceedings:1992fla,Campbell:1997hg,Catani:1999ss,Czakon:2011ve,Catani:2019nqv,Zhu:2020ftr,Catani:2021kcy,DelDuca:2022noh,Catani:2022hkb,Chen:2024hvp,Cieri:2026sbo}. For four soft gluons, previous results include color-ordered soft factors~\cite{Georgiou:2015jfa,McLoughlin:2016uwa,Zlotnikov:2017ahq}, squared currents in energy-ordered approximations~\cite{Bassetto:1983mvz,Schwartz:2014wha,Delenda:2015tbo,Catani:2019nqv,Benslama:2020wib,Khelifa-Kerfa:2020nlc} and a spanning set of color structures for the square, without the corresponding kinematic coefficients~\cite{Frederix:2026lml}. The complete tree-level current in color space was known through three soft gluons. The eikonal rules apply at arbitrary multiplicity~\cite{Berends:1988zn,Catani:1999ss}. Each soft subtree attaches to one hard line, and all orderings of the attachments contribute. The number of diagrams grows factorially, with $123$ labeled diagrams for four gluons on a {\it single} hard line. How can we isolate the irreducible correlations without enumerating these diagrams at each multiplicity?

\vskip 5pt
We construct the tree-level current in any space-time dimension, for arbitrary numbers of soft gluons and massive or massless hard partons. We first sum the trees at each insertion on a hard line $i$ into a {\it block}. For a subset $B$ of the soft gluons, $\mathbf{H}_i(B)=\bT_i^{a}\,p_{i\alpha}\mathcal{A}^{a\alpha}(B)$ is the off-shell Berends--Giele current $\mathcal{A}^{a\alpha}(B)$ of the gluons in $B$, contracted with the hard momentum $p_i$ and carrying one color charge $\bT_i^{a}$ of the line. The sum over the orderings of the insertions along the line is the first equality in
\begin{align}
\bJ_i(X) &\,=\!\! \sum_{(B_1,\ldots,B_k)\in\operatorname{OP}(X)}\!\!
\mathcal{E}_i(B_1,\ldots,B_k)\;\mathbf{H}_i(B_1)\cdots\mathbf{H}_i(B_k)
\nonumber\\[0.2em]
&\,=\!\! \sum_{\{B_1,\ldots,B_k\}\in\Pi(X)}\!\! \Sym\big(\bK_i(B_1),\ldots,\bK_i(B_k)\big)\,,
\label{A1-line}\\[0.4em]
\bJ(X) &\,=\!\! \sum_{\{B_1,\ldots,B_k\}\in\Pi(X)}\!\! \Sym\big(\bK(B_1),\ldots,\bK(B_k)\big)\,,
\qquad
\bK(B) \,=\, \sum_{i=1}^{n}\bK_i(B)\,.
\label{A1-master}
\end{align}
The first sum runs over the ordered partitions $\operatorname{OP}(X)$ of the set $X=\{1,\ldots,m\}$ of soft gluons. Each such partition is a tuple of nonempty disjoint blocks whose union is $X$. The remaining partition sums use the unordered partitions $\Pi(X)$. An ordering of the blocks carries the product of its eikonal propagators, $\mathcal{E}_i(B_1,\ldots,B_k)=\prod_{l=1}^{k}(x_{iB_1}+\cdots+x_{iB_l})^{-1}$, where $x_{iB}=p_i\cdot q_B$ and $q_B$ is the total momentum of $B$. The symmetrized product $\Sym(A_1,\ldots,A_k)$ is the average of the $k!$ ordered products of its arguments, and $n$ is the number of hard partons. The first equality in~\eqref{A1-line} gives the tree-level current at leading power in the soft limit, as in~\eqref{sev-master}. The second defines the {\it irreducible kernels} $\bK_i(B)$, one for each nonempty subset of the soft gluons, as the coefficients of the logarithm of the ordered sum. Here irreducibility refers to the color decomposition, as distinct from one-particle irreducibility. By theorem~\ref{A3-thm-exponentiation}, every $\bK_i(B)$ is a sum of nested commutators of the blocks $\mathbf{H}_i(B')$, $B'\subseteq B$, with coefficients rational in the $x_{iB'}$. All charges in such a commutator belong to the line $i$, so the kernel carries a single color charge, $\bK_i(B)=\bT_i^{c}\,K_i^{c}(B)$,~\eqref{K-is-linear}, and $K_i^{c}(B)$ is homogeneous of degree $|B|-1$ in the structure constants,~\eqref{color-grading}. Every kernel with $|B|\ge2$ therefore vanishes in the abelian limit{. The shuffle relation~\eqref{shuffle-general} for the ordered attachment weights $\mathcal{E}_i$ implies the commutator structure by Ree's theorem~\cite{Ree:1958} (appendix~\ref{app-shuffle}). Since charges on different lines commute, the kernels add in the exponent of the full current,~\eqref{A1-master} and~\eqref{full-current-master}. Exponentiating their sum includes emissions from distinct hard lines,~\eqref{A3-cross-lines}, which would be missing from $\sum_i\bJ_i(X)$.}

\vskip 5pt
We summarize our other results below.
\begin{itemize}[leftmargin=1.5em,itemsep=0.2em,topsep=0.2em,parsep=0.1em]
\item {\it Three forms of the exponent.} In closed form,~\eqref{K-master}, the kernel is the image of the ordered sum under the first Eulerian idempotent~\cite{Solomon:1968}, the projection of a product of non-commuting operators onto its nested-commutator part. In the minimal half-ladder basis~\eqref{K-minimal}, familiar from tree amplitudes~\cite{DelDuca:1999ha,DelDuca:1999rs}, we grade the exponent by the number $k$ of insertions on the line. A single function $\omega_k$ of the $k$ eikonal invariants suffices at each grade, independently of the multiplicity. These {\it universal attachment weights} are given by the cut formula~\eqref{cut-formula}. The recursion~\eqref{K-recursion}, a pre-Lie Magnus expansion (appendix~\ref{app-rota-baxter}), builds all $2^m-1$ kernels from the blocks in $m(3^{m-1}-2^{m-1})$ commutators per hard line,~\eqref{cost}{. Each nonzero Taylor coefficient $\beta_\ell$ of $t/(1-e^{-t})$ first contributes at $m=\ell+1$, by~\eqref{magnus-top-order}.}
\item {\it The universal attachment weights.} The weight $\omega_k$ is the Laplace transform, along the Wilson line of the hard parton, of Solomon's descent function,~\eqref{omega-laplace}. It vanishes on shuffles,~\eqref{omega-shuffle}, and its $k!$ permutations, viewed as rational functions of independent arguments, span a space of dimension $(k-1)!$ over the constants. For every $k$ we determine the exact denominator~\eqref{omega-denominator} and prove that the numerator is primitive, with degrees given by~\eqref{omega-degrees}. Its Newton polytope is a translate of the Loday associahedron~\cite{Postnikov:2009}. We also derive the residues of $\omega_k$ and its limits in energy hierarchies (\S\,\ref{sec-A4} and appendix~\ref{app-A-weights}).
\item {\it Explicit currents.} We obtain the full color-space currents for four to seven soft gluons with open Lorentz indices. Section~\ref{sec-sev-4} gives the four-gluon kernel explicitly, and \S\,\ref{sec-high-multiplicity} describes the structure of the coefficients for five to seven gluons. At two and three gluons we recover the known currents~\cite{Proceedings:1992fla,Catani:1999ss,Catani:2019nqv} as open tensors, separately on each hard line (\S\S\,\ref{sec-sev-12} and~\ref{sec-sev-3}).
\item {\it Forms of the current and the strong Ward identity.} Terms in which the Lorentz index of a soft gluon is carried by its own momentum, $q_r^{\mu_r}$, vanish on physical polarizations, so the current with open indices has several forms. The general formulas apply to both forms used here and are written for the Feynman-gauge form $\bJ_{\rm F}$, built with the three-gluon vertex~\eqref{vertex-g3-full}. We display the kernels of the reduced current $\bJ_\red$, built with the reduced vertex~\eqref{vertex-g3-reduced}. As a formal tensor, $\bJ_\red$ is $\bJ_{\rm F}$ with every term proportional to some $q_r^{\mu_r}$ deleted (\S\,\ref{sec-feynman-rules} and corollary~\ref{w1-cor-proj}). By theorem~\ref{w1-thm-ward}, $q_{r\mu_r}\bJ_\red^{a_1\cdots a_m\,\mu_1\cdots\mu_m}\ket{\psi}=0$ for every color-singlet hard state $\ket{\psi}$, every $m$ and every $r$, with the other $m-1$ indices open. By corollary~\ref{w1-cor-polsum}, every physical polarization sum in the square of the reduced current on such states at real, nonsingular kinematics may be replaced by $-g^{\mu\nu}$. This replacement holds at arbitrary multiplicity without auxiliary reference vectors (\S\,\ref{sec-A6-strong}). For $\bJ_{\rm F}$ only the weak identity~\eqref{full-ward}, with transverse spectators, holds in general.
\item {\it Collinear and energy-ordered limits.} Under the conditions of theorem~\ref{thm-collinear}, a collinear cluster of $b$ soft gluons merges into one gluon in both the current and its exponent. The result extends to several disjoint clusters,~\eqref{collinear-several}. For each ordering of the cluster, the merged gluon carries the corresponding ordered product of charges and a vector. A purely cubic color-ordered recursion,~\eqref{collinear-merge-recursion}, gives this vector without taking a limit, with the parent index open and arbitrary vectors on the daughter legs. The open cluster block attains a pole $b-1$ powers more singular than the physical splitting amplitude (\S\,\ref{sec-A6-collinear}). Merging determines the coefficient of this pole with all Lorentz indices open. On physical daughter polarizations the merging vector is pure gauge for $b=2$ and zero for $b\ge3$. For transverse soft gluons arranged in energy-ordered groups with no hierarchy within each group, the current on a color-singlet hard state factorizes into the ordered product of the group currents,~\eqref{hierarchy-factorization}. In this factorization, which holds under the hypotheses of theorem~\ref{thm-hierarchy}, the harder gluons act as emitters of softer radiation (\S\,\ref{sec-A6-hierarchy}).
\end{itemize}

\vskip 5pt
At the kinematic points tested, two implementations agree coefficient by coefficient through seven soft gluons, and the currents reproduce the soft limits of exact color-ordered tree amplitudes with eight to eleven gluons (\S\,\ref{sec-validation}).

\vskip 5pt
Color-ordered soft factors for any number of gluons follow from the Berends--Giele recursion~\cite{Berends:1987me,Berends:1988zn,Kosower:2002su,Kosower:2003bh}. For a few adjacent soft gluons, they can also be obtained from on-shell methods, BCFW recursion, MHV rules and the scattering equations~\cite{Cachazo:2004kj,Britto:2004ap,Britto:2005fq,Klose:2015xoa,Georgiou:2015jfa,McLoughlin:2016uwa,Zlotnikov:2017ahq}. For real radiation we take the logarithm of the generating series for arbitrary soft subtrees at unrestricted relative energies. The single-line case with one gluon per insertion follows from the multiple-commutator formulas~\cite{Lam:1996uy,Lam:1998tw}. For Wilson-line correlators the non-abelian exponentiation theorem organizes the exponent in webs. Results for mixing matrices and exponentiated color factors extend through four loops, to five loops for six Wilson lines and to three loops for next-to-eikonal webs~\cite{Sterman:1981jc,Gatheral:1983cz,Frenkel:1984pz,Gardi:2010rn,Mitov:2010rp,Gardi:2011wa,Gardi:2011yz,Dukes:2013wa,Gardi:2013ita,Dukes:2013gea,Vladimirov:2014wga,Vladimirov:2015fea,White:2015wha,Agarwal:2020nyc,Agarwal:2021him,Gardi:2021gzz,Agarwal:2021ais,Agarwal:2022wyk,Agarwal:2022xec,Mishra:2023acr,Agarwal:2023yos,Agarwal:2024srg,Danish:2025xyy,Gardi:2025ule,Gardi:2025lws}. For one soft gluon, corrections to the current are known through two loops for any number of massless hard partons, through three loops for two massless hard partons and at one loop for massive hard partons as well. For two soft partons, the one-loop current is known for massless hard partons~\cite{Bern:1998sc,Bern:1999ry,Catani:2000pi,Badger:2004uk,Bierenbaum:2011gg,Li:2013lsa,Duhr:2013msa,Li:2014bfa,Dixon:2019lnw,Zhu:2020ftr,Catani:2021kcy,Czakon:2022dwk,Chen:2023hmk,Herzog:2023sgb}.

\vskip 5pt
We work at tree level and at leading power in the simultaneous soft limit, with arbitrary ratios of the soft energies. Strong ordering follows as a further limit (\S\,\ref{sec-A6-hierarchy}). The construction accommodates any number of massive or massless hard partons in arbitrary representations of a compact Lie group. Since the contractions involve only scalar products, the results hold in any space-time dimension, as in~\eqref{u-span}. The independence of the color chains depends on the group (\S\,\ref{sec-sev-exponent} and appendix~\ref{app-chains}). Soft quark--antiquark pairs can enter through additional blocks with the same exponentiation and attachment weights. We leave the calculation of these blocks to future work (\S\,\ref{sec-outlook}). Studies beyond leading power address the next-to-soft theorem, next-to-leading-power factorization and resummation, soft-quark contributions and the one-loop next-to-soft current~\cite{Low:1958sn,Burnett:1967km,DelDuca:1990gz,Laenen:2008gt,Laenen:2010uz,DelDuca:2017twk,Moult:2019uhz,Liu:2020eqe,Czakon:2023tld,Engel:2023rxp,vanBeekveld:2023liw,Beneke:2024cpq,Beneke:2025ufd,Czakon:2025cxk,Beneke:2026xpa}.

\vskip 5pt
This is the first of three papers on multiple soft-gluon emission at tree level. The Letter~\cite{SoftGluons:L} summarizes the main results. For products of color charges with coincident hard labels, theorem~\noteref{B3-master-theorem}{3.2} in~\cite{SoftGluons:II} extends the single-line Poincar\'e--Birkhoff--Witt decomposition of appendix~\ref{app-lie-part} to several groups of charges. The color identities and graph reduction developed there enter the calculation of the squared triple- and quadruple-soft currents and their connected correlations in~\cite{SoftGluons:III}. That calculation uses the reduced current~\eqref{full-current-master} and the polarization sums of corollary~\ref{w1-cor-polsum} for any number of hard partons. Section~\paperref{C5-sec-compare}{7.4} there checks the resulting squares against direct color-matrix evaluations.

\vskip 5pt
Section~\ref{sec-A2} introduces the soft current, and section~\ref{sec-A3} derives its exponential form. Section~\ref{sec-A4} and appendix~\ref{app-A-weights} study the attachment weights independently of the color algebra. Explicit calculations can use the recursion~\eqref{K-recursion} or the cut formula~\eqref{cut-formula} with the word rule~\eqref{gamma-word}. Section~\ref{sec-cost} discusses the computational cost. Section~\ref{sec-A5} gives examples, and appendix~\ref{app-forest} expresses the kernel at arbitrary multiplicity in terms of momenta and metrics. In section~\ref{sec-A6}, the collinear theorem builds on the block construction, while the strong Ward identity follows independently of exponentiation. The energy-ordered limit follows from the ordered sum~\eqref{sev-master}, the assignment of emissions to hard lines~\eqref{full-current-assign} and the weak Ward identity~\eqref{full-ward}.

\section{The soft current}\label{sec-A2}

\label{sec-eikonal-approximation}

A soft gluon couples at leading power to the momentum and color charge of each hard parton. For several soft gluons, self-interactions among the gluons contribute at the same power as successive emissions from hard lines. The double-soft current illustrates how the eikonal approximation accounts for both mechanisms.

\subsection{Conventions}
\label{sec-conventions}

We use conventional dimensional regularization (CDR)~\cite{tHooft:1972tcz,Bollini:1972ui} with $D=4-2\epsilon$, scale $\mu$ and metric $g_{\alpha\beta}=\mathrm{diag}(+,-,\ldots,-)$. Thus $g^\alpha{}_\alpha=D$, and a gluon has $D-2$ physical polarizations. We take all momenta as outgoing, including those at each vertex, and describe incoming partons by crossing. The $n$ hard partons $i,j,k,l,\ldots$ have momenta $p_i$ and may be massive or massless. The $m$ soft gluons $r,s,t,u,\ldots$ carry momenta $q_r$ with $q_r^2=0$. For a set $B$ of soft gluons we write $q_B\equiv\sum_{r\in B}q_r$, $s_B\equiv q_B^2=2\sum_{r<s\in B}q_r\cdot q_s$ and $x_{iB}\equiv p_i\cdot q_B$. In particular, $s_{rs}=2q_r\cdot q_s$ and $x_{ir}=p_i\cdot q_r$. On a fixed hard line $i$ we abbreviate the eikonal invariants to $x_B$ and $x_r$. With numerical labels we write $q_{12\ldots}\equiv q_1+q_2+\cdots$ and use a comma to separate the hard and soft labels, as in $x_{i,12\ldots}\equiv p_i\cdot q_{12\ldots}$ and $x_{2,1}\equiv p_2\cdot q_1$.

We leave the color and Lorentz indices $a_r,\mu_r$ of each soft gluon open. To contract $\mu_r$, we use an arbitrary test vector $e_r$. For a physical outgoing gluon, $e_r=\varepsilon^*(q_r,\lambda_r)\equiv\varepsilon_r^*$ and $q_r\cdot e_r=0$. Repeated Lorentz indices are contracted with the metric even when both are upper indices. We sum over repeated internal color indices and write all sums over hard partons explicitly, allowing coincident labels unless stated otherwise. Relabeling the soft gluons permutes their momenta, color labels, Lorentz indices and external vectors together. We denote the permutations of a set $X$ by $\mathfrak{S}_X$, with $\mathfrak{S}_k\equiv\mathfrak{S}_{\{1,\ldots,k\}}$, and normalize symmetrized products as
\begin{align}\label{def-Sym}
\operatorname{Sym}(A_1,\ldots,A_k) \,\equiv\, \frac{1}{k!}\sum_{\sigma\in \mathfrak{S}_k}A_{\sigma(1)}\cdots A_{\sigma(k)}
\,=\, \frac{1}{k!}\,\big\{A_1,\ldots,A_k\big\}\,,
\end{align}
where the braces denote the unnormalized sum over all $k!$ orderings and reduce to the anticommutator $\{A_1,A_2\}=A_1A_2+A_2A_1$ for $k=2$. The tensor formulas hold in arbitrary dimension because the contractions use only scalar products of the external vectors.

\subsection{Color space}
\label{sec-color-space}

In the color-space formalism~\cite{Catani:1996jh,Catani:1996vz}, an amplitude is a vector in the tensor product of the color and spin spaces,
\begin{align}\label{def-color-spin-space}
    \ket{\mathcal{M}_{f_1\ldots f_n}(p_1,\ldots,p_n)} = \ket{c_1\ldots c_n} \otimes \ket{\lambda_1\ldots \lambda_n}\, \mathcal{M}^{c_1\ldots c_n;\lambda_{1}\ldots \lambda_n}_{f_1\ldots f_n}(p_1,\ldots,p_n)\,,
\end{align}
where $\ket{c_1\ldots c_n}$ and $\ket{\lambda_1\ldots\lambda_n}$ are orthonormal color and spin bases and the coefficient $\mathcal{M}^{c_1\ldots c_n;\lambda_1\ldots\lambda_n}_{f_1\ldots f_n}$ is the ordinary amplitude for $n$ partons with momenta $p_i$, flavors $f_i$, colors $c_i$ and spin (helicity) labels $\lambda_i$. The squared norm $\braket{\mathcal{M}|\mathcal{M}}$ is the squared amplitude summed over all color and spin indices. We suppress momentum arguments when no confusion can arise. The color charges act on individual factors of the color space and satisfy the $\mathfrak{su}(N_c)$ algebra
\begin{align}\label{color-Lie-algebra}
    [\mathbf{T}_i^a, \mathbf{T}_j^b] = i\delta_{ij}f^{abc}\mathbf{T}_i^c\,,
    \qquad
    {\bf T}_i^a \ket{c_1 \cdots c_n} = \ket{c_1 \cdots c'_i \cdots c_n}\,{T}_{c'_ic_i}^a\,,
\end{align}
with $f^{abc}$ the totally antisymmetric structure constants, $1\le a,b,c\le N_A=N_c^2{-}1$. For a gluon, ${T}^a_{c'c} = i f^{c'ac}$, i.e.\ the adjoint generator $(F_A^a)_{c'c}=-if^{ac'c}$. For a quark or antiquark, ${T}^a_{c'c} = t^a_{c'c}$ or $-t^a_{cc'}$, i.e.\ $t^a$ or $-(t^a)^T$, respectively. With $\operatorname{Tr}_F(t^at^b)=\tfrac12\delta^{ab}$, the quadratic Casimir defined by $\mathbf{T}_i^a\mathbf{T}_i^a=C_i\mathbf{1}$ is $C_A=N_c$ for gluons and $C_F=(N_c^2-1)/(2N_c)$ for quarks and antiquarks. The results are stated for $\mathrm{SU}(N_c)$, but the construction of the current uses the color charges only through their commutation relations and holds for any gauge group. Charges acting on {\it different} partons commute. This property alone suffices to assemble the full soft current from the single-line currents of \S\,\ref{sec-sev-structure}. Finally, an amplitude vector \eqref{def-color-spin-space} is a color singlet, so color is conserved,
\begin{align}\label{color-conservation}
\sum\nolimits_{i} \mathbf{T}_i^a \ket{\mathcal{M}} = 0\,.
\end{align}
We construct the current as an operator on the full color space. The singlet condition \eqref{color-conservation} enters when we establish transversality and factorization in energy-ordered limits.

\vskip 5pt
We organize products of structure constants into real color chains,
\begin{align}\label{f-chain}
\varphi^{c}_{c_1c_2\cdots c_k} \;\equiv\;
f^{c_1c_2b_1}\,f^{b_1c_3b_2}\,f^{b_2c_4b_3}\cdots f^{b_{k-2}\,c_k\,c}\,,
\end{align}
with $k-1$ structure constants. In particular, $\varphi^{c}_{c_1}\equiv\delta^{c_1c}$, $\varphi^{c}_{c_1c_2}=f^{c_1c_2c}$ and $\varphi^{d}_{abc}=f^{abb_1}f^{b_1cd}$. For a word $w=r_1r_2\cdots r_k$ (an ordered set of soft-gluon labels), we write $\varphi^{c}_{w}\equiv\varphi^{c}_{a_{r_1}a_{r_2}\cdots a_{r_k}}$. A chain is the color factor of a left-nested commutator of charges on one line. With $[\mathbf{A}_1,\ldots,\mathbf{A}_k]\equiv[[\ldots[\mathbf{A}_1,\mathbf{A}_2],\ldots],\mathbf{A}_k]$, repeated use of \eqref{color-Lie-algebra} gives
\begin{align}\label{color-chain-collapse}
\big[[\mathbf{T}_i^{a},\mathbf{T}_i^{b}],\mathbf{T}_i^{c}\big] \,=\, -\varphi^{d}_{abc}\,\mathbf{T}_i^{d}\,,
\qquad
\big[\mathbf{T}_i^{c_1},\ldots,\mathbf{T}_i^{c_k}\big] \,=\, i^{\,k-1}\,\varphi^{c}_{c_1c_2\cdots c_k}\;\mathbf{T}_i^{c}\,.
\end{align}
For a word $w=r_1\cdots r_k$, the second identity reads $\mathbf{c}_i(w)\equiv[\mathbf{T}_i^{a_{r_1}},\ldots,\mathbf{T}_i^{a_{r_k}}]=i^{\,k-1}\varphi^{c}_{w}\,\mathbf{T}_i^{c}$, with $\mathbf{c}_i(r)=\mathbf{T}_i^{a_r}$. The formal color chain $\mathbf{c}_i(w)$ carries the phase $i^{k-1}$, whereas the real chain $\varphi$ carries no phase. This reduction to a single charge makes each irreducible kernel linear in the charge of the emitting parton. Products of kernels in the square can then give Casimir invariants.

\subsection{Soft factorization}
\label{sec-soft-current}

When $m$ gluons become soft while the other $n$ partons remain hard, the tree-level amplitude factorizes as~\cite{Berends:1988zn,Catani:1999ss,Catani:2019nqv,Feige:2013zla}
\begin{align}\label{soft-factorization-general}
    \ket{\mathcal{M}_{n+m}(p_1,\ldots,p_n; q_1,\ldots,q_m)}
    \,\simeq\, (\mu^{\epsilon}g_s)^m\, \mathbf{J}(q_1,\ldots,q_m; p_1,\ldots,p_n) \ket{\mathcal{M}_n (p_1,\ldots,p_n)},
\end{align}
where $\simeq$ retains only the leading singular terms as $q_r\to0$ and $g_s$ is the strong coupling. The current $\mathbf{J}$ acts on the color indices of the hard amplitude $\ket{\mathcal{M}_n}$ and leaves its spins unchanged. The prefactor includes all $m$ powers of the coupling.

We take the simultaneous soft limit $q_r=\tau\,\widehat q_r$ with $\tau\to0$, keeping the null vectors $\widehat q_r$, hard momenta and masses fixed at generic values away from further singularities. The relative soft energies and angles need not be ordered. The current is homogeneous of degree $-m$ under this common rescaling, so for fixed polarizations it scales as $\tau^{-m}$. Strongly ordered configurations are obtained as limits of the current (\S\,\ref{sec-A6-hierarchy}). Its color-ordered form is given in~\cite{Berends:1987me,Berends:1988zn}.

\vskip 5pt
The current is constructed in the eikonal approximation~\cite{Bassetto:1983mvz,Catani:1999ss}. At leading power, each soft subtree couples to an external hard line through the eikonal vertex
\begin{align}\label{eikonal-vertex}
\begin{aligned}
\begin{tikzpicture}[scale=1]
  \fill[black,opacity=0.2] (0,0) circle (8pt);
  \draw[line width=0.8pt] (0,0) circle (8pt);
  \draw[gluon] (20pt,0) -- (34.1pt,17.8pt);
  \draw[line width=0.9pt] (0:8pt) -- (0:43pt);
\end{tikzpicture}
\end{aligned}
=
    \mathbf{J}_i^{a\mu}(q) = \mathbf{T}_i^{a}\,\mathcal{S}_i^\mu(q)
    \quad\text{with}\quad
    \mathcal{S}_i^\mu(q) \equiv \frac{p_i^\mu}{p_i\cdot q}\,.
\end{align}
Here $a$ labels the color of the emitted gluon. The eikonal factor includes the adjacent hard propagator, so $q$ is the sum of all soft momenta emitted between the outgoing end of line $i$ and this vertex, the emission at the vertex itself included. The Dirac equation for a hard quark and the on-shell Ward identity for a hard gluon reduce the leading numerator to $2p_i^\mu$ times the external spinor or polarization vector, respectively. The on-shell condition $p_i^2=m_i^2$ reduces the propagator denominator to $2p_i\cdot q+q^2\simeq2p_i\cdot q$ even when $q^2\ne0$. Thus the hard mass enters through $p_i$, with no additional mass dependence in the vertex~\cite{Catani:1996vz,Czakon:2011ve,Bierenbaum:2011gg}. We omit pole prescriptions at generic tree-level kinematics and consider only gluonic soft radiation.

\vskip 5pt
{\bf Power counting.} With the ordinary Feynman rules, the eikonal vertex generates the leading soft current for any number of soft gluons~\cite{Berends:1987me,Berends:1988zn,Catani:1999ss}. Each gluon attaches to an external hard line either directly or through an off-shell soft subtree with a single eikonal attachment. Under the scaling $q_r=\tau\,\widehat q_r$, an eikonal propagator is $O(\tau^{-1})$. A soft subtree with $|B|$ external gluons, $v_3$ cubic vertices and $v_4$ quartic vertices has $v_3+v_4$ propagators, each of order $O(\tau^{-2})$. This count includes the root propagator when $|B|>1$. Each cubic vertex is $O(\tau)$ and each quartic vertex $O(\tau^{0})$, so
\begin{align}\label{soft-tree-power-count}
|B|-1 \,=\, v_3+2v_4\,,\qquad
\tau^{v_3}\,\tau^{-2(v_3+v_4)} \,=\, \tau^{1-|B|}\,,
\end{align}
where the first equation is the tree condition on the numbers of legs and vertices. Including the eikonal propagator gives $O(\tau^{-|B|})$, the same power as for $|B|$ direct insertions. The leading $O(\tau^{-m})$ contribution thus comes from subtrees attached to external hard lines. An attachment to an internal hard line or to the hard scattering lacks the eikonal pole. A quartic vertex coupling two soft gluons directly to a hard gluon line likewise gives only $O(\tau^{-1})$ in place of $O(\tau^{-2})$.

\subsection{Feynman rules and the two forms of the current}
\label{sec-feynman-rules}

In addition to the eikonal vertex \eqref{eikonal-vertex}, we need the gluon propagator and the cubic and quartic vertices. To fix the relative signs, we use the Yang--Mills Lagrangian
\begin{align}\label{coupling-convention}
 &\mathcal L_{\mathrm{YM}}=-\frac14 F_{\rho\sigma}^aF^{a\rho\sigma}\,,
 \qquad\quad
 F_{\rho\sigma}^a=\partial_\rho A_\sigma^a-\partial_\sigma A_\rho^a
 -\mu^\epsilon g_s f^{abc}A_\rho^bA_\sigma^c\,,
\end{align}
with path-integral weight $e^{iS}$. Our sign convention corresponds to $g_s\to-g_s$ in~\cite{Peskin:1995ev}, or equivalently to $A^\mu\to-A^\mu$.

\vskip 5pt
Internal gluon lines are taken in Feynman gauge,
\begin{align}\label{gluon-propagator}
\frac{i\,g^{\mu\nu}\,\delta^{ab}}{k^{2}}\,,
\end{align}
with the external soft-gluon indices left open. The use of $-g^{\mu\nu}$ for external polarization sums requires a separate argument (\S\,\ref{sec-A6-strong}).

The off-shell {\it parent} leg of each vertex carries Lorentz and color indices $(\alpha,a)$. Each child leg carries indices $(\mu_l,c_l)$ and outgoing momentum $k_l$. With the coupling stripped as in~\eqref{soft-factorization-general}, the cubic and quartic vertices read
\begin{align}\label{feynman-rules}
f^{ac_1c_2}\;V_3^{\alpha\mu_1\mu_2}(k_1,k_2)\,,
\qquad\quad
i\!\!\sum_{\sigma\in \mathfrak{S}_{\{2,3\}}}\!\! \varphi^{a}_{c_1c_{\sigma_2}c_{\sigma_3}}\;V_4^{\alpha\mu_1\mu_{\sigma_2}\mu_{\sigma_3}}\,,
\end{align}
where $\mathfrak{S}_{\{2,3\}}$ permutes legs $2$ and $3$ with leg $1$ fixed. The Lorentz tensors are
\begin{align}\label{vertex-g3-full}
V_3^{\alpha\mu_1\mu_2}(k_1,k_2) \,&=\,
g^{\mu_1\alpha}(2k_1{+}k_2)^{\mu_2} - g^{\mu_2\alpha}(2k_2{+}k_1)^{\mu_1} - g^{\mu_1\mu_2}(k_1{-}k_2)^{\alpha}\,,
\\*[0.3em]
\label{vertex-g4}
V_4^{\alpha\mu_1\mu_2\mu_3} \,&=\, 2g^{\mu_1\mu_3}g^{\mu_2\alpha} - g^{\mu_1\mu_2}g^{\mu_3\alpha} - g^{\mu_1\alpha}g^{\mu_2\mu_3}\,,
\end{align}
and {\it the parent index $\alpha$ always occupies the first slot}, with the children in the order shown. The off-shell current in~\cite{Berends:1987me} and the amputated amplitude in~\cite{Kosower:1989xy} place the parent index last. The ordinary three-gluon vertex $V_3$ for outgoing momenta is antisymmetric under the simultaneous exchange $(\mu_1,k_1)\leftrightarrow(\mu_2,k_2)$, as is $f^{ac_1c_2}$. The color-ordered four-gluon tensor $V_4$ carries neither color nor momenta. It is invariant under the exchange $(12)\leftrightarrow(34)$ of slot pairs, reversal of all four slots and any cyclic shift. Its expression is therefore the same whether the parent index comes first or last. In \eqref{feynman-rules}, each ordering of the children contributes one color chain multiplied by the {\it same} tensor $V_4$ with the child indices in the corresponding order. This is the half-ladder form of the usual three-term rule,
\begin{align}\label{quartic-vertex}
\sum_{\sigma\in \mathfrak{S}_{\{2,3\}}} \varphi^{a}_{c_1c_{\sigma_2}c_{\sigma_3}}\,V_4^{\alpha\mu_1\mu_{\sigma_2}\mu_{\sigma_3}}
\,=\;& \varphi^{a}_{c_1c_2c_3}\big(g^{\mu_1\mu_3}g^{\mu_2\alpha}-g^{\mu_1\alpha}g^{\mu_2\mu_3}\big)
+ \varphi^{a}_{c_1c_3c_2}\big(g^{\mu_1\mu_2}g^{\mu_3\alpha}-g^{\mu_1\alpha}g^{\mu_2\mu_3}\big)
\nonumber\\*[0.2em] &
+\, \varphi^{a}_{c_2c_3c_1}\big(g^{\mu_1\mu_2}g^{\mu_3\alpha}-g^{\mu_1\mu_3}g^{\mu_2\alpha}\big)\,,
\end{align}
in the chain notation of \eqref{f-chain}. For example, $\varphi^{a}_{c_1c_2c_3}=f^{c_1c_2b_1}f^{c_3ab_1}$ by the antisymmetry of $f$. The two sides agree by the Jacobi identity. In the half-ladder form, the chain contains all the color dependence, leaving a single Lorentz tensor.

\vskip 5pt
{\bf Signs.} With the convention in \eqref{coupling-convention}, the quark vertex $-i\mu^{\epsilon}g_s\gamma^{\alpha}t^a$ and the adjacent propagator give the positive eikonal factor in \eqref{eikonal-vertex}. The sign in~\cite{Peskin:1995ev} gives $-\mathbf{T}_i^{a}\mathcal{S}_i^{\alpha}$ after stripping the coupling. Before we rearrange the signs, our Feynman-gauge propagator is $-i\delta^{ab}g_{\mu\nu}/(k^2+i0)$. With couplings stripped, the cubic vertex is $-f^{ac_1c_2}V_3^{\alpha\mu_1\mu_2}(k_1,k_2)$ and the quartic vertex is $-i$ times the right-hand side of \eqref{quartic-vertex}. In \eqref{feynman-rules} we have reversed the signs of both the propagator and the vertices. These signs cancel within each tree block, which has as many propagators as internal vertices. Changing the coupling convention, on the other hand, multiplies a block of $|B|$ gluons by $(-1)^{|B|-1}$ and its eikonal vertex by $-1$. The resulting factor $(-1)^m$ is common to all diagrams and cancels in the square.

\vskip 5pt
For the contraction of the parent leg with the hard momentum $p_i$, we write
\begin{align}\label{Vp}
V_3^{p\,\mu_1\mu_2}(k_1,k_2) &\,\equiv\, p_i^{\,\alpha}\,V_3^{\alpha\mu_1\mu_2}(k_1,k_2)
\,=\, p_i^{\mu_1}(2k_1{+}k_2)^{\mu_2} - p_i^{\mu_2}(2k_2{+}k_1)^{\mu_1} - g^{\mu_1\mu_2}\,p_i\newcdot(k_1{-}k_2)\,,
\nonumber\\*[0.2em]
V_4^{p\,\mu_1\mu_2\mu_3} &\,\equiv\, p_i^{\,\alpha}\,V_4^{\alpha\mu_1\mu_2\mu_3}
\,=\, 2g^{\mu_1\mu_3}p_i^{\mu_2} - g^{\mu_1\mu_2}p_i^{\mu_3} - p_i^{\mu_1}g^{\mu_2\mu_3}\,,
\end{align}
where the superscript $p$ marks the contracted index. Exchanging the first two child slots of $V_4$ gives the difference
\begin{align}\label{V4-antisym}
V_4^{\alpha\mu_r\mu_s\mu_t} - V_4^{\alpha\mu_s\mu_r\mu_t}
\,=\, 3\big(g^{\mu_r\mu_t}g^{\mu_s\alpha} - g^{\mu_r\alpha}g^{\mu_s\mu_t}\big)\,.
\end{align}

\vskip 5pt
{\bf The reduced cubic vertex.} The cubic vertex simplifies when contracted with physical polarizations, for which $q_r\cdot\varepsilon_r^*=0$. Define the {\it reduced} cubic vertex and its difference from $V_3$,
\begin{align}\label{vertex-g3-reduced}
&V_3^{{\rm red}\,\alpha\mu_1\mu_2}(q_1,q_2) \,=\, 2g^{\mu_1\alpha}q_1^{\mu_2} - 2g^{\mu_2\alpha}q_2^{\mu_1} - g^{\mu_1\mu_2}(q_1-q_2)^{\alpha}\,,
\\*[0.2em]
\label{vertex-g3-difference}
&V_3^{\alpha\mu_1\mu_2}(q_1,q_2) - V_3^{{\rm red}\,\alpha\mu_1\mu_2}(q_1,q_2) \,=\, g^{\mu_1\alpha}q_2^{\mu_2} - g^{\mu_2\alpha}q_1^{\mu_1}\,.
\end{align}
Each term in \eqref{vertex-g3-difference} contracts one child index with the corresponding momentum. Both terms have the same soft scaling as $V_3$ but vanish identically for transverse children at arbitrary momenta, even with the parent index open. For an internal child, transversality follows from conservation of the Berends--Giele current after summing its trees with transverse external polarizations (\S\,\ref{sec-sev-structure}). The reduced vertex retains the antisymmetry of $V_3$ under $(\mu_1,q_1)\leftrightarrow(\mu_2,q_2)$.

\vskip 5pt
{\bf The two forms.} Physical polarizations are insensitive to terms proportional to $q_r^{\mu_r}$, so the same amplitude admits two useful tensor representations. In the Feynman-gauge current $\mathbf{J}_{\rm F}$ we use $V_3$ in \eqref{vertex-g3-full} at every cubic vertex. In $\mathbf{J}_{\rm red}$ we replace every such vertex, including internal ones, by $V_3^{\rm red}$, leaving the other rules unchanged. The two currents agree on transverse external vectors by \eqref{reduction-licence} and conservation of the Berends--Giele current (lemma~\ref{w1-lem-transverse} in appendix~\ref{app-ward}).

With open indices, this replacement amounts to a {\it deletion rule} in the formal tensor algebra. The reduced current contains only scalar products between vectors from disjoint sets of soft gluons or between a soft vector and $p_i$ (lemma~\ref{w1-lem-monomials}). Since the two forms coincide for transverse vectors, we obtain $\mathbf{J}_{\rm red}$ by deleting from $\mathbf{J}_{\rm F}$ all monomials containing $q_r^{\mu_r}$, or $q_r\cdot e_r$ after contraction, for any $r$. Restoring \eqref{vertex-g3-difference} at each cubic vertex recovers the Feynman-gauge form. The same deletion rule applies to the blocks, single-line currents and irreducible kernels. In particular, it maps the open chain coefficients $\Gamma_i(w)$ in \eqref{K-from-gamma} to $\widehat\Gamma_i(w)$ (corollary~\ref{w1-cor-proj}).

\vskip 5pt
We write general formulas for the Feynman-gauge form with arbitrary test vectors. They apply equally to the reduced form with the corresponding off-shell blocks. In explicit vertex expressions for the kernels, including \eqref{K2} and those in \S\,\ref{sec-explicit}, we use $V_3^{\rm red}$. On color-singlet hard states the reduced form obeys the strong Ward identity of \S\,\ref{sec-A6-strong}, which permits the use of $-g^{\mu\nu}$ even with the remaining Lorentz indices open.

\subsection{One and two soft gluons}
\label{sec-sev-12}

The one- and two-gluon currents illustrate how the eikonal rules separate independent emissions from correlations. For one soft gluon, $\mathbf{J}_i^{a\mu}(q)$ is the eikonal vertex~\eqref{eikonal-vertex}, the single-emission factor~\cite{Low:1958sn,Yennie:1961ad,Weinberg:1965nx,Bassetto:1983mvz}. Summing over the hard lines gives
\begin{align}\label{J1-full}
\mathbf{J}^{a \mu}(q) \,=\, \sum_{i} \mathbf{J}_i^{a \mu}(q)\,.
\end{align}
Since $q\cdot\mathcal{S}_i(q)=1$ on every line, contracting with the gluon momentum gives
\begin{align}\label{single-soft-ward}
    q^{\mu}\,\mathbf{J}^{a\mu}(q) \,=\, q^{\mu}\sum_{i=1}^{n}\mathbf{J}_i^{a\mu}(q)
    \,=\,\sum_{i=1}^{n}\mathbf{T}_i^a\,,
\end{align}
so the single-gluon current is transverse on a color-conserving hard state by \eqref{color-conservation}.

\begin{figure}[htbp]
\centering
\includegraphics[trim=1pt 1pt 1pt 1pt]{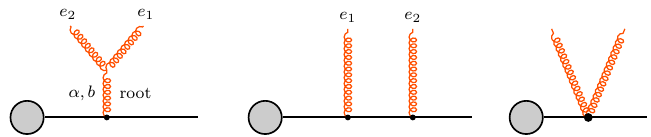}
\caption{From left to right, the diagrams show gluon splitting, one of the two orderings of successive emissions and the full two-gluon current on a single hard line. The small dots in the first two diagrams mark eikonal vertices. The gray disk represents the hard scattering.}\label{fig-sev-2}
\end{figure}

For two gluons emitted from one hard line, the splitting diagram and both orderings of successive emissions contribute at leading power. Figure~\ref{fig-sev-2} shows one of the two orderings.

For the first diagram, the rules of \S\,\ref{sec-feynman-rules} give
\begin{align}\label{soft-vertex-2-1}
\frac{i}{s_{12}}\, f^{a_1a_2 b}\, \mathbf{T}_i^{b}\, {\cal S}_i^{\alpha}(q_{12})\,{V}_3^{\mathrm{red}\,\alpha\mu_1 \mu_2}(q_1, q_2)
\,=\, \frac{i}{s_{12}}\, f^{a_1a_2 b}\,{V}_3^{\mathrm{red}\,\alpha\mu_1 \mu_2}(q_1, q_2)\, \mathbf{J}_i^{b\alpha}(q_{12})\,,
\end{align}
where $q_{12}=q_1+q_2$. We use the reduced vertex \eqref{vertex-g3-reduced} with the child indices $\mu_1,\mu_2$ open. Restoring the two terms in \eqref{vertex-g3-difference} gives the Feynman-gauge form. The internal gluon with indices $(\alpha,b)$ is the root of the two-gluon block. As with larger blocks, we include its propagator $i/s_{12}$ in the block and keep the eikonal denominator $1/x_{12}$ separate.

\vskip 5pt
The contribution of the second diagram, summed over the two orderings of the eikonal insertions along the hard line, is
\begin{align}\label{soft-vertex-2-2}
\mathbf{T}_i^{a_2}\mathbf{T}_i^{a_1}\, {\cal S}_{i}^{\mu_2}(q_2)\,{\cal S}_{i}^{\mu_1}(q_{12})  + (1\leftrightarrow 2)\,.
\end{align}

\vskip 5pt
{\bf The order of the charges.} In the second diagram of figure~\ref{fig-sev-2}, gluon 2 is emitted closer to the outgoing end of the line, while gluon 1 is emitted closer to the hard scattering. The charge of the outer insertion appears on the left in the product $\mathbf{T}_i^{a_2}\mathbf{T}_i^{a_1}$ acting on $\ket{\mathcal{M}_n}$. For a hard quark, this is the order of the color matrices along the spinor line, $\bar u(p_i)\cdots t^{a_2}\cdots t^{a_1}\cdots$. Each eikonal propagator carries the soft momentum accumulated from the outgoing end, $q_2$ for the outer insertion and $q_{12}$ for the inner one.

\vskip 5pt
The color charges in \eqref{soft-vertex-2-2} are symmetrized by the identity
\begin{align}\label{color-charge-decomp-2}
  \mathbf{T}_i^{a} \mathbf{T}_i^{b} \,=\, \frac{1}{2}\{\mathbf{T}_i^{a}, \mathbf{T}_i^{b}\}
  + \frac{1}{2}[\mathbf{T}_i^{a}, \mathbf{T}_i^{b}]
  \,=\, \frac{1}{2}\{\mathbf{T}_i^{a}, \mathbf{T}_i^{b}\}
  + \frac{i}{2} f^{abc}\mathbf{T}_i^{c}\,.
\end{align}
With the eikonal identity (proved for any number of insertions in appendix~\ref{app-shuffle}; it is the abelian part of~(3.12)--(3.13) in~\cite{Berends:1988zn})
\begin{align}\label{eikonal-identity-2}
{\cal S}_i^{\mu_1}(q_{12})\,{\cal S}_i^{\mu_2}(q_2) + {\cal S}_i^{\mu_2}(q_{12})\,{\cal S}_i^{\mu_1}(q_1)
\,=\, {\cal S}_i^{\mu_1}(q_1)\,{\cal S}_i^{\mu_2}(q_2)\,,
\end{align}
equation~\eqref{soft-vertex-2-2} becomes
\begin{align}\label{soft-vertex-2-2-1}
\frac{1}{2}\{\mathbf{T}_i^{a_1}, \mathbf{T}_i^{a_2}\}\, {\cal S}_{i}^{\mu_1}(q_1)\,{\cal S}_{i}^{\mu_2}(q_{2})
+ \frac{i}{2} f^{a_1 a_2 b}\,\mathbf{T}_i^{b}\,{\cal S}_{i}^{\mu_1}(q_{12}) \big({\cal S}_{i}^{\mu_2}(q_1) - {\cal S}_{i}^{\mu_2}(q_2)\big)\,.
\end{align}
Combining \eqref{soft-vertex-2-1} and \eqref{soft-vertex-2-2-1} gives the single-line current for two soft gluons
\begin{align}\label{vertex-2}
\mathbf{J}_i^{a_1a_2  \mu_1\mu_2}(q_1,q_2) \,=\,
\frac{1}{2}\,\big\{\mathbf{J}_i^{a_1 \mu_1}(q_1),\, \mathbf{J}_i^{a_2 \mu_2}(q_2)\big\}
+ \mathbf{K}_i^{a_1a_2  \mu_1\mu_2}(q_1,q_2)\,,
\end{align}
where the irreducible two-gluon kernel is
\begin{align}
\mathbf{K}_i^{a_1a_2 \mu_1\mu_2}(q_1,q_2)
\,&=\,  i f^{a_1 a_2 b}\, \mathbf{T}_i^{b}
  \bigg[\frac{1}{2}\,{\cal S}_i^{\mu_1}(q_{12})\big({\cal S}_i^{\mu_2}(q_1) - {\cal S}_i^{\mu_2}(q_2)\big)
  + \frac{1}{s_{12}}\, V_3^{\mathrm{red}\,\alpha\mu_1 \mu_2}(q_1,q_2)\,{\cal S}_i^{\alpha}(q_{12})
  \bigg]
\nonumber\\*[0.4 em]
\,&=\,  i f^{a_1 a_2 b}
  \bigg[\frac{1}{2}\,g^{\alpha\mu_1}\,\big({\cal S}_i^{\mu_2}(q_1) - {\cal S}_i^{\mu_2}(q_2)\big)
  + \frac{1}{s_{12}}\, V_3^{\mathrm{red}\,\alpha\mu_1 \mu_2}(q_1,q_2)
  \bigg]
\, \mathbf{J}_i^{b\alpha}(q_{12})\,.
\label{K2}
\end{align}
The square bracket in the first line of \eqref{K2} is antisymmetric under the simultaneous exchange $(q_1,\mu_1)\leftrightarrow(q_2,\mu_2)$. Its first term equals $\tfrac12\,p_i^{\mu_1}p_i^{\mu_2}\,(p_i\cdot q_2-p_i\cdot q_1)/[(p_i\cdot q_1)(p_i\cdot q_2)(p_i\cdot q_{12})]$, and its second inherits the antisymmetry of $V_3^{\rm red}$. The kernel $\mathbf{K}_i(12)\equiv\mathbf{K}_i^{a_1a_2\mu_1\mu_2}(q_1,q_2)$ is therefore Bose symmetric since $f^{a_1a_2b}$ is also antisymmetric. This irreducible kernel is the contribution left after subtracting the symmetric product of single emissions.

\vskip 5pt
In the full two-gluon current, emission from two distinct lines, $i \ne j$, gives
\begin{align}\label{J2-2}
 \sum_{\substack{i,j=1\\ i\ne j}}^{n} \mathbf{J}_i^{a_1 \mu_1}(q_1)\, \mathbf{J}_j^{a_2 \mu_2}(q_2)
 \,=\, \frac{1}{2}\sum_{\substack{i,j=1\\ i\ne j}}^{n} \big\{\mathbf{J}_i^{a_1 \mu_1}(q_1),\, \mathbf{J}_j^{a_2 \mu_2}(q_2)\big\}\,,
\end{align}
because color charges acting on different hard lines commute. For emission of both gluons from the same line $i$, we obtain from \eqref{vertex-2}
\begin{align}\label{J2-1}
 \sum^n_{i} \mathbf{J}_i^{a_1a_2  \mu_1\mu_2}(q_1,q_2)
 \,=\, \sum^n_{i}\bigg[\frac{1}{2}\,\big\{\mathbf{J}_i^{a_1 \mu_1}(q_1),\, \mathbf{J}_i^{a_2 \mu_2}(q_2)\big\}
+ \mathbf{K}_i^{a_1a_2  \mu_1\mu_2}(q_1,q_2)\bigg]\,.
\end{align}
Adding the two contributions gives the unrestricted double sum
\begin{align}\label{J2-full-1}
 \mathbf{J}^{a_1a_2  \mu_1\mu_2}(q_1,q_2)
 \,=\,
 \frac{1}{2}\sum^n_{i,j} \big\{\mathbf{J}_i^{a_1 \mu_1}(q_1),\, \mathbf{J}_j^{a_2 \mu_2}(q_2)\big\}
+ \sum^n_{i} \mathbf{K}_i^{a_1a_2  \mu_1\mu_2}(q_1,q_2)
\nonumber\\*[0.4 em]
\,=\,
\frac{1}{2}\big\{\mathbf{J}^{a_1 \mu_1}(q_1),\, \mathbf{J}^{a_2 \mu_2}(q_2)\big\}
+ \mathbf{K}^{a_1a_2  \mu_1\mu_2}(q_1,q_2)\,,
\end{align}
where $\mathbf{K}(12)=\mathbf{K}^{a_1a_2\mu_1\mu_2}=\sum_i \mathbf{K}_i^{a_1a_2\mu_1\mu_2}$ is the kernel summed over the hard lines. Thus the full current has the same structure as \eqref{vertex-2}, with the sums over hard lines performed on each kernel separately. Summing the single-line currents alone would miss emissions from distinct lines. Equations~\eqref{vertex-2} and~\eqref{J2-full-1} reproduce the double-soft current~\cite{Proceedings:1992fla,Catani:1999ss}. In particular, (102) in~\cite{Catani:1999ss} agrees term by term with the reduced kernel~\eqref{K2}. The color-ordered factor is given by (3.11) in~\cite{Berends:1988zn}. The irreducible correlation $\boldsymbol{\Gamma}^{(2)}_{\rm CCT}$ defined by (2.11) in~\cite{Catani:2019nqv} corresponds to $\mathbf{K}(12)$.

\vskip 5pt
{\bf The pattern.} The construction generalizes to any number of soft gluons in terms of off-shell blocks. The block $\mathbf{H}_i(B)$ describes the emission of the soft gluons in $B$ at one eikonal insertion, without its eikonal propagator (\S\,\ref{sec-sev-structure}). For a single gluon, the block is $\mathbf{H}_i(r)=\mathbf{T}_i^{a_r}\,p_i\cdot e_r$, or $\mathbf{T}_i^{a_r}p_i^{\mu_r}$ with the index left open, as in \eqref{K2}. The insertion $\mathbf{H}_i(12)$ represents the $1\to2$ off-shell block in the first diagram of figure~\ref{fig-sev-2}. A product $\mathbf{H}_i(B_1)\cdots\mathbf{H}_i(B_k)$ lists the blocks from the outgoing end of the line inward, as in the second diagram, and the eikonal propagators carry the partial sums $q_{B_1}$, $q_{B_1}+q_{B_2}$, \ldots. In the two-gluon block, the color chain follows the order of the two child slots, as illustrated by $f^{a_1a_2b}\mathbf{T}_i^{b}=-i[\mathbf{T}_i^{a_1},\mathbf{T}_i^{a_2}]$ in \eqref{soft-vertex-2-1}. In terms of the blocks and the eikonal invariants $x_B$, the two-gluon kernel is
\begin{align}\label{K2-pattern}
\mathbf{K}_i(12) \,=\, \omega_1(x_{12})\,\mathbf{H}_i(12)
\,+\, \omega_2(x_1,x_2)\,\big[\mathbf{H}_i(1),\mathbf{H}_i(2)\big]\,,
\end{align}
with the attachment weights
\begin{align}\label{kernels-12}
\omega_1(y_1) \,=\, \frac{1}{y_1}\,,
\qquad\qquad
\omega_2(y_1,y_2) \,=\, \frac{y_2-y_1}{2\,y_1y_2\,(y_1{+}y_2)}\,.
\end{align}
The first term in \eqref{K2-pattern} comes from gluon splitting. The second is the commutator part of the two successive emissions after subtracting their symmetrized product. Equivalently, $\mathbf{K}_i(12)=\widehat\Gamma_i^{\mu_1\mu_2}(12)\,\mathbf{c}_i(12)$, with the color chain $\mathbf{c}_i(12)=[\mathbf{T}_i^{a_1},\mathbf{T}_i^{a_2}]=if^{a_1a_2b}\mathbf{T}_i^{b}$ defined in \eqref{color-chain-collapse} and the reduced chain coefficient $\widehat\Gamma_i^{\mu_1\mu_2}(12)$ given by the square bracket in the first line of \eqref{K2}. Using $V_3$ in place of $V_3^{\rm red}$ gives the Feynman-gauge chain coefficient $\Gamma_i^{\mu_1\mu_2}(12)=\widehat\Gamma_i^{\mu_1\mu_2}(12)+\big(\mathcal{S}_i^{\mu_1}(q_{12})\,q_2^{\mu_2}-\mathcal{S}_i^{\mu_2}(q_{12})\,q_1^{\mu_1}\big)/s_{12}$. The additional terms are precisely those removed by the deletion rule of \S\,\ref{sec-feynman-rules}. The weights in the two terms depend only on the eikonal invariants of the ordered blocks.

\section{Exponentiation of the soft current}\label{sec-A3}

\label{sec-sev}

For more than two gluons, we can still sum the soft trees at each insertion independently using the Berends--Giele recursion, (2.18)--(2.19) in~\cite{Berends:1987me}. The remaining sum over insertion orders exponentiates, with each kernel linear in the color charge of the emitting parton.

\vskip 5pt
The $m$-gluon single-line current $\mathbf{J}_i(X)$, $X=\{1,\ldots,m\}$, or $\mathbf{J}_i^{a_1\cdots a_m\,\mu_1\cdots\mu_m}(q_1,\ldots,q_m)$ in full, collects the tree diagrams in which the $m$ soft gluons are produced from the hard line $i$ alone. Equivalently, it is the tree-level, leading-power $m$-gluon matrix element of the semi-infinite Wilson line of the hard parton $i$~\cite{Feige:2013zla,Feige:2014wja}. We first take the logarithm on one line. Its kernels $\mathbf{K}_i(B)$ then add over hard lines, so that exponentiating their sum includes emissions from distinct lines.

\subsection{Exponentiation on one hard line}
\label{sec-sev-structure}

{\bf Structure of the diagrams.} At tree level and to leading power in the soft limit, a connected subtree of soft gluons attaches to exactly one hard line (\S\,\ref{sec-soft-current}). Three choices therefore specify a diagram. We partition the label set $X=\{1,\ldots,m\}$ into $k$ nonempty blocks, choose the tree that produces the gluons of each block from one off-shell gluon and order the $k$ eikonal insertions along the hard line.

The off-shell current of Berends and Giele~\cite{Berends:1987me} sums over the trees in the second step. Let $\mathcal{A}^{a\alpha}(B;e)$ be the current that produces the on-shell gluons of the block $B$ from one off-shell leg, the root, of color $a$ and Lorentz index $\alpha$. The external leg of each gluon $r\in B$ is contracted with a vector $e_r$, and the current includes its own root propagator for $|B|>1$ but not the eikonal insertion. It is generated by
\begin{align}\label{BG-recursion}
\mathcal{A}^{a\alpha}(B;e) \,=\, \frac{i}{s_B}\bigg[&
\sum_{\{B_1,B_2\}\in\Pi_2(B)} f^{ac_1c_2}\;
V_3^{\alpha\nu_1\nu_2}(q_{B_1},q_{B_2})\;
\mathcal{A}^{c_1\nu_1}(B_1;e)\,\mathcal{A}^{c_2\nu_2}(B_2;e)
\nonumber\\[0.2em] &
+\; i\!\!\!\sum_{\{B_1,B_2,B_3\}\in\Pi_3(B)}\ \sum_{\sigma\in \mathfrak{S}_{\{2,3\}}}\!\!
\varphi^{a}_{c_1c_{\sigma_2}c_{\sigma_3}}\;
V_4^{\alpha\nu_1\nu_{\sigma_2}\nu_{\sigma_3}}
\nonumber\\[0.2em] &\hskip 120pt\times
\mathcal{A}^{c_1\nu_1}(B_1;e)\,\mathcal{A}^{c_2\nu_2}(B_2;e)\,
\mathcal{A}^{c_3\nu_3}(B_3;e)\bigg],
\end{align}
starting from $\mathcal{A}^{a\alpha}(\{r\};e)=\delta^{aa_r}e_r^{\alpha}$, which carries no propagator. The two terms implement the cubic and quartic rules in \eqref{feynman-rules}. Here $V_3$ and $V_4$ are the tensors defined in \eqref{vertex-g3-full}--\eqref{vertex-g4}, with the root index $\alpha$ in their first slot, and $\varphi$ is the real structure-constant chain defined in \eqref{f-chain}. Each summand is invariant under permutations of its blocks, so both outer sums run over unordered partitions. We write $\Pi_k(B)$ for the partitions of $B$ into $k$ nonempty blocks and $\Pi(B)$ for all partitions. The recursion generates precisely the tree diagrams, each once. We keep the adjoint basis and the quartic vertex explicit. The color-flow recursion (3.22)--(3.23) in~\cite{Duhr:2006iq} sums over the same partitions with an auxiliary tensor field for the quartic vertex. See also the equivalent Dyson--Schwinger algorithm in~\cite{Papadopoulos:2005ky}.

All expressions below are multilinear in the test vectors $e_r$ of \S\,\ref{sec-conventions}, so the substitution $e_r^{\nu}\to g^{\nu\mu_r}$ restores the open external indices. When the dependence on $e$ is immaterial, we write $\mathcal{A}^{a\alpha}(B)$. If all external vectors are transverse, $q_r\cdot e_r=0$, as for physical polarizations, we may replace every $V_3$ in \eqref{BG-recursion} by the reduced vertex $V_3^{\rm red}$ of \eqref{vertex-g3-reduced}. This applies to both internal and external vertices. Contracting the discarded piece \eqref{vertex-g3-difference} with the two subcurrents gives
\begin{align}\label{reduction-licence}
&\big[V_3-V_3^{\rm red}\big]^{\alpha\nu_1\nu_2}(q_{B_1},q_{B_2})\,
\mathcal{A}^{c_1\nu_1}(B_1)\,\mathcal{A}^{c_2\nu_2}(B_2)
\nonumber\\*
&\quad\,=\, \mathcal{A}^{c_1\alpha}(B_1)\,\big[q_{B_2}\newcdot\mathcal{A}^{c_2}(B_2)\big]
\,-\, \mathcal{A}^{c_2\alpha}(B_2)\,\big[q_{B_1}\newcdot\mathcal{A}^{c_1}(B_1)\big]\,,
\end{align}
which vanishes because each subcurrent is transverse to its total momentum. For a single gluon this follows from $q_r\cdot e_r=0$, and for a block from conservation $q_B\cdot\mathcal{A}^{a}(B)=0$ of the Berends--Giele current,~(2.26) in~\cite{Berends:1987me}.

The eikonal vertex \eqref{eikonal-vertex} contracts the root leg with $p_{i\alpha}$, so only the contracted current appears:
\begin{align}\label{def-W}
H_i^{a}(B;e) \,\equiv\, p_{i\alpha}\,\mathcal{A}^{a\alpha}(B;e)\,,
\qquad
H_i^{a}(\{r\};e) \,=\, \delta^{a a_r}\,p_i\newcdot e_r\,,
\qquad
\mathbf{H}_i(B) \,\equiv\, \mathbf{T}_i^{a}\,H_i^{a}(B;e)\,.
\end{align}
The insertion $\mathbf{H}_i(B)$ emits the block $B$ from hard line $i$ through a single color charge. Its adjoint coefficient $H_i^{a}(B)$ carries the soft colors and includes the root propagator for $|B|>1$. We keep the eikonal denominator separate, so for a single gluon $\mathbf{H}_i(r)=\mathbf{T}_i^{a_r}\,p_i\cdot e_r$.

The eikonal propagators encode the third choice, the insertion order. We list the blocks from the outgoing end of the hard line inward, starting with $B_1$ (\S\,\ref{sec-sev-12}). At leading power the $l$-th hard propagator is $1/[2p_i\cdot(q_{B_1}+\cdots+q_{B_l})]$. Proceeding inward (\S\,\ref{sec-eikonal-approximation}), we reduce each eikonal numerator to $2p_i^{\alpha}$ times the same external spinor or polarization vector. The factors of $2$ cancel, and one ordering contributes the ordered attachment weight
\begin{align}\label{def-x-and-E}
\mathcal{E}_i(B_1,\ldots,B_k) \,\equiv\, \prod_{l=1}^{k} \frac{1}{x_{iB_1}+x_{iB_2}+\cdots+x_{iB_l}}\,,
\end{align}
the product of its $k$ eikonal propagators, with $x_{B_1}+\cdots+x_{B_l}=x_{B_1\cup\cdots\cup B_l}$ by additivity. Summing over all three choices gives the single-line current for a set $X$ of soft gluons,
\begin{empheq}[box=\fbox]{align}\label{sev-master}
\mathbf{J}_i(X)
\,=\!\!\!\! \sum_{(B_1,\ldots,B_k)\in\operatorname{OP}(X)}\!\!\!\!
\mathcal{E}_i(B_1,\ldots,B_k)\;
\mathbf{H}_i(B_1)\,\mathbf{H}_i(B_2)\cdots \mathbf{H}_i(B_k)\,,
\end{empheq}
where $\operatorname{OP}(X)$ denotes the ordered partitions of $X$ into nonempty disjoint blocks $(B_1,\ldots,B_k)$ with $1\le k\le |X|$. We set $\mathbf{J}_i(\emptyset)=\mathbf{1}$.
For $X=\{1,2\}$ the ordered set partitions are $(\{1,2\})$, $(\{1\},\{2\})$ and $(\{2\},\{1\})$, so
\begin{align}\label{sev-master-m2}
\mathbf{J}_i(12) \,=\, \frac{\mathbf{H}_i(12)}{x_{12}}
\,+\, \frac{\mathbf{H}_i(1)\mathbf{H}_i(2)}{x_1\,x_{12}}
\,+\, \frac{\mathbf{H}_i(2)\mathbf{H}_i(1)}{x_2\,x_{12}}\,,
\end{align}
where the first term corresponds to the first diagram in figure~\ref{fig-sev-2} and gives \eqref{soft-vertex-2-1} with $\mathcal{A}^{a\alpha}(12)$ from the first line of \eqref{BG-recursion}. The last two terms correspond to the two orderings of the second diagram, \eqref{soft-vertex-2-2}. Sections~\ref{sec-sev-3} and~\ref{sec-sev-4} evaluate \eqref{sev-master} at $m=3$ and $m=4$.

For a fixed color ordering, only partitions into consecutive blocks contribute to~\eqref{sev-master}. After contraction with the soft polarizations this gives, up to normalization, the one-sided soft factor (4.1)--(4.4) in~\cite{Berends:1988zn}. Two such factors describe emission between adjacent hard gluons, (4.7) there. They also enter the conjectured two-line formula (4.21) in~\cite{Zlotnikov:2017ahq} through the functions $P^{(i)}$ in (4.2), (4.10) and (4.16) there, up to a term in (4.16) independent of the hard momentum that cancels between the lines. The formula was checked against tree amplitudes at $m=4,5$. With the Wilson-line direction in place of $p_i$, the semi-infinite line retains the total-momentum propagator in~\eqref{def-x-and-E}, as shown by (30) in~\cite{Kotko:2016qxv}. On an infinite line a delta function replaces it, (45) and (47)--(49) in~\cite{Cruz-Santiago:2015nxa} and (29), (32) in~\cite{Kotko:2016qxv} (see also~\cite{Kotko:2014aba}).

\vskip 5pt
{\bf The single-line current is an exponential.} The ordered products in \eqref{sev-master} contain both successive independent emissions and correlations due to noncommuting color charges. To separate the two, we exploit a factorization property of the eikonal weights. Initially take $\mathrm{Re}\,x_B>0$ for every block. Writing $1/x_B = \int_0^\infty\! du\, e^{-u\,x_B}$ turns the ordered attachment weight into an ordered integral over a simplex,
\begin{align}\label{simplex}
\mathcal{E}_i(B_1,\ldots,B_k)
\,=\, \int_{\infty>u_1>\cdots>u_k>0} \! d^k u\;\prod_{l=1}^{k} e^{-x_{B_l}u_l}\,,
\end{align}
so $\mathbf{J}_i$ is the multilinear part of a path-ordered exponential along the Wilson line, with larger $u$ to the left. Equivalently, the weights obey a shuffle relation that requires no integral representation. A shuffle of two lists of blocks interleaves them while preserving the order within each list~\cite{Ree:1958}. The sum of the weights over all shuffles equals the product of the weights of the two lists. The simplest case
\begin{align}\label{eikonal-identity-blocks}
\frac{1}{x_S}\,\frac{1}{x_T} \,=\, \frac{1}{x_{S\cup T}}\left(\frac{1}{x_S}+\frac{1}{x_T}\right)
\qquad (S\cap T=\emptyset)
\end{align}
is the two-emission eikonal identity~\eqref{eikonal-identity-2} written for blocks. It follows from the additivity of $x_B$ in $B$ alone. The same additivity, applied by induction (appendix~\ref{app-shuffle}), gives the general relation for two ordered sequences $u$ and $v$ of blocks,
\begin{align}\label{shuffle-general}
\sum_{\sigma\,\in\,u\,\text{\rm\;shuffle\;}v} \mathcal{E}(\sigma) \;=\; \mathcal{E}(u)\,\mathcal{E}(v)\,,
\end{align}
where the sum runs over the $\binom{|u|+|v|}{|u|}$ shuffles of $u$ and $v$, each counted once even if two of them give the same word. Here $x_u\equiv\sum_{B\in u}x_B$ sums the entries of a sequence with their multiplicity, and $\mathcal{E}(\emptyset)=1$. Iterating \eqref{shuffle-general} for $k$ single letters gives the eikonal shuffle identity~\eqref{shuffle-identity}. Appendix~\ref{app-shuffle} relates this scalar identity to the shuffle relations for color-ordered soft factors.

To isolate the irreducible correlations, assign to each soft gluon $r$ a commuting nilpotent marker $\xi_r$, $\xi_r^2=0$, and write $\xi_B=\prod_{r\in B}\xi_r$. We collect the blocks, currents and logarithm of the current over all subsets in the generating series
\begin{align}\label{magnus-generating}
\mathcal{H}_i \,=\, \sum_{B}\mathbf{H}_i(B)\,\xi_B\,,
\qquad
F_i \,=\, \mathbf{1}+\sum_{B}\mathbf{J}_i(B)\,\xi_B\,,
\qquad
\mathcal{K}_i \,\equiv\, \log F_i \,=\, \sum_{B}\mathbf{K}_i(B)\,\xi_B\,,
\end{align}
where the sums run over the nonempty subsets $B$ of the set $X=\{1,\ldots,m\}$ of soft gluons and $\mathbf{J}_i(B)$ is the current \eqref{sev-master} for the gluons of $B$ alone. The logarithm exists and terminates because every $\xi_r$ is nilpotent, and its coefficients {\it define} the irreducible kernels $\mathbf{K}_i(B)$, one per nonempty $B$. Since the $\xi_r$ commute and square to zero, a product $\xi_{B_1}\cdots \xi_{B_k}$ survives only when the blocks are disjoint, and is then $\xi_{B_1\cup\cdots\cup B_k}$. The coefficient of $\xi_X$ in $F_i=\exp\mathcal{K}_i$ is therefore
\begin{empheq}[box=\fbox]{align}\label{sev-exponentiation}
\mathbf{J}_i(X)
\,=\!\! \sum_{\{B_1,\ldots,B_k\}\in\Pi(X)}\!\!
\operatorname{Sym}\big(\mathbf{K}_i(B_1),\ldots,\mathbf{K}_i(B_k)\big)\,,
\end{empheq}
where the sum runs over unordered set partitions. The $1/k!$ in the symmetrized product \eqref{def-Sym} comes from the exponential. This identity holds for any family of operators indexed by subsets. The special property of the eikonal weights is that the logarithm involves only nested commutators.

\begin{theorem}[exponentiation on one hard line]\label{A3-thm-exponentiation}
Every irreducible kernel $\mathbf{K}_i(B)$ defined by \eqref{magnus-generating} is a linear combination of nested commutators of the blocks
$\mathbf{H}_i(B')$, $B'\subseteq B$, with coefficients that
are rational functions of the $x_{B'}$.
\end{theorem}

A linear combination of nested commutators is a Lie polynomial in the block letters. The recursion~\eqref{K-recursion}, derived directly from~\eqref{sev-master}, proves the theorem by induction on $|B|$ (\S\,\ref{sec-sev-exponent}). Applying the Poincar\'e--Birkhoff--Witt decomposition~\cite{Poincare:1900,Birkhoff:1937,Witt:1937} (theorem 0.2 in~\cite{Reutenauer:1993}) to each ordered product and summing the shuffles gives a second proof and the closed form~\eqref{K-master} (appendix~\ref{app-lie-part}). Equivalently, the logarithm is a Lie series by Ree's theorem~\cite{Ree:1958} applied to~\eqref{shuffle-general} (appendix~\ref{app-shuffle}), or by Chen's theorem~\cite{Chen:1957} for the iterated integrals~\eqref{simplex} (corollary 3.5 in~\cite{Reutenauer:1993}).

For $m\le4$, \eqref{sev-exponentiation} reads
\begin{align}\label{sev-exponentiation-low}
\mathbf{J}_i(1) &\,=\, \mathbf{K}_i(1)\,,
\qquad\quad
\mathbf{J}_i(12) \,=\, \operatorname{Sym}\big(\mathbf{K}_i(1),\mathbf{K}_i(2)\big) + \mathbf{K}_i(12)\,,
\nonumber\\[0.2em]
\mathbf{J}_i(123) &\,=\, \operatorname{Sym}\big(\mathbf{K}_i(1),\mathbf{K}_i(2),\mathbf{K}_i(3)\big)
 + \sum_{(rs|t)} \operatorname{Sym}\big(\mathbf{K}_i(rs),\mathbf{K}_i(t)\big) + \mathbf{K}_i(123)\,,
\nonumber\\[0.2em]
\mathbf{J}_i(1234) &\,=\, \operatorname{Sym}\big(\mathbf{K}_i(1),\mathbf{K}_i(2),\mathbf{K}_i(3),\mathbf{K}_i(4)\big)
 + \sum_{(rs|t|u)} \operatorname{Sym}\big(\mathbf{K}_i(rs),\mathbf{K}_i(t),\mathbf{K}_i(u)\big)
\nonumber\\ &\hskip 22pt
 + \sum_{(rs|tu)} \operatorname{Sym}\big(\mathbf{K}_i(rs),\mathbf{K}_i(tu)\big)
 + \sum_{(rst|u)} \operatorname{Sym}\big(\mathbf{K}_i(rst),\mathbf{K}_i(u)\big) + \mathbf{K}_i(1234)\,,
\end{align}
where $\mathbf{K}_i(r)=\mathbf{J}_i(r)=\mathbf{T}_i^{a_r}\,p_i\cdot e_r/x_r$ is the eikonal vertex \eqref{eikonal-vertex} contracted with $e_r$, and $(rs|t)$ denotes the set partition $\{\{r,s\},\{t\}\}$. The sum in $\mathbf{J}_i(123)$ runs over the $3$ partitions of shape $2{+}1$, and those in $\mathbf{J}_i(1234)$ over the $6$, $3$ and $4$ partitions of shapes $2{+}1{+}1$, $2{+}2$ and $3{+}1$. Each equation has as many terms as there are set partitions of $m$ elements, giving $2$, $5$ and $15$ terms for $m=2,3,4$, respectively. The second entry is the two-gluon single-line current \eqref{vertex-2}, with $\mathbf{K}_i(12)$ given by \eqref{K2}. For $m=5,6,7$ we group the terms by shape. Let $\mathbf{J}_i^{[\lambda]}(X)$ denote the sum of $\operatorname{Sym}\big(\mathbf{K}_i(B_1),\ldots,\mathbf{K}_i(B_k)\big)$ over the set partitions $\{B_1,\ldots,B_k\}$ of $X$ with shape $\lambda$, a partition of $|X|$ written with multiplicities as exponents. Then
\begin{align}\label{sev-exponentiation-56}
\mathbf{J}_i(12345) &\,=\, \mathbf{J}_i^{[1^5]}+\mathbf{J}_i^{[2\,1^3]}+\mathbf{J}_i^{[2^2\,1]}+\mathbf{J}_i^{[3\,1^2]}+\mathbf{J}_i^{[3\,2]}+\mathbf{J}_i^{[4\,1]}+\mathbf{K}_i(12345)\,,
\nonumber\\[0.2em]
\mathbf{J}_i(123456) &\,=\, \mathbf{J}_i^{[1^6]}+\mathbf{J}_i^{[2\,1^4]}+\mathbf{J}_i^{[2^2\,1^2]}+\mathbf{J}_i^{[2^3]}+\mathbf{J}_i^{[3\,1^3]}+\mathbf{J}_i^{[3\,2\,1]}+\mathbf{J}_i^{[3^2]}
\nonumber\\ &\hskip 22pt
+\mathbf{J}_i^{[4\,1^2]}+\mathbf{J}_i^{[4\,2]}+\mathbf{J}_i^{[5\,1]}+\mathbf{K}_i(123456)\,,
\nonumber\\[0.2em]
\mathbf{J}_i(1234567) &\,=\, \mathbf{J}_i^{[1^7]}+\mathbf{J}_i^{[2\,1^5]}+\mathbf{J}_i^{[2^2\,1^3]}+\mathbf{J}_i^{[2^3\,1]}+\mathbf{J}_i^{[3\,1^4]}+\mathbf{J}_i^{[3\,2\,1^2]}+\mathbf{J}_i^{[3\,2^2]}
\nonumber\\ &\hskip 22pt
+\mathbf{J}_i^{[3^2\,1]}+\mathbf{J}_i^{[4\,1^3]}+\mathbf{J}_i^{[4\,2\,1]}+\mathbf{J}_i^{[4\,3]}+\mathbf{J}_i^{[5\,1^2]}+\mathbf{J}_i^{[5\,2]}+\mathbf{J}_i^{[6\,1]}+\mathbf{K}_i(1234567)\,,
\end{align}
where each $\mathbf{J}_i^{[\lambda]}$ has the argument $X$ on the left. A shape with $c_j$ blocks of size $j$ accounts for $m!/\prod_j\big[(j!)^{c_j}c_j!\big]$ set partitions. In the order of the terms in~\eqref{sev-exponentiation-56}, the multiplicities are $1,10,15,10,10,5,1$ at five gluons, $1,15,45,15,20,60,10,15,15,6,1$ at six and $1,21,105,105,35,210,105,70,35,105,35,21,21,7,1$ at seven. They sum to $52$, $203$ and $877$, respectively.

\vskip 5pt
{\bf One color charge per kernel.} By theorem~\ref{A3-thm-exponentiation} each $\mathbf{K}_i(B)$ is a combination of nested commutators of the $\mathbf{H}_i$. All their charges act on the same hard line, so by \eqref{color-chain-collapse} every such commutator collapses to a single charge,
\begin{align}\label{nested-collapse}
\big[\mathbf{H}_i(B_1),\ldots,\mathbf{H}_i(B_k)\big] \,=\, i^{\,k-1}\, \varphi^{c}_{c_1c_2\cdots c_k}\,
\Big(\prod_{l=1}^{k}H_i^{c_l}(B_l)\Big)\,\mathbf{T}_i^{c}\,,
\end{align}
with left-nested brackets and the chain $\varphi$ as in \eqref{f-chain}. Hence every $\mathbf{K}_i(B)$ is {\it linear} in the color charge,
\begin{align}\label{K-is-linear}
\mathbf{K}_i(B) \,=\, \mathbf{T}_i^{c}\,K_i^{c}(B)\,,
\end{align}
where $K_i^{c}(B)$ depends on $f^{abc}$, $p_i$, the soft momenta, the external vectors and the metric. The hard parton enters this coefficient only through its momentum, so the same function applies to a quark, an antiquark or a gluon.

\subsection{Assembly over the hard lines}
\label{A3-assembly}

The soft current $\mathbf{J}$ in \eqref{soft-factorization-general} includes emissions from all $n$ hard lines. At tree level and to leading power in the soft limit, every soft subtree attaches to one hard line, and insertions on different lines are ordered independently. To obtain the full current, we therefore sum the product of single-line currents over all assignments of gluons to hard lines,
\begin{align}\label{full-current-assign}
\mathbf{J}(X) \,=\!\!\!
\sum_{X_1\sqcup\cdots\sqcup X_n=X}\!\!\!
\mathbf{J}_1(X_1)\,\mathbf{J}_2(X_2)\cdots\mathbf{J}_n(X_n)\,,
\end{align}
where the factors commute because the charges act on distinct hard lines. With the markers in \eqref{magnus-generating}, \eqref{full-current-assign} reads $F=\prod_iF_i$ for the series $F=\mathbf{1}+\sum_B\mathbf{J}(B)\,\xi_B$ of the full currents. The markers eliminate every product in which a gluon is assigned twice. Since $F_i=\exp\mathcal{K}_i$ and the $\mathcal{K}_i$ of different lines commute, $F=\exp\big(\sum_i\mathcal{K}_i\big)$, and the coefficient of $\xi_X$ is
\begin{empheq}[box=\fbox]{align}\label{full-current-master}
\mathbf{J}(X)
\,=\!\! \sum_{\{B_1,\ldots,B_k\}\in\Pi(X)}\!\!
\operatorname{Sym}\big(\mathbf{K}(B_1),\ldots,\mathbf{K}(B_k)\big)\,,
\qquad
\mathbf{K}(B) \,=\, \sum_{i}\mathbf{K}_i(B)\,,
\end{empheq}
so the replacement $\mathbf{K}_i\to\mathbf{K}$ in \eqref{sev-exponentiation} and its low-multiplicity expansions \eqref{sev-exponentiation-low} and \eqref{sev-exponentiation-56} gives the full current. At $m=2$ we recover \eqref{J2-full-1}. This argument uses only the single attachment of each soft subtree and the commutativity of charges on distinct hard lines. In particular, \eqref{full-current-master} holds on the full hard color space.

For $|X|>1$ and $n\ge2$ hard lines, the full current is not $\sum_i\mathbf{J}_i(X)$. By multilinearity, we can expand each $\operatorname{Sym}$ in \eqref{full-current-master} in the line labels of its kernels. The terms in which all kernels carry the same label sum to $\sum_i\mathbf{J}_i(X)$ by \eqref{sev-exponentiation}. The remaining terms give
\begin{align}\label{A3-cross-lines}
\mathbf{J}(X)-\sum_i\mathbf{J}_i(X)
\,=\!\!\sum_{\substack{\{B_1,\ldots,B_k\}\in\Pi(X)\\[0.1em] k\ge2}}\ \sum_{\substack{i_1,\ldots,i_k\\[0.1em] \text{not all equal}}}\!\!
\operatorname{Sym}\big(\mathbf{K}_{i_1}(B_1),\ldots,\mathbf{K}_{i_k}(B_k)\big)\,,
\end{align}
the emission of the gluons of $X$ from at least two different hard lines, with $i_l$ the hard line of the kernel of $B_l$. For $X=\{1,2\}$ the right-hand side is $\sum_{i\neq j}\mathbf{J}_i(1)\,\mathbf{J}_j(2)$, the contribution \eqref{J2-2}, and \eqref{A3-cross-lines} is the $m$-gluon version of the observation made below \eqref{J2-full-1}.

Restricting~\eqref{full-current-master} to one line and one gluon per insertion recovers the multiple-commutator expansion (theorems 5 and 6 in~\cite{Lam:1996uy}, section II in~\cite{Lam:1999dm} and sections IV--V in~\cite{Lam:1998tw}). In the strongly ordered regime the coherent-state operator for real and virtual emission also factorizes over hard lines, (3.3)--(3.4) in~\cite{Catani:1984dp}. The cluster expansion (2.11) there gives the generator of the energy-ordered exponential through order $g_s^3$ in (3.11). This generator differs from the logarithm of the ordered exponential (see also~\cite{Catani:1985xt}). Equations~(12)--(18) in~\cite{Lam:1999ue} relate the energy- and time-ordered forms. Related exponentiation results apply to webs with real emission from two non-abelian lines coupled through a singlet~\cite{Laenen:2008gt} and to squared amplitudes~\cite{Laenen:2010uz,vanBeekveld:2023liw}, including the generating functional (8.7)--(8.9) in~\cite{Catani:2019nqv}.

\subsection{Explicit form of the exponent}
\label{sec-sev-exponent}

We derive three equivalent expressions for $\mathbf{K}_i$. A projection onto nested commutators gives a closed formula. A recursion avoids the explicit sum over orderings, while a half-ladder expansion isolates the universal weights $\omega_k$ used in \S\,\ref{sec-explicit}.

\vskip 5pt
{\bf The exponent in closed form.} The operation that extracts $\mathbf{K}_i$ from \eqref{sev-master} keeps the commutator part of a product of charges and discards everything that is already a product of lower kernels. For two charges, this operation gives $\mathbf{T}^{a}\mathbf{T}^{b}\mapsto\frac12[\mathbf{T}^{a},\mathbf{T}^{b}]$, the second half of \eqref{color-charge-decomp-2}. For $k$ letters, it is the first Eulerian idempotent $E$, denoted by $\theta$ in~\cite{Solomon:1968} and given in bracket form by (1.2) there. Its restriction to words of length $k$ is $E_k$,
\begin{align}\label{eulerian-idempotent}
E_k(A_1,\ldots,A_k) \,=\, \sum_{\sigma\in \mathfrak{S}_k}
\frac{(-1)^{d(\sigma)}}{k^{2}\,\binom{k-1}{d(\sigma)}}\;
\big[A_{\sigma_1},A_{\sigma_2},\ldots,A_{\sigma_k}\big]\,,
\qquad
d(\sigma) = \sharp\{l<k:\ \sigma_l>\sigma_{l+1}\}\,,
\end{align}
a fixed combination of left-nested brackets whose coefficients depend on $\sigma$ only through its number of descents. In the word basis,
\begin{align}\label{theta-matrix-def}
E\big(A_{\sigma_1}\cdots A_{\sigma_k}\big) \,=\, \sum_{\sigma'\in \mathfrak{S}_k}
\Theta_{\sigma\sigma'}\;A_{\sigma'_1}\cdots A_{\sigma'_k}\,,
\end{align}
the $k!\times k!$ matrix $\Theta$ has the closed form
\begin{align}\label{theta-matrix}
\Theta_{\sigma\sigma'} \,=\, \frac{(-1)^{d(\pi)}}{k\,\binom{k-1}{d(\pi)}}\,,
\qquad \pi = \sigma^{-1}\sigma'\,,
\end{align}
depending on $\sigma$ and $\sigma'$ only through the number of descents of $\pi$. In Solomon's descent formula, (2.3) in~\cite{Solomon:1968} and corollary 3.16 in~\cite{Reutenauer:1993}, the coefficient of a word with $p=d+1$ ascending runs is $(-1)^{p-1}/(p\binom{k}{p})$. Relabeling by $\sigma$ sends $\pi$ to $\sigma\circ\pi$ and gives row $\sigma$ in~\eqref{theta-matrix}. The bracket coefficient in~\eqref{eulerian-idempotent} is smaller by a factor $k$ (appendix~\ref{app-lie-part}).
Throughout the rest of this subsection we treat each block as a formal non-commuting letter and extend $E$ linearly from words to polynomials. The resulting identities carry over to the operators because substituting $\mathbf{H}_i(B)\,\xi_B$ for the letter representing block $B$ defines an algebra homomorphism. It annihilates every word with overlapping blocks and commutes with the logarithm of \eqref{magnus-generating}. The projection $E$ fixes Lie polynomials and annihilates symmetrized products $\operatorname{Sym}(L_1,\ldots,L_k)$ of $k\ge2$ Lie polynomials (lemmas 7 and 8 in~\cite{Solomon:1968}, theorem 3.7 and corollary 3.16 in~\cite{Reutenauer:1993}). Thus only $\mathbf{K}_i(X)$ survives when we apply $E$ to~\eqref{sev-exponentiation}. Applying the same projection to the ordered sum~\eqref{sev-master} gives the exponent in closed form,
\begin{empheq}[box=\fbox]{align}\label{K-master}
\mathbf{K}_i(X) \,=\!\!\! \sum_{(B_1,\ldots,B_k)\in\operatorname{OP}(X)}\!\!\!
\mathcal{E}_i(B_1,\ldots,B_k)\;
E_k\big(\mathbf{H}_i(B_1),\ldots,\mathbf{H}_i(B_k)\big)\,,
\end{empheq}
again over ordered set partitions, with
\begin{align}\label{theta-list}
E_1(A_1) &\,=\, A_1\,,
\qquad
E_2(A_1,A_2) \,=\, \tfrac{1}{2}\,[A_1,A_2]\,,
\nonumber\\[0.3em]
E_3(A_1,A_2,A_3) &\,=\, \tfrac{1}{3}\,[A_1,A_2,A_3] - \tfrac{1}{6}\,[A_1,A_3,A_2]\,,
\nonumber\\[0.3em]
E_4(A_1,A_2,A_3,A_4) &\,=\, \tfrac{1}{12}\Big(3\,[A_1,A_2,A_3,A_4] - [A_1,A_2,A_4,A_3]
- [A_1,A_3,A_2,A_4]
\nonumber\\ &\hskip 45pt
- [A_1,A_3,A_4,A_2] - [A_1,A_4,A_2,A_3] + [A_1,A_4,A_3,A_2]\Big)\,.
\end{align}
We need only these four entries of the {\it fixed-first} form, with $A_1$ innermost in every bracket. For $E$ at arbitrary length, see~\eqref{theta-fixed-first} in appendix~\ref{app-lie-part}.

\vskip 5pt
For each ordering in~\eqref{K-master}, $E_k$ acts on $k$ off-shell blocks on a single hard line. The same commutator projection appears in the Magnus expansion of a path-ordered exponential~\cite{Magnus:1954zz,Blanes:2008xlr,Grensing:1986bg} and in the effective vertices for emission from a Wilson line, (20)--(22c) and (31), (33)--(36) in~\cite{Gardi:2013ita}. With $A_1$ farthest from the hard scattering, (22c) there gives $E_3$ in~\eqref{theta-list}. The first two rows of~\eqref{theta-matrix-3} give the word coefficients in (43a)--(43b) there. For the expansion through fourth order see (14)--(16) in~\cite{Vladimirov:2014wga} and (4.1)--(4.2), (A.1) in~\cite{Vladimirov:2015fea}. In the exponent of a Wilson-line correlator, subtraction of symmetrized products of lower-order webs leaves connected color factors ((9) and (17) in~\cite{Mitov:2010rp}, theorem 2.1 in~\cite{Gardi:2013ita}). A connected graph may contain several effective vertices on one line, so the single-charge property~\eqref{K-is-linear} need not extend to that exponent.

\vskip 5pt
{\bf The recursion.} Expanding \eqref{K-master} in the word basis using \eqref{theta-matrix} gives $k!$ orderings for each of the $S(m,k)\,k!$ ordered partitions into $k$ blocks, where $S(m,k)$ is a Stirling number of the second kind. The total $\sum_k S(m,k)(k!)^2$ reaches about $2.5\cdot10^9$ terms at $m=8$. We avoid enumerating them by organizing the recursion according to the number $\ell$ of commutators,
\begin{align}\label{K-recursion}
&\boldsymbol{\Omega}_{i,0}(X) \,=\, \mathbf{H}_i(X)\,,
\qquad
\boldsymbol{\Omega}_{i,\ell}(X) \,=\!\! \sum_{\emptyset\neq S\subsetneq X}\!\!
\big[\mathbf{K}_i(S),\,\boldsymbol{\Omega}_{i,\ell-1}(X\setminus S)\big]\,,
\nonumber\\*[0.3em]
&x_X\,\mathbf{K}_i(X) \,=\, \sum_{\ell=0}^{|X|-1}\beta_{\ell}\,\boldsymbol{\Omega}_{i,\ell}(X)\,,
\end{align}
where the Magnus coefficients $\beta_\ell$ are the Taylor coefficients of $t/(1-e^{-t})=\sum_{\ell\ge0}\beta_\ell\,t^\ell$. In terms of the Bernoulli numbers $\mathrm{B}_\ell$, with $\mathrm{B}_1=-\tfrac12$, they are $\beta_\ell=(-1)^\ell\,\mathrm{B}_\ell/\ell!$, namely $\beta_\ell=1,\ \tfrac12,\ \tfrac1{12},\ 0,\ -\tfrac1{720},\ 0,\ \tfrac1{30240}$ for $\ell=0,1,\ldots,6$. As the proof below shows, the sign of $\beta_{1}$ is fixed by the {\it prefix} partial sums in \eqref{def-x-and-E}. The opposite sign fails already at $m=2$. The recursion is triangular in $|X|$, since $\mathbf{K}_i(S)$ is evaluated on a strictly smaller set. For the same reason
\begin{align}\label{W-vanishing}
\boldsymbol{\Omega}_{i,\ell}(X) \,=\, 0 \qquad\text{unless}\qquad |X| \,\geq\, \ell+1\,,
\end{align}
since each of the $\ell$ brackets removes at least one label. We can therefore restrict the sum over $S$ in \eqref{K-recursion} to $1\le|S|\le|X|-\ell$, speeding up the recursion by skipping vanishing terms. At $|X|=1$ the recursion gives $x_r\mathbf{K}_i(r)=\mathbf{H}_i(r)$, the eikonal vertex \eqref{eikonal-vertex}, and at $|X|=2$
\begin{align}\label{K-recursion-m2}
x_{12}\,\mathbf{K}_i(12) \,=\, \mathbf{H}_i(12)
+ \tfrac12\Big(\tfrac{1}{x_1}-\tfrac{1}{x_2}\Big)\big[\mathbf{H}_i(1),\mathbf{H}_i(2)\big]\,,
\end{align}
which is the irreducible double-soft kernel \eqref{K2-pattern}, obtained without drawing a diagram.

All intermediate terms in~\eqref{K-recursion} are linear combinations of nested commutators of the blocks. We can therefore implement the recursion directly on the coefficients of the charges. Writing $\mathbf{K}_i(S)=\mathbf{T}_i^{c}K_i^{c}(S)$ and $\boldsymbol{\Omega}_{i,\ell}(X)=\mathbf{T}_i^{d}\,\Omega^{d}_{i,\ell}(X)$, we evaluate the outer bracket using~\eqref{color-Lie-algebra}. This gives step 3 in \S\,\ref{sec-sev-size}, with color factors $f^{abc}$ and coefficients $\beta_\ell$. The recursion depends on a block only through $\mathbf{H}_i(B)$ and $x_B$. For a given ordering of blocks the attachment weight is therefore independent of the number of gluons in each block.

\vskip 5pt
{\bf Proof of the recursion.} We derive the recursion as a Magnus expansion using the generating series \eqref{magnus-generating}. We fix the line $i$ throughout and assume only the definition of the $\mathbf{K}_i(B)$, namely $\mathcal{K}_i=\log F_i$. Let $\mathfrak{d}$ be the derivation defined by $\mathfrak{d} \xi_r=x_r\,\xi_r$. By the eikonal identity (additivity of $x_B$ in $B$), the derivation acts on a block as $\mathfrak{d} \xi_B=x_B\,\xi_B$. It commutes with the charges. The last $\mathcal{E}_i$-factor in \eqref{sev-master} is $1/x_X$, so peeling the last insertion off gives $x_X\mathbf{J}_i(X)=\sum_{\emptyset\ne B\subseteq X}\mathbf{J}_i(X\setminus B)\,\mathbf{H}_i(B)$, i.e.
\begin{align}\label{magnus-evolution}
\mathfrak{d} F_i \,=\, F_i\,\mathcal{H}_i\,,
\end{align}
with $\mathcal{H}_i$ on the {\it right} because the last block is the rightmost factor. This is the right-multiplication convention of theorem 13 in~\cite{Menous:2013log}. With $\mathrm{ad}_{\mathcal{K}_i}=[\mathcal{K}_i,\,\cdot\,]$, we insert $F_i=e^{\mathcal{K}_i}$ and use the identity $e^{-\mathcal{K}_i}\,\mathfrak{d} e^{\mathcal{K}_i}=\int_0^1\!e^{-t\mathcal{K}_i}(\mathfrak{d}\mathcal{K}_i)e^{t\mathcal{K}_i}\,dt=\frac{1-e^{-\mathrm{ad}_{\mathcal{K}_i}}}{\mathrm{ad}_{\mathcal{K}_i}}\,\mathfrak{d}\mathcal{K}_i$. This identity holds for any derivation $\mathfrak{d}$ because the integrand is $\frac{d}{dt}\big[e^{-t\mathcal{K}_i}\,\mathfrak{d} e^{t\mathcal{K}_i}\big]$ and $e^{-t\mathcal{K}_i}Ae^{t\mathcal{K}_i}=e^{-t\,\mathrm{ad}_{\mathcal{K}_i}}A$ for any $A$. Thus
\begin{align}\label{magnus-equation}
\mathcal{H}_i \,=\, \frac{1-e^{-\mathrm{ad}_{\mathcal{K}_i}}}{\mathrm{ad}_{\mathcal{K}_i}}\,\mathfrak{d}\mathcal{K}_i
\qquad\Longleftrightarrow\qquad
\mathfrak{d}\mathcal{K}_i \,=\, \frac{\mathrm{ad}_{\mathcal{K}_i}}{1-e^{-\mathrm{ad}_{\mathcal{K}_i}}}\,\mathcal{H}_i
\,=\, \sum_{\ell\ge0}\beta_{\ell}\,\mathrm{ad}_{\mathcal{K}_i}^{\,\ell}\,\mathcal{H}_i\,,
\end{align}
where the last step is the definition of the $\beta_\ell$, with $\beta_1=+\frac12$. Both power series are finite polynomials in the $\xi_r$, so no convergence question arises and no inverse of $\mathrm{ad}_{\mathcal{K}_i}$ is taken. The coefficient of $\xi_X$ on the left is $x_X\mathbf{K}_i(X)$. On the right, $\mathrm{ad}_{\mathcal{K}_i}^{\,\ell}\mathcal{H}_i$ sums over all decompositions of $X$ into a disjoint union $S_1\sqcup\cdots\sqcup S_\ell\sqcup B$. Each decomposition contributes $[\mathbf{K}_i(S_1),[\mathbf{K}_i(S_2),\ldots,[\mathbf{K}_i(S_\ell),\mathbf{H}_i(B)]\ldots]]$. The sum builds $\boldsymbol{\Omega}_{i,\ell}(X)$ one bracket at a time, giving \eqref{K-recursion}.

The recursion also proves theorem~\ref{A3-thm-exponentiation} by induction on $|X|$. The initial term $\boldsymbol{\Omega}_{i,0}(X)=\mathbf{H}_i(X)$ is a single block. For $\ell\ge1$, every term of $\boldsymbol{\Omega}_{i,\ell}(X)$ is a nested commutator of a block with kernels $\mathbf{K}_i$ on proper subsets of $X$. By the induction hypothesis, these kernels are combinations of nested commutators of the blocks. Hence $\mathbf{K}_i(X)$ is a combination of nested commutators of the blocks, with coefficients rational in the $x_B$. The sign of $\beta_1$ in \eqref{magnus-equation} follows from the order of the factors. If the last insertion acted from the left, $\mathfrak{d} F_i=\mathcal{H}_i F_i$, the same argument would give $t/(e^{t}-1)$ with linear coefficient $-\frac12$ instead of $+\frac12$.

Both~\eqref{K-master} and~\eqref{K-recursion} compute the coefficients of $\log F_i$. The recursion realizes the pre-Lie Magnus expansion~\cite{AgrachevGamkrelidze:1981,EbrahimiFard:2007pre,EbrahimiFardManchon:2012} with division by $x_B$ as the weight-zero Rota--Baxter operator. Appendix~\ref{app-rota-baxter} derives the pre-Lie product from the eikonal and Jacobi identities.

\vskip 5pt
{\bf The half-ladder basis and the universal attachment weights.} Expanding the dependent brackets in~\eqref{K-master} in a basis reveals the universal attachment weights. Grade $\mathbf{K}_i(X)$ by the number $k$ of eikonal insertions. For each partition of $X$ into $k$ blocks, we treat the blocks as distinct letters. The grade-$k$ contribution from this partition is a multilinear Lie polynomial, a combination of nested commutators in which every block occurs exactly once. Such polynomials span a space of dimension $(k-1)!$. A basis consists of the left-nested brackets with one chosen letter held innermost (section 5.6.2 in~\cite{Reutenauer:1993}). Taking the innermost letter to be the block $B_1$ that contains the lowest label of $X$ gives
\begin{empheq}[box=\fbox]{align}\label{K-minimal}
\mathbf{K}_i(X) \,=\!\!\!\sum_{\substack{(B_1,\ldots,B_k)\in\operatorname{OP}(X)\\[0.1em] \min X\,\in\,B_1}}\!\!\!
\omega_k\big(x_{B_1},\ldots,x_{B_k}\big)\;
\big[\mathbf{H}_i(B_1),\ldots,\mathbf{H}_i(B_k)\big]\,,
\end{empheq}
where the sum runs over the ordered set partitions whose {\it first} block contains the lowest label. This leaves $(k-1)!$ orderings for each unordered partition into $k$ blocks instead of $k!$. A single function $\omega_k$ suffices at each grade for every multiplicity. It is given by the {\it cut formula}
\begin{empheq}[box=\fbox]{align}\label{cut-formula}
\omega_k(y_1,\ldots,y_k) \,=\, \sum_{p=1}^{k}\frac{(-1)^{p+1}}{p}
\sum_{0=j_0<j_1<\cdots<j_p=k}\ \prod_{l=1}^{p}
\mathcal{E}\big(y_{j_{l-1}+1},\ldots,y_{j_l}\big)\,,
\end{empheq}
a sum over the $2^{k-1}$ ways of cutting the word $y_1\cdots y_k$ into consecutive pieces, with $\mathcal{E}(y_1,\ldots,y_k)=\prod_{l=1}^{k}(y_1{+}\cdots{+}y_l)^{-1}$ the ordered attachment weight \eqref{def-x-and-E} read as a function of its scalar arguments; $\mathcal{E}_i(B_1,\ldots,B_k)$ is this function at $y_l=x_{B_l}$. Equivalently, $\omega_k$ is the coefficient of the {\it product} $\mathbf{H}_i(B_1)\cdots\mathbf{H}_i(B_k)$ in the logarithm of \eqref{sev-master}, and \eqref{cut-formula} is \eqref{K-master} read off word by word. A product of $p$ ordered sub-partitions of $X$ reproduces the word $B_1\cdots B_k$ only if it cuts the word into $p$ consecutive pieces, whence the sum over cuts and the $(-1)^{p+1}/p$ of the logarithm. To see why this works, expand the left-nested bracket $[A_1,A_2,\ldots,A_k]$ into products. Exactly one product begins with $A_1$, namely $A_1A_2\cdots A_k$, and its coefficient is one. In the basis \eqref{K-minimal} the coefficient of a bracket is therefore the coefficient of the corresponding word.

In color space the fixed-first brackets give the Del Duca--Dixon--Maltoni half-ladder basis, (2.9) in~\cite{DelDuca:1999ha} and (2.1) in~\cite{DelDuca:1999rs}. In~\eqref{K-minimal} the letters are whole blocks. With gluon 1 as the root, the $(k-1)!$ words beginning with the lowest remaining label correspond to the 1,2-basis of $(k+1)$-gluon subamplitudes. The Kleiss--Kuijf relation (20) in~\cite{Kleiss:1988ne} fixes all other word coefficients, as used below in~\eqref{K-from-gamma}. Its equivalence to the shuffle relation (2.15) in~\cite{Berends:1988zn} follows from section 4.3 in~\cite{Kuijf:1991kn}. An all-$n$ proof is given in~\cite{DelDuca:1999rs}. For general Lie polynomials see proposition 2.4 in~\cite{Frost:2019fjn}.

The attachment weights, studied in \S\,\ref{sec-kernels}, obey a reversal rule and vanish at equal arguments:
\begin{align}\label{omega-symmetries}
\omega_k(y_k,\ldots,y_1) \,=\, (-1)^{k+1}\,\omega_k(y_1,\ldots,y_k)\,,
\qquad\qquad
\omega_k(y,\ldots,y) \,=\, 0 \qquad (k\ge2)\,.
\end{align}
Both follow from the vanishing of $\omega_k$ on shuffles, \eqref{omega-shuffle}, where they are derived together with two further relations. The reversal rule follows from the antipode of the shuffle algebra, which acts by signed reversal. At equal arguments the ordered sum is the exponential of the sum of the weighted letters.

\vskip 5pt
{\bf The color grading.} Equation~\eqref{K-minimal} also fixes how many structure constants a term of the exponent carries. A tree over a block $B$ has $v_3$ cubic and $v_4$ quartic vertices with $v_3+2v_4=|B|-1$,~\eqref{soft-tree-power-count}. By \eqref{feynman-rules} the tree carries one $f$ per cubic vertex and two per quartic. So $\mathbf{H}_i(B)=\mathbf{T}_i^{a}H_i^{a}(B)$ is one charge times a tensor homogeneous of degree $|B|-1$ in the structure constants, and a grade-$k$ bracket of blocks supplies $k-1$ more. Every term of $\mathbf{K}_i(X)$, $|X|=m$, therefore carries exactly one color charge and a color tensor homogeneous of degree
\begin{align}\label{color-grading}
(k-1)+\sum_{l=1}^{k}\big(|B_l|-1\big) \,=\, m-1
\end{align}
in the structure constants, independently of the grade $k$ and of the partition. At $m=3$ this reproduces the {\it maximally non-abelian} property of the irreducible three-gluon correlation stated below (3.6) in~\cite{Catani:2019nqv}. In the abelian limit $f^{abc}\to0$, only the single-gluon kernel survives.

\vskip 5pt
{\bf The exponent word by word.} Expanding the blocks themselves in words of the color charges gives the coefficient of every color chain in $\mathbf{K}_i(X)$ as a scalar function of the momenta and the external vectors. For a word $w=w_1w_2\cdots w_{|B|}$ on a set $B$ of soft gluons (\S\,\ref{sec-color-space}), $\mathbf{T}_i^{(w)}\equiv\mathbf{T}_i^{a_{w_1}}\mathbf{T}_i^{a_{w_2}}\cdots\mathbf{T}_i^{a_{w_{|B|}}}$ is the corresponding ordered product of charges. As for the blocks, the charges $\mathbf{T}_i^{a_r}$ are treated as formal non-commuting letters, one per soft gluon; every identity below holds in the free algebra on these letters and descends to the operators. For a polynomial $P$ in the letters, $[\mathbf{T}_i^{(w)}]\,P$ denotes the coefficient of the word $\mathbf{T}_i^{(w)}$ in $P$. The color-dressed block $\mathbf{T}_i^{a}\,\mathcal{A}^{a\alpha}(B;e)$ is multilinear in the charges of the gluons of $B$, so it expands in the $|B|!$ words,
\begin{align}\label{u-word}
\mathbf{T}_i^{a}\,\mathcal{A}^{a\alpha}(B;e) \,=\, \sum_{w}\, u_w^{\alpha}(e)\,\mathbf{T}_i^{(w)}\,,
\end{align}
and the coefficient $u_w^{\alpha}(e)$, the root vector of the word, is the color-ordered off-shell current for the ordering $w$. The root index $\alpha$ is open and the external indices are contracted with the test vectors. Leaving the external indices open gives the tensor $U^{\alpha;\mu_{w_1}\cdots\mu_{w_{|B|}}}(w)$, whose external slots follow the order of the word, so that $u_w^{\alpha}(e)=U^{\alpha;\mu_{w_1}\cdots\mu_{w_{|B|}}}(w)\prod_{r\in B}e_{r\mu_r}$. The root vectors obey the color-ordered Berends--Giele recursion
\cite{Berends:1987me},
\begin{align}\label{u-recursion}
s_w\,u_w^{\alpha} \,=\, \sum_{w=BC} V_3^{\alpha\nu_1\nu_2}(q_B,q_C)\,u_B^{\nu_1}u_C^{\nu_2}
\,+\, \sum_{w=BCD} V_4^{\alpha\nu_1\nu_2\nu_3}\,u_B^{\nu_1}u_C^{\nu_2}u_D^{\nu_3}\,,
\qquad
u_r^{\alpha}(e) \,=\, e_r^{\alpha}\,,
\end{align}
where the two sums run over splittings of the word $w$ into two and three consecutive nonempty subwords, respectively. Here $q_w$ is the total momentum of the letters of $w$ and $s_w=q_w^2$. The tensors $V_3$ and $V_4$ are given by \eqref{vertex-g3-full}--\eqref{vertex-g4} with the root index in the first slot. The argument $e$ of the root vectors is suppressed except in the seed, which for the open tensor is $U^{\alpha;\mu_r}(r)=g^{\alpha\mu_r}$. To compare with (2.18)--(2.19) in~\cite{Berends:1987me}, we put the root first, omit the trace basis and $2g^{n-1}$, and write the brackets (2.7) and (2.13) there as explicit vertex tensors. Each cubic vertex changes sign, $V^{\nu_1\nu_2\alpha}(k_1,k_2,-(k_1{+}k_2))=-V_3^{\alpha\nu_1\nu_2}(k_1,k_2)$. The current in that convention is therefore $(-1)^{|w|-1}u^{\alpha}_w$.

Equation~\eqref{u-recursion} follows from \eqref{BG-recursion} by reading its color factors as commutators. By \eqref{color-Lie-algebra} the cubic factor is $f^{ac_1c_2}\mathbf{T}_i^{a}=-i[\mathbf{T}_i^{c_1},\mathbf{T}_i^{c_2}]$, and by \eqref{color-chain-collapse} the two chains of the quartic rule are
\begin{align}\label{quartic-ordered-color}
\varphi^{a}_{c_1c_2c_3}\,\mathbf{T}_i^{a} \,=\, -\big[[\mathbf{T}_i^{c_1},\mathbf{T}_i^{c_2}],\mathbf{T}_i^{c_3}\big]\,,
\qquad
\varphi^{a}_{c_1c_3c_2}\,\mathbf{T}_i^{a} \,=\, -\big[[\mathbf{T}_i^{c_1},\mathbf{T}_i^{c_3}],\mathbf{T}_i^{c_2}\big]\,,
\end{align}
of which only the first contains the ordered product $\mathbf{T}_i^{c_1}\mathbf{T}_i^{c_2}\mathbf{T}_i^{c_3}$, with coefficient $-1$, since the bracket $[[\mathbf{T}_i^{c_1},\mathbf{T}_i^{c_2}],\mathbf{T}_i^{c_3}]$ contains it with coefficient one. With the factors $i/s_B$ and $i$ in \eqref{BG-recursion}, this sign and the two phases combine to give $+1$. We then expand the commutators into words. Induction on $|B|$ shows that $\mathbf{T}_i^{a}\mathcal{A}^{a\alpha}(B)$ is a combination of nested commutators of the charges whose word coefficients obey \eqref{u-recursion}. For a word $w$, the cubic rule gives one term for each cut of $w$ into two consecutive pieces, and the quartic rule gives one for each cut into three. For every word, the two color orderings in the quartic rule combine into a single tensor $V_4$. Its first slot holds the root, and the daughter slots follow the order of the word. The commutator form implies the vanishing shuffle sums $J_{w\,\text{\rm shuffle}\,w'}=0$ of color-ordered currents, (2.15)--(2.16) and (2.19)--(2.21) in~\cite{Berends:1988zn} (see also~\cite{Lee:2015upy,Mafra:2015vca,Mafra:2016ltu,Frost:2020eoa}). Contracting the root index with $p_i$,
\begin{align}\label{h-word}
h_i(w;e) \,\equiv\, p_i\newcdot u_w(e)\,,
\qquad\qquad
\mathbf{H}_i(B) \,=\, \sum_{w}\,h_i(w;e)\,\mathbf{T}_i^{(w)}\,,
\end{align}
so that in the last step of \eqref{u-recursion} the vertex tensors appear in the contracted forms $V_3^{p}$, $V_4^{p}$ defined in \eqref{Vp}. For a single gluon, $h_i(r;e)=p_i\cdot e_r$, or $p_i^{\mu_r}$ with the external index left open.

\vskip 5pt
{\bf Lorentz contractions in the recursion.} We can perform the Lorentz contractions recursively while keeping scalar products factored. For every word $w$ in the labels of a set $B$, the root vector of
\eqref{u-recursion} lies in the span of the $2|B|$ vectors $\{e_r,q_r:r\in B\}$,
\begin{align}\label{u-span}
u_w^{\alpha}(e) \,=\, \sum_{r\in B}\Big(c_{w,r}\;e_r^{\alpha} \,+\, d_{w,r}\;q_r^{\alpha}\Big)\,,
\qquad\qquad
h_i(w;e) \,=\, \sum_{r\in B}\Big(c_{w,r}\;p_i\newcdot e_r \,+\, d_{w,r}\;x_r\Big)\,,
\end{align}
with $c_{w,r}$, $d_{w,r}$ rational functions of the invariants. Every contraction internal to
\eqref{u-recursion} therefore reduces to $e_r\cdot e_s$,
$q_r\cdot e_s$ and $q_r\cdot q_s$, and the contraction with the hard line to
$p_i\cdot e_r$ and $x_r=p_i\cdot q_r$.
{\it Proof.} We proceed by induction on $|B|$, starting from $u_r^{\alpha}(e)=e_r^{\alpha}$. Assume the claim for the proper consecutive subwords of $w$. For the splitting $w=BC$, contracting the daughters into $V_3$ defined in \eqref{vertex-g3-full} gives, with the argument $e$ suppressed,
\begin{align}\label{u-span-cubic}
V_3^{\alpha\nu_1\nu_2}(q_B,q_C)\,u_B^{\nu_1}u_C^{\nu_2} \,=\,
\big[(2q_B{+}q_C)\newcdot u_C\big]\,u_B^{\alpha}
\,-\, \big[(2q_C{+}q_B)\newcdot u_B\big]\,u_C^{\alpha}
\,-\, \big(u_B\newcdot u_C\big)\,(q_B{-}q_C)^{\alpha}\,,
\end{align}
so the free index lies on $u_B$, $u_C$ or $q_B-q_C$. The first two vectors lie in the span by hypothesis, and the third is a difference of sums of leaf momenta. The quartic tensor \eqref{vertex-g4} carries no momentum, so for $w=BCD$ the same contraction returns $2(u_B\cdot u_D)u_C^{\alpha}-(u_B\cdot u_C)u_D^{\alpha}-(u_C\cdot u_D)u_B^{\alpha}$, with the free index on a daughter. Division by $s_w$ preserves the span. The span is thus closed under both sewings. Each square bracket and dot product above pairs two vectors in this span, proving the second part of the statement. $\square$

\vskip 3pt
The vectors need not be linearly independent. In particular, the derivation requires neither an inverse Gram matrix nor a four-dimensional identity. For the open tensor $U(w)$, \eqref{u-span} holds with $e_r^{\alpha}$ replaced by $g^{\alpha\mu_r}$, the form in which the ordered-forest expansion of appendix~\ref{app-forest} is written.

The ordered sum \eqref{sev-master} multiplies blocks, so its ordered-word coefficients follow by concatenation. Writing $\mathbf{J}_i(B)=\sum_w j_i(w;e)\mathbf{T}_i^{(w)}$ over the $|B|!$ words of $B$,
\begin{align}\label{j-word}
j_i(w;e) \,=\!\! \sum_{w=B_1B_2\cdots B_k}\!\! \mathcal{E}_i(B_1,\ldots,B_k)\;h_i(B_1;e)\,h_i(B_2;e)\cdots h_i(B_k;e)\,,
\end{align}
where the sum runs over the $2^{|B|-1}$ divisions of the word $w$ into consecutive nonempty subwords and $\mathcal{E}_i$, defined in \eqref{def-x-and-E}, is evaluated on their label sets. Only consecutive subwords can produce $w$ upon concatenation, as in the Wilson-line sum discussed after~\eqref{sev-master}. The same observation applies to the logarithm $\mathcal{K}_i=\sum_{p\ge1}(-1)^{p-1}(F_i-\mathbf{1})^p/p$. Denoting the coefficient of $\mathbf{T}_i^{(w)}$ in $\mathbf{K}_i(B;e)$ by $\gamma_i(w;e)$, we obtain
\begin{align}\label{log-word-rule}
{\gamma_i(w;e)} \,=\!\! \sum_{w=C_1C_2\cdots C_p}\!\! \frac{(-1)^{p-1}}{p}\;
j_i(C_1;e)\,j_i(C_2;e)\cdots j_i(C_p;e)\,,
\end{align}
where each $C_j$ is a consecutive nonempty subword. Inserting \eqref{j-word} and summing over the cuts of each fixed block sequence gives precisely the weight in \eqref{cut-formula}. Thus
\begin{align}\label{gamma-word}
{\gamma_i(w;e)}
\,=\!\! \sum_{w=B_1B_2\cdots B_k}\!\! \omega_k\big(x_{B_1},\ldots,x_{B_k}\big)\;
h_i(B_1;e)\,h_i(B_2;e)\cdots h_i(B_k;e)\,.
\end{align}
The division into blocks specifies which gluons belong to each subtree. The cuts in $\omega_k$ implement the subtractions in the logarithm for this fixed division. For example, $w=123$ has the four divisions $123$, $1|23$, $12|3$ and $1|2|3$, so
\begin{align}\label{gamma-word-example}
\gamma_i(123;e) \,=\,& \omega_1(x_{123})\,h_i(123;e) + \omega_2(x_1,x_{23})\,h_i(1;e)\,h_i(23;e)
+ \omega_2(x_{12},x_3)\,h_i(12;e)\,h_i(3;e)
\nonumber\\* &
+ \omega_3(x_1,x_2,x_3)\,h_i(1;e)\,h_i(2;e)\,h_i(3;e)\,,
\end{align}
and replacing every $\omega_k$ by the uncut weight $\mathcal{E}_i$ gives $j_i(123;e)$ instead. By the remark below \eqref{cut-formula}, a left-nested bracket beginning with $\mathbf{T}_i^{a_{w_1}}$ contains exactly one word beginning with that letter, namely $\mathbf{T}_i^{(w)}$ itself, with coefficient one. Since $\mathbf{K}_i(X)$ is a combination of nested commutators of the charges, it is therefore reconstructed from the $(m-1)!$ coefficients $\gamma_i(w;e)$ of the words that begin with the lowest label of $X$, the fixed-first color-chain coefficients,
\begin{align}\label{K-from-gamma}
\mathbf{K}_i(X;e) \,&=\!\! \sum_{w:\ w_1=\min X}\!\! \gamma_i(w;e)\,
\mathbf{c}_i(w)\,,
\nonumber\\*[0.2em]
K_i^{c}(X;e) \,&=\, i^{\,m-1}\!\! \sum_{w:\ w_1=\min X}\!\! \gamma_i(w;e)\,
\varphi_w^{c}\,,
\nonumber\\*[0.2em]
\gamma_i(w;e) \,&=\, \Big(\prod_{r\in w}e_{r\mu_r}\Big)\,\Gamma_i^{\mu_{w_1}\cdots\mu_{w_m}}(w)\,,
\nonumber\\*[0.2em]
\Big(\prod_{r\in w}e_{r\mu_r}\Big)\,\widehat\Gamma_i^{\mu_{w_1}\cdots\mu_{w_m}}(w)
\,&=\,\gamma_i(w;e)\Big|_{q_r\cdot e_r\to0\ (r\in w)}\,,
\end{align}
with $m=|X|$ and the color chains $\mathbf{c}_i(w)=i^{m-1}\varphi_w^{c}\,\mathbf{T}_i^{c}$ in \eqref{color-chain-collapse}, which give the second form. Each word beginning with $\min X$ is counted once, with no further factorial. The Kleiss--Kuijf relation discussed below~\eqref{cut-formula} fixes the remaining coefficients.

The coefficients are multilinear in the test vectors. In the third line of~\eqref{K-from-gamma}, the replacement $e_r^{\nu}\to g^{\nu\mu_r}$ restores the open indices of the Feynman-gauge chain coefficient $\Gamma_i(w)$ in the order of the word. For the reduced coefficient $\widehat\Gamma_i(w)$ in the last line, we first delete every monomial of $\gamma_i(w;e)$ containing $q_r\cdot e_r$ for some $r\in w$. This formal operation on scalar products removes precisely the terms proportional to $q_r^{\mu_r}$ in $\Gamma_i(w)$ (\S\,\ref{sec-feynman-rules} and corollary~\ref{w1-cor-proj}). The open tensors give the same contraction with physical vectors $e_r=\varepsilon_r^*$. At one gluon they coincide, $\Gamma_i^{\mu}(r)=\widehat\Gamma_i^{\mu}(r)=\mathcal{S}_i^{\mu}(q_r)$. At two gluons they differ by the terms below~\eqref{K2} arising from the difference between $V_3$ and $V_3^{\rm red}$.

Equations~\eqref{u-recursion}, \eqref{j-word} and \eqref{gamma-word} determine the Feynman-gauge coefficients directly from scalar products, bypassing the commutator expansion in~\eqref{K-minimal}. The deletion rule then gives the reduced coefficients. Expanding each $h_i(B_l;e)$ in~\eqref{gamma-word} down to single gluons by~\eqref{u-recursion} gives the ordered-forest expansion of $\gamma_i(w;e)$ in appendix~\ref{app-forest}.

\vskip 5pt
{\bf Minimality.} The brackets in \eqref{K-minimal} are a basis of the multilinear combinations of nested commutators of the {\it blocks}. A grade-$k$ term is a $k$-fold bracket of whole off-shell subtrees, with one space of dimension $(k-1)!$ per set partition into $k$ blocks; there are $S(m,k)(k-1)!$ such brackets at grade $k$ and $\dim(m)$ in all,~\eqref{dim-count}. The color content of $\mathbf{K}_i(X)$ is far smaller, because the blocks are themselves combinations of nested commutators of the charges. After expansion of the blocks via \eqref{u-recursion}, $\mathbf{K}_i(X)$ is a combination of $m$-fold nested commutators of the $m$ charges on the line. Each charge occurs once in every term. The $(m-1)!$ chain coefficients $\gamma_i(w;e)$ in \eqref{K-from-gamma} specify this combination. At $m=7$ the two counts are $9366$ and $720$. This reduction is distinct from the basis reduction in \eqref{K-minimal}.

\vskip 5pt
{\bf The color chains at finite $N_c$.} The $(m-1)!$ formal color chains $\mathbf{c}_i(w)$ in \eqref{K-from-gamma} are independent in the free Lie algebra. Their structure-constant chains $\varphi_w^{c}$ remain independent through $m=7$ for every $N_c\ge3$ and at $m=8$ for every $N_c\ge4$. At $N_c=3$ and $m=8$ the linear relations among them form a $56$-dimensional space. These relations are the multilinear identities of degree eight of the Lie algebra $\mathfrak{sl}(3)$ determined by Drensky and Kasparian~\cite{Drensky:1983eight}. For $\mathfrak{sl}(2)$ the chains are dependent from $m=5$ onward. The decomposition \eqref{K-from-gamma} of the exponent on the color chains is therefore unique through the seven soft gluons computed here, for every $N_c\ge3$; appendix~\ref{app-chains} gives the proofs and identifies the relations.

\subsection{Size and evaluation of the exponent}
\label{sec-sev-size}\label{sec-cost}

The number $\dim(m)$ of basis brackets in the exponent grows factorially with the multiplicity $m$. However, the coefficients require no attachment weights beyond $\omega_1,\ldots,\omega_m$, and the recursion builds the full table of irreducible kernels using exactly $m(3^{m-1}-2^{m-1})$ Lie brackets (table~\ref{tab-size}).

\vskip 5pt
{\bf (a) Growth.} Each set partition contributes one space of multilinear Lie polynomials. As long as the blocks are formal letters, the basis brackets in \eqref{K-minimal} are independent. Their number at multiplicity $m$ is
\begin{align}\label{dim-count}
\sum_{k=1}^{m} S(m,k)\,(k-1)! \,=\, 1,\ 2,\ 6,\ 26,\ 150,\ 1082,\ 9366
\qquad (m=1,\ldots,7)\,.
\end{align}
The same sequence $\dim(m)$ counts the {\it cyclically ordered set partitions} of $m$ labels, OEIS \texttt{A000629}$(m-1)$ \cite{OEIS:2026}, and equals $2\,\mathrm{Fub}(m-1)$ for $m\ge2$, with $\mathrm{Fub}$ the Fubini (ordered Bell) numbers. Its exponential generating function is $\sum_{m\ge1}\dim(m)\,t^m/m!=-\log(2-e^{t})$. Indeed, a nonempty labeled block has generating function $e^{t}-1$, so $\sum_{m}S(m,k)(k-1)!\,t^{m}/m!=(e^{t}-1)^{k}/k$, and summing over the grades $k$ gives $-\log\big(1-(e^{t}-1)\big)$.
The highest grade contains the $(m-1)!$ purely eikonal brackets in which every block is a single gluon. At seven gluons these account for only $720$ of the $9366$ basis brackets (appendix~\ref{app-counting}). All others involve at least one multi-gluon subtree.

\begin{table}[tbp]
\centering
\footnotesize
\setlength{\tabcolsep}{3pt}
\begin{tabular}{r l r r r r r r}
\hline\hline
$m$ & grades $S(m,k)(k-1)!$ & $\dim(m)$ & ordered & set & word & recursion & droppable\\
 & & & set part. & part. & coefficients & brackets & \\
\hline
1 & 1 & 1 & 1 & 1 & 1 & 0 & 0\\
2 & 1, 1 & 2 & 3 & 2 & 4 & 2 & 0\\
3 & 1, 3, 2 & 6 & 13 & 5 & 15 & 15 & 0\\
4 & 1, 7, 12, 6 & 26 & 75 & 15 & 64 & 76 & 4\\
5 & 1, 15, 50, 60, 24 & 150 & 541 & 52 & 325 & 325 & 15\\
6 & 1, 31, 180, 390, 360, 120 & 1082 & 4683 & 203 & 1956 & 1266 & 47\\
7 & 1, 63, 602, 2100, 3360, 2520, 720 & 9366 & 47293 & 877 & 13699 & 4655 & 126\\
8 & 1, 127, 1932, 10206, 25200, 31920, 20160, 5040 & 94586 & 545835 & 4140 & 109600 & 16472 & 318\\
\hline\hline
\end{tabular}
\caption{Columns two and three count the grade-$k$ basis brackets for $k=1,\ldots,m$ and give their sum $\dim(m)$ in~\eqref{dim-count}. Columns four and five count terms in~\eqref{sev-master} and~\eqref{sev-exponentiation}. Column six counts word coefficients over all nonempty subsets ($\lfloor \mathrm{e}\,m!\rfloor-1$). For~\eqref{K-recursion}, the last two columns give the total bracket count~\eqref{cost} and the number that can be skipped~\eqref{cost-saving}. The second, fourth and sixth columns correspond to the OEIS sequences \texttt{A028246}, \texttt{A000670} and \texttt{A000522}$(m)-1$.}
\label{tab-size}
\end{table}

\vskip 5pt
{\bf (b) Orbits.} The $\dim(m)$ brackets involve far fewer distinct coefficient {\it functions}. Relabelings that fix the lowest soft label permute the fixed-first ordered set partitions. The stabilizer of the lowest label is the symmetric group on the remaining $m-1$ labels, so two brackets lie in the same class exactly when their block sizes form the same composition of $m$. There are therefore $2^{m-1}$ classes, one per composition $(c_1,\ldots,c_k)$, of sizes
\begin{align}\label{orbit-sizes}
\frac{(m-1)!}{(c_1-1)!\,c_2!\cdots c_k!}\,,
\end{align}
and on each class the attachment weight is the same function of the $x_{iB_l}$. At $m=7$ there are $64$ classes. The two largest each have size $720$ and correspond to the compositions $(2,1,1,1,1,1)$ and $(1,1,1,1,1,1,1)$. The $9366$ brackets of the seven-gluon exponent therefore use just the seven functions $\omega_1,\ldots,\omega_7$, with $\sum_k2^{k-1}=2^{m}-1=127$ cut terms in total. Universality in~\eqref{K-minimal} means that the same rational function applies throughout a grade. Its value at fixed kinematics can change under relabeling because the invariants $x_{iB}$ are permuted as well.

\vskip 5pt
{\bf (c) The Bernoulli orders.} To identify the orders in \eqref{K-recursion} that contribute at a given multiplicity, we consider the lowest multiplicity at which $\boldsymbol{\Omega}_{i,\ell}$ can be nonzero, namely $|X|=\ell+1$. At this multiplicity all blocks are singletons and the word coefficients take the form of finite differences.

For $|X|=\ell+1$ and any ordering $w$ of the labels in $X$, the coefficient of $\mathbf{T}_i^{(w)}$ in $\boldsymbol{\Omega}_{i,\ell}(X)$ is
\begin{align}\label{magnus-top-order}
\Big(\prod_{r\in X}\frac{p_i\newcdot e_r}{x_r}\Big)\;
\sum_{j=0}^{\ell}(-1)^{\ell-j}\binom{\ell}{j}\,x_{w_{j+1}}\,,
\end{align}
where the sum is the $\ell$-th forward difference of the eikonal invariants read along the word.
{\it Proof.} Expanding the commutators gives $\mathrm{ad}_{A_1}\cdots\mathrm{ad}_{A_\ell}(A_{\ell+1})=\sum_{S\subseteq\{1,\ldots,\ell\}}(-1)^{\ell-|S|}\,A_{S,\uparrow}\,A_{\ell+1}\,A_{S^{c},\downarrow}$. Here the arrows order the factors by increasing or decreasing position in the original list. For each subset $S$, exactly one ordering of the blocks produces a given word. This gives $\binom{\ell}{j}$ orderings with $|S|=j$. The weight is $\prod_{r\in X}1/x_r$ times $x_{w_{j+1}}$, because the innermost slot in \eqref{K-recursion} carries $\mathbf{H}_i$, not $\mathbf{K}_i$, and so brings no eikonal denominator of its own. $\square$

\vskip 3pt
{\it Each nonzero $\beta_\ell$ first contributes at $m=\ell+1$.} Since the coefficients $(-1)^{\ell-j}\binom{\ell}{j}$ are not all equal for $\ell\ge1$, $\boldsymbol{\Omega}_{i,\ell}(X)$ is nonzero at $|X|=\ell+1$ for generic $x_r$, and by \eqref{W-vanishing} it vanishes at lower multiplicity. The orders present at multiplicity $m$ are therefore $\ell=0,1,2,4,\ldots,2\lfloor(m-1)/2\rfloor$. There are $\lfloor(m-1)/2\rfloor+2$ such orders for $m\ge2$ since $\beta_\ell=0$ for odd $\ell\ge3$. The order-$\ell$ sum has $S(m,\ell+1)\,(\ell+1)!$ terms, and the next new order after $\beta_6$ is $\beta_8$, which enters at $m=9$. The final sum thus uses about half the orders at large $m$. The intermediate odd orders of $\boldsymbol{\Omega}_{i,\ell}$ are still needed to build the even ones.

For $\ell\ge1$ and $|X|=\ell+1$, the open tensor $\boldsymbol{\Omega}_{i,\ell}(X)$ in the free algebra vanishes precisely when all $x_r$ coincide. Indeed, interchanging two labels in slots with different signed binomial coefficients forces their invariants to agree if all word coefficients vanish. An individual coefficient vanishes whenever $x_{w_j}$ is a polynomial of degree less than $\ell$ in the position $j$ along the word.

Written out, the low orders in \eqref{K-recursion} are
\begin{align}\label{K-recursion-four-orders}
x_X\,\mathbf{K}_i(X) \,=\;& \mathbf{H}_i(X)
\,+\,\tfrac12\!\sum_{(S_1,S_2)}\!\big[\mathbf{K}_i(S_1),\mathbf{H}_i(S_2)\big]
\,+\,\tfrac1{12}\!\!\sum_{(S_1,S_2,S_3)}\!\!\big[\mathbf{K}_i(S_1),[\mathbf{K}_i(S_2),\mathbf{H}_i(S_3)]\big]
\nonumber\\*[0.2em]
&-\,\tfrac1{720}\!\!\sum_{(S_1,\ldots,S_5)}\!\!
\mathrm{ad}_{\mathbf{K}_i(S_1)}\mathrm{ad}_{\mathbf{K}_i(S_2)}\mathrm{ad}_{\mathbf{K}_i(S_3)}\mathrm{ad}_{\mathbf{K}_i(S_4)}\,\mathbf{H}_i(S_5)\,,
\qquad |X|\le6\,,
\end{align}
where each sum runs over the ordered tuples of nonempty disjoint blocks whose union is $X$. By \eqref{W-vanishing}, a sum with more blocks than labels is empty. One gluon gives $\mathbf{H}_i(r)/x_r$, two gluons give \eqref{K-recursion-m2}, and three and four gluons use the first three terms only. At $m=7$ the term with $\beta_6=\tfrac1{30240}$ first contributes, summing over the $7!$ orderings of seven singleton blocks.

The grade row of table~\ref{tab-size} is row $m$ of the Worpitzky triangle, OEIS \texttt{A028246} \cite{OEIS:2026}. By Worpitzky's classical identity~\cite{Worpitzky:1883}, weighting this row with the coefficients of the logarithm gives the Bernoulli number of index $m-1$,
\begin{align}\label{worpitzky}
(m-1)!\,\beta_{m-1} \,=\, \sum_{k=1}^{m}\frac{(-1)^{k-1}}{k}\,S(m,k)\,(k-1)!\,,
\qquad
\sum_{m\ge1}\beta_{m-1}\,\frac{t^{m}}{m} \,=\, -\,\mathrm{Li}_2\big(1-e^{t}\big)\,,
\end{align}
in the convention $\beta_1=+\tfrac12$ in \eqref{K-recursion}. Equations~(29) and~(35) in~\cite{Worpitzky:1883}, with $a^{\ell}_{k}=k!\,S(\ell,k)$, give $\ell!\,\beta_\ell=\sum_{k=1}^{\ell}\frac{(-1)^{k}}{k+1}\,k!\,S(\ell,k)$ for $\ell\ge2$, while the same sum gives $-\tfrac12$ at $\ell=1${, as in equation~(24.15.6) in~\cite{Olver:2026}.}
Both identities follow from the exponential generating function $(e^{t}-1)^{k}/k$ for the grade-$k$ counts in part (a). Weighting it by $(-1)^{k-1}/k$ and summing over $k$ gives $\sum_{k\ge1}(-1)^{k-1}(e^{t}-1)^{k}/k^{2}=-\mathrm{Li}_2(1-e^{t})$, whose derivative is $t\,e^{t}/(e^{t}-1)=t/(1-e^{-t})$.
At $m=7$ the grade row of $\mathbf{K}_i(\{1,\ldots,7\})$ gives $1-\tfrac{63}{2}+\tfrac{602}{3}-\tfrac{2100}{4}+\tfrac{3360}{5}-\tfrac{2520}{6}+\tfrac{720}{7}=\tfrac1{42}$. The coefficients $(-1)^{k-1}/k$ come from the attachment weights themselves: $(-1)^{k-1}$ is the reversal sign in \eqref{omega-symmetries}, and $1/k$ is the value of the cut sum \eqref{cut-formula} when every eikonal factor $\mathcal{E}$ is set to one, $\sum_p\frac{(-1)^{p+1}}{p}\binom{k-1}{p-1}=\frac1k$. It is not the value of $\omega_k$ at equal arguments, which is zero for $k\ge2$ by \eqref{omega-symmetries}.

\vskip 5pt
{\bf (d) The cost.} Computing the whole table $\{\mathbf{K}_i(X):\emptyset\neq X\subseteq\{1,\ldots,m\}\}$ from \eqref{K-recursion}, with the vanishing terms in \eqref{W-vanishing} skipped, costs exactly
\begin{align}\label{cost}
m\,\big(3^{m-1}-2^{m-1}\big) \ \ \text{Lie brackets} \;=\; 2,\ 15,\ 76,\ 325,\ 1266,\ 4655,\ 16472
\qquad (m=2,\ldots,8)\,,
\end{align}
one for each triple $(X,\ell,S)$ with $\emptyset\neq S\subsetneq X$ and $|X\setminus S|\ge \ell\ge1$. A set $X$ of size $a$ admits, for each $\ell$, the subsets $S$ with $|S|=s\le a-\ell$, so the count is $\sum_a\binom{m}{a}\sum_{s=1}^{a-1}\binom{a}{s}(a-s)=\sum_a\binom{m}{a}\big[a2^{a-1}-a\big]=m3^{m-1}-m2^{m-1}$, by $\sum_a\binom{m}{a}a\,z^{a-1}=m(1+z)^{m-1}$ at $z=2$ and $z=1$. In the purely eikonal sector, where $\mathbf{H}_i(B)$ is dropped for $|B|>1$, the count is smaller still. Skipping the odd $\boldsymbol{\Omega}_{i,\ell}$, $\ell\ge3$, for the full set saves a few percent, as shown in \eqref{cost-saving} and the droppable column of table~\ref{tab-size}.
The bracket count in~\eqref{cost} assumes that the blocks are known. To construct them, the recursion~\eqref{BG-recursion} visits each unordered splitting of a subset of the $m$ gluons into two or three blocks once. There are $S(m+1,3)$ and $S(m+1,4)$ such splittings, respectively, since $\sum_{B}S(|B|,j)=S(m+1,j+1)$. The number of splittings thus grows as $4^m/6$, dominated by the quartic vertex, while the bracket count in \eqref{cost} grows as $m\,3^{m-1}$.

At $m=7,8$, the word expansion of \eqref{K-master} for the full set contains $3.85\cdot10^{7}$ and $2.49\cdot10^{9}$ terms, respectively. Equation~\eqref{cost} counts the Lie brackets needed to compute the kernels for {\it all} nonempty subsets, giving $4655$ and $16\,472$, respectively. The corresponding number of basis brackets in the full table is $\sum_a\binom{m}{a}\dim(a)=4,\ 15,\ 66,\ 365,\ 2528,\ 21259,\ 210430$ for $m=2,\ldots,8$. The recursive count is smaller at $m=2$ and for every $m\ge5$. It first falls below $\dim(m)$, the number of basis brackets in the top kernel alone, at $m=7$, where $4655<9366$.

To evaluate the current as an operator, we compute the vectors $K_i^c(X)$ with their Lorentz indices open and assemble the current using \eqref{full-current-master}. For each hard line, the kernel table stores one $(N_c^2-1)$-component color vector of Lorentz tensors per nonempty subset. The recursion also retains the intermediate vectors indexed by $(X,\ell)$. Explicit word coefficients $\gamma_i(w;e)$ and $j_i(w;e)$ are useful for comparisons with color-ordered amplitudes. The number of coefficients grows factorially. For each family, a table covering all nonempty subsets has $\lfloor\mathrm{e}\,m!\rfloor-1$ entries, or $13\,699$ at $m=7$ and $109\,600$ at $m=8$ (table~\ref{tab-size}).

In an explicit color space, we assemble the full current either from the single-line currents or from the exponent table. In the first route, $\mathbf{J}(X)$ follows from \eqref{full-current-assign} with the product $\prod_iF_i$ taken one line at a time (step 5 below), since the assignment sum itself has $n^m$ terms. Using the peeling recursion~\eqref{magnus-evolution} for the single-line currents bypasses the construction of the kernels and costs $O(n\,3^{m})$ operator products for $n$ hard lines. In the second route, we use the table $\{\mathbf{K}(B)\}$ to evaluate the exponential in \eqref{full-current-master} without enumerating set partitions. With $\mathbf{P}_k(X)$ the coefficient of $\xi_X$ in $\big(\sum_B\mathbf{K}(B)\,\xi_B\big)^{k}$,
\begin{align}\label{subset-exponential}
&\mathbf{P}_0(\emptyset)=\mathbf{1}\,,\qquad \mathbf{P}_0(B)=0\ \ (B\neq\emptyset)\,,
\qquad
\mathbf{P}_k(X) \,=\!\! \sum_{\emptyset\neq B\subseteq X}\!\! \mathbf{K}(B)\,\mathbf{P}_{k-1}(X\setminus B)\,,
\nonumber\\*[0.2em]
&\mathbf{J}(X) \,=\, \sum_{k=0}^{|X|}\frac{1}{k!}\,\mathbf{P}_k(X)\,,
\end{align}
with $\mathbf{P}_k(X)=0$ when $|X|<k$. Each ordered product of $k$ kernels on disjoint blocks occurs exactly once in $\mathbf{P}_k$, and the $1/k!$ turns the sum over the $k!$ orderings of a partition into the $\operatorname{Sym}$ in \eqref{full-current-master}. The order of the factors in \eqref{subset-exponential} matters because kernels on the same hard line do not commute. Evaluating the subset exponential in order of increasing $|X|$ requires $O(m\,3^{m})$ operator products and storage for $O(m\,2^{m})$ operators. Expanding every symmetrized product in \eqref{full-current-master} gives one product per ordered partition, $47\,293$ at $m=7$ and $545\,835$ at $m=8$ (table~\ref{tab-size}).

In \eqref{K-recursion}, retaining $\boldsymbol{\Omega}_{i,\ell}(X)$ for all nonempty $X$ and $0\le\ell<|X|$ requires $\sum_X |X|=m\,2^{m-1}$ entries per line. Each entry is one color vector in the operator calculation but may involve $|X|!$ coefficients in a word expansion. The sums in step 3, \eqref{cost}, and in the iteration over lines in step 5 are subset convolutions. For these, $3^m$ is not a lower bound. The ranked M\"obius transform and inversion (theorem 1 in~\cite{Bjorklund:2007}) require $O(2^mm^2)$ ring operations and $m+1$ times the storage.

\vskip 5pt
{\bf (e) Evaluating the current.} The soft subtrees can be computed once and reused for each hard line. The inputs are the hard momenta $p_i$, $i=1,\ldots,n$, and the soft data $(q_r,a_r,\mu_r)$, $r=1,\ldots,m$.
\begin{enumerate}[leftmargin=1.6em,itemsep=0.2em,topsep=0.2em]
\item {\it Off-shell blocks, once for all hard lines.} For every nonempty $B\subseteq\{1,\ldots,m\}$,
in order of increasing $|B|$, run the Berends--Giele recursion \eqref{BG-recursion}, starting from the leaf $\mathcal{A}^{a\alpha}(r)=\delta^{aa_r}g^{\alpha\mu_r}$, which is $\delta^{aa_r}e_r^{\alpha}$ with its external index left open. Each step uses the blocks of proper subsets, so the table of $2^m{-}1$ off-shell blocks $\mathcal{A}^{a\alpha}(B)$ must be retained. This is the only step in which the gluon self-couplings appear, and $\mathcal{A}^{a\alpha}(B)$ does not depend on the hard line.
\item {\it Project onto the line.} For the line $i$, set
$H_i^{a}(B)=p_{i\alpha}\,\mathcal{A}^{a\alpha}(B)$, so that $H_i^{a}(r)=\delta^{aa_r}p_i^{\mu_r}$, and evaluate the eikonal invariants $x_B$.
The hard momentum $p_i$ enters only through $H_i^a(B)$ and $x_B$.
\item {\it Exponent.} For every nonempty $X$, in order of increasing $|X|$, set $\Omega^{d}_{i,0}(X)=H_i^{d}(X)$ and,
for $\ell=1,\ldots,|X|-1$,
\[
\Omega^{d}_{i,\ell}(X) \,=\, i f^{cbd}\!\!\!\!\!\!\sum_{\substack{\emptyset\neq S\subsetneq X\\[0.1em] |S|\,\le\,|X|-\ell}}\!\!\!\!\!\!
K_i^{c}(S)\,\Omega^{b}_{i,\ell-1}(X\setminus S)\,,
\qquad\text{then}\qquad
K_i^{d}(X) \,=\, \frac{1}{x_X}\sum_{\ell=0}^{|X|-1}\beta_\ell\,\Omega^{d}_{i,\ell}(X)\,.
\]
The inner sum uses $\Omega^{b}_{i,\ell-1}$ on {\it proper subsets} of $X$, so the table
$\{\Omega^{d}_{i,\ell}(X')\}$ is kept as it is built, as in step 1. The restriction $|S|\le|X|-\ell$ is
a consequence of \eqref{W-vanishing} and avoids terms that vanish identically. The recursion retains the free Lorentz indices $\mu_r$,
one on $K_i^{d}(X)$ for each gluon of $X$. The coefficients depend only on $f^{abc}$, $p_i$, the soft momenta and the
metric.
\item {\it Irreducible kernel and single-line current.} $\mathbf{K}_i(B)=\mathbf{T}_i^{c}K_i^{c}(B)$. If
the single-line current $\mathbf{J}_i$ is required, compute it for each $X$ in order of increasing $|X|$ using the peeling
recursion $x_X\mathbf{J}_i(X)=\sum_{\emptyset\ne B\subseteq X}\mathbf{J}_i(X\setminus B)\,\mathbf{H}_i(B)$
in \eqref{magnus-evolution}, with $\mathbf{H}_i(B)=\mathbf{T}_i^{a}H_i^{a}(B)$ from step 2. This
evaluates the ordered sum \eqref{sev-master} one insertion at a time and avoids the $k!$ orderings of
\eqref{sev-exponentiation}.
\item {\it Current.} Repeat steps 2--4 for each hard line and
assemble $\mathbf{J}(\{1,\ldots,m\})$ by \eqref{full-current-assign}, folding the lines in one at a time:
$\mathbf{J}^{[1..i]}(X)=\sum_{B\subseteq X}\mathbf{J}^{[1..i-1]}(X\setminus B)\,\mathbf{J}_i(B)$ for
$i=1,\ldots,n$ and every $X$, starting from $\mathbf{J}^{[1..0]}(X)=\delta_{X\emptyset}\mathbf{1}$
(the last fold is needed only for $X=\{1,\ldots,m\}$). Alternatively, given the kernels $\mathbf{K}(B)=\sum_i\mathbf{K}_i(B)$ in~\eqref{full-current-master}, we can evaluate $\mathbf{J}(\{1,\ldots,m\})$
directly using the subset exponential~\eqref{subset-exponential}.
\end{enumerate}
Counting each tensor contraction or operator product as one operation, we need $O(4^m)$ vertex contractions in step 1 for all hard lines together. Each line requires $m(3^{m-1}-2^{m-1})$ Lie brackets in step 3, as in \eqref{cost}. Building the single-line currents and combining them one line at a time in steps 4--5 costs $O(3^m)$ operator products per line. Expanding in color words as in \eqref{gamma-word} incurs the factorial output size discussed in part (d).

\section{The universal attachment weights}\label{sec-A4}

\label{sec-kernels}

In \eqref{K-minimal} the Berends--Giele blocks contain all soft self-interactions. For each basis bracket with $k$ insertions, the same function $\omega_k$ combines the eikonal denominators with the subtractions in the logarithm. Its arguments are the ordered invariants $x_{iB_1},\ldots,x_{iB_k}$, regardless of the sizes of the blocks.

We first identify the independent orderings of $\omega_k$ and relate the weights to the positions of insertions on the Wilson line. The pole structure of the weights then determines the behavior of individual brackets in soft hierarchies. For direct evaluation, the cut formula \eqref{cut-formula} or the interval recurrence in appendix~\ref{app-A-weights} suffices.

\subsection{Definition and closed forms}\label{sec-weights-family}

\vskip 5pt
{\bf The first four weights.} Throughout this section we abbreviate
\begin{align}\label{E-notation}
\mathcal{E}(jl\ldots) \,\equiv\, \mathcal{E}(y_j,y_l,\ldots)
\,=\, \frac{1}{y_j}\,\frac{1}{y_j{+}y_l}\cdots\,,
\qquad
Y_{a,b} \,\equiv\, y_a+y_{a+1}+\cdots+y_b\,,
\end{align}
so that a cut of the word $y_1\cdots y_k$ into $p$ consecutive pieces contributes the product of the
$p$ factors $\mathcal{E}$ of its pieces, with the coefficient $(-1)^{p+1}/p$. In \eqref{K-minimal}
the arguments $y_1,\ldots,y_k$ are the scalars $x_{iB_1},\ldots,x_{iB_k}$ of the blocks, in the order
in which the blocks appear in the bracket. Read as cut sums, the first two weights \eqref{kernels-12} are $\omega_1=\mathcal{E}(1)$ and $\omega_2=\mathcal{E}(12)-\tfrac12\mathcal{E}(1)\mathcal{E}(2)$.
For $\omega_3$ and $\omega_4$ we group the terms by the position of the first cut,
\begin{align}\label{kernels-3}
\omega_3(y_1,y_2,y_3) \,=\, \frac{1}{y_1}\left[\frac{1}{Y_{1,2}}\bigg(\frac{1}{Y_{1,3}}-\frac{1}{2y_3}\bigg)
\,+\, \frac{1}{y_2}\bigg(\frac{1}{3y_3}-\frac{1}{2Y_{2,3}}\bigg)\right],
\end{align}
\begin{align}\label{kappa4}
\omega_4(y_1,y_2,y_3,y_4) \,=\, \frac{1}{y_1}\bigg\{&
\frac{1}{Y_{1,2}}\bigg[\frac{1}{Y_{1,3}}\bigg(\frac{1}{Y_{1,4}}-\frac{1}{2\,y_4}\bigg)
+\frac{1}{y_3}\bigg(\frac{1}{3\,y_4}-\frac{1}{2\,Y_{3,4}}\bigg)\bigg]
\nonumber\\*[0.2em]
&+\frac{1}{y_2}\bigg[\frac{1}{Y_{2,3}}\bigg(\frac{1}{3\,y_4}-\frac{1}{2\,Y_{2,4}}\bigg)
+\frac{1}{y_3}\bigg(\frac{1}{3\,Y_{3,4}}-\frac{1}{4\,y_4}\bigg)\bigg]\bigg\}\,.
\end{align}
Expanding the braces in \eqref{kappa4} gives the $2^{3}$ ways of
cutting the word $1234$ into consecutive pieces, weighted by $+1$, $-\tfrac12$, $+\tfrac13$,
$-\tfrac14$ according to the number of pieces.
For large $k$, the sum of $2^{k-1}$ cut terms is much more compact than the expanded expression over a common denominator (table~\ref{tab-kernel-arith}).

To make Bose symmetry manifest at grade three, we express $\omega_3$ in terms of the weight $\eta_3$ in \eqref{kernel-A}, as in \S\,\ref{sec-sev-3}. This form assigns one bracket to each splitting of the three arguments, leaving one redundant structure. The two-insertion weight $\omega_2$ enters the double-soft kernel~\eqref{K2} and the corresponding terms with quark--antiquark blocks, (3.4) in~\cite{DelDuca:2022noh} and (3.7) in~\cite{Chen:2024hvp} (see also (B.3) in~\cite{Czakon:2011ve} and (3.8) in~\cite{Czakon:2022dwk}). At grade three, summing the purely eikonal first term of (3.7) in~\cite{Catani:2019nqv} over the three splittings in (3.4) there and applying the Jacobi identity (3.6) gives the weight $\omega_3$ in~\eqref{K-minimal}.

\vskip 5pt
{\bf Reversal of the insertion order.} Reversing the arguments converts the prefix sums in~\eqref{cut-formula} into suffix sums. These occur in the expansion of a time-ordered exponential $U$ into irreducible factors, where the product $C_{m_1}\cdots C_{m_k}$ carries the weight $\prod_{i=1}^{k}\big[\sum_{j\ge i}m_j\big]^{-1}$, (4.1) in~\cite{Lam:1998tw}. Its coefficient $\eta$ in $\ln U$, defined by (5.3) there and distinct from $\eta_3$ in~\eqref{kernel-A}, thus satisfies for $k\ge2$
\begin{align}\label{lam-eta}
\eta(m_1,\ldots,m_k) \,=\, \omega_k(m_k,\ldots,m_1) \,=\, (-1)^{k+1}\,\omega_k(m_1,\ldots,m_k)\,,
\end{align}
where the second equality follows from~\eqref{omega-symmetries}. For $k=2,3,4$, we recover the coefficients (5.5)--(5.7) in~\cite{Lam:1998tw} after the corrections below, as well as all commutator coefficients in (5.4) there.\footnote{We correct three misprints and one index error. The cut forms of (5.5) and (5.6) in~\cite{Lam:1998tw} are correct. (i) The numerator of (5.5) over its common denominator should read $(x-y)$. (ii) In (5.6) the numerator should read $y^2(x{-}y{+}z)+y(2x^2{+}2z^2{-}3xz)-xz(x{+}z)$ over the denominator $6xyz(x{+}y)(y{+}z)(x{+}y{+}z)$. The numerator thus contains an additional $-y^3$. (iii) The term in (5.7) corresponding to the cut $(wx|y|z)$ should read $1/[3(w{+}x)xyz]$. (iv) The value $1/360$ quoted below (5.6) belongs to $\eta(1,1,3)$, which corresponds to the term $[C_1,[C_1,C_3]]$ in (5.4). The coefficient $\eta(1,1,2)$ vanishes. The other values quoted there, $\eta(2,1)=\eta(3,1)=1/12$, $\eta(4,1)=3/40$, $\eta(3,2)=1/60$, $\eta(2,2,1)=1/240$ and $\eta(1,1,1,2)=1/720$, follow from the corrected expressions.} With the nesting reversed, the coefficient of a basis commutator is again the coefficient of its unique fixed-first word, as in appendix~E there and~\cite{Dragt:1983zz} (section 4 in~\cite{ArnalCasasChiralt:2018}).

\vskip 5pt
{\bf The shuffle relation and its consequences.} At a given grade, all constant-coefficient linear relations among permutations of the attachment weight and both properties in \eqref{omega-symmetries} follow from a single fact. {\it The weight $\omega_k$ vanishes
on shuffles}. For any splitting of the $k$ arguments into two nonempty words $u$ and $v$, each ordered
arbitrarily and not necessarily as in $y_1\cdots y_k$,
\begin{align}\label{omega-shuffle}
\sum_{w\,\in\,u\,\text{\rm\;shuffle\;}v}\!\!\omega_k\big(y_{w_1},\ldots,y_{w_k}\big) \,=\, 0\,,
\end{align}
the sum running, as in \eqref{shuffle-general}, over the $\binom{k}{|u|}$ interleavings that preserve
the internal order of $u$ and of $v$. The reason is that \eqref{cut-formula} is the logarithm of the
ordered attachment weight $\mathcal{E}$ in the deconcatenation convolution, as the derivation of
\eqref{cut-formula} from \eqref{K-master} shows term by term. The ordered weight $\mathcal{E}$ is multiplicative
on shuffles, $\sum_{w\in u\,\text{\rm shuffle}\,v}\mathcal{E}(y_w)=\mathcal{E}(y_u)\mathcal{E}(y_v)$,
by \eqref{shuffle-general} read on scalar arguments. In the
language of appendix~\ref{app-kernel-character}, $\mathcal{E}$ is a character of the shuffle algebra, so its
logarithm $\omega$ is an infinitesimal character, and \eqref{omega-shuffle} is the infinitesimal
character property. We derive four consequences of this property.

\begin{enumerate}[leftmargin=1.6em,itemsep=0.15em,topsep=0.2em]
\item {\it Reversal.} The antipode of the shuffle algebra is signed reversal, $S(w)=(-1)^{k}\tilde w$ on a word of length $k$, and an
infinitesimal character $\omega$ satisfies $\omega\circ S=-\omega$. Together these give
$\omega_k(y_k,\ldots,y_1)=(-1)^{k+1}\omega_k(y_1,\ldots,y_k)$, the first of
\eqref{omega-symmetries}.
\item {\it Vanishing on the diagonal.} Iterating \eqref{omega-shuffle} gives
$\sum_{\sigma\in\mathfrak{S}_k}\omega_k(y_{\sigma_1},\ldots,y_{\sigma_k})=0$ for $k\ge2$. At equal
arguments all $k!$ terms coincide, so $\omega_k(y,\ldots,y)=0$, the second of
\eqref{omega-symmetries}.
\item {\it Cyclic sums.} The sum of $\omega_k$ over the $k$ cyclic shifts of its arguments vanishes for
$k\ge2$ as a rational identity, \eqref{omega-cyclic-sum}, proved in appendix~\ref{app-kernel-character}.
\item {\it Rank.} The $k!$ functions obtained by permuting the arguments of $\omega_k$ span a space of
dimension exactly $(k-1)!$, the number of brackets in the fixed-first basis of \eqref{K-minimal}. This rank concerns rational functions of independent arguments. Additional relations can arise
at special kinematic points, for instance on the diagonal. To derive the upper bound, we use Ree's theorem.
By \eqref{omega-shuffle}, the vector of the $k!$ orderings is annihilated by shuffles of two
nonempty words. These shuffles span the annihilator of the multilinear part of the free Lie algebra (the dual form of Ree's theorem~\cite{Ree:1958}, condition (iv) of theorem 3.1 in~\cite{Reutenauer:1993}). The annihilator has
dimension $k!-(k-1)!$, while the multilinear Lie part itself has dimension $(k-1)!$. The bound is attained, so the shuffles generate all constant linear relations among the
functions $\omega_k(y_\sigma)$. By the chamber form \eqref{omega-chamber}
below, the vector of weights $\omega_k(y_\sigma)$ is obtained from the column vector of ordered weights $\mathcal{E}(y_\pi)$ by left multiplication by
the transpose of $\Theta$ in \eqref{theta-matrix}, of rank $(k-1)!$. The $\mathcal{E}(y_\pi)$ are linearly independent, being the Laplace
transforms of the indicators of the $k!$ disjoint chambers of the simplex representation
\eqref{simplex}. Appendix~\ref{app-kernel-character} proves both facts and completes the dimension count.
\end{enumerate}

\vskip 5pt
{\bf The chamber form and a Laplace transform.} Reading
\eqref{K-master} word by word with Solomon's descent formula~\eqref{theta-matrix} gives $\omega_k$ as a sum over the $k!$ orderings of its arguments,
\begin{align}\label{omega-chamber}
\omega_k(y_1,\ldots,y_k) \,=\, \sum_{\pi\in\mathfrak{S}_k}
\frac{(-1)^{d(\pi^{-1})}}{k\,\binom{k-1}{d(\pi^{-1})}}\;
\mathcal{E}\big(y_{\pi_1},\ldots,y_{\pi_k}\big)
\,=\, \sum_{\pi\in\mathfrak{S}_k}\Theta_{\pi,\mathrm{id}}\;\mathcal{E}\big(y_{\pi}\big)\,,
\end{align}
one column of the matrix $\Theta$ defined in \eqref{theta-matrix}, contracted with the ordered attachment weights of the
$k!$ orderings of the insertions along the line. In the mould calculus the time-ordered exponential and its logarithm correspond to $\mathcal{E}$ and~\eqref{omega-chamber}, respectively (examples 3.2 and 3.11, (8) and (34) in~\cite{Chapoton:2008mould}). The descent number is that of $\pi^{-1}$, not of
$\pi$: the two agree for $k\le3$, and \eqref{omega-chamber} fails from $k=4$ on if they
are interchanged. When applying (9) in~\cite{Chapoton:2008mould}, one must therefore match the permutation convention to that in~\eqref{omega-chamber}. Appendix~\ref{app-theta-matrix} makes the same inversion when
$\Theta$ is compared with the web mixing matrices.

A second derivation of \eqref{omega-chamber}, in appendix~\ref{app-kernel-character}, needs only the binomial identity~\eqref{descent-coefficient}, not Solomon's formula. Substituting the simplex representation \eqref{simplex} into every factor of the cut formula gives the continuous cut form \eqref{omega-continuous-cut}. Its integral kernel is constant on each of the $k!$ regions corresponding to the different orderings of the insertions.

Along the Wilson line, the ordering $\pi$ contributes the chamber
$u_{\pi_1}>\cdots>u_{\pi_k}$ in the insertion positions $u_j$. The $k!$ chambers tile
$(0,\infty)^k$ up to boundaries of measure zero, and \eqref{omega-chamber} becomes
\begin{align}\label{omega-laplace}
\omega_k(y_1,\ldots,y_k) \,=\, \int_{[0,\infty)^k}\!\! d^{k}u\;
e^{-\sum_j y_ju_j}\;\Phi_k(u)\,,
\qquad
\Phi_k(u) \,=\, \frac{(-1)^{\alpha(u)}}{k\,\binom{k-1}{\alpha(u)}}\,,
\end{align}
with $\alpha(u)$ the number of ascents of the sequence $(u_1,\ldots,u_k)$: {\it the universal attachment weight is
the Laplace transform, along the hard parton's Wilson line, of Solomon's descent function.}
The integral converges whenever $\mathrm{Re}\,y_j>0$ for all $j$. Elsewhere the rational expression supplies its analytic continuation away from the poles.
For $k\ge2$, the kernel $\Phi_k$ changes sign, so the integral representation~\eqref{omega-laplace} does not imply positivity of $\omega_k$.

The Laplace transform in~\eqref{omega-laplace} converts the ordering constraints along the Wilson line into eikonal propagators. The kernel $L_k$ in the continuous Baker--Campbell--Hausdorff formula, (6.6)--(6.9) and (7.17) in~\cite{MielnikPlebanski:1970}, gives $\Phi_k$. In the Chen--Strichartz representation~\cite{Chen:1957,Strichartz:1987} with tree weights~\cite{Kim:2024svw,Murua:2006}, (2.19)--(2.21) in~\cite{Brandhuber:2025igz} give $\Phi_k/k$. The same bracket basis~\cite{Dragt:1983zz} occurs in the Magnus expansion in the Malvenuto--Reutenauer framework~\cite{MalvenutoReutenauer:1995}, (25)--(27) in~\cite{ArnalCasasChiralt:2018}, and in the multilinear Baker--Campbell--Hausdorff term (13) in~\cite{Arnal:2020xpt}.

\vskip 5pt
\subsection{Analytic structure}\label{sec-weights-properties}

{\bf Common denominator and degrees.} Each cut term in~\eqref{cut-formula} is $\pm1/p$ times the reciprocal of a product of $k$ distinct partial sums $Y_{a,b}$. Thus all poles of $\omega_k$ are simple. We show that the common denominator obtained from these factors is minimal,
\begin{align}\label{omega-denominator}
\omega_k(y_1,\ldots,y_k) \,=\, \frac{N_k(y)}{\mathrm{lcm}(1,\ldots,k)\;
\prod_{1\le a\le b\le k}Y_{a,b}}\,,
\end{align}
with $\mathrm{lcm}(1,\ldots,k)$ the least common multiple of the integers from $1$ to $k$. The integer coefficients of $N_k$ have greatest common divisor one, and no partial sum $Y_{a,b}$ divides $N_k$. We prove both claims for all $k$ at the end of this subsection.

\vskip 5pt
Each gluon occurs once, so only multilinear words enter. The integer factor $\mathrm{lcm}(1,\ldots,k)$ grows as $e^{k(1+o(1))}$. For comparison, in the general Baker--Campbell--Hausdorff series~\cite{Campbell:1897,Campbell:1898,Baker:1905,Hausdorff:1906} (corollary 3.4 in~\cite{Reutenauer:1993}), the degree-$n$ word coefficients of $\log(e^Ae^B)$ have least common denominator $n!\,d_n$, where $d_n$ is a product over primes below $n$ (theorem 1 in~\cite{Hofstaetter:2020}).

Since $\omega_k$ is homogeneous of degree $-k$ and the denominator of
\eqref{omega-denominator} has degree $k(k+1)/2$, one factor per consecutive partial sum, the degrees of $N_k$ are
\begin{align}\label{omega-degrees}
\deg N_k \,=\, \frac{k(k-1)}{2}\,,
\qquad\qquad
\deg_{y_j} N_k \,=\, j\,(k+1-j)-1\,,
\end{align}
where the second degree follows by counting the $j(k+1-j)$ intervals containing position $j$. Exactly one power is lost because $\omega_k$ falls off as $1/y_j$ at large $y_j$ with a coefficient that does not vanish identically (\eqref{omega-large-weight-integrated} and \eqref{large-weight-flag} of appendix~\ref{A-appB-residues}). Equivalently, $j(k+1-j)-1$ is the support function of the Newton polytope \eqref{newton-polytope} in the direction of $y_j$. Both degrees hold for every $k$. Table~\ref{tab-kernel-arith} collects the arithmetic through $k=8$. Exact factorization~\cite{FLINT:2026} establishes irreducibility over $\mathbb Q$ for $3\le k\le8$, while $N_2=y_2-y_1$ is linear. Irreducibility for $k\ge9$ remains open.

\begin{table}[tbp]
\centering
\small
\setlength{\tabcolsep}{3.4pt}
\begin{tabular}{r r r r l r r l}
\hline\hline
$k$ & cuts $2^{k-1}$ & monomials of $N_k$ & $\deg N_k$ & $\deg_{y_j}N_k$ & $\mathrm{lcm}(1,\ldots,k)$ & content & irreducible\\
\hline
1 & 1 & 1 & 0 & 0 & 1 & 1 & ---\\
2 & 2 & 2 & 1 & 1, 1 & 2 & 1 & (linear)\\
3 & 4 & 8 & 3 & 2, 3, 2 & 6 & 1 & yes\\
4 & 8 & 48 & 6 & 3, 5, 5, 3 & 12 & 1 & yes\\
5 & 16 & 557 & 10 & 4, 7, 8, 7, 4 & 60 & 1 & yes\\
6 & 32 & 7846 & 15 & 5, 9, 11, 11, 9, 5 & 60 & 1 & yes\\
7 & 64 & 142264 & 21 & 6, 11, 14, 15, 14, 11, 6 & 420 & 1 & yes\\
8 & 128 & 3100442 & 28 & 7, 13, 17, 19, 19, 17, 13, 7 & 840 & 1 & yes\\
\hline\hline
\end{tabular}
\caption{For each numerator $N_k$ in~\eqref{omega-denominator}, we give the numbers of cuts and monomials, the total and partial degrees in~\eqref{omega-degrees}, the least common multiple of $1,\ldots,k$ and the content. The last column indicates irreducibility over $\mathbb{Q}$.}
\label{tab-kernel-arith}
\end{table}

\vskip 5pt

{\bf Residues, limits, Newton polytope and evaluation.} The remaining structural results are stated here and proved in appendix~\ref{app-A-weights}. Several of them follow from one deformation of the cut sum. Let $\mathsf{M}$ be the strictly upper-triangular matrix of interval weights $\mathsf{M}_{ab}=\mathcal{E}(y_{a+1},\ldots,y_b)$, $0\le a<b\le k$. The cut formula gives the $(0,k)$ entry of $\log(1+\mathsf{M})$. Moreover, $\omega_k=\int_0^1Q_k(x)\,dx$, where $Q_k$ is a polynomial of degree $k-1$ in $x$, as in \eqref{omega-deformation}.
\begin{itemize}[leftmargin=1.6em,itemsep=0.15em,topsep=0.2em]
\item {\it Residues.} At the outermost partial sum the residue collapses onto the ordered weight with the last argument omitted, $\mathrm{Res}_{\,Y_{1,k}=0}\,\omega_k=\mathcal{E}(y_1,\ldots,y_{k-1})$. At every other partial sum $Y_{a,b}$, the residue is the ordered weight $\mathcal{E}(y_a,\ldots,y_{b-1})$ times a weighted integral of the product of two deformations, one for the arguments to the left of the interval $[a,b]$ and one for those to its right. The $x$-integral in \eqref{omega-residue-internal} generally prevents a direct product formula. For instance, the residue of $\omega_3$ at $y_3=0$ is $(2y_1-y_2)/[6y_1y_2(y_1+y_2)]$, which is not proportional to $\omega_2(y_1,y_2)$.
\item {\it One argument much smaller or much larger.} For $k\ge2$ and $y_k\to0$, $y_k\,\omega_k$ tends to the cut sum of the remaining word with the coefficients $(-1)^{p}/(p+1)$ in place of $(-1)^{p+1}/p$, \eqref{omega-soft-residue}. For generic values of the other arguments, $\omega_k$ scales as $1/y_k$ in this limit and as $1/y_j$ when $y_j\to\infty$. The latter behavior in~\eqref{omega-large-weight-integrated} fixes the degrees in~\eqref{omega-degrees}.
\item {\it Hierarchies.} For positive arguments with each successive ratio tending to zero or infinity, let $d$ count the descents of the resulting pattern. Then $\omega_k\to(-1)^{d}/[k\binom{k-1}{d}]\,\prod_jy_j^{-1}$, \eqref{omega-strong-ordering}: Solomon's descent weight once more, now attached to the pattern of the hierarchy. The coefficient is nonzero for every $d$, so each weight scales as the product of inverse arguments. Runs of comparable neighboring arguments inside a hierarchy are covered by \eqref{omega-tied-hierarchy}. These limits show why the exponent of the current, unlike the current itself, is not expected to factorize in the energy hierarchies of \S\,\ref{sec-A6-hierarchy}.
\item {\it Near the diagonal.} For $k\ge2$, differentiating \eqref{omega-shuffle} at equal arguments fixes the gradient up to one constant per grade, $\partial\omega_k/\partial y_j=(-1)^{j-1}\binom{k-1}{j-1}\kappa_k$ at $y_1=\cdots=y_k=1$, with the constants generated by $\sum_k\kappa_kz^k=-\mathrm{Ein}(z)\,z/(1-e^{-z})$, \eqref{omega-diagonal-gradient}. Consequently the weight is at least quadratic in the displacement if the shifts are polynomial in position of degree at most $k-2$.
\item {\it Newton polytope.} The Newton polytope of $N_k$ is the Minkowski sum of the simplices of the intervals $[a,b]$, $a<b$, \eqref{newton-polytope}. Shifting it by $(1,\ldots,1)$ gives the Loday realization of the associahedron~\cite{Postnikov:2009}, with $\mathrm{Cat}_k=\binom{2k}{k}/(k+1)$ vertices. The hierarchy limits determine the vertices \eqref{hierarchy-vertex} and their coefficients, allowing us to prove the primitivity of $N_k$ for every $k$.
\item {\it Evaluation.} The interval recurrence \eqref{interval-recurrence} evaluates $\omega_k=[\log(1+\mathsf{M})]_{0k}$ in $O(k^3)$ operations with $O(k^2)$ storage, without enumerating the $2^{k-1}$ cuts. The inverse of $1+\mathsf{M}$ is known in closed form, \eqref{interval-inverse}, and $\lceil k/2\rceil$ Gauss--Legendre nodes integrate $Q_k$ exactly. The commutation of $\mathsf{M}$ with $\log(1+\mathsf{M})$, \eqref{omega-commutation}, relates the attachment weights of different grades.
\end{itemize}

The proof of \eqref{omega-denominator} has three steps. (i) Divisibility: the cut terms have the stated denominator and prefactors $\pm1/p$ with $p\le k$, so $\mathrm{lcm}(1,\ldots,k)\prod Y_{a,b}\,\omega_k$ is a polynomial with integer coefficients. (ii) The bound $\mathrm{lcm}$ is attained because $N_k$ is primitive. The coefficients of $N_k$ include the integers $\pm\mathrm{lcm}(1,\ldots,k)/[k\binom{k-1}{d}]$, one for each $d=0,\ldots,k-1$. These are the coefficients at the vertices \eqref{hierarchy-vertex} of its Newton polytope (appendix~\ref{app-A-weights}). Their greatest common divisor is $\mathrm{lcm}(1,\ldots,k)/\mathrm{lcm}_d\{k\binom{k-1}{d}\}=1$, by the binomial identity recalled in the next paragraph, so the content of $N_k$ is $1$. If an integer $\mathcal{Q}$ clears the coefficients of $\big(\prod_{a\le b}Y_{a,b}\big)\,\omega_k$, then $(\mathcal{Q}/\mathrm{lcm}(1,\ldots,k))\,N_k$ is integral, which for a primitive $N_k$ forces $\mathrm{lcm}(1,\ldots,k)$ to divide $\mathcal{Q}$. Thus no smaller constant suffices.
(iii) No partial sum cancels: by \eqref{omega-residue-internal}, two further residues in the disjoint
groups of variables left and right of $Y_{a,b}$ reduce the $x$-integral to
$\int_0^1(-x)^{[a>1]}(1-x)^{[b<k]}dx\in\{1,\tfrac12,-\tfrac12,-\tfrac16\}$. Appendix~\ref{A-appB-residues} proves step (iii) and gives a second proof of step (ii) by the flag residue~\eqref{flag-value}, in which the order of the residues matters.

The constant is also visible in the chamber form \eqref{omega-chamber}, whose coefficients $(-1)^{d}/[k\binom{k-1}{d}]$ have denominators with least common multiple
$k\cdot\mathrm{lcm}\big\{\binom{k-1}{d}\big\}_{d=0}^{k-1}=\mathrm{lcm}(1,\ldots,k)$, by the identity
$\mathrm{lcm}\big\{\binom{n}{0},\ldots,\binom{n}{n}\big\}=\mathrm{lcm}(1,\ldots,n{+}1)/(n{+}1)$, problem E2686 in~\cite{Montgomery:1977}, solved in~\cite{MontgomeryBreusch:1979} and proved from Kummer's theorem~\cite{Kummer:1852} in~\cite{Farhi:2009}.

\section{Three to seven soft gluons}\label{sec-A5}

\label{sec-explicit}

The four-gluon kernel has $26$ basis brackets in the blocks and only six independent chains in the free Lie algebra of the charges. Exponentiating the sum of the single-line kernels as in~\eqref{full-current-master} gives the four-gluon current on the full hard color space. We first illustrate the construction at three gluons, where the result can be compared with the known current, and then give the four-gluon kernel and the structure of the five- to seven-gluon coefficients.

\vskip 5pt
{\bf Choice of form.} The kernels, blocks and chain coefficients $\widehat\Gamma_i(w)$ printed in this section use the reduced form specified in \S\,\ref{sec-feynman-rules}: each cubic vertex is the reduced vertex \eqref{vertex-g3-reduced}, and its contraction with the hard momentum is
\begin{align}\label{A5-Vp-red}
V_3^{{\rm red}\,p\,\mu_1\mu_2}(k_1,k_2) \,\equiv\, p_i^{\,\alpha}\,V_3^{{\rm red}\,\alpha\mu_1\mu_2}(k_1,k_2)
\,=\, 2p_i^{\mu_1}k_1^{\mu_2} - 2p_i^{\mu_2}k_2^{\mu_1} - g^{\mu_1\mu_2}\,p_i\newcdot(k_1{-}k_2)\,,
\end{align}
the reduced counterpart of $V_3^{p}$ in \eqref{Vp}. The quartic vertex is the same in both forms, and $\mathbf{J}_{\rm F}$ follows by $V_3^{\rm red}\to V_3$ at every cubic vertex.
\subsection{Three soft gluons}
\label{sec-sev-3}

Three gluons can be emitted at a single insertion through two cubic vertices or one quartic vertex. Two insertions produce a pair and a single gluon, while three insertions give purely eikonal emission.

\vskip 5pt
{\bf The off-shell block.} Throughout this section, we leave the external indices open ($e_r^{\nu}\to g^{\nu\mu_r}$ in the leaves of \eqref{BG-recursion}) and suppress the argument $e$. The three cubic--cubic trees and the quartic contact term of the block organize into one term per color chain,
\begin{align}
\mathcal{A}^{a\alpha}(123) &\,=-\frac{1}{s_{123}}\sum_{(rs|t)} \varphi^{a}_{a_ra_sa_t}
\left[\frac{V_3^{{\rm red}\,\beta\mu_r\mu_s}(q_r,q_s)\,V_3^{{\rm red}\,\alpha\beta\mu_t}(q_{rs},q_t)}{s_{rs}}
+ \tfrac13\Big(V_4^{\alpha\mu_r\mu_s\mu_t} - V_4^{\alpha\mu_s\mu_r\mu_t}\Big)\right],
\nonumber\\*[0.4em]
\label{W3}
H_i^{a}(123) &\,=-\frac{1}{s_{123}}\sum_{(rs|t)} \varphi^{a}_{a_ra_sa_t}
\left[\frac{V_3^{{\rm red}\,\beta\mu_r\mu_s}(q_r,q_s)\,V_3^{{\rm red}\,p\,\beta\mu_t}(q_{rs},q_t)}{s_{rs}}
+ g^{\mu_r\mu_t}p_i^{\mu_s} - p_i^{\mu_r}g^{\mu_s\mu_t}\right],
\end{align}
where $(rs|t)$ runs over the three splittings $(12|3)$, $(13|2)$, $(23|1)$. The cubic--cubic topologies supply the $V_3^{\rm red}V_3^{\rm red}$ terms and the quartic vertex the $V_4$ terms. The half-ladder rule in \eqref{feynman-rules} gives the quartic vertex as two chains, $\varphi^{a}_{a_1a_2a_3}V_4^{\alpha\mu_1\mu_2\mu_3}+\varphi^{a}_{a_1a_3a_2}V_4^{\alpha\mu_1\mu_3\mu_2}$. In the three-term form \eqref{quartic-vertex}, the Jacobi identity distributes the vertex evenly over the three chains. Each chain then multiplies $\tfrac13(V_4^{\alpha\mu_r\mu_s\mu_t}-V_4^{\alpha\mu_s\mu_r\mu_t})=g^{\mu_r\mu_t}g^{\mu_s\alpha}-g^{\mu_r\alpha}g^{\mu_s\mu_t}$ by \eqref{V4-antisym}. The contraction of this tensor with $p_{i\alpha}$ gives the last two terms of \eqref{W3}. This redistribution fixes the factor $\tfrac13$. The antisymmetry of the chain in $a_r\leftrightarrow a_s$ does not by itself project $V_4$ onto its antisymmetric part in $\mu_r\leftrightarrow\mu_s$, since the color labels are fixed, not summed. That part, $\tfrac12\big(V_4^{\alpha\mu_r\mu_s\mu_t}-V_4^{\alpha\mu_s\mu_r\mu_t}\big)$, would not reproduce the quartic vertex. The three chains are also linearly dependent. For the real chains $\varphi$ defined in \eqref{f-chain}, the Jacobi identity reads
\begin{align}\label{chain-jacobi}
\varphi^{a}_{a_1a_2a_3} - \varphi^{a}_{a_1a_3a_2} + \varphi^{a}_{a_2a_3a_1} \,=\, 0\,,
\end{align}
so eliminating one chain returns the usual two-term half-ladder form. We keep all three because the sum over $(rs|t)$ is then manifestly Bose symmetric. On transverse external vectors, $q_r\cdot e_r=0$, the blocks agree with those of the Feynman-gauge form, by \eqref{reduction-licence} and the conservation of the two-gluon subcurrent (lemma~\ref{w1-lem-transverse}).

\vskip 5pt
{\bf The irreducible kernel.} The three-gluon kernel uses the attachment weights $\omega_1$ and $\omega_2$ in \eqref{kernels-12} and $\omega_3$ in \eqref{kernels-3}. For $X=\{1,2,3\}$, the three grades of \eqref{K-minimal} correspond to $k=1,2,3$ blocks,
\begin{align}\label{K3-block}
\mathbf{K}_i(123) \,=\,&
\omega_1(x_{123})\,\mathbf{H}_i(123)
\,+\, \sum_{(rs|t)} \omega_2\big(x_{rs},x_t\big)\,\big[\mathbf{H}_i(rs),\,\mathbf{H}_i(t)\big]
\nonumber\\* &
\,+\!\! \sum_{\sigma\in \mathfrak{S}_{\{2,3\}}}\!\! \omega_3\big(x_1,x_{\sigma_2},x_{\sigma_3}\big)\,
\big[[\mathbf{H}_i(1),\mathbf{H}_i(\sigma_2)],\mathbf{H}_i(\sigma_3)\big]\,.
\end{align}
The six structures agree with the count \eqref{dim-count} at $m=3$. The $k=2$ term requires no choice of innermost block. Since $\omega_2$ and $[\mathbf{H}_i(rs),\mathbf{H}_i(t)]$ are both antisymmetric under exchange of the two blocks, the two orderings give the same term. The three splittings already form a basis. The $k=1$ term is the three-gluon off-shell block attached to the line through one eikonal propagator,
\begin{align}\label{K3-first-term}
\omega_1(x_{123})\,\mathbf{H}_i(123) \,=\, \mathbf{T}_i^{a}\,\mathcal{A}^{a\alpha}(123)\,\mathcal{S}_i^{\alpha}(q_{123})\,,
\end{align}
the three-gluon analogue of the first term in equation~\eqref{K2-pattern}.

\vskip 5pt
{\bf Bose symmetry.} The fixed-first basis singles out gluon~$1$ in the innermost commutator. Recovering \eqref{K3-block} after a relabeling therefore requires the Jacobi identity
\begin{align}\label{K3-jacobi}
\big[[\mathbf{H}_i(2),\mathbf{H}_i(3)],\mathbf{H}_i(1)\big] \,=\,
\big[[\mathbf{H}_i(1),\mathbf{H}_i(3)],\mathbf{H}_i(2)\big] - \big[[\mathbf{H}_i(1),\mathbf{H}_i(2)],\mathbf{H}_i(3)\big]\,{.}
\end{align}
Bose symmetry becomes manifest when the two basis brackets of the last line of \eqref{K3-block} are traded for three, one per splitting,
\begin{align}\label{K3-bose}
\sum_{\sigma\in \mathfrak{S}_{\{2,3\}}}\!\! \omega_3\big(x_1,x_{\sigma_2},x_{\sigma_3}\big)
\big[[\mathbf{H}_i(1),\mathbf{H}_i(\sigma_2)],\mathbf{H}_i(\sigma_3)\big]
\,=\, \sum_{(rs|t)} \eta_3\big(x_r,x_s;x_t\big)\,
\big[[\mathbf{H}_i(r),\mathbf{H}_i(s)],\mathbf{H}_i(t)\big]\,,
\end{align}
with the weight
\begin{align}\label{kernel-A}
\eta_3(y_1,y_2;y_3) \,&=\, \frac{y_2-y_1}{6\,(y_1{+}y_2{+}y_3)}
\left[\frac{1}{y_1y_2\,(y_1{+}y_2)} - \frac{1}{y_3\,(y_1{+}y_3)(y_2{+}y_3)}\right],
\nonumber\\*[0.3em]
\omega_3(y_1,y_2,y_3) \,&=\, \eta_3(y_1,y_2;y_3) - \eta_3(y_2,y_3;y_1)\,,
\end{align}
where the second relation follows by comparing coefficients in \eqref{K3-jacobi}. The weight $\eta_3$ is unique up to a totally antisymmetric function of its three arguments, which drops out against the Jacobi identity. It is antisymmetric in its first two arguments, like $[[\mathbf{H}_i(r),\mathbf{H}_i(s)],\mathbf{H}_i(t)]$ under $r\leftrightarrow s$, so it carries an overall factor $y_2-y_1$ and vanishes at $y_1=y_2$. Each summand in \eqref{K3-bose} is therefore even under $r\leftrightarrow s$, and a permutation of the labels $(q_r,a_r,\mu_r)$ merely permutes the three splittings. The weight $\eta_3$ is associated with grade three and is independent of the gluon multiplicity. It reappears at $m=4$ in \eqref{K4-k3-sym} with a two-gluon block in one of its slots. The purely eikonal term in \eqref{K3-bose} is a difference of two products of eikonal factors,
\begin{align}\label{A-eikonal-form}
\eta_3\big(x_r,x_s;x_t\big)\,p_i^{\mu_r}p_i^{\mu_s}p_i^{\mu_t}
\,=\;& \tfrac16\,\mathcal{S}_i^{\mu_t}(q_{123})\,\mathcal{S}_i^{\mu_r}(q_{rs})
\big(\mathcal{S}_i^{\mu_s}(q_r) - \mathcal{S}_i^{\mu_s}(q_s)\big)
\nonumber\\*[0.2em] &
- \tfrac16\,\mathcal{S}_i^{\mu_r}(q_{123})\,\mathcal{S}_i^{\mu_t}(q_{t})
\big(\mathcal{S}_i^{\mu_s}(q_{rt}) - \mathcal{S}_i^{\mu_s}(q_{st})\big),
\end{align}
the direct generalization of the second term of \eqref{K2-pattern}. For three gluons, the manifestly symmetric form uses three brackets, of which two are independent. At four gluons the symmetric forms in \S\,\ref{sec-sev-4} have $1+7+18+24=50$ terms, counting each ordering in \eqref{K4-k4-sym} once before expanding $E_4$. We use \eqref{K-minimal} with its $26$ basis brackets \eqref{dim-count}.

\vskip 5pt
{\bf Collapse to a single charge.} All three charges sit on the same line, so the nested brackets collapse by \eqref{nested-collapse} and $\mathbf{K}_i(123)$ becomes linear in $\mathbf{T}_i$, as \eqref{K-is-linear} asserts. In the symmetric form \eqref{K3-bose} the terms of the splitting $(rs|t)$ carry the chain $\varphi^{a}_{a_ra_sa_t}$, and
\begin{align}\label{K3-kappa}
\mathbf{K}_i(123) \,=\, \mathbf{T}_i^{a}\,K_i^{a}(123)\,,
\qquad
K_i^{a}(123) \,=\, \sum_{(rs|t)} \varphi^{a}_{a_ra_sa_t}\;G(rs|t)\,,
\end{align}
where the coefficient of each color chain is
\begin{align}\label{K3-G}
G(rs|t) \,=\,& -\frac{1}{x_{123}\,s_{123}}
\left[\frac{V_3^{{\rm red}\,\beta\mu_r\mu_s}(q_r,q_s)\,V_3^{{\rm red}\,p\,\beta\mu_t}(q_{rs},q_t)}{s_{rs}}
+ \tfrac13\Big(V_4^{p\,\mu_r\mu_s\mu_t} - V_4^{p\,\mu_s\mu_r\mu_t}\Big)\right]
\nonumber\\*[0.3em]
&- \frac{\omega_2(x_{rs},x_t)}{s_{rs}}\;V_3^{{\rm red}\,p\,\mu_r\mu_s}(q_r,q_s)\;p_i^{\mu_t}
\;-\; \eta_3\big(x_r,x_s;x_t\big)\;p_i^{\mu_r}p_i^{\mu_s}p_i^{\mu_t}\,,
\end{align}
which is antisymmetric under $(q_r,\mu_r)\leftrightarrow(q_s,\mu_s)$. Its three terms are the three grades in \eqref{K3-block}, in the same order. The Jacobi relation~\eqref{chain-jacobi} among the color factors in~\eqref{K3-jacobi} allows us to eliminate one of the three chains.

By \eqref{full-current-master}, the full triple-soft current is
\begin{align}\label{J3-full}
\mathbf{J}(123) \,=\, \operatorname{Sym}\big(\mathbf{J}(1),\mathbf{J}(2),\mathbf{J}(3)\big)
+ \sum_{(rs|t)}\tfrac12\big\{\mathbf{K}(rs),\,\mathbf{J}(t)\big\} + \mathbf{K}(123)\,.
\end{align}
To compare the reduced kernel $\mathbf{K}_i(123)$ with the irreducible correlation $\boldsymbol{\Gamma}^{(3)}_{i,{\rm CCT}}$ given by (3.4) and (3.7) in~\cite{Catani:2019nqv}, we must account for the freedom to shift the three chain coefficients by a Jacobi identity. For each splitting, we find $G(rs|t)=\gamma^{\rm CCT}_i(q_r,q_s;q_t)+\Upsilon^{\mu_r\mu_s\mu_t}$, with the shift
\begin{align}\label{CCT-delta}
\Upsilon^{\mu_1\mu_2\mu_3} \,=\, -\,p_i^{\mu_1}p_i^{\mu_2}p_i^{\mu_3}\;
\frac{(x_1-x_2)(x_1-x_3)(x_2-x_3)}{12\,x_1x_2x_3\,x_{12}\,x_{13}\,x_{23}}
\end{align}
with the labels $1,2,3$ replaced by $r,s,t$. The shift is purely eikonal and odd under every transposition of the three gluons, so $\sum_{(rs|t)}\varphi^{a}_{a_ra_sa_t}\Upsilon^{\mu_r\mu_s\mu_t}$ is $\Upsilon^{\mu_1\mu_2\mu_3}$ times the vanishing combination \eqref{chain-jacobi} and drops out of $K_i^{a}(123)$. The reduced kernels therefore agree as open tensors on each hard line. Combining them with~\eqref{K2} reproduces the full triple-soft current (3.1) in~\cite{Catani:2019nqv}. For transverse polarizations the gauge-independent expression obtained there using color conservation, equation~(2.3), agrees line by line with our Feynman-gauge current.

\vskip 5pt
In the abelian limit $f^{abc}\to0$, $\mathbf{K}_i(12)$ and $\mathbf{K}_i(123)$ vanish by the color grading~\eqref{color-grading}, and $\mathbf{J}_i(123)$ collapses by the shuffle identity~\eqref{shuffle-identity} to the product $\mathbf{J}_i(1)\mathbf{J}_i(2)\mathbf{J}_i(3)$ of independent eikonal factors (\S\,\ref{sec-full-properties}). If $q_3$ alone becomes much softer at fixed directions, $\mathbf{K}_i(123)$ can still contribute at leading power. For generic $x_1,x_2$, the weights $\omega_3$ and $\eta_3$ scale as $1/x_3$ (\S\,\ref{sec-A6-hierarchy}).

\subsection{Four soft gluons}
\label{sec-sev-4}

\begin{figure}[htbp]
\centering
\includegraphics[trim=1pt 1pt 1pt 1pt]{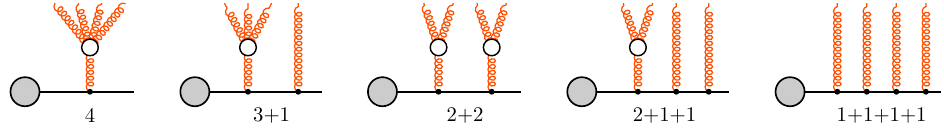}
\caption{The diagrams show the five ways of distributing four soft gluons among eikonal insertions (dots), classified by block size. Open circles denote multi-gluon blocks, and the gray disk represents the hard scattering.}\label{fig-sev-4}
\end{figure}

Figure~\ref{fig-sev-4} shows how four soft gluons attach to one hard line in $k=1,\ldots,4$ blocks, where $k$ is the grade in~\eqref{K-minimal}. A single four-gluon block contains either three cubic vertices or one cubic and one quartic vertex. The three cubic vertices form a comb or a balanced tree. In a tree with both types of vertex, the quartic vertex lies at the root or one step away. Two blocks allow the splittings $3{+}1$ and $2{+}2$, while three blocks give $2{+}1{+}1$. Four single insertions give the purely eikonal term.

\vskip 5pt
{\bf The off-shell block.} The four-gluon off-shell current follows from the Berends--Giele recursion \eqref{BG-recursion} with the cubic and quartic rules in \eqref{feynman-rules}. We need only the contraction $H_i^{a}(B)$ defined in \eqref{def-W}. Besides $V_3^{{\rm red}\,p}$ from \eqref{A5-Vp-red}, it contains the contracted quartic tensor $V_4^{p}$ defined in \eqref{Vp}. Contracting one third of the difference in~\eqref{V4-antisym} with the hard momentum gives the contact term in the three-gluon block. The contraction $H_i^{a}(1234)$ takes a particularly simple form in the half-ladder color basis,
\begin{align}\label{W4-ddm}
H_i^{a}(1234) \,=\,-i\!\!\sum_{\sigma\in\mathfrak{S}_{\{2,3,4\}}}\!\! \varphi^{a}_{a_1a_{\sigma_2}a_{\sigma_3}a_{\sigma_4}}\;
h_i\big(1\sigma_2\sigma_3\sigma_4\big)\,,
\end{align}
where $h_i(w)$ is the ordered-word coefficient \eqref{h-word} of the block, obtained by contracting the hard momentum with the color-ordered off-shell current \eqref{u-word} for the word $w$. The off-shell half-ladder decomposition~\eqref{W4-ddm} follows from~\eqref{BG-recursion} by the argument in \S\,\ref{sec-sev-exponent}. Each fixed-first word supplies the coefficient of its bracket. By~\eqref{color-chain-collapse}, $[\mathbf{T}_i^{a_1},\mathbf{T}_i^{a_{\sigma_2}},\ldots,\mathbf{T}_i^{a_{\sigma_k}}]=i^{k-1}\varphi^{a}_{a_1a_{\sigma_2}\cdots a_{\sigma_k}}\mathbf{T}_i^{a}$. For four letters this gives the phase $-i$ in~\eqref{W4-ddm}, leaving $h_i$ free of this phase. The coefficient $h_i(1234)$ splits into one piece per topology of the block,
\begin{align}\label{w1234}
h_i(1234) \,=\, \frac{1}{s_{1234}}\,\Big[\,h_{\rm comb} + h_{\rm bal} + h_{\rm in} + h_{\rm root}\,\Big]\,,
\end{align}
with the comb and balanced cubic topologies
{\small
\begin{align}\label{w1234-cubic}
h_{\rm comb} \,&=\,
 \frac{V_3^{{\rm red}\,p\,\mu_1\beta}(q_1,q_{234})\,V_3^{{\rm red}\,\beta\mu_2\gamma}(q_2,q_{34})\,
       V_3^{{\rm red}\,\gamma\mu_3\mu_4}(q_3,q_4)}{s_{234}\,s_{34}}
\nonumber\\[0.2em] &\hskip 8pt
+\frac{V_3^{{\rm red}\,p\,\mu_1\beta}(q_1,q_{234})\,V_3^{{\rm red}\,\beta\gamma\mu_4}(q_{23},q_4)\,
       V_3^{{\rm red}\,\gamma\mu_2\mu_3}(q_2,q_3)}{s_{234}\,s_{23}}
\nonumber\\[0.2em] &\hskip 8pt
+\frac{V_3^{{\rm red}\,p\,\beta\mu_4}(q_{123},q_4)\,V_3^{{\rm red}\,\beta\mu_1\gamma}(q_1,q_{23})\,
       V_3^{{\rm red}\,\gamma\mu_2\mu_3}(q_2,q_3)}{s_{123}\,s_{23}}
\nonumber\\[0.2em] &\hskip 8pt
+\frac{V_3^{{\rm red}\,p\,\beta\mu_4}(q_{123},q_4)\,V_3^{{\rm red}\,\beta\gamma\mu_3}(q_{12},q_3)\,
       V_3^{{\rm red}\,\gamma\mu_1\mu_2}(q_1,q_2)}{s_{123}\,s_{12}}\,,
\nonumber\\[0.4em]
h_{\rm bal} \,&=\,
 \frac{V_3^{{\rm red}\,p\,\beta\gamma}(q_{12},q_{34})\,V_3^{{\rm red}\,\beta\mu_1\mu_2}(q_1,q_2)\,
       V_3^{{\rm red}\,\gamma\mu_3\mu_4}(q_3,q_4)}{s_{12}\,s_{34}}\,,
\end{align}
}
and the two topologies containing the quartic vertex
{\small
\begin{align}\label{w1234-quartic}
h_{\rm in} \,&=\,
 \frac{V_3^{{\rm red}\,p\,\mu_1\beta}(q_1,q_{234})\,V_4^{\beta\mu_2\mu_3\mu_4}}{s_{234}}
+\frac{V_3^{{\rm red}\,p\,\beta\mu_4}(q_{123},q_4)\,V_4^{\beta\mu_1\mu_2\mu_3}}{s_{123}}\,,
\nonumber\\*[0.4em]
h_{\rm root} \,&=\,
 \frac{V_4^{p\,\mu_1\mu_2\gamma}\,V_3^{{\rm red}\,\gamma\mu_3\mu_4}(q_3,q_4)}{s_{34}}
+\frac{V_4^{p\,\mu_1\beta\mu_4}\,V_3^{{\rm red}\,\beta\mu_2\mu_3}(q_2,q_3)}{s_{23}}
+\frac{V_4^{p\,\beta\mu_3\mu_4}\,V_3^{{\rm red}\,\beta\mu_1\mu_2}(q_1,q_2)}{s_{12}}\,.
\end{align}
}
The first vertex factor in each term is the root vertex of the block, contracted with the hard momentum $p_i$. The root splits the gluons as $1{+}3$ in the four comb terms and as $2{+}2$ in the balanced term. The quartic vertex lies one step below the root in the two terms of $h_{\rm in}$ and at the root in the three terms of $h_{\rm root}$. For a five-leg tree, \eqref{soft-tree-power-count} gives $v_3+2v_4 = 3$, so at most one vertex can be quartic. The ten terms thus exhaust the ordered tree topologies. As at three gluons, the block agrees with its Feynman-gauge counterpart on transverse external vectors (lemma~\ref{w1-lem-transverse}).

\vskip 5pt
{\bf The irreducible kernel.} For $X=\{1,2,3,4\}$, \eqref{K-minimal} has four grades. Here $B_1$ denotes the block containing gluon~$1$.
\begin{align}\label{K4-k1}
\mathbf{K}_i(1234)\Big|_{k=1} &\,=\, \omega_1(x_{1234})\,\mathbf{H}_i(1234)
\,=\, \mathbf{T}_i^{a}\,\mathcal{A}^{a\alpha}(1234)\,\mathcal{S}_i^{\alpha}(q_{1234})\,,
\\[0.35em]
\label{K4-k2}
\mathbf{K}_i(1234)\Big|_{k=2} &\,=\!\!\! \sum_{\{B_1,B_2\}\in\Pi_2(\{1,2,3,4\})}\!\!\!
\omega_2\big(x_{B_1},x_{B_2}\big)\;\big[\mathbf{H}_i(B_1),\mathbf{H}_i(B_2)\big]\,,
\\[0.35em]
\label{K4-k3}
\mathbf{K}_i(1234)\Big|_{k=3} &\,=\!\!\! \sum_{\{B_1,B_2,B_3\}\in\Pi_3(\{1,2,3,4\})}
\ \sum_{\sigma\in\mathfrak{S}_{\{2,3\}}}\!\!\!
\omega_3\big(x_{B_1},x_{B_{\sigma_2}},x_{B_{\sigma_3}}\big)\;
\big[\mathbf{H}_i(B_1),\mathbf{H}_i(B_{\sigma_2}),\mathbf{H}_i(B_{\sigma_3})\big],
\\[0.35em]
\label{K4-k4}
\mathbf{K}_i(1234)\Big|_{k=4} &\,=\!\!\! \sum_{\sigma\in\mathfrak{S}_{\{2,3,4\}}}\!\!\!
\omega_4\big(x_1,x_{\sigma_2},x_{\sigma_3},x_{\sigma_4}\big)\;
\big[\mathbf{H}_i(1),\mathbf{H}_i(\sigma_2),\mathbf{H}_i(\sigma_3),\mathbf{H}_i(\sigma_4)\big]\,.
\end{align}
The four grades correspond to the diagrams in figure~\ref{fig-sev-4} with one, two, three and four blocks. In~\eqref{K4-k2} we sum over the seven two-block partitions of $\{1,2,3,4\}$, four of shape $3{+}1$ and three of shape $2{+}2$. The first sum in \eqref{K4-k3} runs over the six partitions of shape $2{+}1{+}1$. Of the universal attachment weights in \S\,\ref{sec-kernels}, $\omega_1$, $\omega_2$ and $\omega_3$ already occur at two or three gluons. Only the four-letter weight $\omega_4$ in~\eqref{kappa4} is new. All blocks in~\eqref{K4-k4} are singletons and carry no propagator by~\eqref{def-W}. Each cut therefore gives a chain of eikonal factors, making~\eqref{K4-k4} the purely eikonal four-insertion analogue of~\eqref{A-eikonal-form}. From one multiplicity to the next only the off-shell blocks $\mathbf{H}_i(B)$ change, apart from the new attachment weight $\omega_m$.

\vskip 5pt
As at three gluons, Bose symmetry follows because \eqref{K-master} sums over all ordered set partitions. The basis in \eqref{K4-k1}--\eqref{K4-k4} obscures this symmetry by singling out gluon~$1$. Reversing the application of the Jacobi identity in \eqref{K-minimal} makes the symmetry manifest. At $k=3$ this is the rewriting \eqref{K3-bose} of the three-gluon kernel, with the weight $\eta_3$ in \eqref{kernel-A}, applied block by block to the six partitions $\{B,\{r\},\{s\}\}$ of shape $2{+}1{+}1$,
\begin{align}\label{K4-k3-sym}
\mathbf{K}_i(1234)\Big|_{k=3} \,=\, \sum_{\{B,r,s\}}\Big\{&
\eta_3\big(x_B,x_r;x_s\big)\big[[\mathbf{H}_i(B),\mathbf{H}_i(r)],\mathbf{H}_i(s)\big]
\nonumber\\*[0.2em] &
+ \eta_3\big(x_B,x_s;x_r\big)\big[[\mathbf{H}_i(B),\mathbf{H}_i(s)],\mathbf{H}_i(r)\big]
\nonumber\\*[0.2em] &
+ \eta_3\big(x_r,x_s;x_B\big)\,\big[[\mathbf{H}_i(r),\mathbf{H}_i(s)],\mathbf{H}_i(B)\big]\Big\}\,,
\end{align}
where $r\leftrightarrow s$ exchanges the first two terms in braces and leaves the third invariant. This form uses $18$ brackets instead of $12$. At $k=4$ the symmetric form is \eqref{K-master} restricted to the finest partition,
\begin{align}\label{K4-k4-sym}
\mathbf{K}_i(1234)\Big|_{k=4} \,=\!\! \sum_{\sigma\in\mathfrak{S}_4}\!\!
\mathcal{E}_i\big(\sigma_1,\sigma_2,\sigma_3,\sigma_4\big)\;
E_4\big(\mathbf{H}_i(\sigma_1),\mathbf{H}_i(\sigma_2),\mathbf{H}_i(\sigma_3),\mathbf{H}_i(\sigma_4)\big)\,,
\end{align}
with $E_4$ the six-term expression in \eqref{theta-list}: $24$ orderings in place of $6$ brackets. We use the minimal forms \eqref{K4-k1}--\eqref{K4-k4} below and give \eqref{K4-k3-sym} and \eqref{K4-k4-sym} to display Bose symmetry explicitly.

\vskip 5pt
Collapsing the brackets in \eqref{K4-k1}--\eqref{K4-k4} with \eqref{color-chain-collapse} gives the manifestly linear form \eqref{K-is-linear},
\begin{align}\label{K4-kappa}
\mathbf{K}_i(1234) \,&=\, \mathbf{T}_i^{a}\,K_i^{a}(1234)\,,
\nonumber\\*[0.3em]
K_i^{a}(1234) \,&=\!\!\!\!\!\!\sum_{\substack{(B_1,\ldots,B_k)\in\operatorname{OP}(\{1,2,3,4\})\\[0.15em] 1\,\in\,B_1}}\!\!\!\!\!\!
i^{\,k-1}\,\omega_k\big(x_{B_1},\ldots,x_{B_k}\big)\;
\varphi^{a}_{c_1c_2\cdots c_k}\;\prod_{l=1}^{k}H_i^{c_l}(B_l)\,,
\end{align}
a sum of $26$ color chains contracted with the blocks $H_i^{c}(B)$ defined in \eqref{def-W}, \eqref{W3} and \eqref{W4-ddm}, one per bracket in \eqref{K4-k1}--\eqref{K4-k4}: the number \eqref{dim-count} at $m=4$, $1+7+12+6$ by grade. The dependence on $p_i$ enters through the invariants $x_{iB}$ in the weights and through the blocks $H_i^c(B)$.

\vskip 5pt
The $123$ labeled diagrams in table~\ref{tab-shapes} contribute to the full single-line current $\mathbf{J}_i(1234)$. Its irreducible kernel requires only $26$ brackets because each block sums the soft trees at one insertion and each weight $\omega_k$ combines the ordered eikonal denominators with the logarithmic subtractions. Reconstructing the current requires the symmetrization in \eqref{sev-exponentiation-low} since even the two kernels $\mathbf{K}_i(rs)$ and $\mathbf{K}_i(tu)$ in the $2{+}2$ sector need not commute.

\vskip 5pt
{\bf One chain coefficient.} By \eqref{K-from-gamma}, the chain coefficients of the six words beginning with gluon~$1$ determine the kernel. For the word $1234$, \eqref{gamma-word} sums over the eight divisions of the word into consecutive pieces:
\begin{align}\label{A5-word-1234}
\widehat\Gamma_i^{\mu_1\mu_2\mu_3\mu_4}(1234) \,=\,&\ \omega_1(x_{1234})\,h_i(1234) + \omega_2(x_1,x_{234})\,h_i(1)\,h_i(234)
\nonumber\\[0.2em]
&+ \omega_2(x_{12},x_{34})\,h_i(12)\,h_i(34) + \omega_2(x_{123},x_4)\,h_i(123)\,h_i(4)
\nonumber\\[0.2em]
&+ \omega_3(x_1,x_2,x_{34})\,h_i(1)\,h_i(2)\,h_i(34) + \omega_3(x_1,x_{23},x_4)\,h_i(1)\,h_i(23)\,h_i(4)
\nonumber\\[0.2em]
&+ \omega_3(x_{12},x_3,x_4)\,h_i(12)\,h_i(3)\,h_i(4)
\nonumber\\[0.2em]
&+ \omega_4(x_1,x_2,x_3,x_4)\,h_i(1)\,h_i(2)\,h_i(3)\,h_i(4)\,,
\end{align}
where each factor $h_i(w)$ carries the indices of the gluons in its piece $w$. The term with $\omega_3(x_1,x_{23},x_4)$ corresponds to the division $1|23|4$. The factors are the ordered-word coefficients \eqref{h-word} of the blocks. For one and two gluons, $h_i(r)=p_i^{\mu_r}$ and $h_i(rs)=V_3^{{\rm red}\,p\,\mu_r\mu_s}(q_r,q_s)/s_{rs}$. The four-gluon coefficient $h_i(1234)$ is given in~\eqref{w1234}--\eqref{w1234-quartic}. At three gluons, extracting the coefficient of the word $rst$ in \eqref{W3} gives
\begin{align}\label{A5-h3}
h_i(rst) \,&=\, \frac{1}{s_{rst}}\bigg[
\frac{V_3^{{\rm red}\,p\,\mu_r\beta}(q_r,q_{st})\,V_3^{{\rm red}\,\beta\mu_s\mu_t}(q_s,q_t)}{s_{st}}
+\frac{V_3^{{\rm red}\,p\,\beta\mu_t}(q_{rs},q_t)\,V_3^{{\rm red}\,\beta\mu_r\mu_s}(q_r,q_s)}{s_{rs}}
\nonumber\\*[0.2em]
&\hskip 40pt + V_4^{p\,\mu_r\mu_s\mu_t}\bigg]\,.
\end{align}
Expanding the factors into their color-ordered trees turns the eight terms in \eqref{A5-word-1234} into the $21$ ordered forests of the word (appendix~\ref{app-forest}), $10+7+3+1=\sum_kF_{4,k}$ in \eqref{ordered-tree-count}. These forests are the terms of one chain coefficient, not the $123$ labeled diagrams of $\mathbf{J}_i(1234)$, which carry no fixed order of the gluons. The other five fixed-first words follow by relabeling the momenta and the indices together, and \eqref{K-from-gamma} assembles $\mathbf{K}_i(1234)$ from the six. With the ordered weight $\mathcal{E}_i$ defined in \eqref{def-x-and-E} in place of $\omega_k$, \eqref{A5-word-1234} gives instead, by \eqref{j-word}, the coefficient of the ordered product $\mathbf{T}_i^{a_1}\mathbf{T}_i^{a_2}\mathbf{T}_i^{a_3}\mathbf{T}_i^{a_4}$ in $\mathbf{J}_i(1234)$.

\vskip 5pt
{\bf The full current.} In the four-gluon expansion \eqref{sev-exponentiation-low} we replace each $\mathbf{K}_i$ by $\mathbf{K}=\sum_i\mathbf{K}_i$, as required by \eqref{full-current-master}. For a single gluon this gives $\mathbf{K}(r)=\mathbf{J}(r)=\sum_i\mathbf{T}_i^{a_r}\mathcal{S}_i^{\mu_r}(q_r)$. The four-gluon current sums over fifteen set partitions, including the single-block term $\mathbf{K}(1234)$. Each term is a normalized symmetrized product \eqref{def-Sym} with its own $1/k!$. Each shape is realized by $N$ set partitions, counted below \eqref{sev-exponentiation-56}. Since each term depends only on its set partition, the sum over the shape is $N$ times the average of any one of its terms over the $m!$ relabelings of the gluons, its Bose symmetrization. For the shape $3{+}1$,
\begin{align}\label{A5-bose-average}
\sum_{(rst|u)}\operatorname{Sym}\big(\mathbf{K}(rst),\mathbf{J}(u)\big)
\,=\, \frac{4}{4!}\sum_{\sigma\in\mathfrak{S}_4}\operatorname{Sym}\big(\mathbf{K}(\sigma_1\sigma_2\sigma_3),\mathbf{J}(\sigma_4)\big)\,.
\end{align}
After Bose symmetrization, the five shapes enter $\mathbf{J}(1234)$ with coefficients $1$, $6$, $3$, $4$ and $1$, which count set partitions. The factor $1/k!$ in each symmetrized product remains inside the average.

\vskip 5pt
{\bf The example shared with the companion papers.} The term of shape $3{+}1$ whose singleton is gluon~$1$ is $\operatorname{Sym}\big(\mathbf{J}(1),\mathbf{K}(234)\big)$. Substituting $\mathbf{J}(1)=\sum_k\mathbf{T}_k^{a_1}\mathcal{S}_k^{\mu_1}(q_1)$ and expanding $\mathbf{K}(234)=\sum_i\mathbf{K}_i(234)$ in its two fixed-first chains via \eqref{K-from-gamma} gives
\begin{align}\label{A5-shared-example}
\operatorname{Sym}\big(\mathbf{J}(1),\mathbf{K}(234)\big)
\,&=\!\! \sum_{w\,\in\,\{234,\,243\}}\frac{1}{2!}\sum_{i,k}\mathcal{S}_k^{\mu_1}(q_1)\,\widehat\Gamma_i^{\mu_{w_1}\mu_{w_2}\mu_{w_3}}(w)
\Big(\mathbf{T}_k^{a_1}\,\mathbf{c}_i(w)+\mathbf{c}_i(w)\,\mathbf{T}_k^{a_1}\Big)\,,
\nonumber\\*[0.2em]
\mathbf{c}_i(w) \,&=\, \big[\mathbf{T}_i^{a_{w_1}},\mathbf{T}_i^{a_{w_2}},\mathbf{T}_i^{a_{w_3}}\big] \,=\, -\,\varphi^{c}_{w}\,\mathbf{T}_i^{c}\,,
\end{align}
where the second line gives the formal color chain of the word and its reduction by \eqref{color-chain-collapse}. The terms with $w=234$ and $w=243$, written $1|234$ and $1|243$ with a bar between the two blocks, interfere in the square. We use their pairing $1|234\times1|243$ as an example throughout the three papers. Section~\paperref{B5-sec-example}{5.4.2} in~\cite{SoftGluons:II} develops the color algebra for this pairing. Its kinematic weight in the squared current and its contribution to the connected correlations are derived in sections~\paperref{C4-sec-example}{6.4} and~\paperref{C5-sec-example}{7.3} in~\cite{SoftGluons:III}. On each side of the pairing, the only assembly factor is the $1/2!$ from the symmetrized product of two blocks. It multiplies the two ordered products, with the charge of gluon~$1$ to the left or to the right of the chain. For $k\neq i$ the two charges act on different hard lines, and the two orderings are equal. The chain coefficients are those of \eqref{K3-kappa}--\eqref{K3-G}, relabeled to the gluons $2,3,4$ and reduced to the two fixed-first chains with \eqref{chain-jacobi},
\begin{align}\label{A5-shared-gamma}
\widehat\Gamma_i(234) \,=\, G(34|2)-G(23|4)\,,
\qquad
\widehat\Gamma_i(243) \,=\, -\,G(24|3)-G(34|2)\,,
\end{align}
each index carried by its own gluon.

\vskip 5pt
The four-gluon current retains the full dependence on relative soft energies and all open Lorentz indices in arbitrary dimension. Section 4 in~\cite{Chen:2024hvp} announced a construction of the four-gluon current by a Berends--Giele-like recursion. Color-ordered results include four-dimensional helicity factors~\cite{Georgiou:2015jfa,McLoughlin:2016uwa} and the scattering-equation integrals (3.19)--(3.22) in~\cite{Zlotnikov:2017ahq}, evaluated numerically there for four gluons.

\subsection{Five to seven soft gluons}
\label{sec-high-multiplicity}

For five, six and seven soft gluons, the kernels have $150$, $1082$ and $9366$ basis brackets~\eqref{dim-count}, respectively, with terms in every grade $k=1,\ldots,m$ of the exponent. Each additional gluon introduces just one new weight, $\omega_m$, despite the growth in the number of terms shown in tables~\ref{tab-kernel-arith}, \ref{tab-size} and \ref{tab-shapes}. Trees with two or three quartic vertices first occur at five and seven gluons, respectively. Both follow from the second line of \eqref{BG-recursion} without an additional rule. The terms proportional to $\beta_4$ and $\beta_6$ in \eqref{K-recursion} first contribute at five and seven gluons, respectively, by \eqref{magnus-top-order}. The exponentiation \eqref{sev-exponentiation}, the minimal basis \eqref{K-minimal} with the universal weights of \S\,\ref{sec-kernels}, and the recursion \eqref{K-recursion} with its cost \eqref{cost} hold at every multiplicity.

\label{sec-sev-shapes}
The multiplicity $m$ determines which subsets of the soft gluons can form blocks,
how many tree diagrams each block sums and how many orderings of the insertions are
possible along the hard line. Table~\ref{tab-shapes} gives these counts for $m\le7$, complementing the counts for the exponent in table~\ref{tab-size}. At every $m$, grade $1$ in \eqref{K-minimal} has a single term, the $m$-gluon block attached through one
eikonal vertex, and grade $m$ contains $(m-1)!$ purely eikonal brackets.

\begin{table}[tbp]
\centering
\small
\setlength{\tabcolsep}{4pt}
\begin{tabular}{r r l r r r r r}
\hline\hline
$m$ & $\mathcal{T}_m$ & by $v_4=0,1,2,3$ & $\mathcal{T}^{\rm ord}_m$ & $\sum_kF_{m,k}$ & diagrams & unordered & denominators\\
\hline
1 & 1 & 1 & 1 & 1 & 1 & 1 & 1\\
2 & 1 & 1 & 1 & 2 & 3 & 2 & 3\\
3 & 4 & 3, 1 & 3 & 6 & 16 & 8 & 11\\
4 & 25 & 15, 10 & 10 & 21 & 123 & 51 & 44\\
5 & 220 & 105, 105, 10 & 38 & 81 & 1240 & 451 & 186\\
6 & 2485 & 945, 1260, 280 & 154 & 332 & 15495 & 5111 & 816\\
7 & 34300 & 10395, 17325, 6300, 280 & 654 & 1420 & 231280 & 70687 & 3678\\
\hline\hline
\end{tabular}
\caption{For each multiplicity, we count the labeled trees $\mathcal{T}_m$ of a block, grouped by the number $v_4$ of quartic vertices, and the color-ordered trees $\mathcal{T}^{\rm ord}_m$ and ordered forests $\sum_kF_{m,k}$ of a word. Column six counts the labeled diagrams of $\mathbf{J}_i(\{1,\ldots,m\})$. Column seven counts them up to permutations of the eikonal insertions. The last column counts distinct denominators for a fixed word in the ordered-forest expansion (appendix~\ref{app-counting}).}
\label{tab-shapes}
\end{table}

\vskip 5pt
{\bf Shapes of set partitions.} Grouping the set partitions of $\{1,\ldots,m\}$ by
shape, the multiset of block sizes, extends
\eqref{sev-exponentiation-low} to arbitrary $m$ without an explicit expansion. The number of shapes among the set partitions in table~\ref{tab-size} equals the number of integer partitions of $m$.
In \eqref{sev-exponentiation} each shape contributes the Bose average of one representative
symmetrized product of
kernels times the number of set partitions of that shape (\S\,\ref{sec-sev-4}). Table~\ref{tab-shapes} splits the labeled trees by their number $v_4$ of quartic vertices; the color-ordered trees split by $v_4$ as $2,1$ at
$m=3$, then $5,5$, then $14,21,3$ and $42,84,28$ at $m=6$, and at $m=7$ as the first row of
table~\ref{A4-tab-sectors} of appendix~\ref{app-counting}.

\vskip 5pt
{\bf Grading by insertions and quartic vertices.} An ordered forest for a word $w$ of $m$ gluons has $k$ trees. This number is both the number of eikonal insertions on the hard line and the grade in \eqref{K-minimal}. If the forest has $v_3$ cubic and $v_4$ quartic vertices, then
\begin{align}\label{high-vertex-grading}
 v_3+2v_4=m-k,\qquad
 \gamma_i(w;e)=\sum_{k=1}^{m}
 \sum_{v_4=0}^{\lfloor(m-k)/2\rfloor}
 \gamma_i^{[k,v_4]}(w;e),
\end{align}
by \eqref{soft-tree-power-count} applied to each tree. Here $\gamma_i^{[k,v_4]}$ collects the terms in \eqref{gamma-word} whose forests have $k$ trees and $v_4$ quartic vertices, each with the attachment weight $\omega_k$ of its division of $w$. Summing over $v_4$ gives the grade-$k$ part $\gamma_i^{[k]}$. A word of $m$ gluons has $2^{m-1}$ divisions, giving $16$, $32$ and $64$ for $m=5$, $6$ and $7$, respectively. The number of ordered forests with $k$ trees is denoted by $F_{m,k}$ in \eqref{ordered-tree-count}. The counts are $38$, $26$, $12$, $4$, $1$ at $m=5$ and $154$, $105$, $49$, $18$, $5$, $1$ at $m=6$, in order of increasing $k=1,\ldots,m$. They sum to $81$ and $332$, respectively, as in table~\ref{tab-shapes}. For $m=7$ the last column of table~\ref{A4-tab-sectors} gives the counts. These counts include every allowed number of quartic vertices.

\vskip 5pt
{\bf Reading one seven-gluon coefficient.} For $\mathbf{K}_i(1\cdots7)$, we tabulate the $9366$ brackets of the minimal basis in \eqref{dim-count}. The counts are $S(7,k)\,(k-1)!=1$, $63$, $602$, $2100$, $3360$, $2520$ and $720$ for grades $k=1,\ldots,7$, respectively. Each entry is an ordered list of blocks $(B_1,\ldots,B_k)$, with gluon~$1$ in $B_1$ and the labels of each block in increasing order, and stands for the term in \eqref{K-minimal} with that list. The entry $(\{1,5\},\{2,3,7\},\{4,6\})$, for instance, is
\begin{align}\label{A5-read-K7}
&\omega_3\big(x_{15},x_{237},x_{46}\big)\,\big[\mathbf{H}_i(15),\mathbf{H}_i(237),\mathbf{H}_i(46)\big]
\nonumber\\*[0.2em]
&\qquad =\, -\,\omega_3\big(x_{15},x_{237},x_{46}\big)\,\varphi^{c}_{c_1c_2c_3}\,H_i^{c_1}(15)\,H_i^{c_2}(237)\,H_i^{c_3}(46)\,\mathbf{T}_i^{c}\,,
\end{align}
with the phase $i^{k-1}=-1$ in \eqref{nested-collapse}. The block order fixes both the arguments of $\omega_3$ and the nesting of the commutator. Upon expansion the product $\mathbf{H}_i(15)\,\mathbf{H}_i(237)\,\mathbf{H}_i(46)$, the only one that begins with the block of gluon~$1$, has the blocks in the order of their insertions from the outgoing parton toward the hard scattering, as in \eqref{def-x-and-E}. The adjoint index $c$ of the hard charge $\mathbf{T}_i^{c}$ sits on the last structure constant of $\varphi^{c}_{c_1c_2c_3}=f^{c_1c_2b}f^{bc_3c}$, together with the root color $c_3$ of the last block. The momentum $p_i$ enters only through the eikonal invariants $x_B$ and the blocks $H_i^{c}(B)$, so one table serves every hard line. It also serves both forms of the current, which differ only in their blocks. Since each block is the color-dressed Berends--Giele current of its gluons, the order of its external legs matters only when we expand the block in words using \eqref{h-word}. Among the words that begin with gluon~$1$, the entry contributes only to those of the form $15\,u\,v$, with $u$ a word of $\{2,3,7\}$ and $v$ a word of $\{4,6\}$. To the coefficient of $1523746$, for instance, it contributes $\omega_3(x_{15},x_{237},x_{46})\,h_i(15;e)\,h_i(237;e)\,h_i(46;e)$, the term of the division $15|237|46$ among the $64$ in \eqref{gamma-word}, which multiplies the chain $\mathbf{c}_i(1523746)=i^{6}\varphi^{c}_{a_1a_5a_2a_3a_7a_4a_6}\mathbf{T}_i^{c}$ in \eqref{K-from-gamma}.

For reference, consider the hard momentum $p_i=3b_0+b_1$, the soft momenta $q_j=b_0+b_j$ and the transverse external vectors $e_j=q_j+b_{1+(j\bmod7)}$, $j=1,\ldots,7$, built on an orthonormal basis $b_0,\ldots,b_7$ of eight-dimensional Minkowski space, $b_0^2=1$ and $b_j^2=-1$ for $j>0$. At this kinematic point
\begin{align}\label{A5-seven-value}
\gamma_i(1234567;e) \,=\, -\frac{35389}{13608000}\,,
\qquad
j_i(1234567;e) \,=\, \frac{261389}{1512000}\,,
\end{align}
where the first value is the coefficient of the chain $\mathbf{c}_i(1234567)$ in $\mathbf{K}_i(1\cdots7)$ and the second is that of the ordered product $\mathbf{T}_i^{(1234567)}$ in $\mathbf{J}_i(1\cdots7)$. Both forms give these values. For a check in four space-time dimensions, take $p_i=(4,1,1,1)$, the soft momenta $(3,1,2,2)$, $(3,2,-1,2)$, $(7,2,3,-6)$, $(9,1,-4,8)$, $(9,4,4,-7)$, $(11,-2,6,9)$ and $(11,6,-6,7)$ for $q_1,\ldots,q_7$, and $e_j=(0,\vec q_j\times\hat x)$ with $\hat x=(1,0,0)$. There $\gamma_i(1234567;e)=-4.156149989\times10^{-3}$ and $j_i(1234567;e)=-1.777732764\times10^{-3}$, to ten significant digits.

\vskip 5pt
{\bf Checks.}\phantomsection\label{sec-validation} Two independent implementations based on the same Feynman rules, ordered sum and logarithm give identical coefficients through seven gluons for arbitrary test vectors and massive or massless hard partons. At the kinematic points tested, the currents reproduce the soft limits of exact color-ordered tree amplitudes~\cite{Berends:1987me} for every permutation of the four to seven soft gluons. We also checked the weak Ward identity \eqref{full-ward}, collinear merging \eqref{collinear-factorization} and energy-ordered factorization \eqref{hierarchy-factorization} for all configurations tested.

For a massless quark--antiquark pair $L,R$ with hard color tensor $\delta_{c_L c_R}$, the quark charges act on the color string from the left and the antiquark charges from the right, in reverse order with a minus sign per charge. The coefficient of $t^{a_{w_1}}\cdots t^{a_{w_m}}$ is
\begin{align}\label{dipole-word}
j_{LR}(w) \,=\, \sum_{d=0}^{m}(-1)^{m-d}\,j_L(w_1\cdots w_d;e)\,j_R(w_m\cdots w_{d+1};e)
\,=\, \frac{\langle LR\rangle}{\langle Lw_1\rangle\langle w_1w_2\rangle\cdots\langle w_mR\rangle}\,,
\end{align}
with $j_i(\emptyset;e)=1$. The second equality, the MHV soft factor~\cite{Parke:1986gb,Georgiou:2015jfa}, holds for positive-helicity external vectors $e_r=|n_r\rangle[r|/\langle r\,n_r\rangle$ with reference spinors $n_r$ satisfying $\langle r\,n_r\rangle\ne0$.

\section{Conservation and limits}\label{sec-A6}

\label{sec-full-current}

Gauge invariance constrains the sum over hard lines, while collinear poles probe individual soft subtrees. In an energy hierarchy the harder gluons themselves become emitters, and the full current for transverse gluons factorizes on color singlets at leading power in the energy ratios. The scope of these results depends on which Lorentz indices are left open, as summarized in \S\,\ref{sec-conclusions}.

\subsection{Basic properties and the weak Ward identity}
\label{sec-full-properties}

The block representation makes Bose symmetry and homogeneity transparent. The word expansion reveals which propagator poles can occur. We use both descriptions to separate properties of individual terms from those that require the sum over emissions.

\vskip 5pt
{\bf Bose symmetry and scaling.} A relabeling of the soft gluons (\S\,\ref{sec-conventions}) permutes the
ordered set partitions in \eqref{sev-master}. Each block $\mathbf{H}_i(B)$ is
symmetric in the gluons of $B$, because \eqref{BG-recursion} sums over all partitions of $B$. Hence
$\mathbf{J}_i(X)$ is Bose symmetric, and so are its logarithm $\mathbf{K}_i(X)$, the sum over
lines $\mathbf{K}(X)$ and the full current \eqref{full-current-master}, a sum over unordered set
partitions of symmetrized products. The symmetry is manifest in \eqref{sev-master} and
\eqref{K-master}. The minimal basis \eqref{K-minimal} singles out the first
label, obscuring the symmetry only in the notation. The Jacobi identity makes it manifest again, as
\S\S\,\ref{sec-sev-3} and \ref{sec-sev-4} show at three and four gluons.

Each term in \eqref{sev-master} is
homogeneous of degree $-m$ in the soft momenta and of degree $0$ in $p_i$. By the power count \eqref{soft-tree-power-count}, the block $\mathbf{H}_i(B)$ defined in \eqref{def-W}
has degree $-(|B|-1)$ in the soft momenta and $1$ in $p_i$, while the ordered attachment weight
$\mathcal{E}_i(B_1,\ldots,B_k)$ defined in \eqref{def-x-and-E} and the attachment weight
$\omega_k(x_{B_1},\ldots,x_{B_k})$ in \eqref{cut-formula} have degree $-k$ in both. A term with $k$ blocks therefore has degree $-k-\sum_{l}(|B_l|-1)=-m$ in the soft
momenta and $-k+k=0$ in $p_i$. Consequently $\mathbf{J}_i(X)$, $\mathbf{K}_i(X)$ and
$\mathbf{J}(X)$ are invariant under rescaling $p_i$ by any nonzero number. These arguments apply to massive and massless hard partons alike. For fixed $e_r$ the full current scales as $\tau^{-m}$ under $q_r\to\tau q_r$, as assumed in \eqref{soft-factorization-general}.

\vskip 5pt
{\bf The pole alphabet.} The possible poles of $h_i(w;e)$, $j_i(w;e)$ and $\gamma_i(w;e)$ in \S\,\ref{sec-sev-exponent} follow from the subwords of $w$.
By the recursion \eqref{u-recursion}, every denominator of $u_w(e)$, hence of $h_i(w;e)$, is an $s_B$ with
$B$ a consecutive subword of $w$ of at least two letters.
Every denominator of $\omega_k(x_{B_1},\ldots,x_{B_k})$ is a consecutive partial sum
$x_{B_a}+\cdots+x_{B_c}=x_{B_a\cup\cdots\cup B_c}$, again an $x_B$ with $B$ a consecutive subword of
$w$, and only consecutive block divisions of $w$ contribute to $\gamma_i(w;e)$ in \eqref{gamma-word}
and to $j_i(w;e)$ in \eqref{j-word}. For $j_i(w;e)$ the eikonal sums start at the first letter. For $\gamma_i(w;e)$ each cut in $\omega_k$ starts a new sequence of prefix sums, so any consecutive subword can contribute an eikonal denominator. Neither coefficient includes a propagator $1/q_r^2$ for an on-shell external gluon. Summing over words, the kernel $\mathbf{K}_i(X)$ and
the single-line current $\mathbf{J}_i(X)$ can have poles only at $s_B=0$ for subsets $B\subseteq X$ with
$|B|\ge2$ and at $x_B=0$ for nonempty $B\subseteq X$.

The size of the pole alphabet depends only on $m$. A word of
length $m$ has $\binom{m+1}{2}$ consecutive subwords, $\binom{m}{2}$ of them with at least two
letters, so a chain coefficient $\gamma_i(w;e)$ carries at most
\begin{align}\label{pole-count}
\binom{m+1}{2}\;+\;\binom{m}{2} \;=\; m^2
\end{align}
distinct poles --- $21+15=36$ at $m=6$, $28+21=49$ at $m=7$. An ordered-word coefficient $j_i(w;e)$, whose eikonal poles are the $m$ prefixes, carries at most $m+\binom{m}{2}=m(m+1)/2$, that is $28$ at $m=7$. Each pole is simple, by the ordered-forest expansion~\eqref{allm-K-master} of appendix~\ref{app-forest}. A single
term of $\gamma_i(w;e)$ carries the propagators of one ordered forest, which belong to distinct
consecutive subwords, times the eikonal factors of one cut of $\omega_k$, which are distinct partial sums (the prefix sums of the pieces of the cut).
No letter appears squared, so multiplying $\gamma_i(w;e)$ by the $m^2$ letters of
\eqref{pole-count} clears every denominator. It leaves a polynomial in the scalar products
of the external vectors. By the scaling above, this polynomial is homogeneous of degree $3m(m-1)/2$ in the soft momenta
and $m(m+1)/2$ in $p_i$. Its rational coefficients have denominators dividing
$\mathrm{lcm}(1,\ldots,m)$, since the only possible fractional coefficient in each term of the ordered-forest expansion is $(-1)^{p+1}/p$
from~\eqref{cut-formula}. At $m=3$, for example, some coefficients have denominator $3$. An exact calculation confirms all $m^2$ poles of $\gamma_i(w;e)$ through $m=6$. The counting argument alone does not exclude numerator cancellations at higher multiplicity.

For nonzero, future-directed soft momenta the $x_r=p_i\cdot q_r$ on a given line are nonnegative for an outgoing hard parton and nonpositive for an incoming one. Thus $x_B$ cannot vanish on a massive line and vanishes on a massless line only if every gluon in $B$ is collinear to that line. In contrast, the invariants $s_B$ vanish when the gluons in $B$ become mutually collinear, a
boundary of the physical region studied in \S\,\ref{sec-A6-collinear}.

As rational functions, $x_X\mathbf{J}_i(X)$ and $x_X\mathbf{K}_i(X)$ are regular at generic points of $x_X=0$, even when this pole lies outside the physical region. The recursions \eqref{magnus-evolution} and \eqref{K-recursion} express their values there in terms of $\mathbf{H}_i(X)$ and the currents or kernels on proper subsets. For the attachment weights, the residue at the outermost pole is $\mathrm{Res}_{Y_{1,k}=0}\,\omega_k=\mathcal{E}(y_1,\ldots,y_{k-1})$ (see appendix~\ref{app-A-weights} after \eqref{omega-residue-internal}). The residues at a single argument in \eqref{omega-soft-residue} need not be proportional to $\omega_{k-1}$.

\vskip 5pt
{\bf Color and gauge invariance.} By \eqref{color-grading}, every term of $\mathbf{K}_i(X)$
carries exactly one color charge of the line $i$ and a color tensor homogeneous of degree $|X|-1$ in
the structure constants, independently of its grade and partition. Through
\eqref{sev-exponentiation} this induces a grading of the current distinct from the
grade $k$ in \eqref{K-minimal}. A term of $\mathbf{J}_i(X)$, $|X|=m$, built from $n_{\mathbf T}$ irreducible
kernels carries exactly $n_{\mathbf T}$ charges and $m-n_{\mathbf T}$ structure constants. The single-line current
is thus graded by the number of charges, from the top kernel at $n_{\mathbf T}=1$ to the purely abelian end at $n_{\mathbf T}=m$.

In the abelian limit, only independent emissions remain. To see this, set the structure constants to zero.
Every block with more than one gluon vanishes, since each term in \eqref{BG-recursion} carries at
least one $f$. All commutators of charges vanish as well. Each $\mathbf{K}_i(B)$ with $|B|\ge2$ therefore vanishes because
\eqref{K-minimal} expresses it as a combination of the block $\mathbf{H}_i(B)$ and nested commutators of blocks on
smaller subsets. Thus \eqref{sev-exponentiation} reduces to
$\mathbf{J}_i(X)=\operatorname{Sym}(\mathbf{K}_i(1),\ldots,\mathbf{K}_i(m))=\prod_{s\in X}\mathbf{H}_i(s)/x_s$
with commuting factors. The same product follows from \eqref{sev-master}: only singleton
blocks survive, and the shuffle identity \eqref{shuffle-identity} of appendix~\ref{app-shuffle} collapses the sum over their $m!$ orderings
to the product of independent emissions,
the statement~(4.9) in~\cite{Berends:1988zn} for color-ordered soft factors.
Summed over lines, $\mathbf{K}(s)=\mathbf{J}(s)$, and \eqref{full-current-master} gives
$\mathbf{J}(X)=\prod_{s\in X}\mathbf{J}(s)$, the product of single emissions, at any
$m$. At $m=2$ this is the vanishing of $\mathbf{K}(12)$ in \eqref{vertex-2}, and at $m=3$ it is
recorded in \S\,\ref{sec-sev-3}.

For a hard amplitude with physical spin states satisfying color conservation~\eqref{color-conservation}, the full current obeys the \emph{weak Ward identity} for each soft leg $r\in X=\{1,\ldots,m\}$,
\begin{align}\label{full-ward}
q_r^{\mu_r}\,\Big(\prod_{s\neq r}e_s^{\mu_s}\Big)\,
\mathbf{J}^{a_1\cdots a_m\,\mu_1\cdots\mu_m}(X)\,\ket{\mathcal{M}_n} \,=\, 0\,,
\qquad q_s\newcdot e_s=0\quad(s\neq r)\,,
\end{align}
where all the other soft gluons are transverse. For physical spectator polarizations this reproduces equation~(2.7) in~\cite{Catani:2019nqv}. The identity generalizes~\eqref{single-soft-ward} to arbitrary multiplicity and follows from on-shell gauge invariance and factorization~\cite{Catani:1999ss}. With transverse spectators, the shift $e_r\to e_r+\varkappa\,\widehat q_r$ leaves $\ket{\mathcal{M}_{n+m}}$ unchanged. By~\eqref{soft-factorization-general}, the current with $e_r$ replaced by $q_r$ therefore annihilates $\ket{\mathcal{M}_n}$. Transversality suffices because the tree-level Slavnov--Taylor identity~\cite{Taylor:1971ff,Slavnov:1972fg} expresses $q_r^{\mu_r}\mathcal{M}^{\mu_1\cdots\mu_m}$ contracted with the spectator vectors as a sum of terms each containing $q_s\cdot e_s$ for some $s\neq r$. In particular, several spectators may carry $e_s=q_s$ since $q_s^2=0$, a case needed in appendix~\ref{app-hierarchy}.

Leaving the spectator indices open in \eqref{full-ward} distinguishes the two forms of the current. The identity still holds for $\mathbf{J}_{\rm red}$ (\S\,\ref{sec-A6-strong}), but can fail for $\mathbf{J}_{\rm F}$ built with the vertex \eqref{vertex-g3-full} (\S\,\ref{sec-feynman-rules}). Already at $m=2$, replacing $e_1$ by $q_1$ and leaving $e_2$ unrestricted on a color-conserving hard state gives
\begin{align}\label{double-ward-open}
\mathbf{J}_{\rm F}(12)\big|_{e_1\to q_1}\ket{\mathcal{M}_n} \,=\, i f^{a_1a_2b}\,\frac{q_2\newcdot e_2}{s_{12}}\,\sum_i\frac{p_i\newcdot q_1}{p_i\newcdot q_{12}}\,\mathbf{T}_i^{b}\ket{\mathcal{M}_n}\,,
\end{align}
where the remainder comes entirely from $\Gamma_i^{\mu_1\mu_2}(12)-\widehat\Gamma_i^{\mu_1\mu_2}(12)$, as shown in \eqref{w1-m2} in appendix~\ref{app-ward}. It vanishes for transverse $e_2$. Otherwise, the weights $x_{i1}/x_{i,12}$ generally differ from line to line, preventing cancellation by color conservation alone in \eqref{w1-feynman-m2}.

Even with transverse spectators, \eqref{full-ward} requires the full current acting on a color singlet. It need not hold on a non-singlet or for individual currents $\mathbf{J}_i$, kernels $\mathbf{K}_i(X)$ or diagram classes. Already at $m=1$ the sum over hard lines in \eqref{single-soft-ward} produces the total color charge.

\subsection{The strong Ward identity}\label{sec-A6-strong}

The weak Ward identity suffices for amplitudes contracted with physical polarizations. In the square, however, replacing a polarization sum by $-g^{\mu\nu}$ leaves the corresponding indices of the two currents contracted with each other. For the next gluon, we can no longer assume transversality in those indices. The reduced current resolves this problem. On a color singlet, contracting it with any one soft momentum gives zero even with all remaining indices open.

\begin{theorem}[strong Ward identity]\label{w1-thm-ward}
Let $p=(p_1,\ldots,p_n)$ be a point with nonzero on-shell hard momenta $p_i$, massive or massless. We allow arbitrary linear relations such as $\sum_ip_i=0$ and impose no restriction on the Gram matrix. Let $\ket{\psi}$ be any hard color singlet, $\sum_i\bT_i^a\ket{\psi}=0$. For instance, $\ket{\psi}$ can be the color vector $\ket{\mathcal{M}_n(p)}$ of any spin component of a hard amplitude, including amplitudes with colorless particles. The hard amplitude may be evaluated in four dimensions or in conventional dimensional regularization, at tree level or at any loop order. Then for every soft multiplicity $m$ and every $r=1,\ldots,m$,
\begin{align}\label{eq-strong-ward}
q_{r\mu_r}\,\bJ_\red^{a_1\cdots a_m\,\mu_1\cdots\mu_m}(q_1,\ldots,q_m)\ket{\psi}\,=\,0\,,
\end{align}
with the other $m-1$ Lorentz indices free. The equality holds as a formal tensor identity in the soft variables. Expand the left-hand side in tensor monomials built from the soft momenta, the metric and a basis of a nondegenerate subspace containing the hard momenta. Each coefficient vanishes as a rational function of the scalar products of the soft momenta with one another and with the basis vectors. The identity therefore holds in arbitrary dimension, including four dimensions and $D=4-2\epsilon$.
\end{theorem}

For $p_i\neq0$, no eikonal denominator $p_i\cdot q_B$ vanishes identically as a function of the soft momenta. Only the hard color vector may include loop corrections. The soft current in~\eqref{eq-strong-ward} is the tree-level current in~\eqref{soft-factorization-general}.

The strong identity holds for the full current $\bJ_\red$ acting on a singlet. Individual chain coefficients need not be transverse. For instance, $q_{1\mu_1}\widehat\Gamma_i^{\mu_1\mu_2}(12)=-\tfrac12\mathcal{S}_i^{\mu_2}(q_2)+q_1^{\mu_2}/(2\,q_1\cdot q_2)\neq0$, with $\widehat\Gamma_i^{\mu_1\mu_2}(12)$ the square bracket in the first line of \eqref{K2}. The proof, in appendix~\ref{app-ward}, uses exactly the following inputs.
\begin{itemize}[leftmargin=2.4em, itemsep=0.1em, topsep=0.2em]
\item[(a)] The weak Ward identity \eqref{full-ward} for the current on $\ket{\psi}$ with the other legs transverse. In \S\,\ref{sec-full-properties} we derive this identity from the on-shell Ward identity for the $(n+m)$-parton tree amplitude with transverse spectators and the factorization \eqref{soft-factorization-general}. To extend the weak identity to every singlet, we apply the same argument in an auxiliary gauge theory. There the hard partons are scalar fields in the prescribed color representations and a gauge-invariant local source has tree-level color tensor $\ket{\psi}$. The resulting identity holds at complex hard and soft momenta in a dimension high enough for (d) below (lemma~\ref{w1-thm-ward-app}).
\item[(b)] The conservation of the Berends--Giele current,~(2.26) in~\cite{Berends:1987me}, at internal vertices, which holds also when one of the on-shell legs carries its own momentum as its polarization vector (lemma~\ref{w1-lem-transverse}).
\item[(c)] The absence of terms in which a soft momentum carries its own Lorentz index when the reduced vertex is used (lemma~\ref{w1-lem-monomials}).
\item[(d)] The linear independence of tensor monomials in sufficiently high dimension (lemmas~\ref{w1-lem-independence} and \ref{w1-lem-vanishing}).
\end{itemize}
The proof works at arbitrary multiplicity for a fixed hard color singlet at the chosen kinematic point. The Feynman-gauge current $\bJ_{\rm F}$ violates condition (c). Contracting with $q_r$ can leave terms proportional to $q_s^{\mu_s}$ for $s\ne r$, invisible to the weak Ward identity but incompatible in general with \eqref{eq-strong-ward}. Equations~\eqref{double-ward-open}, \eqref{w1-feynman} and \eqref{w1-feynman-m2} exhibit these terms.

\begin{corollary}[polarization sums]\label{w1-cor-polsum}
Let $p$ be a real hard point and take real soft momenta away from all poles. Let $\ket{\mathcal{M}_n(p)}$ be the color vector of the hard amplitude at $p$ or any other color singlet. Consider tensors of the form $d_r^{\mu\nu}=-g^{\mu\nu}+q_r^\mu y_r^\nu+z_r^\mu q_r^\nu$, $r=1,\ldots,m$, with arbitrary vectors $y_r$ and $z_r$. One example is the sum over physical polarizations of gluon $r$ in an axial gauge with reference vector $n_r$, given by $d^{\mu\nu}(q_r,n_r)=-g^{\mu\nu}+(q_r^\mu n_r^\nu+n_r^\mu q_r^\nu)/(q_r\cdot n_r)-n_r^2\,q_r^\mu q_r^\nu/(q_r\cdot n_r)^2$. In this case $y_r=n_r/(q_r\cdot n_r)-n_r^2q_r/(q_r\cdot n_r)^2$ and $z_r=n_r/(q_r\cdot n_r)$. The reference vectors $n_r$ must have nonzero scalar products with their respective gluon momenta but need not be light-like and may differ from gluon to gluon. Then, with the soft colors summed,
\begin{align}
&\bigl\langle \mathcal{M}_n(p)\big|\,\big[\bJ_{\red\,\mu_1\cdots\mu_m}\big]^\dagger d_1^{\mu_1\nu_1}\cdots d_m^{\mu_m\nu_m}\bJ_{\red\,\nu_1\cdots\nu_m}\,\big|\mathcal{M}_n(p)\bigr\rangle 
\nonumber\\*
&\qquad=\,(-1)^m\bigl\langle \mathcal{M}_n(p)\big|\,\big[\bJ_{\red\,\mu_1\cdots\mu_m}\big]^\dagger g^{\mu_1\nu_1}\cdots g^{\mu_m\nu_m}\bJ_{\red\,\nu_1\cdots\nu_m}\,\big|\mathcal{M}_n(p)\bigr\rangle \,.
\label{w1-polsum}
\end{align}
\end{corollary}

{\it Proof.} Expand the product of the $d_r$. Any term containing a gauge piece for leg $r$ contracts $q_{r\nu_r}$ into $\bJ_\red\ket{\mathcal{M}_n}$ or $q_{r\mu_r}$ into $\bra{\mathcal{M}_n}\bJ_\red^\dagger$, with all other indices contracted with arbitrary tensors. The term vanishes by \eqref{eq-strong-ward} or its Hermitian conjugate because $q_r$ is real. \hfill$\square$

Equation~(\paperref{eq-Jsq-g}{2.14}) in~\cite{SoftGluons:III} uses the reduced current and $-g^{\mu\nu}$ to define the squared current on the full hard color space. By corollary~\ref{w1-cor-polsum} this prescription reproduces the physical square on every color singlet at real, nonsingular kinematics. For $\mathbf{J}_{\rm F}$ the gauge terms need not cancel, even on a singlet. For two gluons, equation~\eqref{w1-feynman-m2} shows the obstruction at amplitude level and equation~(\paperref{C2-feynman-square}{2.13}) in Paper~III gives the difference in the square.

Theorem~\ref{w1-thm-ward} extends the conservation law for two and three soft gluons (equations~(104)--(106) in~\cite{Catani:1999ss} and~(2.8) in~\cite{Catani:2019nqv}) to arbitrary multiplicity on singlets. The reduced tree-level current permits the metric replacement in equation~(4.6) of the latter work without auxiliary vectors. Projecting each index with a physical polarization tensor, as in equation~(A.1) there, yields a current transverse on arbitrary hard states but dependent on auxiliary vectors (appendix~\ref{app-ward}).

\subsection{Collinear limits}\label{sec-A6-collinear}

When $b$ soft gluons become collinear, their pairwise invariants scale as $\delta^2$ in \eqref{collinear-kinematics}. A tree with open Lorentz indices can then develop a pole of order $\delta^{-2(b-1)}$. To obtain its coefficient, we replace the cluster for each ordering by a single gluon carrying a merging vector and the ordered product of charges, then sum over the orderings. This replacement holds for the blocks, kernels and currents.

The distinction between an open tensor and a physical amplitude is crucial. For transverse daughter polarizations, the merging vector is longitudinal for $b=2$ and vanishes for $b\ge3$. The physical splitting amplitude enters at a different order in $\delta$ and is outside the scope of the merging theorem.

{\bf The collinear limit.} Let a subset $B$ of the soft gluons, $|B|=b\ge2$, become mutually
collinear while the others are held fixed. With $P$ a light-like direction, $n$ an auxiliary
light-like vector with $P\cdot n\ne0$, and nonzero fractions $z_r$, take $\delta\to0$ with
\begin{align}\label{collinear-kinematics}
q_r \,=\, z_r\,P \,+\, \delta\,k_{\perp r} \,-\, \frac{\delta^2\,k_{\perp r}^2}{2z_r\,(P\newcdot n)}\;n\,,
\qquad r\in B\,,
\qquad \sum_{r\in B}z_r=1\,,\qquad \sum_{r\in B}k_{\perp r}=0\,,
\end{align}
with the transverse vectors $k_{\perp r}$ in the space-like subspace orthogonal to $P$ and to $n$, so that
$k_{\perp r}^2\le0$. Every $q_r$
is then exactly light-like, the cluster momentum is $q_B=P+O(\delta^2)$, and every invariant internal to
the cluster is $O(\delta^2)$. This is the standard multi-collinear parametrization, (18)--(21) in~\cite{Catani:1999ss}. In the merged label set $\check X=(X\setminus B)\cup\{\check r\}$, a single gluon $\check r$ of momentum $P$ replaces the cluster. We denote the objects of \S\,\ref{sec-sev} on $\check X$ by $\check{\mathbf{H}}_i$, $\check{\mathbf{J}}_i$, $\check{\mathbf{K}}_i$ and $\check{\mathbf{J}}$. The same formulas apply with $m$ replaced by
$m-b+1$. We treat the merged gluon like any other gluon and leave the spectator momenta unchanged, so $\check x_{\check S}=p_i\cdot\check q_{\check S}$ and
$\check s_{\check S}=\check q_{\check S}^{\,2}$ for $\check S\subseteq\check X$. For a word $w$ on a nonempty subset of the letters of $B$, with color-ordered
off-shell current $u^{\alpha}_w(e)$ defined in \eqref{u-word}--\eqref{u-recursion}, define the {\it merging vector}
\begin{align}\label{collinear-merge}
M^{\alpha}_B(w) \,\equiv\, \lim_{\delta\to0}\ \delta^{2(|w|-1)}\,u^{\alpha}_w(e)\,,
\end{align}
where the normalization gives $M_B(r)=e_r$ for a single letter and a factor $\delta^{2(b-1)}$ for words on all of $B$. Lemma~\ref{lem-blocks-merge} establishes the existence of the limit.

\vskip 5pt
{\it The invariants.} For a fixed cluster $B$, the invariants are rational functions of $\delta$ and fall into three classes. First, for $S\subseteq B$ with $|S|\ge2$, we obtain from
$k_{\perp r}\cdot P=k_{\perp r}\cdot n=0$ and \eqref{collinear-kinematics}
\begin{align}\label{collinear-sigma}
s_S \,=\, \delta^{2}\,\sigma_S\,,
\qquad
\sigma_S \,=\, k_{\perp S}^2 \,-\, z_S\sum_{r\in S}\frac{k_{\perp r}^2}{z_r}
\,=\, -\sum_{r<s\,\in\,S}\frac{\big(z_s\,k_{\perp r}-z_r\,k_{\perp s}\big)^{2}}{z_r\,z_s}\,,
\end{align}
with $z_S=\sum_{r\in S}z_r$ and $k_{\perp S}=\sum_{r\in S}k_{\perp r}$; the two forms agree on expanding the squares.
$\sigma_S$ is $\delta$-independent, and for $z_r>0$ and space-like
$k_{\perp r}$ the second form gives $\sigma_S\ge0$, with equality exactly when the $k_{\perp r}/z_r$ coincide on $S$,
which (G2) below excludes.
Second, for every other $S$ with $|S|\ge2$, that is, whenever $S$ contains a
spectator, $s_S$ is regular at $\delta=0$, with
\begin{align}\label{collinear-s-limit}
s_S\big|_{\delta=0} \,=\, \big(z_{S\cap B}\,P+q_{S\setminus B}\big)^{2}
\,=\, 2\,z_{S\cap B}\,\big(P\newcdot q_{S\setminus B}\big)+s_{S\setminus B}\,,
\end{align}
which is nonzero by (G3) below. For $S\supseteq B$ this is $\check s_{\check S}$
with $\check S=(S\setminus B)\cup\{\check r\}$, since $z_B=1$.
For $S$ disjoint from $B$ we have $\check S=S$.
If $S$ meets only part of $B$, the fraction $z_{S\cap B}$ must be retained.
Third, every $x_S=p_i\cdot q_S$ is regular at $\delta=0$, with
\begin{align}\label{collinear-x-limit}
x_S\big|_{\delta=0} \,=\, z_{S\cap B}\;(p_i\newcdot P)\;+\;x_{S\setminus B}\,,
\qquad\text{so}\qquad
x_S\big|_{\delta=0} \,=\, \check x_{\check S}
\quad\text{whenever}\quad S\supseteq B\ \text{ or }\ S\cap B=\emptyset\,,
\end{align}
by additivity. Thus among the propagator denominators only
$s_S$ with $S\subseteq B$ and $|S|\ge2$ vanish in the limit under the conditions below.

Throughout, the hard momenta, the spectator momenta and the
external vectors $e_r$ are independent of $\delta$. To isolate the cluster singularity, we impose the following conditions.
\begin{align}\label{collinear-genericity}
&\text{(G1)}\ \ x_{iS}\big|_{\delta=0}\neq0 \quad\text{for every }\emptyset\neq S\subseteq X\ \text{and every hard line } i\,;
\nonumber\\[0.2em]
&\text{(G2)}\ \ \sigma_S\neq0 \quad\text{for every } S\subseteq B,\ |S|\ge2\,;
\nonumber\\[0.2em]
&\text{(G3)}\ \ \big(z_{S\cap B}\,P+q_{S\setminus B}\big)^{2}\neq0
\quad\text{for every } S\subseteq X,\ |S|\ge2,\ S\not\subseteq B\,,
\end{align}
with $\sigma_S$ defined in \eqref{collinear-sigma}. For positive energy fractions and future-directed $P$ and spectator momenta, (G1) holds automatically on a massive line,
since all contributions to $x_{iS}$ have the same strict sign. On a massless line it excludes additional hard-collinear singularities, as in \eqref{soft-factorization-general}.
By (G2) all internal $s_S$ vanish at exactly the same rate, $\delta^2$.
Condition (G3) keeps every other soft propagator regular, including those in
the merged kinematics and those built from spectators alone.
For mixed subsets, (G3) also tests the propagators in \eqref{u-recursion} whose leaf sets contain only part of $B$ and one or more spectators, as counted in \eqref{collinear-tree-count}. With one spectator and $z_{S\cap B}\ne0$, the condition follows from the case $z_{S\cap B}=1$. With two or more spectators, a possibility that first arises at $m=4$, the merged invariants alone need not suffice. For $z_r>0$ and future-directed, pairwise noncollinear $P$ and spectator momenta, all invariants in (G3) are strictly positive.

Linearity in each $e_r$ extends the leading coefficient to smooth polarizations $e_r(\delta)=e^{(0)}_r+O(\delta)$, including physical ones, by evaluating it at $e^{(0)}_r$.

\begin{theorem}[collinear merging]\label{thm-collinear}
Under \textup{(G1)--(G3)}, the coefficient of $\delta^{-2(b-1)}$ in the
$m$-gluon kernel is obtained from the $(m-b+1)$-gluon kernel by replacing
the cluster with one gluon $\check r$ of momentum $P$. For each ordering $w$
of $B$, this gluon carries the vector $M_B(w)$ and the ordered product of
the charges of $w$,
\begin{align}\label{collinear-factorization}
\lim_{\delta\to0}\ \delta^{2(b-1)}\ \mathbf{K}_i(X) \,=\,
\sum_{w}\ \check{\mathbf{K}}_i\big(\check X\big)
\Big|_{e_{\check r}\to M_B(w),\ \
\mathbf{T}_i^{a_{\check r}}\to\,
\mathbf{T}_i^{a_{w_1}}\!\cdots\mathbf{T}_i^{a_{w_{b}}}}\,,
\end{align}
where the sum runs over the $b!$ words on the letters of $B$. The same result holds with $\mathbf{K}_i$
replaced by the block $\mathbf{H}_i$, by the single-line current $\mathbf{J}_i$, by the full current
$\mathbf{J}(X)$ in \eqref{full-current-master} and by its exponent $\mathbf{K}=\sum_i\mathbf{K}_i$.
\end{theorem}

The substitution in \eqref{collinear-factorization} acts on formal words of charges
before any color identities are imposed. Each term contains the merged letter exactly once,
on one hard line. Thus the identity holds coefficient by coefficient in the word expansions
\eqref{j-word}--\eqref{gamma-word}, for arbitrary external vectors in any dimension
and on the full hard color space. After multiplication by $\delta^{2(b-1)}$ the
remainder is $O(\delta)$ even if the displayed coefficient vanishes, since the cubic
vertices can receive linear corrections from $\delta k_{\perp r}$.

The merging vectors inherit the vanishing shuffle sums of the color-ordered currents $u^{\alpha}_w(e)$, (2.15) in~\cite{Berends:1988zn}, since taking the limit in~\eqref{collinear-merge} preserves linear relations. Thus $\sum_{v''\,\in\,v\,\text{\rm\;shuffle\;}v'}M_B(v'')=0$ for every pair of nonempty words $v,v'$ on complementary subsets of $B$. The shuffle relations express all $b!$ merging vectors in terms of the $(b-1)!$ with a fixed first letter, as in the Kleiss--Kuijf basis~\cite{Kleiss:1988ne}. Equivalently, $\sum_vM_B(v)\,\mathbf{T}_i^{(v)}$, with $\mathbf{T}_i^{(v)}=\mathbf{T}_i^{a_{v_1}}\cdots\mathbf{T}_i^{a_{v_b}}$, is a Lie polynomial. By the rule used for \eqref{K-from-gamma}, it equals $\sum_{w:\,w_1=\min B}M_B(w)\,\mathbf{c}_i(w)=\big(i^{\,b-1}\sum_{w:\,w_1=\min B}\varphi^{c}_w\,M_B(w)\big)\,\mathbf{T}_i^{c}$. At leading power, the cluster therefore enters every object of \S\,\ref{sec-sev} as an ordinary gluon with adjoint index $c$. For each $c$, the vector $i^{\,b-1}\sum_{w:\,w_1=\min B}\varphi^{c}_w\,M_B(w)$ is the same on every hard line and plays the role of a multiparticle polarization (section 4.3.1 in~\cite{Mafra:2015vca}). The relations hold exactly for the coefficient of the open-index pole. For the corresponding shuffle and reflection relations at physical splitting order see (5.47), (5.49) and (6.25) in~\cite{DelDuca:1999ha} and~\cite{Kosower:2002su,Birthwright:2005ak,Duhr:2008wc}. Reflection already holds for the off-shell current, (2.24) in~\cite{Berends:1987me}.

The theorem follows because the blocks merge (lemma~\ref{lem-blocks-merge}), and the attachment
weights tend to their values on the merged blocks, as in \eqref{collinear-weights} below. Using these facts, appendix~\ref{app-collinear}
derives \eqref{collinear-factorization} by power counting for each of these objects. Terms in which the gluons of $B$ are emitted at two or more
eikonal insertions or, in the full current, from two or more hard lines are
suppressed by at least $\delta^2$ relative to the maximal pole.

\begin{lemma}[the blocks merge]\label{lem-blocks-merge}
Let $S\subseteq X$ be nonempty and let $w$ be a word on $S$, with
$c=|S\cap B|$ cluster letters. Then
\begin{itemize}\setlength\itemsep{0.15em}
\item[\textup{(i)}] $\delta^{2(c-1)}u^{\alpha}_w(e)$ is regular at $\delta=0$ when $c\ge1$, and $u^{\alpha}_w(e)$ is
$\delta$-independent when $c=0$;
\item[\textup{(ii)}] for $c\ge1$, the value of $\delta^{2(c-1)}u^{\alpha}_w(e)$ at $\delta=0$ vanishes unless the cluster letters
of $w$ are \emph{consecutive} in $w$, so a word that interleaves a spectator with the cluster is
suppressed by at least one further power of $\delta^{2}$;
\item[\textup{(iii)}] if $c=b$ and the cluster letters are consecutive, $w=w'\,v\,w''$ with $v$ a word
on $B$ and $w',w''$ words on $S\setminus B$, then
\begin{align}\label{collinear-block-merge}
\lim_{\delta\to0}\ \delta^{2(b-1)}\,u^{\alpha}_{w}(e)
\,=\, \check u^{\alpha}_{w'\,\check r\,w''}(e)\Big|_{e_{\check r}=M_B(v)}\,,
\end{align}
the color-ordered current on the merged label set, with the merged gluon carrying the merging vector
\eqref{collinear-merge} in place of an external vector; the same statement holds for
$h_i(w;e)=p_i\cdot u_w(e)$ and hence, word by word, for $\mathbf{H}_i(S)$;
\item[\textup{(iv)}] the merging vector is finite and $\delta$-independent, and is given, without a limit, by
\eqref{collinear-merge-recursion} below; in particular the quartic vertex does not contribute to the leading open-index pole of the cluster block.
\end{itemize}
\end{lemma}

To obtain the merging vector in (iv) without taking a limit, we use the color-ordered off-shell current of the cluster at the maximal pole. In the recursion \eqref{u-recursion}, we freeze the momenta at their collinear values $z_CP$, replace the propagator denominators $s_C$ by the transverse invariants $\sigma_C$ of \eqref{collinear-sigma} and omit the quartic rule. This leaves only {\it cubic} vertices,
\begin{align}\label{collinear-merge-recursion}
\sigma_v\ M^{\alpha}_B(v) \,=\!\! \sum_{v=CD}\!\!
V_3^{\alpha\beta\gamma}\big(z_C P,\,z_D P\big)\ M^{\beta}_B(C)\,M^{\gamma}_B(D)\,,
\qquad M^{\alpha}_B(r)=e^{\alpha}_r\ \ \big(\text{or }g^{\alpha\mu_r}\big)\,,
\end{align}
the sum running over the splittings of $v$ into two consecutive nonempty subwords $C$ and $D$, where, by \eqref{vertex-g3-full},
\begin{align}\label{collinear-merge-vertex}
V_3^{\alpha\beta\gamma}\big(z_C P,z_D P\big) \,=\,
g^{\beta\alpha}\,(2z_C{+}z_D)\,P^{\gamma} - g^{\gamma\alpha}\,(2z_D{+}z_C)\,P^{\beta}
- g^{\beta\gamma}\,(z_C{-}z_D)\,P^{\alpha}\,.
\end{align}
For a word $v$ on all of $B$, a cubic tree over its $b$ letters has $b-1$ internal vertices and $b-1$ propagators, its root
propagator included, so each term in \eqref{collinear-merge-recursion} carries $b-1$ factors
$1/\sigma$ and $b-1$ vertices. The merging vector is therefore homogeneous of
degree $-(b-1)$ in the $\sigma$'s and of degree $-2(b-1)$ in the transverse momenta, and it depends on
the $k_{\perp r}$ only through the $\sigma_C$ of the consecutive subwords $C$ of $v$. For $b=2$ it is a
single cubic vertex over one propagator,
$M^{\alpha}_B(12)=V_3^{\alpha\beta\gamma}(z_1P,z_2P)\,e^{\beta}_1e^{\gamma}_2/\sigma_{12}
=-M^{\alpha}_B(21)$.
Appendix~\ref{app-collinear} proves the lemma by counting the powers of $\delta$ in each tree diagram of $u^{\alpha}_w(e)$.
The power count~\eqref{collinear-tree-bound} removes the quartic vertex with the parent index open and for arbitrary daughter vectors. In the purely cubic recursions (5.40), (5.42)--(5.44) in~\cite{Berends:1987me} and (4.1), (4.8) in~\cite{Kosower:1989xy}, the simplification relies on a choice of transverse polarizations. For recursions at physical splitting order, see (3.1)--(3.3) in~\cite{Catani:2012ri}, (8.3)--(8.4) in~\cite{Duhr:2008wc} and (8.8) in~\cite{Kosower:2002su}.

Equations~\eqref{collinear-merge-recursion}--\eqref{collinear-merge-vertex} use the Feynman-gauge form $\mathbf{J}_{\rm F}$, as in \S\,\ref{sec-sev}. The proof in appendix~\ref{app-collinear} requires only that the cubic vertex be linear in the momenta of its two children. Thus the theorem also holds for $\mathbf{J}_{\rm red}$ if we use the reduced vertex~\eqref{vertex-g3-reduced} throughout, including in the merging recursion~\eqref{collinear-merge-recursion}. The frozen vertex then loses $z_D\,g^{\beta\alpha}P^{\gamma}-z_C\,g^{\gamma\alpha}P^{\beta}$, the frozen form of \eqref{vertex-g3-difference}. In general, the two vertices yield different merging vectors because the omitted terms contribute $z_D\,M^{\alpha}_B(C)\,P\cdot M_B(D)-z_C\,M^{\alpha}_B(D)\,P\cdot M_B(C)$. If every $e_r$ is orthogonal to $P$, all $P\cdot M_B$ vanish and the merging vectors coincide, as shown below for physical polarizations.

\vskip 5pt
{\bf The attachment weights in the collinear limit.} By \eqref{collinear-x-limit}, every
$\mathcal{E}_i(B_1,\ldots,B_k)$ defined in \eqref{def-x-and-E} is regular at $\delta=0$ because its denominators are
the prefix sums $x_{B_1\cup\cdots\cup B_l}$, nonzero there by (G1). So is every
$\omega_k(x_{B_1},\ldots,x_{B_k})$ in \eqref{cut-formula}, a finite
sum of products of such $\mathcal{E}_i$, whose denominators are the consecutive partial sums
$x_{B_a\cup\cdots\cup B_c}$. If every $B_l$ either contains the cluster or is disjoint from
it, every consecutive partial sum contains all of the cluster or none of it, so by
\eqref{collinear-x-limit} each tends to the corresponding merged invariant and
\begin{align}\label{collinear-weights}
\mathcal{E}_i(B_1,\ldots,B_k)\ \longrightarrow\ \mathcal{E}_i(\check B_1,\ldots,\check B_k)\,,
\qquad
\omega_k(x_{B_1},\ldots,x_{B_k})\ \longrightarrow\ \omega_k(\check x_{\check B_1},\ldots,\check x_{\check B_k})\,,
\end{align}
where $\check B_l$ denotes the block obtained by replacing $B$ with $\check r$. Merging leaves the weights unchanged because the cluster enters them only through
$x_B\to p_i\cdot P$. This follows from the additivity of $x_B$, which also gives the eikonal identity \eqref{eikonal-identity-blocks} underlying exponentiation of the ordered sum.

\vskip 5pt
{\bf Several clusters.} The theorem extends to any number of disjoint clusters $B_1,B_2,\ldots\subseteq X$, $b_d=|B_d|\ge2$, each parametrized as in \eqref{collinear-kinematics} with its own direction $P_d$, auxiliary vector $n_d$, fractions $z_r$, transverse vectors $k_{\perp r}$ and parameter $\delta_d$. The merged label set is $\check X=(X\setminus\bigcup_dB_d)\cup\{\check r_1,\check r_2,\ldots\}$, in which $\check r_d$ carries the momentum $P_d$. As before, we impose (G1) for every $x_{iS}$ and (G2) for the subsets of each cluster. Condition (G3) requires a nonzero limit of $s_S$ for every $S$ with $|S|\ge2$ that is not contained in a single cluster. This includes subsets meeting two or more clusters and therefore requires the $P_d$ to be pairwise non-collinear. Then, for $\mathcal{X}$ any of $\mathbf{H}_i$, $\mathbf{J}_i$, $\mathbf{K}_i$, $\mathbf{K}$ and $\mathbf{J}$,
\begin{align}\label{collinear-several}
\Big(\prod_{d}\delta_d^{2(b_d-1)}\Big)\,\mathcal{X}(X) \,=\, \Big(\prod_{d}\mathscr{M}_{B_d}\Big)\,\check{\mathcal{X}}(\check X) \,+\, O\Big(\sum_{d}|\delta_d|\Big)\,,
\end{align}
where $\mathscr{M}_{B_d}$ is the substitution on the right of \eqref{collinear-factorization} for the merged letter $\check r_d$: the sum over the $b_d!$ words $v$ on $B_d$, with $e_{\check r_d}\to M_{B_d}(v)$ and $\mathbf{T}_i^{a_{\check r_d}}\to\mathbf{T}_i^{a_{v_1}}\cdots\mathbf{T}_i^{a_{v_{b_d}}}$. The substitutions act on different letters and commute. The remainder estimate holds as the $\delta_d$ tend independently to zero at arbitrary relative rates.
We apply the proof of appendix~\ref{app-collinear} to each cluster separately. The result does not cover nested clusters or clusters collinear to a hard line.

\vskip 5pt
{\bf The maximal pole is attained.} For every $b\ge2$ and every ordering $v$ of $B$, the open cluster block attains the pole $\delta^{-2(b-1)}$ at generic kinematics. Appendix~\ref{app-collinear} proves that $M_B(v)$ is nonzero on a dense open set satisfying (G2), for both choices of cubic vertex. The color sum, contraction with the merged current or projection on a particular hard state can still cancel this coefficient.

\vskip 5pt
{\bf Open indices and physical polarizations.} The merging vector is the coefficient of $\delta^{-2(b-1)}$ in the color-ordered cluster current with open Lorentz indices. The physical tree-level splitting amplitude scales as $\delta^{-(b-1)}$ for transverse daughters and a physical parent polarization
{((23)--(25) in~\cite{Catani:1999ss}, the discussion below (2.4) in~\cite{Catani:2012ri}, (3.5)--(3.6) in~\cite{Birthwright:2005ak} and (4.19), (5.52) in~\cite{DelDuca:1999ha}, see also~\cite{Catani:2003vu,DelDuca:2019ggv,DelDuca:2020vst}).}
The singular limit of the color-ordered off-shell current gives the physical splitting amplitude in light-cone gauge. This identification fails in Feynman gauge, as equations~(3.3) and (3.7) in~\cite{Kosower:2002su} show.
Suppose every daughter satisfies
$P\cdot e_r=0$, as a physical polarization $e_r=\varepsilon_r^*$ does at order $\delta^{0}$, by
the $\delta^{0}$ coefficient of $q_r\cdot\varepsilon_r^*=0$. Contracted with two such vectors,
\eqref{collinear-merge-vertex} collapses to
$-(M_B(C)\cdot M_B(D))\,(z_C-z_D)\,P^{\alpha}$, so $M_B(v)$ is a multiple
of $P^\alpha$ for $|v|=2$. For a longer word, at least one of $C,D$ has length two or more. By induction, its vector is proportional to $P$ or vanishes, and the other is orthogonal to $P$. Thus the first two terms of \eqref{collinear-merge-vertex} vanish by transversality, and the third vanishes because $M_B(C)\cdot M_B(D)=0$. This gives $M_B(v)=0$ for $|v|\ge3$ with either cubic vertex. For two daughters, $M_B(21)=-M_B(12)$ combines the two orderings in~\eqref{collinear-factorization} into a commutator with one adjoint index. The resulting longitudinal contribution vanishes in the full merged current by~\eqref{full-ward} on a color-singlet hard state with transverse spectators.

With open indices, $M_B(v)$ need not be transverse to the limiting cluster momentum $P$. At $b=2$, contracting
\eqref{collinear-merge-vertex} with $P$ leaves $(z_1-z_2)P^{\beta}P^{\gamma}$, so that $P\cdot M_B(12)=(z_1-z_2)(P\cdot e_1)(P\cdot e_2)/\sigma_{12}$ (twice that for $\mathbf{J}_{\rm red}$). Transversality of the daughter polarizations removes this term. If
$q_r\cdot e_r=0$ for every $r\in B$, then $q_{B\alpha}\mathcal{A}^{a\alpha}(B)=0$ word by word,
by conservation of the Berends--Giele current, (2.26) in~\cite{Berends:1987me}. Multiplying by $\delta^{2(b-1)}$ and taking the limit gives $P\cdot M_B(v)=0$ also for smooth, $\delta$-dependent physical polarizations. For fixed $e_r$ transverse throughout the limit, the coefficients of $1$, $\delta$ and $\delta^2$ in $q_r\cdot e_r=0$ give $P\cdot e_r=k_{\perp r}\cdot e_r=k_{\perp r}^2(n\cdot e_r)=0$ by \eqref{collinear-kinematics}. Thus the possible longitudinal contraction above reflects the use of open indices and persists even when the daughters are on shell.

The power count distinguishes quartic vertices inside the cluster from those involving spectators. Inside the cluster, replacing two cubic vertices by a quartic one removes a propagator and costs a factor of $\delta^2$ by \eqref{collinear-tree-bound} in appendix~\ref{app-collinear}. Thus the quartic vertex drops out of the pole in \eqref{collinear-factorization} by part (iv) of lemma~\ref{lem-blocks-merge}. The merged recursion in \eqref{collinear-block-merge} retains quartic vertices involving spectators. At the physical splitting order $\delta^{-(b-1)}$ the quartic vertex can contribute inside the cluster for $b\ge3$~\cite{Catani:1999ss}, consistent with the effective four-gluon vertex in equation (3.3) in~\cite{Catani:2012ri}. For $b=2,3,4$, we explicitly checked that the cluster current has this weaker singularity with physical daughter and parent polarizations. A derivation for general $b$ would require terms beyond the maximal pole.

For $b=2$, the physical limit involves a lower-point current and the $g\to gg$ splitting amplitudes, (7.25)--(7.35) in~\cite{Berends:1987me}. With transverse daughters the vector given by (6.11)--(6.13) in~\cite{Mangano:1990by} omits a term proportional to $P_\mu$. For double-soft emission, (5.6)--(5.7) in~\cite{Magnea:2025zut} give the physical splitting limit. At three gluons, (6.13)--(6.14) there show that iterated limits need not commute for mixed helicities.

\vskip 5pt

\subsection{Energy hierarchies}\label{sec-A6-hierarchy}

The simultaneous soft current also describes emissions separated by large energy ratios. To allow for comparable energies within a group, partition $X$ into ordered
groups $G_1,\ldots,G_N$ and let
\begin{align}\label{hierarchy-scaling}
q_s \,=\, \tau^{\alpha_t}\,\widehat q_s \quad\text{for } s\in G_t\,,
\qquad 0<\alpha_1<\alpha_2<\cdots<\alpha_N\,,
\qquad \tau\to0\,,
\end{align}
with scaling powers $\alpha_t$. The groups are thus strongly ordered, $G_1\gg G_2\gg\cdots\gg G_N$, while no
hierarchy is imposed inside a group. For transverse gluons and generic directions, the current on a color-singlet hard state then
factorizes into the ordered product of the currents of the groups,
\begin{align}\label{hierarchy-factorization}
\mathbf{J}(X) \,\longrightarrow\,
\mathbf{J}\big(G_N;\mathsf{E}_N\big)\ \cdots\ \mathbf{J}\big(G_2;\mathsf{E}_2\big)\,\mathbf{J}\big(G_1;\mathsf{E}_1\big)\,,
\end{align}
with the softest group on the left. Gluons in the harder groups emit the softer gluons through their adjoint charges. We define the factors $\mathbf{J}(G_t;\mathsf{E}_t)$ in \eqref{J-group} below.

\vskip 3pt
{\bf Emitters.} The construction of \S\,\ref{sec-sev-structure} does not require the
line carrying the eikonal insertions to be a {\it hard} line. Equation~\eqref{eikonal-vertex} requires only
a momentum and a color charge, and \eqref{def-x-and-E}--\eqref{sev-master} then follow unchanged. We
therefore speak of an {\it emitter} $\iota$, a line of fixed momentum $P_{\iota}$ carrying a charge
$\mathbf{T}_{\iota}$, with eikonal invariants $x_{\iota B}=P_{\iota}\cdot q_B$, ordered attachment weights $\mathcal{E}_{\iota}$ built from them and blocks $\mathbf{H}_{\iota}(B)=\mathbf{T}_{\iota}^{a}\,P_{\iota\alpha}\mathcal{A}^{a\alpha}(B)$, and write
\begin{align}\label{J-emitters}
\mathbf{J}(X;\mathsf{E}) \,=\!\!\!\sum_{X=\bigsqcup_{\iota\in\mathsf{E}}X_{\iota}}\ \prod_{\iota\in\mathsf{E}}
\bigg[\!\!\!\sum_{(B_1,\ldots,B_k)\in\operatorname{OP}(X_{\iota})}\!\!\!\mathcal{E}_{\iota}(B_1,\ldots,B_k)\,
\mathbf{H}_{\iota}(B_1)\cdots\mathbf{H}_{\iota}(B_k)\bigg]
\end{align}
for the current emitting the soft set $X$ from the emitter set $\mathsf{E}$. An emitter with $X_\iota=\emptyset$ contributes the identity. With
$\mathsf{E}$ the $n$ hard partons, \eqref{J-emitters} is \eqref{full-current-assign} with
\eqref{sev-master}, the current $\mathbf{J}(X)$ itself. With $\mathsf{E}$ enlarged by
on-shell soft gluons $s$, each of momentum $q_s$ and with an adjoint charge $\mathbf{T}_{(s)}$ acting on its
color index $a_s$, it gives the factors in \eqref{hierarchy-factorization}:
\begin{align}\label{J-group}
\mathbf{J}\big(G_t\,;\,\mathsf{E}_t\big)\,,
\qquad
{\mathsf{E}_t \,=\, \{1,\ldots,n\}_{\mathrm{hard}}\ \sqcup\ G_1\sqcup\cdots\sqcup G_{t-1}}\,.
\end{align}
Thus $\mathsf{E}_1$ is the set of hard partons. Hard and soft labels refer to distinct emitters even when their numerical values coincide. For $t>1$, $\mathbf{J}(G_t;\mathsf{E}_t)$ includes radiation from every harder group.
Charges of different emitters commute, so the product in \eqref{J-emitters} and each
factor in \eqref{hierarchy-factorization} are unambiguous. The factors themselves do not commute and must appear in the order shown.

\begin{theorem}[hierarchy factorization]\label{thm-hierarchy}
Scale the soft momenta as in \eqref{hierarchy-scaling}, holding the $\widehat q_s$, the hard momenta and the external vectors $e_s$ fixed. Let $\Sigma(X)=\sum_t\alpha_t\,|G_t|$ and, for $N\ge2$, $\Delta=\min_t(\alpha_{t+1}-\alpha_t)$. For $N=1$, \eqref{hier-theorem} holds without the error term. Assume that
\begin{itemize}\setlength\itemsep{0.15em}
\item[\textup{(H1)}] every soft gluon is transverse, $e_s\cdot q_s=0$, as for physical polarizations $e_s=\varepsilon_s^*$;
\item[\textup{(H2)}] the hard state is a color singlet, $\sum_i\mathbf{T}_i^{a}\ket{\mathcal{M}_n}=0$, which is color conservation \eqref{color-conservation};
\item[\textup{(H3)}] the fixed vectors $\widehat q_s$ and $p_i$ are generic in the following sense. For every nonempty set $S$ of soft gluons, the sum of $p_i\cdot\widehat q_s$ over the gluons $s$ with the smallest scaling power in $S$ is nonzero for every hard momentum $p_i$. The same sum with $\widehat q_{s'}$ in place of $p_i$ must be nonzero for every soft gluon $s'\notin S$. For $|S|\ge2$, we also require that the sum of $\widehat q_s\cdot\widehat q_{s'}$ over the pairs $s\neq s'$ in $S$ with the smallest combined scaling power be nonzero.
\end{itemize}
Then
\begin{align}\label{hier-theorem}
\mathbf{J}(X)\ket{\mathcal{M}_n} \,=\, \Big[\mathbf{J}(G_N;\mathsf{E}_N)\,\mathbf{J}(G_{N-1};\mathsf{E}_{N-1})\cdots\mathbf{J}(G_1;\mathsf{E}_1)
\,+\, O(\tau^{-\Sigma(X)+\Delta})\Big]\ket{\mathcal{M}_n}\,,
\end{align}
where the error term is absolute, not relative. The product is exactly $\tau^{-\Sigma(X)}$
times a $\tau$-independent operator, so the relative correction is $O(\tau^{\Delta})$ whenever that
operator does not annihilate $\ket{\mathcal{M}_n}$. The
softest group acts from the left, and in each factor $\mathbf{J}(G_t;\mathsf{E}_t)$, defined in \eqref{J-group}, the gluons of $G_t$
are emitted from the hard partons and from every gluon of every harder group.
\end{theorem}

In appendix~\ref{app-hierarchy}, we expand the ordered representation \eqref{sev-master}--\eqref{full-current-assign} first for $\alpha_t=t$ and then for general gaps. Condition (H3) ensures that the leading term of every denominator survives, including those for emission from a harder soft gluon. It fails only on a proper algebraic subset, which includes pairwise collinear directions. As in \S\,\ref{sec-soft-current}, the hard amplitude is away from additional soft and collinear singularities. The Ward identity \eqref{full-ward} cancels longitudinal contributions under (H1) and (H2). A non-transverse $e_s$ can leave an extra term at leading power. Under (H1), the two forms of the current coincide by lemma~\ref{w1-lem-transverse} in appendix~\ref{app-ward}, so the theorem applies to both $\mathbf{J}_{\rm F}$ and $\mathbf{J}_{\rm red}$.

The bound $O(\tau^{-\Sigma(X)})$ holds even if the leading operator annihilates the hard state. The leading term was nonzero in every case tested. The error estimate applies to the leading-power current at fixed generic directions. It need not be uniform near a zero of a coefficient in (H3), and matching to the full amplitude introduces a separate error.

{\it Energy orderings.} For $N=1$ the product reduces to the simultaneous soft current. For $G_t=\{t\}$ it gives the strongly ordered product of single-gluon currents, with each gluon emitted from the hard partons and all harder soft gluons.
The latter limit recovers the product used in amplitude-level evolution, (2) and (8) in~\cite{AngelesMartinez:2016iow} (with physical polarizations in (6)--(7) there) and (2.6) in~\cite{Pathak:2021wdr}. At fixed color ordering it gives the nesting (4.14) in~\cite{Berends:1988zn} (see also~\cite{Kosower:2003bh}).
For three gluons the product is given by (4.5)--(4.6) in~\cite{Magnea:2024jqg}. Under (H1)--(H3), theorem~\ref{thm-hierarchy} proves the tree-level ansatz (4.7) there and covers the partially ordered groups discussed after it and after (6.73)--(6.74) in~\cite{Agarwal:2021ais}.
The $\mathrm{Fub}(m)$ ordered set partitions of $X$ give all patterns with $1\le N\le m$ ($47\,293$ at $m=7$, table~\ref{tab-size}). Up to relabeling, only the ordered group sizes matter. This leaves $2^{m-1}$ shapes, of which $2^{m-1}-1$ have $N\ge2$ ($31$ at $m=6$, $63$ at $m=7$).

On each hard line the leading orderings place softer blocks to the left,
where the hardest gluon in a block sets its scale. Any ordering that violates
this condition is suppressed by at least a factor of $\tau^\Delta$
(\eqref{hier-lemmaB} in appendix~\ref{app-hierarchy}).
The operator order in \eqref{hierarchy-factorization} also reflects the color spaces
on which the currents act. Each factor creates the gluon color indices on which
the adjoint charges in later emissions act. Omitting these emissions from the
harder gluons generally removes a leading contribution.

Only the cancellation of longitudinal terms from radiation off harder soft gluons requires the hard state to be a singlet (\eqref{hier-ward-step} in appendix~\ref{app-hierarchy}). The contribution in which the softer groups are emitted solely from hard lines factorizes on the full color space. For emission from harder soft gluons, the longitudinal terms multiply Ward contractions of the harder current and can survive at order $\tau^{-\Sigma(X)}$ on a non-singlet. At $m=2$, with $G_1=\{1\}$ and $G_2=\{2\}$, the deviation is proportional to the total color charge,
\begin{align}\label{hierarchy-m2-deviation}
\mathbf{J}(12) - \mathbf{J}\big(G_2;\mathsf{E}_2\big)\,\mathbf{J}\big(G_1;\mathsf{E}_1\big)
\;\longrightarrow\;
-\,i\,\frac{e_1\newcdot e_2}{s_{12}}\;f^{a_1a_2b}\sum_i\mathbf{T}_i^{b}\,,
\end{align}
which comes from the $g^{\mu_1\mu_2}$ term of (101) in~\cite{Catani:1999ss}. It drops out of the strongly ordered formula (107) there on a singlet. Appendix~\ref{app-hierarchy} derives \eqref{hierarchy-m2-deviation} from
\eqref{sev-master} and \eqref{BG-recursion}, phase included.

The proof applies to the assembled current. In a strict hierarchy, \eqref{omega-strong-ordering} shows that the attachment weights retain their leading scaling even for several insertions. Thus irreducible kernels can still contribute at leading power. This differs from collinear merging in \eqref{collinear-factorization}, where separating a cluster across several insertions costs powers of the collinear parameter.

A single-line current need not factorize by itself. In the purely eikonal sector, retaining only singleton blocks on both sides, the three-gluon result reads $\mathbf{J}_i(123)\to\big(\mathbf{H}_i(3)/x_3\big)\,\mathbf{J}_i(12)$ when gluon~3 is the softest. This follows from \eqref{def-x-and-E} with the softest block first. Beyond this sector, the softest gluon can be emitted from a harder one, producing additional poles $1/(q_r\cdot q_3)$. Line by
line, this leaves longitudinal terms proportional to $q_s\cdot\mathbf{J}_i(\bar S)$ for a gluon $s$ in the harder groups $\bar S=G_1\cup\cdots\cup G_{N-1}$, as in \eqref{hier-single-line} in appendix~\ref{app-hierarchy}. These terms need not vanish on a single line, as \eqref{single-soft-ward} already shows. The sum over lines and assignments combines them into the Ward contraction \eqref{full-ward}.

\vskip 5pt

\section{Conclusions}\label{sec-conclusions}

\subsection{Results and scope}

We have constructed the tree-level current for any number of gluons at leading power in the simultaneous soft limit, with arbitrary relative energies. The logarithm of the ordered sum on each hard line is linear in its color charge, as shown in~\eqref{K-is-linear}. Charges on different lines commute, so their contributions to the exponent add. The construction applies to massive and massless hard partons in arbitrary representations and requires no dimension-specific Gram identities.

Soft subtrees describe the interactions among emitted gluons. A single weight $\omega_k$ accounts for the eikonal propagators in any ordering of $k$ attachments, regardless of subtree size. We have determined the denominators, residues, limiting behavior and Newton polytopes of these weights. The operator recursion avoids enumerating all ordered words (\S\,\ref{sec-cost}). For four to seven gluons we give explicit kernels with open Lorentz indices. At the points tested, two implementations agree on every coefficient, and the currents reproduce the soft limits of eight- to eleven-gluon tree amplitudes (\S\,\ref{sec-validation}).

The half-ladder basis is minimal in the free Lie algebra. For $\mathfrak{su}(N_c)$ with $N_c\ge3$, the color chains remain independent through seven soft gluons. At $m=8$ this independence holds for $N_c\ge4$ but fails for $N_c=3$ (appendix~\ref{app-chains}). The chain coefficients $\gamma_i(w;e)$ exhibit all $m^2$ poles allowed by~\eqref{pole-count} through $m=6$. At higher multiplicities, numerator cancellations could remove some poles. Exact factorization shows that the numerator of $\omega_k$ is irreducible over the rationals for $3\le k\le8$ (table~\ref{tab-kernel-arith}). The Newton polytope alone does not settle irreducibility for general $k$.

On color-singlet hard states, the strong Ward identity for the reduced current allows each polarization sum to be replaced by $-g^{\mu\nu}$. For transverse gluons in groups widely separated in energy, the current on such a state factorizes into an ordered product of group currents at leading order in the energy ratios, subject to the nondegeneracy conditions of theorem~\ref{thm-hierarchy}. Each harder gluon then acts as a source of softer radiation. The theorem gives an absolute error bound even when the leading product annihilates the hard state. In all hierarchies tested the leading term was nonzero.

The collinear limit distinguishes the current with open indices from a physical amplitude. For a cluster of $b$ gluons satisfying the hypotheses of theorem~\ref{thm-collinear}, the coefficient of the maximal pole of the $m$-gluon exponent is fixed by the $(m-b+1)$-gluon exponent with the cluster replaced by its parent, as in~\eqref{collinear-factorization}. The weights reduce to those of the merged blocks, as in~\eqref{collinear-weights}. The result extends to disjoint clusters. Nested clusters and clusters collinear to a hard line require separate analyses.

For physical daughter polarizations the merging vector is longitudinal for $b=2$ and vanishes for $b\ge3$. The physical splitting amplitude is less singular than the open cluster current by $b-1$ powers of the collinear parameter. We verified this scaling for $b=2,3,4$ with physical daughter and parent polarizations. A general derivation within this construction requires subleading terms. For unrestricted external vectors, it remains to determine when the leading pole survives color contraction or projection onto a hard state.

\subsection{Applications and extensions}\label{sec-outlook}

Interference between hard lines in the squared current produces multi-parton color correlations. The squared $m$-gluon current first enters at N$^{m}$LO. For two massless hard partons, the triple-real contribution to the N$^3$LO zero-jettiness soft function involves three gluons or a gluon and a quark--antiquark pair~\cite{Baranowski:2024vxg,Baranowski:2024ysi}. The corresponding squared currents enter the five-parton antenna functions in~\cite{Chen:2025kez}. Four real soft gluons first contribute at N$^4$LO, as discussed in section 4 in~\cite{Chen:2024hvp}.

In sections~\paperref{sec-C3}{3} and~\paperref{sec-W4-results}{4} in~\cite{SoftGluons:III}, we use the color identities in~\cite{SoftGluons:II} to express the three- and four-gluon squares in terms of connected correlations. At higher multiplicities the recursion in \S\,\ref{sec-cost} gives the current directly in a chosen color space. For five gluons, extracting the connected correlation from the square still requires determining the independent color tensors and their kinematic coefficients (section~\paperref{w4-sec-outlook}{8.3} in~\cite{SoftGluons:III}).

In amplitude-level color evolution~\cite{AngelesMartinez:2016iow,AngelesMartinez:2018cfz,Forshaw:2019ver,Pathak:2021wdr}, equation~\eqref{hierarchy-factorization} identifies the product of currents to subtract for comparable energies within groups and strong ordering between groups. At second order one subtracts iterated single emissions from the double-soft current~\cite{Catani:1999ss}, as in the density-operator evolution in~\cite{Platzer:2022jny}. The factorization into group currents could also help organize strongly ordered counterterms~\cite{Magnea:2024jqg} and extend studies of subleading color in soft-gluon evolution~\cite{Forshaw:2025bmo,Chargeishvili:2026qke}.

Other applications retain the soft-gluon helicities. Examples include celestial operator products constructed from double- and triple-soft currents~\cite{Magnea:2025zut} and the Sugawara stress tensor~\cite{Sugawara:1967rw} built from the double-soft limit of positive-helicity gluons. The latter construction was tested in the triple- and quadruple-soft limits in~\cite{McLoughlin:2016uwa}.

The shuffle relations suggest comparing the ordered insertions with the homotopy-algebraic description of Berends--Giele currents~\cite{Macrelli:2019afx,Lopez-Arcos:2019hvg,Bonezzi:2023xhn}. One could also compare the half-ladder weights with the quasi-shuffle construction of color--kinematics numerators in heavy-mass effective theory~\cite{Brandhuber:2021bsf,Brandhuber:2022enp} and the color-ordered projection on one line with soft factors obtained by scaffolding scalar amplitudes~\cite{Arkani-Hamed:2024fyd}.

The weights $\omega_k$ also apply to subtrees containing soft quark--antiquark pairs, provided each subtree attaches to the hard line through a single gluon. The eikonal invariants remain additive and each subtree couples to one color charge. With the fermion order and signs fixed, only the color and kinematic factors internal to each subtree need a separate calculation. For a gluon and a pair, the second line of equation~(3.4) in~\cite{DelDuca:2022noh} involves $\omega_2$ for the blocks $\{3\}$ and $\{12\}$. For two pairs of distinct flavors, labeled $12$ and $34$, flavor conservation keeps each pair in one block. The two pairs may attach together or separately, giving
\begin{align}\label{two-block-K}
\mathbf{K}_i(1234) \,=\, \omega_1\big(x_{1234}\big)\,\mathbf{H}_i(1234)
\,+\, \omega_2\big(x_{12},x_{34}\big)\,\big[\mathbf{H}_i(12),\mathbf{H}_i(34)\big]\,{.}
\end{align}
The second term uses the weight in~\eqref{K2-pattern}. Inserting the kernel into~\eqref{full-current-master} gives
\begin{align}\label{two-pair-block-kernel}
\mathbf{J}(1234) \,=\, \tfrac12\big\{\mathbf{J}(12),\mathbf{J}(34)\big\} \,+\, \sum_i\mathbf{K}_i(1234)\,,
\end{align}
where $\mathbf{J}(12)=\sum_i\omega_1(x_{i,12})\,\mathbf{H}_i(12)$ is the one-pair current given by equation~(2.14) in~\cite{Zhu:2020ftr} and equations~(14)--(15) in~\cite{Catani:2021kcy}. The anticommutator includes emissions from different hard lines as well as the symmetrized product on a single line.

Both the two-pair current in equations~(3.6)--(3.10) in~\cite{Chen:2024hvp} and the light-cone gauge result in equations~(2.9)--(2.14) in~\cite{Cieri:2026sbo} have this form. Equation~(3.7) in~\cite{Chen:2024hvp} gives the commutator coefficient $\tfrac12\mathcal{S}_i^\mu(q_{1234})\big(\mathcal{S}_i^\nu(q_{12})-\mathcal{S}_i^\nu(q_{34})\big)=\omega_2(x_{12},x_{34})\,p_i^\mu p_i^\nu$ by~\eqref{kernels-12}. Diagrams in which one gluon produces all four fermions give the first term in~\eqref{two-block-K}. The two calculations agree on the symmetrized product and the tripole terms. The decomposition does not resolve the numerical discrepancy reported in~\cite{Cieri:2026sbo} for the dipole terms in the square on color singlets.

For massless hard partons, our result supplies the tree-level input to the one-loop pole formula for any number of soft gluons (equation~(20) in~\cite{Catani:2021kcy}). The finite part is known for one gluon~\cite{Bern:1998sc,Bern:1999ry,Catani:2000pi}, two gluons~\cite{Zhu:2020ftr,Czakon:2022dwk} and a quark--antiquark pair~\cite{Zhu:2020ftr,Catani:2021kcy,Czakon:2022dwk}. Even a single soft gluon correlates two hard lines at one loop~\cite{Catani:2000pi}. A loop-level exponent must therefore include correlations between lines. How these relate to the connected color factors of virtual webs (theorem~2.1 in~\cite{Gardi:2013ita}) remains to be established.

\phantomsection
\section*{Data availability}
\addcontentsline{toc}{section}{Data availability}
For up to seven soft gluons, we provide machine-readable expressions for the chain and ordered-word coefficients in both the Feynman-gauge and reduced forms. These coefficients, the kernel basis and the attachment weights are available on Zenodo~\cite{SoftGluons:Zenodo}.

\phantomsection
\section*{Acknowledgments}
\addcontentsline{toc}{section}{Acknowledgments}
ZL thanks Xinguang Chen, Vittorio Del Duca, Claude Duhr, Einan Gardi and Rayan Haindl for fruitful collaborations on this topic and is especially grateful to Claude for introducing him to the subject and sharing many ideas. This work was supported in part by the Start-up Research Fund of Southeast University (No.\,RF1028624160). Large language models (primarily \mbox{GPT-5.5} and Kimi~K3) were used under the authors' direction to help formulate Lie algebra identities, develop and check their proofs, write verification code, search the literature, and edit the manuscript. The authors take full responsibility for the results and the final manuscript.

\newpage
\appendix

\section{Proofs for the single-line exponent}\label{app-A-pbw}

\label{app-color-identities}

To exponentiate the single-line current \eqref{sev-master}, we use two properties of ordered attachments. Their eikonal weights obey a shuffle relation (appendix~\ref{app-shuffle}), while the color charges in $\mathbf{H}_i(B_1)\cdots\mathbf{H}_i(B_k)$ admit a Poincar\'e--Birkhoff--Witt (PBW) decomposition (appendix~\ref{app-lie-part}). For a product of several symmetrized groups of charges, as in the color algebra of the squared current, the PBW decomposition becomes the master identity, theorem~\paperref{B3-master-theorem}{3.2} in~\cite{SoftGluons:II}. It reduces to \eqref{pbw} for groups of one charge each.

All charges act on the same hard line. We write $\mathbf{T}^{a}\equiv\mathbf{T}_i^{a}$ and $\mathcal{E}\equiv\mathcal{E}_i$. Braces denote the unnormalized symmetric product defined in \eqref{def-Sym}, brackets with several entries are left-nested, and we follow the color-space conventions in~\cite{Catani:1996jh,Catani:1996vz}. Appendix~\ref{app-lie-part} reviews standard results on free Lie algebras~\cite{Solomon:1968,Reutenauer:1993,Bandiera:2020aqn}.

\subsection{The eikonal shuffle identity}
\label{app-shuffle}

Summing the product of eikonal propagators over all orderings of the insertions along the hard line gives the product for independent emissions. With $x_r = p_i\cdot q_r$ and the ordered attachment weight $\mathcal{E}$ defined in \eqref{def-x-and-E},
\begin{align}\label{shuffle-identity}
\sum_{\sigma\in \mathfrak{S}_k}\;\prod_{j=1}^{k}\frac{1}{x_{\sigma_1}+x_{\sigma_2}+\cdots+x_{\sigma_j}}
\;=\; \prod_{r=1}^{k}\frac{1}{x_r}\,,
\end{align}
or, restoring the Lorentz structure,
\begin{align}\label{shuffle-identity-S}
\sum_{\sigma\in \mathfrak{S}_k}\;\prod_{j=1}^{k}
\mathcal{S}_i^{\mu_{\sigma_j}}\!\big(q_{\sigma_1}+q_{\sigma_2}+\cdots+q_{\sigma_j}\big)
\;=\; \prod_{r=1}^{k}\mathcal{S}_i^{\mu_r}(q_r)\,,
\end{align}
which for $k=2$ is the two-emission identity~\eqref{eikonal-identity-2}. In the abelian limit, this identity reduces the single-line current to a product of eikonal factors. Equation~\eqref{shuffle-identity} follows by iterating the shuffle relation~\eqref{shuffle-general} for $k$ one-letter sequences. The shuffle relation also underlies the third proof of the exponentiation theorem and the linear relations~\eqref{omega-shuffle} among the attachment weights. We prove it by induction on $|u|+|v|$. If one sequence is empty, the only shuffle is the other sequence. Otherwise every shuffle ends with the last block of $u$ or with the last block of $v$, and its last $\mathcal{E}$-factor is $1/(x_u+x_v)$ in either case. By the induction hypothesis the left side is therefore ${(x_u+x_v)^{-1}}\big[\mathcal{E}(u')\mathcal{E}(v)+\mathcal{E}(u)\mathcal{E}(v')\big]$, where $u'$ and $v'$ denote the sequences with their last blocks removed. Since $\mathcal{E}(u')=x_{u}\mathcal{E}(u)$ and $\mathcal{E}(v')=x_{v}\mathcal{E}(v)$, the bracket is $(x_u+x_v)\mathcal{E}(u)\mathcal{E}(v)$. The argument uses only the additivity of $x$ over the entries of a list and therefore also applies to overlapping lists, including those with repeated gluons. In the simplex representation \eqref{simplex}, equation~\eqref{shuffle-identity} states that the $k!$ chambers, one per ordering of the insertions, tile $(0,\infty)^k$ up to boundaries of measure zero.

\vskip 5pt
When imposed on all pairs of words, equation~\eqref{shuffle-general} is the hypothesis of Ree's theorem~\cite{Ree:1958} (condition (iii) of theorem 3.2 in~\cite{Reutenauer:1993}). The theorem states that a series $S=\sum_w c(w)\,w$ in the free algebra on an alphabet, with coefficients in a commutative ring containing the rational numbers and $c(\emptyset)=1$, is group-like --- has a Lie logarithm --- if and only if $c(u)c(v)=\sum_{w\in u\,\text{\rm shuffle}\,v}c(w)$ for {\it all} pairs of words.
The third proof of the exponentiation theorem needs only the disjoint case and stays inside the bookkeeping algebra \eqref{magnus-generating}. Equip that algebra with the coproduct $\Delta A_B=A_B\otimes\mathbf{1}+\mathbf{1}\otimes A_B$ on the block letters, extended multiplicatively, with the $\xi_B$ and the kinematic coefficients as shared scalars. On a word $A_{B_1}\cdots A_{B_k}\,\xi_{B_1\cup\cdots\cup B_k}$ of the ordered sum, $\Delta$ distributes the letters between the two factors in every order-preserving way. Hence $\Delta F_i$ is a sum over pairs $(U,V)$ of disjoint ordered lists of blocks of $\big(\sum_{w\in U\,\text{\rm shuffle}\,V}\mathcal{E}(w)\big)\,A_U\otimes A_V\,\xi_{U\cup V}$, with $A_U$ the product of the block letters of $U$ in their order and $A_B\to\mathbf{H}_i(B)$ substituted at the end. Terms with overlapping lists vanish because the $\xi_r$ square to zero. The shuffle relation turns the coefficient into $\mathcal{E}(U)\mathcal{E}(V)$, so $\Delta F_i=F_i\otimes F_i$: the ordered sum is group-like. Since $F_i\otimes F_i=(F_i\otimes\mathbf{1})(\mathbf{1}\otimes F_i)$ with commuting factors whose logarithms add, $\log F_i$ is primitive, $\Delta\log F_i=\log F_i\otimes\mathbf{1}+\mathbf{1}\otimes\log F_i$ (the equivalence of conditions (i) and (ii) of theorem 3.2 in~\cite{Reutenauer:1993}). Primitive elements are Lie polynomials by Friedrichs' criterion~\cite{Friedrichs:1953}, the companion of Ree's theorem (theorem 1.4(iii) and section 1.6.5 in~\cite{Reutenauer:1993} for polynomials, condition (iii) of theorem 3.1 there for series).

\vskip 5pt
The scalar identity~\eqref{shuffle-identity} is the eikonal identity~\cite{Gatheral:1983cz,Frenkel:1984pz}. Equations~(2.6) and (2.15) in~\cite{Laenen:2010uz} give the versions for single letters and ordered groups, respectively. For the shuffle of one letter with two others, see (2.11) in~\cite{Lam:1996uy}. Here the letters can be entire soft subtrees because $x$ is additive. In a commutative Rota--Baxter algebra, (27)--(28) in~\cite{Ebrahimi-Fard:2007xna} give the Bohnenblust--Spitzer identity. At weight zero it reduces to~\eqref{shuffle-identity}, including coincident arguments. The scalar proof in lemma 6.1 there uses the same tiling by $k!$ simplices. For the underlying combinatorial lemma, see theorem 2.2 in~\cite{Spitzer:1956} and for polarization see~\cite{RotaSmith:1972}.

\vskip 5pt
For color-ordered soft factors the letters are single gluons. A run of adjacent letters contributes a current, (4.2) and (4.4) in~\cite{Berends:1988zn}. Multiplicativity then uses the vanishing shuffle sums of these currents, (2.15)--(2.16) and (B.9) there and (2.5) in~\cite{Mafra:2015vca}. This gives the color-ordered form of $\Delta F_i=F_i\otimes F_i$ for one or two hard legs, (B.4)--(B.5) and (4.8) in~\cite{Berends:1988zn}. Its abelian limit recovers~\eqref{shuffle-general} for single-gluon letters. Summing all orderings gives (4.9) there, with the two-gluon case (3.12) also given by (3.18) in~\cite{Currie:2013dwa}. For photons the spinor form is (3.13) in~\cite{Badger:2008rn}.

\subsection{Decomposition of a product of color charges}
\label{app-lie-part}

By~\eqref{color-chain-collapse}, nested commutators of charges on one hard line reduce to a single charge, whereas ordinary products do not. The PBW identity \eqref{pbw} separates the two, writing an ordered product of $k$ charges as a sum of symmetrized products of Lie polynomials, one factor per block of a set partition. For two charges it gives the decomposition~\eqref{color-charge-decomp-2} used for double emission. Three charges already require a choice of Lie basis,
\begin{align}\label{color-decomp-3}
\mathbf{T}^{a_1}\mathbf{T}^{a_2}\mathbf{T}^{a_3}
\,=\;&
\frac{1}{6}\,\big\{\mathbf{T}^{a_1},\mathbf{T}^{a_2},\mathbf{T}^{a_3}\big\}
\,+\, \frac{1}{4}\sum_{(rs|t)}\big\{[\mathbf{T}^{a_r},\mathbf{T}^{a_s}],\,\mathbf{T}^{a_t}\big\}
\nonumber\\*[0.3em]
&+\, \frac{1}{3}\,\big[[\mathbf{T}^{a_1},\mathbf{T}^{a_2}],\mathbf{T}^{a_3}\big]
\,-\, \frac{1}{6}\,\big[[\mathbf{T}^{a_1},\mathbf{T}^{a_3}],\mathbf{T}^{a_2}\big]\,,
\end{align}
where $(rs|t)$ runs over the three splittings $(12|3)$, $(13|2)$, $(23|1)$. The last line is the Lie part of the word $\mathbf{T}^{a_1}\mathbf{T}^{a_2}\mathbf{T}^{a_3}$; by \eqref{color-chain-collapse} it equals $\big({-}\tfrac13 \varphi^{d}_{a_1a_2a_3} + \tfrac16 \varphi^{d}_{a_1a_3a_2}\big)\mathbf{T}^{d}$.

\vskip 5pt
The first Eulerian idempotent $E$ in~\eqref{eulerian-idempotent} projects onto the free Lie algebra along symmetrized products of Lie polynomials ((1.2) and lemmas 7 and 8 in~\cite{Solomon:1968}, proposition 3.6 and theorem 3.7 in~\cite{Reutenauer:1993}). The same projection gives the integrand at each order of the Magnus expansion~\cite{Magnus:1954zz,Bialynicki-Birula:1969qvk,Strichartz:1987} (section 2.2 in~\cite{Blanes:2008xlr} and section 2 in~\cite{ArnalCasasChiralt:2018}). For the explicit coefficients and a proof of idempotence, see (7.17)--(7.18), (7.20) and (11.8) in~\cite{MielnikPlebanski:1970}. Theorem 4.33 and lemma 5.25 in~\cite{Gelfand:1994hg} identify this integrand with the first Eulerian idempotent (see also sections 4.10 and 5.3 there and~\cite{Barr:1968,Reutenauer:1986}). Because \eqref{K-master} applies $E$ to arguments {\it not} listed in increasing label order, $d(\sigma)$ in \eqref{eulerian-idempotent} counts the descents of the summation index $\sigma$, with the arguments taken in the order given. In the {\it fixed-first} form of~\eqref{theta-list}, $A_1$ is innermost in every bracket. This form extends to arbitrary $k$,
\begin{align}\label{theta-fixed-first}
E_k(A_1,\ldots,A_k) \,=\, \frac{1}{k}\sum_{\sigma\in\mathfrak{S}_{\{2,\ldots,k\}}}
\frac{(-1)^{d(\sigma)}}{\binom{k-1}{d(\sigma)}}\;\big[A_1,A_{\sigma_2},\ldots,A_{\sigma_k}\big]\,,
\qquad k\ge2\,,
\end{align}
where $d(\sigma)$ counts the descents of the tail $(\sigma_2,\ldots,\sigma_k)$ --- the initial letter $A_1$, being the smallest, introduces none --- and $E_1(A_1)=A_1$. The formula follows from \eqref{eulerian-idempotent} in three steps. First, the $(k-1)!$ left-nested brackets with $A_1$ innermost are a basis of the multilinear Lie polynomials in $A_1,\ldots,A_k$ (\S\,\ref{sec-sev-exponent}, before \eqref{K-minimal}). Each contains exactly one word beginning with $A_1$, namely $A_1A_{\sigma_2}\cdots A_{\sigma_k}$, with coefficient one, and these words are distinct. Second, $E_k(A_1,\ldots,A_k)$ is a Lie polynomial and hence admits an expansion in this basis. The coefficient of the bracket $[A_1,A_{\sigma_2},\ldots,A_{\sigma_k}]$ is the coefficient of the word $A_1A_{\sigma_2}\cdots A_{\sigma_k}$ in $E_k(A_1,\ldots,A_k)$. Third, Solomon's descent formula~\eqref{theta-matrix} at $\sigma=\mathrm{id}$ gives this coefficient as $(-1)^{d}/(k\binom{k-1}{d})$, where $d$ counts the descents of the word, all in its tail.
The coefficient itself follows from $E=\log_{\star}\mathrm{Id}$, the logarithm of the identity map for the convolution product ((3.2.7) in~\cite{Reutenauer:1993}, where $E$ is the first canonical projection $\pi_1$). The convolution unit $1_{\star}$ projects onto the empty word. With the coproduct $\Delta A=A\otimes\mathbf{1}+\mathbf{1}\otimes A$ on the letters, the $p$-th convolution power of $\mathrm{Id}-1_{\star}$ distributes the $k$ positions of the word $A_1\cdots A_k$ among $p$ ordered nonempty blocks in all possible ways. It preserves the order of the letters within each block and concatenates the blocks. To obtain a given output word with $d$ descents, we must cut it into $p$ consecutive increasing blocks. Each descent requires a cut. The remaining $p-1-d$ cuts can occupy any of the other $k-1-d$ gaps, so the word occurs $\binom{k-1-d}{p-1-d}$ times at order $p$. Its coefficient in $\log_{\star}\mathrm{Id}=\sum_{p\ge1}\frac{(-1)^{p-1}}{p}(\mathrm{Id}-1_{\star})^{\star p}$ is therefore
\begin{align}\label{descent-coefficient}
\sum_{p=d+1}^{k}\frac{(-1)^{p-1}}{p}\binom{k-1-d}{p-1-d}
\,=\, (-1)^{d}\int_0^1 t^{d}(1-t)^{k-1-d}\,dt
\,=\, \frac{(-1)^{d}}{k\binom{k-1}{d}}\,,
\end{align}
by $\frac1p=\int_0^1t^{p-1}dt$, the binomial theorem and the beta integral.
Equation~\eqref{theta-fixed-first} is~(2.7) in~\cite{Bandiera:2020aqn}; theorem 1.8 in~\cite{Bandiera:2017eulerian} is its mirror image, with the last letter innermost ((1) there is Solomon's word form, \eqref{theta-matrix} at $\sigma=\mathrm{id}$). Equation~\eqref{K-minimal} uses the fixed-first basis, though a Hall or Lyndon basis would serve equally well. There are also $(k-1)!$ multilinear Lyndon words (section 5.6.2 in~\cite{Reutenauer:1993}). The coefficients of all $k!$ words, rather than those of the $(k-1)!$ basis brackets, are read off the matrix \eqref{theta-matrix}. With $E$, the decompositions \eqref{color-charge-decomp-2} and \eqref{color-decomp-3} are the cases $k=2,3$ of the Poincar\'e--Birkhoff--Witt identity~\cite{Poincare:1900,Birkhoff:1937,Witt:1937}
\begin{align}\label{pbw}
A_1A_2\cdots A_k \,&=\, \sum_{p=1}^{k}\frac{1}{p!}
\sum_{(S_1,\ldots,S_p)\in\operatorname{OP}(\{1,\ldots,k\})}
E\big(A_{S_1}\big)\,E\big(A_{S_2}\big)\cdots E\big(A_{S_p}\big)
\nonumber\\*
&=\, {\sum_{\{S_1,\ldots,S_p\}\in\Pi(\{1,\ldots,k\})}\operatorname{Sym}\big(E(A_{S_1}),\ldots,E(A_{S_p})\big)}\,,
\end{align}
where the first inner sum runs over all {\it ordered} set partitions of $\{1,\ldots,k\}$ and the second over the set $\Pi(\{1,\ldots,k\})$ of {\it unordered} ones. The tuple $A_S\equiv(A_{s_1},\ldots,A_{s_{|S|}})$ for $S=\{s_1<\cdots<s_{|S|}\}$ lists the letters with labels in $S$, in their original relative order, so that $E(A_S)$ is \eqref{eulerian-idempotent} applied to those $|S|$ letters. The unordered form is equation~(1.3) in~\cite{Solomon:1968}. Both forms follow from theorem~3.7 in~\cite{Reutenauer:1993} on multilinear words. The ordered sum uses the projections $\pi_p=\tfrac{1}{p!}\,\mathrm{conc}_p\circ\pi_1^{\otimes p}\circ\delta_p$ in equation~(3.2.6), with $\pi_1=E$ by corollary~3.16. Grouping by unordered partitions gives the symmetrized products in equation~(3.2.1). Refined by set partitions rather than by the number of blocks, \eqref{pbw} is the decomposition by the Garsia--Reutenauer idempotents,~(243) and theorems 102, 117 and 118 in~\cite{AguiarMahajan:2013}.

\vskip 5pt
{\bf The exponentiation theorem and the closed form.} In the second proof of the exponentiation theorem, which also yields~\eqref{K-master}, we treat the blocks as formal letters and apply~\eqref{pbw} to every word $\mathbf{H}_i(B_1)\cdots\mathbf{H}_i(B_k)$ of the ordered sum \eqref{sev-master}. Each set partition of the $k$ positions in a word gives a symmetrized product of $E$'s. To regroup the sum, consider a word $w=(B_1,\ldots,B_k)$ with its positions partitioned into $p$ groups. Taking the union of the blocks in each group gives an unordered partition $\{X_1,\ldots,X_p\}$ of the gluon labels. Within each $X_t$, the blocks form an ordered partition $u_t$ in the order in which they appear in $w$. The ordered partitions $u_t$ together with their interleaving determine $w$ and its groups uniquely. At fixed $u_1,\ldots,u_p$, the iterated shuffle relation~\eqref{shuffle-general} factorizes the sum of the weights over all interleavings,
$\sum_{w\in u_1\,\text{\rm sh}\cdots\text{\rm sh}\,u_p}\mathcal{E}(w)=\prod_t\mathcal{E}(u_t)$, while the operator $\operatorname{Sym}(E(u_1),\ldots,E(u_p))$ does not depend on the interleaving. Hence
\begin{align}\label{pbw-collect}
\mathbf{J}_i(X) \,&=\!\!\sum_{\{X_1,\ldots,X_p\}\in\Pi(X)}\!\!{\sum_{u_1,\ldots,u_p}\!\Big(\prod_{t=1}^p\mathcal{E}(u_t)\Big)\operatorname{Sym}\big(E(u_1),\ldots,E(u_p)\big)}
\nonumber\\
&=\!\!\sum_{\{X_1,\ldots,X_p\}\in\Pi(X)}\!\!\operatorname{Sym}\big(\mathbf{K}_i(X_1),\ldots,\mathbf{K}_i(X_p)\big)\,,
\nonumber\\
\mathbf{K}_i(X)\,&\equiv\sum_{u\in\operatorname{OP}(X)}\mathcal{E}(u)\,E(u)\,,
\end{align}
where each $u_t$ in the first line runs over $\operatorname{OP}(X_t)$. Read for every label set $X$ at once, the first two lines of \eqref{pbw-collect} say $F_i=\exp\big(\sum_X\mathbf{K}_i(X)\xi_X\big)$ in the bookkeeping algebra \eqref{magnus-generating}. The $1/p!$ of $\operatorname{Sym}$ is the $1/p!$ of the exponential, and $\xi_{X_1}\cdots\xi_{X_p}=\xi_X$ exactly for disjoint unions. Since $\exp$ and $\log$ are mutually inverse on that nilpotent algebra, the $\mathbf{K}_i$ so defined are the coefficients of $\log F_i$, the $\mathbf{K}_i$ of the main text. This is \eqref{sev-exponentiation} with $\mathbf{K}_i$ given by \eqref{K-master}, and each $\mathbf{K}_i(X)$ is a Lie polynomial because $E$ produces one. The identity holds in the free algebra on the block letters and descends to the operators by substituting $\mathbf{H}_i(B)\,\xi_B$ for the letter of the block $B$, as in \S\,\ref{sec-sev-exponent}.

\subsection{Eikonal Rota--Baxter and pre-Lie structure}
\label{app-rota-baxter}

The algebraic structure behind the recursion \eqref{K-recursion} is a Rota--Baxter operator of weight zero and the pre-Lie product it induces. It shows exactly which properties of the eikonal approximation the recursion uses: the eikonal identity for the propagators and the Jacobi identity for the color charges. Take as the elements of an algebra the functions assigning to each nonempty $B\subseteq\{1,\ldots,m\}$ an element of the color algebra, multiplied by disjoint union, and let
\begin{align}\label{RB-operator}
\big(\mathcal{R}f\big)(B) \,=\, \frac{f(B)}{x_B}\,,
\qquad x_B = p_i\newcdot q_B\,,
\end{align}
be the insertion of the block $B$ on the Wilson line through one eikonal propagator.

\vskip 3pt
The operator $\mathcal{R}$ is a Rota--Baxter operator~\cite{Baxter:1960lax,Rota:1969a,Rota:1969b} of weight zero,
\begin{align}\label{RB-axiom}
\mathcal{R}(u)\,\mathcal{R}(v) \,=\, \mathcal{R}\big(\mathcal{R}(u)\,v + u\,\mathcal{R}(v)\big)\,.
\end{align}
Evaluated on a block $B$, both sides are sums over the splittings $B=S\cup T$ into disjoint blocks of the same color factor $u(S)\,v(T)$. Splitting by splitting, the axiom is therefore the eikonal identity~\eqref{eikonal-identity-blocks}, the two-emission identity~\eqref{eikonal-identity-2} written for blocks. Conversely \eqref{eikonal-identity-blocks} forces $x_{S\cup T}=x_S+x_T$, so for the ordered attachment weights the Rota--Baxter property and the eikonal identity are the same statement.

\vskip 3pt
The associated product
\begin{align}\label{prelie-product}
(S,A_1)\rhd(T,A_2) \,=\, \Big(S\sqcup T,\; \frac{[A_1,A_2]}{x_S}\Big)
\qquad (S\cap T=\emptyset\,,\ \text{zero otherwise})\,,
\end{align}
which grafts one block onto the Wilson line through one eikonal vertex, is left pre-Lie. Indeed, with $a=(S,A_1)$, $b=(T,A_2)$, $c=(U,A_3)$ and $\mathrm{assoc}(a,b,c)=(a\rhd b)\rhd c - a\rhd(b\rhd c)$,
\begin{align}\label{prelie-proof}
\mathrm{assoc}(a,b,c) - \mathrm{assoc}(b,a,c)
&\,=\, \big[[A_1,A_2],A_3\big]\Big(\frac{1}{x_Sx_{ST}}+\frac{1}{x_Tx_{ST}}\Big)
\nonumber\\*[0.2em]
&\qquad - \frac{\big[A_1,[A_2,A_3]\big]-\big[A_2,[A_1,A_3]\big]}{x_Sx_T}
\,=\, 0\,,
\end{align}
the first bracket collapsing by \eqref{eikonal-identity-blocks} and the second by the Jacobi identity. For disjoint labels and additive $x$, the difference of the associators is the Jacobi identity divided by $x_Sx_T$. Conversely, for a Lie bracket with $[[A_1,A_2],A_3]\ne0$, its vanishing requires $x_{ST}=x_S+x_T$. These are the two ingredients used separately in \S\S\,\ref{sec-sev-structure}--\ref{sec-sev-exponent} and appendix~\ref{app-shuffle}. The product $\rhd$ depends on each block only through its color factor and $x_S$. Its numerical expansion coefficients are therefore independent of the internal structure of each block and of the total multiplicity. Applied to the recursion~\eqref{K-recursion}, this gives the universal attachment weights $\omega_k$ of~\eqref{cut-formula}.

\vskip 3pt
{\it Family algebras.} We index the operators by nonempty multisets of gluon labels, on which $x$ is additive. Additivity would fail for sets under union, since $x_{\alpha\cup\alpha}=x_\alpha$. The operators $P_Bf=f/x_B$ form a Rota--Baxter family of weight zero, and the products $a\rhd_Bb=[a,b]/x_B$ form a left pre-Lie family algebra (definition 1.1 in~\cite{ZhangGaoManchon:2020}, definition 2.3 and theorem 2.4 in~\cite{ManchonZhang:2020}). The family construction arose at weight $-1$ from the Taylor subtractions of BPHZ renormalization~\cite{Bogoliubov:1957gp,Hepp:1966eg,Zimmermann:1969jj} (proposition 9.1 in~\cite{Ebrahimi-Fard:2006yct}).

\vskip 3pt
For the eikonal product, $\boldsymbol{\Omega}'=\sum_X x_X\mathbf{K}_i(X)\,\xi_X$ is the pre-Lie Magnus series and $\mathcal{K}_i=\mathcal{R}(\boldsymbol{\Omega}')$. The last application of $\mathcal{R}$ supplies the total-momentum propagator. Thus~\eqref{K-recursion} gives the coefficient of $\xi_X$ in the series before that propagator is included. This specializes theorem 2 and corollary 9 of~\cite{EbrahimiFard:2007pre}, equation (43) there. For a generator acting on the right, the coefficients are $(-1)^\ell\mathrm{B}_\ell/\ell!=\beta_\ell$ (theorem 12 in~\cite{Ebrahimi-Fard:2013amv}, theorems 13 and 15 and example 14 in~\cite{Menous:2013log}).

The equality of~\eqref{K-master} and~\eqref{K-recursion} follows here from uniqueness of the coefficients of $\log F_i$. More generally the first Eulerian idempotent resums the Magnus series in a pre-Lie algebra (theorem 4 in~\cite{Chapoton:2012sol}). For the planar tree expansion and the convention with the last letter innermost see propositions 3.25 and 3.6 and corollary 3.26 in~\cite{Bandiera:2017eulerian}. Section 5 in~\cite{Ebrahimi-Fard:2013amv} gives the Rota--Baxter case, and section 9 in~\cite{MielnikPlebanski:1970} treats the integral case.

\vskip 3pt
To obtain~\eqref{RB-operator} from the family indexed by multisets, one passes to the semigroup algebra (proposition 9.2 in~\cite{Ebrahimi-Fard:2006yct}) and sets repeated labels to zero. Equations~(5) and (7) in~\cite{Ebrahimi-Fard:2013amv} then give~\eqref{RB-axiom} and the product $[\mathcal{R}(a),b]$ at weight zero. The algebraic time-ordering $T_R$ in section 4 there corresponds to~\eqref{sev-master}, with theorem 9 identifying the expression before the last $\mathcal R$ as the image of a symmetric product. The noncommutative Bohnenblust--Spitzer identity (theorems 6.2 and 7.1 in~\cite{Ebrahimi-Fard:2007xna}) decomposes the ordered sum itself. At weight zero~\cite{Lam:1998tw}, products of symmetrized left-nested eikonal commutators carry numerical coefficients $1/[m_1(m_1+m_2)\cdots(m_1+\cdots+m_k)]$ fixed by the block sizes $m_j$ (see the discussion below corollary 6.2 and (36) in~\cite{Ebrahimi-Fard:2007xna}). In the logarithm~\eqref{K-minimal} the weights instead depend on the kinematic invariants $x_B$.

\vskip 3pt
The weight-zero construction used here requires no counterterms. In perturbative renormalization the usual Birkhoff--Bogoliubov decomposition uses weight $-1$~\cite{Bogoliubov:1957gp,Connes:1999yr,Ebrahimi-Fard:2004jns}. A post-Lie description~\cite{MuntheKaasLundervold:2013} with the same product would require $[a,b]\rhd c=0$, since the associator is symmetric in its first two arguments. The universal tree formulas for the Magnus expansion also apply. They involve binary rooted trees~\cite{IserlesNorsett:1999} (section 2.5 in~\cite{Blanes:2008xlr}), planar rooted trees in the dendriform form (theorem 4 in~\cite{EbrahimiFardManchon:2012}) and rooted trees in the pre-Lie form (theorem 2.26 in~\cite{Bandiera:2017eulerian}). For the continuous Baker--Campbell--Hausdorff series, the corresponding formula involves labeled rooted trees through the Butcher--Connes--Kreimer Hopf algebra~\cite{Murua:2006,Butcher:1972,Connes:1998qv}. The pre-Lie expansion involves $k^{k-1}$ labeled rooted trees on $k$ block-vertices compared with the $k!$ orderings in \eqref{K-master} and the $(k-1)!$ basis brackets in \eqref{K-minimal}.

\section{The ordered-forest expansion}
\label{app-forest}

We derive an explicit expression for the open chain coefficient $\Gamma_i(w)$ by evaluating \eqref{K-minimal} one word at a time, with the blocks $h_i(B;e)$ expanded into ordered trees by the color-ordered Berends--Giele recursion \eqref{u-recursion}~\cite{Berends:1987me} and the attachment weights $\omega_k$ left in their cut form \eqref{cut-formula}. Contraction with the external polarization vectors gives $\gamma_i(w;e)$ in \eqref{gamma-word}, while \eqref{K-from-gamma} assembles the chains into $\mathbf{K}_i(X)$.

\vskip 5pt
{\bf Ordered forests.} Fix a word $w=w_1w_2\cdots w_m$ in the labels of $X$, $|X|=m$. An {\it ordered forest} of $w$ with $k$ trees is a division $w=B_1B_2\cdots B_k$ of the word into consecutive nonempty pieces together with one ordered tree over each piece. An ordered tree is a rooted plane tree whose internal vertices have two or three ordered daughters and whose leaves, read from left to right, are the letters of the piece. Let $\mathfrak{F}_k(w)$ be the set of these forests; their number is $F_{m,k}=[z^m]T(z)^k$ in \eqref{ordered-tree-count}, whose sum over $k$ is listed in table~\ref{tab-shapes}. Their trees are those of the recursion \eqref{u-recursion}: a cubic vertex splits a subword into two consecutive pieces, a quartic one into three. For an internal vertex $\mathsf{v}$ let $L(\mathsf{v})$ be the set of leaves below it. The line above $\mathsf{v}$ carries the momentum $q_{L(\mathsf{v})}$ and the propagator $1/s_{L(\mathsf{v})}$, the root line of each tree included, while a tree consisting of a single leaf $r$ has no propagator. Each tree is inserted on the hard line through one eikonal vertex, which contracts its root index with $p\equiv p_i$, and the $k$ insertions of the forest are weighted by $\omega_k(x_{B_1},\ldots,x_{B_k})$.

\vskip 5pt
{\bf The vertex table.} Number the ports of a vertex $0,1,2$ or $0,1,2,3$. Port $0$ is the parent leg, carrying the root index $\alpha$, which occupies the first slot in \eqref{vertex-g3-full}--\eqref{vertex-g4}; ports $1,2$ (and $3$) correspond to the daughters in order. Both $V_3$ and $V_4$ have three terms. In each term of $V_3$, a metric pairs two ports and a momentum vector occupies the remaining port. In each term of $V_4$, two metrics pair the four ports. Each term carries a numerical coefficient $c_{\mathsf{v}}(\mathsf{t}_{\mathsf{v}})$. The label $\mathsf{t}_{\mathsf{v}}\in\{1,2,3\}$ marks the term chosen at the vertex $\mathsf{v}$. With $k_1$ and $k_2$ denoting the total momenta of the first and second daughters of a cubic vertex,
\begin{center}
\renewcommand{\arraystretch}{1.2}
\begin{tabular}{c c c c}
vertex & paired ports & vector on the free port & $c_{\mathsf{v}}(\mathsf{t}_{\mathsf{v}})$\\
\hline
cubic & $(0,1)$ & port $2$: $2k_1+k_2$ & $1$\\
 & $(0,2)$ & port $1$: $2k_2+k_1$ & $-1$\\
 & $(1,2)$ & port $0$: $k_1-k_2$ & $-1$\\[0.3em]
quartic & $(0,2),(1,3)$ & none & $2$\\
 & $(0,1),(2,3)$ & none & $-1$\\
 & $(0,3),(1,2)$ & none & $-1$
\end{tabular}
\end{center}
The table is \eqref{vertex-g3-full}--\eqref{vertex-g4} row by row: $g^{\mu_1\alpha}(2k_1+k_2)^{\mu_2}$ pairs the ports $(0,1)$ and puts $2k_1+k_2$ on port $2$, and so on. The quartic rows are $2g^{\mu_1\mu_3}g^{\mu_2\alpha}$, $-g^{\mu_1\alpha}g^{\mu_2\mu_3}$ and $-g^{\mu_1\mu_2}g^{\mu_3\alpha}$, the single ordering of $V_4$ that survives for a given word by \eqref{quartic-ordered-color}.

\vskip 5pt
{\bf The path rule.} Choose one term $\mathsf{t}_{\mathsf{v}}$ at every internal vertex of a forest. The metrics pair ports, and an internal line identifies the parent port of the lower vertex with the daughter port of the upper one. Since a tree has no cycles, the paired ports form open paths. Each end of a path is an external Lorentz index $\mu_r$ of a leaf, the vector $R_{\mathsf{v}}$ that the table puts on the free port of a vertex $\mathsf{v}$ ($2k_1+k_2$, $2k_2+k_1$ or $k_1-k_2$), or the momentum $p$ on the root port of a tree. The two ends of a path $\pi$ determine its contribution
\begin{align}\label{path-factors}
\mathsf{p}(\pi) \,=\, g^{\mu_r\mu_s}\ \ \text{for the ends }(\mu_r,\mu_s)\,,\qquad
R_{\mathsf{v}}^{\mu_r}\ \ \text{for }(\mu_r,R_{\mathsf{v}})\,,\qquad
R_{\mathsf{v}}\newcdot R_{\mathsf{v}'}\ \ \text{for }(R_{\mathsf{v}},R_{\mathsf{v}'})\,,
\end{align}
with $p$ counted among the $R$'s; the product of these factors over all paths performs every internal contraction of the forest. A tree consisting of a single leaf $r$ is the path $(p,\mu_r)$ and contributes $p^{\mu_r}$.

\vskip 5pt
{\bf The expansion.} With these ingredients,
\begin{align}\label{allm-K-master}
\mathbf{K}_i^{a_1\cdots a_m\,\mu_1\cdots\mu_m}(q_1,\ldots,q_m)
\,=\;& i^{\,m-1}\!\!\sum_{w:\,w_1=1}\!\! \varphi_w^{c}\,\mathbf{T}_i^{c}
\nonumber\\* &\times
\sum_{k=1}^{m}\ \sum_{F\in\mathfrak{F}_k(w)}\!\!\omega_k\big(x_{B_1},\ldots,x_{B_k}\big)
\sum_{\mathsf{t}}\ \prod_{\mathsf{v}\in V(F)}\frac{c_{\mathsf{v}}(\mathsf{t}_{\mathsf{v}})}{s_{L(\mathsf{v})}}\ \prod_{\pi}\mathsf{p}(\pi)\,,
\end{align}
where the outer sum runs over the $(m-1)!$ words beginning with the lowest label, taken to be $1$, $B_1,\ldots,B_k$ are the pieces of the forest and $V(F)$ is the set of its internal vertices. The innermost sum runs over the $3^{|V(F)|}$ choices of one term per internal vertex, and the last product over the paths determined by $\mathsf{t}$, with the factors \eqref{path-factors}; empty products equal one. In the notation of \S\,\ref{sec-sev-exponent} the three inner sums are the open chain coefficient $\Gamma_i^{\mu_{w_1}\cdots\mu_{w_m}}(w)$, whose contraction with the $e_r$ is $\gamma_i(w;e)$. The sum over $k$ and the pieces is the sum over the divisions of $w$ in \eqref{gamma-word}; the sum over the trees of a piece, with the vertex terms and the path factors, expands the block coefficient $h_i(B_l;e)=p\cdot u_{B_l}(e)$ through \eqref{u-recursion} down to the single gluons.

Like the general formulas of \S\,\ref{sec-sev}, \eqref{allm-K-master} uses the three-gluon vertex \eqref{vertex-g3-full} at every cubic vertex and so gives the Feynman-gauge kernel $\mathbf{K}_{i,{\rm F}}$. The reduced kernel $\mathbf{K}_{i,{\rm red}}$ follows by the deletion rule. In each path factor $R_{\mathsf{v}}^{\mu_r}$ in \eqref{path-factors} we delete terms explicitly proportional to $q_r^{\mu_r}$. This gives $\widehat\Gamma_i(w)$ in \eqref{K-from-gamma} and, after contraction with the test vectors, removes every monomial containing a factor $q_r\cdot e_r$. The phase $i^{m-1}$ in \eqref{K-from-gamma} follows from the chain collapse \eqref{color-chain-collapse}. Once this phase is factored out, the open kinematic coefficients are real for real momenta. For $m=1$ the formula gives $\mathbf{T}_i^{a_1}p^{\mu_1}/x_1$, the eikonal vertex \eqref{eikonal-vertex}. At $m=2$ the two forests of the word $12$ are the cubic tree over $12$ and the two single leaves $1|2$. These forests yield~\eqref{K2} with $V_3$ in place of $V_3^{\rm red}$. At a cubic vertex with two external children, the deletion amounts to the replacement $V_3\to V_3^{\rm red}$ in~\eqref{vertex-g3-difference}, which restores~\eqref{K2}. At $m=3$ and $4$ we recover the three- and four-gluon kernels of \S\S\,\ref{sec-sev-3} and \ref{sec-sev-4} with phases $-1$ and $-i$, respectively. The deletion rule converts both kernels from Feynman gauge to their reduced forms. Expanding $\omega_k$ into its cuts makes every term in \eqref{allm-K-master} a single monomial in momenta and metrics over a product of $s_B$'s and $x_B$'s. For numerical work, we evaluate $\omega_k$ more efficiently using the interval recurrence \eqref{interval-recurrence} of appendix~\ref{app-evaluation}.

\vskip 5pt
{\bf Derivation.} Equation~\eqref{allm-K-master} is \eqref{K-minimal} read word by word: \eqref{K-from-gamma} with $\gamma_i(w;e)$ given by \eqref{gamma-word}. The only additional step beyond \S\,\ref{sec-sev-exponent} is to expand the ordered-word coefficients $h_i(B;e)=p\cdot u_B(e)$ of the blocks through the color-ordered recursion \eqref{u-recursion}. Iterating down to the leaves produces exactly one term per ordered tree over the piece $B$. By \eqref{quartic-ordered-color} the two color orderings of the quartic rule in \eqref{feynman-rules} combine, for every word, into the single tensor $V_4$ with the daughter slots ordered as their letters appear in the word. The table and the path rule \eqref{path-factors} record the expansion of each vertex tensor into its three terms. Appendices~\ref{app-lie-part} and~\ref{app-shuffle} establish that the result is a Lie polynomial and that the fixed-first brackets form a basis. Hence the $(m-1)!$ fixed-first coefficients determine $\mathbf{K}_i(X)$. Each step is an identity of rational functions at generic momenta and requires no assumptions about the external vectors. The formula therefore holds with open external indices. Contracting them with arbitrary test vectors $e_r$ gives the scalar form $\gamma_i(w;e)$ used in the main text.

\vskip 5pt
{\bf Number of denominators.} A single term in \eqref{allm-K-master} carries one propagator $1/s_{L(\mathsf{v})}$ per internal vertex of its forest and the $k$ eikonal factors of one cut of $\omega_k$, and nothing else. A forest of $k$ trees over $m$ leaves with $v_4$ quartic vertices has $m-k-v_4$ internal vertices, so a single term carries exactly
\begin{align}\label{denominator-count-per-term}
(m-k-v_4)\,+\,k \,=\, m-v_4
\end{align}
denominator factors. Each term thus contains at most $m$ factors drawn from the $m^2$ possible denominators in \eqref{pole-count}. The ordered-forest expansion produces one denominator per ordered forest and cut of $\omega_k$, $\sum_k2^{k-1}F_{m,k}$ in all; with $T$ in \eqref{ordered-tree-count} their number is
\begin{align}\label{denominator-count}
[z^{m}]\;\frac{T}{1-2T}\,,
\end{align}
the last column of table~\ref{tab-shapes}. Through $m=7$ they are pairwise distinct, by explicit enumeration. The purely cubic ones, the terms with $v_4=0$ that carry all $m$ factors, number $\binom{2m-1}{m-1}$, $1716$ at $m=7$. Sorted by their number of factors, the distinct denominators at $m=7$ are $12$ with four, $372$ with five, $1578$ with six and $1716$ with seven, $3678$ in all.

\subsection{Counting trees, forests, sectors and brackets}\label{app-counting}

\vskip 5pt
{\bf Trees and diagrams.} An $m$-gluon block $\mathbf{H}_i(B)$ is obtained by contracting the off-shell Berends--Giele current with the hard momentum and color charge. The recursion \eqref{BG-recursion} builds that current from $\mathcal{T}_m$ labeled trees, with one term in the counting recursion per unordered partition of the $m$ labels into two or three parts,
\begin{align}\label{tree-count}
\mathcal{T}_1 \,=\, 1\,,
\qquad
\mathcal{T}_m \,=\, \sum_{\{B_1,B_2\}}\mathcal{T}_{|B_1|}\mathcal{T}_{|B_2|}
\;+\; \sum_{\{B_1,B_2,B_3\}}\mathcal{T}_{|B_1|}\mathcal{T}_{|B_2|}\mathcal{T}_{|B_3|}\,,
\end{align}
where we count the two color orderings of a quartic contact as a single diagram. Distributed over the ordered set partitions, the single-line current $\mathbf{J}_i(\{1,\ldots,m\})$ therefore contains $\sum\prod_l\mathcal{T}_{|B_l|}$ labeled diagrams, the ``diagrams'' column of table~\ref{tab-shapes}. Exponentiation and recursion avoid the need to enumerate all these diagrams. The sequence $\mathcal{T}_m$ is OEIS \texttt{A268163}~\cite{OEIS:2026}. Its exponential generating function is the compositional inverse of $x-\frac{x^2}{2}-\frac{x^3}{6}$ (one cubic and one quartic vertex). Putting the root line of the block on shell gives the same count for tree diagrams of the $(m+1)$-gluon amplitude. Table 2 in~\cite{Kleiss:1988ne} gives the same breakdown through ten gluons using recursion~(43) there. The ``diagrams'' and ``unordered'' columns have the exponential generating functions $1/(1-\mathcal{T})-1$ and $e^{\mathcal{T}}-1$, with $\mathcal{T}(z)=\sum_m\mathcal{T}_mz^m/m!$.

\vskip 5pt
{\bf Ordered trees and forests.} For a fixed color ordering the counts are smaller. An $m$-gluon block contains $\mathcal{T}^{\rm ord}_m$ ordered trees --- the trees of the color-ordered recursion \eqref{u-recursion}, in which the daughters of every vertex are ordered --- generated by
\begin{align}\label{ordered-tree-count}
T(z) \,=\, z + T(z)^2 + T(z)^3\,,
\qquad
\mathcal{T}^{\rm ord}_m \,=\, [z^m]\,T(z)\,,
\qquad
F_{m,k} \,=\, [z^m]\,T(z)^k\,,
\end{align}
since the root of an ordered tree is a leaf, a cubic vertex with two ordered subtrees or a quartic vertex with three. Expanding the blocks in \eqref{gamma-word} through \eqref{u-recursion} writes the grade-$k$ part of the chain coefficient $\gamma_i(12\cdots m;e)$ as a sum over its $F_{m,k}$ ordered forests with $k$ trees. We count forests before expanding the vertex tensors in momenta and metrics and $\omega_k$ into cuts. Equation~\eqref{allm-K-master} gives the ordered-forest expansion explicitly. The number of color-ordered trees grows asymptotically by a factor $27/5$ per gluon, and $\mathcal{T}^{\rm ord}_m$ is OEIS \texttt{A001002}, the dissections of a convex polygon into triangles and quadrilaterals~\cite{Motzkin:1945,Motzkin:1948}. The ordered forests of a word of $m$ gluons number $\sum_kF_{m,k}=[z^m]\,T/(1-T)$, and $1/(1-T)$ satisfies $(1+z)(1-T)^{-3}-4(1-T)^{-2}+4(1-T)^{-1}-1=0$, the equation recorded for OEIS \texttt{A279565}, which is therefore the forest column of table~\ref{tab-shapes}.

\vskip 5pt
{\bf The sectors at seven gluons.} The two gradings of \S\,\ref{sec-high-multiplicity} --- by the number $k$ of trees of an ordered forest and by the number $v_4$ of quartic vertices it carries --- are independent. Together they classify all terms of the seven-gluon current. By \eqref{high-vertex-grading}, $v_4\le\lfloor(m-k)/2\rfloor$. The bigraded count is $[z^{m}u^{v_4}]\,T(z,u)^{k}$, where $T=z+T^{2}+uT^{3}$ is \eqref{ordered-tree-count} with a variable $u$ marking each quartic vertex. Lagrange inversion evaluates it in closed form, $k\,(m+v_3+v_4-1)!/(m!\,v_3!\,v_4!)$ with $v_3=m-k-2v_4$. At $m=7$ the sectors are those of table~\ref{A4-tab-sectors}.
\begin{table}[tbp]
\centering
\small
\setlength{\tabcolsep}{7pt}
\begin{tabular}{r|r r r r|r}
\hline\hline
$k\,\backslash\,v_4$ & $0$ & $1$ & $2$ & $3$ & $F_{7,k}$\\
\hline
1 & 132 & 330 & 180 & 12 & 654\\
2 & 132 & 240 & 72 & --- & 444\\
3 & 90 & 108 & 12 & --- & 210\\
4 & 48 & 32 & --- & --- & 80\\
5 & 20 & 5 & --- & --- & 25\\
6 & 6 & --- & --- & --- & 6\\
7 & 1 & --- & --- & --- & 1\\
\hline
total & 429 & 715 & 264 & 12 & 1420\\
\hline\hline
\end{tabular}
\caption{The $1420$ ordered forests of seven gluons are grouped by the number $k$ of trees and the number $v_4$ of quartic vertices. Dashes mark the sectors excluded by $v_4\le\lfloor(7-k)/2\rfloor$; the last column is $F_{7,k}$ in \eqref{ordered-tree-count}, and the first row splits the $\mathcal{T}^{\rm ord}_7=654$ color-ordered trees.}
\label{A4-tab-sectors}
\end{table}
All sixteen sectors that the bound $v_4\le\lfloor(7-k)/2\rfloor$ allows are nonempty, and the table sorts the $1420$ ordered forests of table~\ref{tab-shapes} by both gradings at once.  Three quartic vertices occur for the first time at this multiplicity, and only in the twelve one-root trees of the $v_4=3$ column. These carry no cubic vertex and are the $\tfrac17\binom{9}{3}=12$ plane trees with seven leaves all of whose internal vertices are ternary. Every sector is evaluated by the same contractions, with the weight $\omega_k$ of its own number $k$ of trees; the grading organizes the answer without changing it.

\vskip 5pt
{\bf Growth of the basis.} The number $\dim(m)$ of basis brackets, \eqref{dim-count}, has the exponential generating function $-\log(2-e^{t})$ (\S\,\ref{sec-sev-size}).
Its growth follows from the singularity at $t=\ln2$: $\dim(m)\sim(m-1)!/(\ln2)^{m}$~\cite{OEIS:2026}, so $\dim(m)/\dim(m-1)\sim(m-1)/\ln2$. The grades peak at $k^{*}\approx m/(2\ln2)\approx0.72\,m$: at $m=7$ the largest grade is $k=5$, with $3360$ of the $9366$ brackets, against $m/(2\ln2)=5.05$. The purely eikonal top grade, the $(m-1)!$ terms in which every block is a single gluon, is the fraction $(m-1)!/\dim(m)\sim(\ln2)^{m}$ of all brackets.

\vskip 5pt
{\bf Odd orders of the recursion.} The cost of computing all the $\mathbf{K}_i(X)$ from \eqref{K-recursion} is counted in Lie brackets by \eqref{cost} (\S\,\ref{sec-sev-size}).
For odd $\ell\ge3$, $\beta_\ell=0$ eliminates $\boldsymbol{\Omega}_{i,\ell}(X)$ from $\mathbf{K}_i(X)$, but on a proper subset it still enters $\boldsymbol{\Omega}_{i,\ell+1}(X^\prime)$ for some larger $X^\prime$, with $\beta_{\ell+1}\ne0$. Only for $X=\{1,\ldots,m\}$ can we omit these odd orders. Each costs $\sum_{b=1}^{|X|-\ell}\binom{|X|}{b}$ brackets, so the total saving is
\begin{align}\label{cost-saving}
\sum_{\ell\ \mathrm{odd},\ \ell\ge3}\ \sum_{b=1}^{m-\ell}\binom{m}{b}
\,=\, 0,\ 0,\ 4,\ 15,\ 47,\ 126,\ 318
\qquad (m=2,\ldots,8)\,,
\end{align}
which lowers the cost at $m=4,\ldots,8$ from $76$, $325$, $1266$, $4655$ and $16472$ to $72$, $310$, $1219$, $4529$ and $16154$ brackets: a saving of a few percent at most.

\section{Independence of the color chains at finite \texorpdfstring{$N_c$}{Nc}}\label{app-chains}

The $(m-1)!$ nested commutators underlying the chains $\varphi_w^{c}$ in \eqref{K-from-gamma} are independent in the free Lie algebra. Upon evaluation in $\mathfrak{su}(N_c)$ this independence survives through $m=7$ for every $N_c\ge3$, and at $m=8$ for every $N_c\ge4$ but not for $N_c=3$. There the $5040$ chains obey $56$ independent linear relations, the degree-eight Lie identities of $\mathfrak{sl}(3)$ found by Drensky and Kasparian~\cite{Drensky:1983eight}.

Minimality holds in the {\it free} Lie algebra, where nested commutators of formal letters obey only antisymmetry and the Jacobi identity. In a representation, additional multilinear identities can make the chains linearly dependent. Such an identity is a linear combination of nested commutators of $m$ arguments that vanishes for all choices of the arguments in the algebra, with each argument appearing once per term. By multilinearity, an identity holds for the real Lie algebra $\mathfrak{su}(N_c)$ of the color group if and only if it holds for its complexification $\mathfrak{sl}(N_c)$. For $\mathfrak{sl}(3)$ there are no such identities below degree eight (remark 5.8 in~\cite{Drensky:1983eight}). Under the group $\mathfrak{S}_8$ of permutations of the arguments, the space of degree-eight identities decomposes into two irreducible representations $S^{(4,1^4)}$ and $S^{(3,1^5)}$ labeled by hook-shaped Young diagrams, of dimensions $35$ and $21$ (theorem 5.7 in~\cite{Drensky:1983eight}, which gives a generator of each). The chains are therefore independent through $m=7$ for $\mathfrak{sl}(3)$ and hence for every $N_c\ge3$, since $\mathfrak{sl}(3)\subset\mathfrak{sl}(N_c)$. For three colors at $m=8$, the $5040$ chains have rank $4984$ over $\mathbb{Q}$.

In the chain basis both statements follow from exact computation, which also gives the relations explicitly. Full rank over a finite field at an integer specialization proves independence through $m=7$, since a rank over $\mathbb{F}_p$ bounds the rank over $\mathbb{Q}$ from below. At $m=8$ the same bound allows at most $56$ relations, and $56$ linearly independent integer combinations of the chains annihilate the nine-index color tensor exactly. As a representation of $\mathfrak{S}_8$, their span is $S^{(3,1^5)}\oplus S^{(4,1^4)}$. Each summand occurs once in this span, whereas the space of multilinear nested commutators of eight arguments contains three and four copies, respectively. The $\mathfrak S_8$-orbits of the two generators in theorem 5.7 in~\cite{Drensky:1983eight} span the relation space after complete polarization and expansion in the chains.\footnote{In the terminology of the identities literature this is $m_3=8$~\cite{Drensky:1983eight}, where $m_{N_c}$ is the minimal degree of a Lie identity of $\mathfrak{sl}(N_c)$ (in characteristic zero, that of a multilinear one). Here $m_2=5$ is theorem 36.1 in~\cite{Razmyslov:1989,Razmyslov:1994} ($m_2\ge5$ in~\cite{Bahturin:1987}), $m_{N_c}\le N_c^2+1$ is corollary 1 in~\cite{KanelBelov:2017images}, and the general value is open (question 3 in~\cite{KanelBelov:2017images}, corollary 5.4 and question 5.5 in~\cite{KanelBelov:2020}). A dependence among the chains at multiplicity $m$ is a multilinear weak identity of degree $m-1$ for the pair $(\mathrm{End}\,\mathfrak{sl}(3),\mathrm{ad}\,\mathfrak{sl}(3))$~\cite{Drensky:2020weak}.}

The identity is special to $N_c=3$, and for $N_c\ge4$ there is a short reason. A multilinear combination of nested commutators of at least two arguments is unchanged when a multiple of the unit matrix is added to any of its arguments, so a Lie identity of $\mathfrak{sl}(N_c)$ is a polynomial identity of all $N_c\times N_c$ matrices (lemma 1 in~\cite{KanelBelov:2017images}). By the theorem of Amitsur and Levitzki~\cite{Amitsur:1950minimal} (theorem 2.3 in~\cite{Drensky:2020weak}), the algebra of $N_c\times N_c$ matrices has no polynomial identity of degree below $2N_c$. Its identities of degree $2N_c$ are the multiples of the standard polynomial $s_{2N_c}$, which is not a combination of nested commutators when $2N_c>2$ (theorem 1 in~\cite{KanelBelov:2017images}). So $\mathfrak{sl}(N_c)$ has no multilinear Lie identity of degree $\le2N_c$, and the chains are independent at $m=8$ for every $N_c\ge4$ --- for $N_c\ge5$ by the first statement alone.

For an amplitude with $m+1$ gluons these chains give the $(m-1)!$ half-ladder color factors~\cite{DelDuca:1999ha,DelDuca:1999rs}. At $N_c=3$ they are independent through eight gluons and first satisfy $56$ independent relations at nine. By the argument just given they remain independent at nine gluons for every $N_c\ge4$. At $N_c=3$ the chains become linearly dependent at sufficiently high multiplicity, as noted below~(1.7) in~\cite{Du:2015apa}. For twelve gluons, the dimension $3\,609\,760$ of the $N_c=3$ color space in table 1 there is already smaller than the number $10!$ of half-ladder factors. The explicit results through $m=7$ are therefore unaffected. Minimality in \eqref{K-minimal} refers to the free algebra. Beyond that range, the representation~\eqref{K-from-gamma} ceases to be unique at $N_c=3$. The exponent and the coefficients $\gamma_i(w;e)$ are defined by the construction and do not change, but two sets of coefficients differing by one of the $56$ relations give the same color operator.

The dimension of the $\mathfrak{sl}(3)$ intertwiner space alone does not force the degree-eight identities. There are $19280$ independent equivariant maps $(\mathbf{8})^{\otimes 8}\to\mathbf{8}$ (the nine-gluon entry of table~1 in~\cite{Du:2015apa}) and only $5040$ chains. An expression alternating in $\dim\mathfrak{g}+1$ adjoint actions first yields an identity at degree $\dim\mathfrak{sl}(3)+2=10$ (corollary 1 in~\cite{KanelBelov:2017images}). Nor can the Schur--Weyl criterion~\cite{Schur:1901,Weyl:1939} explain the degree-eight identities. The symmetry types of multilinear nested commutators of eight arguments have at most seven rows, whereas the criterion eliminates types with more than $\dim\mathfrak{g}$ rows (theorems 4.57 and 4.63 in~\cite{Etingof:2011}).

For $\mathfrak{sl}(2)$ these tests do apply. At $m=5$ the space of equivariant maps has dimension $15$, less than the number $24$ of chains. The chains are linearly dependent from $m=5$ onwards, since five is the minimal degree of a Lie identity of $\mathfrak{sl}(2)$. The ranks at $m=2,\ldots,8$ are $1,\ 2,\ 6,\ 14,\ 36,\ 90,\ 232$, the codimensions of the weak identities of $(\mathrm{End}\,\mathfrak{sl}(2),\mathrm{ad}\,\mathfrak{sl}(2))$ (lemma 3.3, theorem 3.7 and proposition 3.8 in~\cite{Domokos:2020cocharacters}). At $m=5$ the relation space is $S^{(3,1,1)}\oplus S^{(2,1^3)}$. The four-dimensional summand corresponds to the standard identity of every three-dimensional Lie algebra, while the six-dimensional summand corresponds to an identity specific to $\mathfrak{sl}(2)$. At $N_c=3$ the multilinear identity of the Lie algebra itself first appears at eight soft gluons, or nine gluons in all. The familiar overcompleteness of the trace basis beyond $N_c$ gluons~\cite{Dittner:1972hm,Cvitanovic:1976am,Keppeler:2012ih} concerns products of fundamental generators and already sets in at four gluons.

\section{Structure of the attachment weights}\label{app-A-weights}

This appendix proves the properties of the attachment weights $\omega_k$ stated in \S\,\ref{sec-kernels}. Appendix~\ref{app-theta-matrix} identifies $\Theta$ as a web mixing matrix. Appendix~\ref{app-kernel-character} treats the infinitesimal-character property, the rank of the permuted family, the cyclic sums and the deformation of the cut sum. We then derive the residues and limits (appendix~\ref{A-appB-residues}), determine the Newton polytope and prove primitivity of the numerator $N_k$ (appendix~\ref{app-newton-polytope}), and discuss numerical evaluation (appendix~\ref{app-evaluation}). The proofs use only the single-line logarithm of \S\,\ref{sec-A3} --- the ordered attachment weights \eqref{def-x-and-E}, their simplex representation \eqref{simplex} and the cut formula \eqref{cut-formula} --- and the shuffle relation~\eqref{shuffle-general}, with the notation \eqref{E-notation} and the conventions of appendix~\ref{app-A-pbw}. Neither the number of hard lines nor the multiplicity of the current enters the proofs.

\subsection{The first Eulerian idempotent and web mixing matrices}
\label{app-theta-matrix}

Section~\ref{sec-sev-exponent} derives the matrix $\Theta$ of the first Eulerian idempotent $E$ on multilinear words, equations~\eqref{theta-matrix-def}--\eqref{theta-matrix}. Appendix~\ref{app-lie-part} obtains the coefficient~\eqref{descent-coefficient} by counting words. The same count appears in lemma 3.14 and the proof of theorem 3.11 in~\cite{Reutenauer:1993}. There the alternating binomial series is summed with the linear form $x^j\mapsto\int_{-1}^{0}x^j\,dx$ in place of $\frac1p=\int_0^1t^{p-1}dt$ (corollary 3.16 there). The bracket form \eqref{eulerian-idempotent}, with its coefficients $(-1)^{d}/(k^2\binom{k-1}{d})$, represents the same element. The word form is a Lie polynomial (lemma 5 in~\cite{Solomon:1968}, by Friedrichs' criterion). The left-normed bracketing of a Lie polynomial of degree $k$ returns it $k$ times, by the Dynkin--Specht--Wever theorem~\cite{Dynkin:1947,Dynkin:1949,Specht:1948,Wever:1949} (theorem 1.4(v) in~\cite{Reutenauer:1993} for the right-normed bracketing; section 1.6.6 there, after~\cite{Baker:1905}, for the left-normed form used here). Bracketing the word form and dividing by $k$ therefore gives \eqref{eulerian-idempotent}, which is how Solomon relates his two forms (lemma 6 in~\cite{Solomon:1968}).

\vskip 3pt
Four properties of $\Theta$ are used in \S\,\ref{sec-kernels} and appendix~\ref{app-kernel-character}. First, $\Theta^2=\Theta$. By \eqref{theta-matrix-def}, $\Theta$ is the matrix of $E$ on the multilinear component in the word basis, so the matrix of a composition is the product of the matrices; and $E_k$ is idempotent, since the first Eulerian idempotent is a Lie idempotent of $\mathbb{Q}[\mathfrak{S}_k]$ (theorem 8.16 in~\cite{Reutenauer:1993}, (8.4.3) there). Second, $\operatorname{Tr}\,\Theta=(k-1)!$. On the diagonal $\pi=\sigma^{-1}\sigma=\mathrm{id}$ has no descent, so every diagonal entry in \eqref{theta-matrix} is $1/k$ and the trace is $k!/k$, as for any Lie idempotent (theorem 8.14 and lemma 8.4 in~\cite{Reutenauer:1993}). Third, $\mathrm{rank}\,\Theta=\operatorname{Tr}\,\Theta=(k-1)!$, the dimension of the multilinear part of the free Lie algebra, because an idempotent matrix over $\mathbb{Q}$ is diagonalizable with eigenvalues $0$ and $1$. Fourth, every row and every column sums to zero for $k\ge2$. Since \eqref{theta-matrix} depends on $\sigma$ and $\sigma'$ only through $\pi=\sigma^{-1}\sigma'$, and $\pi$ runs over $\mathfrak{S}_k$ either way, all these sums equal $\sum_{\pi}(-1)^{d(\pi)}/[k\binom{k-1}{d(\pi)}]$. That number is the sum of the word-basis coefficients of $E(A_1\cdots A_k)$, a Lie polynomial for $k\ge2$, and the coefficients of a commutator sum to zero.

\vskip 3pt
The commutative subalgebra of $\mathbb{Q}[\mathfrak{S}_k]$ containing~\eqref{theta-matrix} is spanned by the Eulerian idempotents, equivalently by the sums of permutations with a given number of descents. At each $k$ it is the {\it F-ordering algebra} (section 11 in~\cite{MielnikPlebanski:1970}), whose minimal idempotents are the ordering operators $L^j$, with $L^1=E_k$. Both the ambient algebra of permutors and the F-orderings go back to~\cite{Bialynicki-Birula:1969qvk} (section 10 in~\cite{MielnikPlebanski:1970}, section 2 in~\cite{NovelliThibon:2012}). For $k=3$, in the lexicographic basis $123,132,213,231,312,321$,
\begin{align}\label{theta-matrix-3}
\Theta \,=\, \frac{1}{6}
\begin{pmatrix}
\phantom{-}2 & -1 & -1 & -1 & -1 & \phantom{-}2\\
-1 & \phantom{-}2 & -1 & \phantom{-}2 & -1 & -1\\
-1 & -1 & \phantom{-}2 & -1 & \phantom{-}2 & -1\\
-1 & \phantom{-}2 & -1 & \phantom{-}2 & -1 & -1\\
-1 & -1 & \phantom{-}2 & -1 & \phantom{-}2 & -1\\
\phantom{-}2 & -1 & -1 & -1 & -1 & \phantom{-}2
\end{pmatrix}.
\end{align}

\vskip 5pt
{\it Web mixing matrices.} Consider the web $(1,1,\ldots,1,k)$ in which $k$ gluons attach to a common Wilson line and each connects to a separate line. Its mixing matrix is the first Eulerian idempotent, as stated by (5.104) in~\cite{Brandhuber:2026dkd}. To fix the permutation convention in~\eqref{omega-chamber}, let $D_\pi$ denote the diagram with attachments ordered as $\pi$ along the common line. Theorem 6.8 in~\cite{Dukes:2013wa} gives the entry for $D_\pi,D_\sigma$ as $(-1)^{\mu-1}/[k\binom{k-1}{\mu-1}]$, where $\mu=\mathrm{minimal}(\pi,\sigma)$ counts the left-to-right passes over $\pi$ needed to read the letters in order $\sigma$.

{\it (i) Relative permutation.} A new pass starts whenever the next letter lies to the left of the previous one in $\pi$, a descent of $\pi^{-1}(\sigma_1),\pi^{-1}(\sigma_2),\ldots$. Thus $\mu-1=d(\pi^{-1}\sigma)$ for every $\pi$, which gives~\eqref{theta-matrix} with $(\sigma,\sigma')\to(\pi,\sigma)$. For the equivalent ascent convention and the matrices through $k=4$ see (37), (47), (50) and (51) in~\cite{Dukes:2013gea}. The $k=3$ case also appears as (C.6) in~\cite{Gardi:2010rn} and (74) in~\cite{Gardi:2013ita}. Section 4.4 and table 2 in~\cite{Agarwal:2024srg} cover two to six loops.

{\it (ii) Orientation.} In the convention $W=\sum_{D,D'}F(D)R_{DD'}C(D')$ used in~\cite{Dukes:2013wa}, the row carries the kinematics and the column specifies the color factor. Thus $R=\Theta$. At $k=3$, a simultaneous permutation of rows and columns gives the lexicographic order in~\eqref{theta-matrix-3}. At $k=4$ the orientation matters. With the ordering used in~\cite{Dukes:2013gea}, equation~\eqref{theta-matrix} agrees entry by entry with equation~(51) there.

{\it (iii) Asymmetry.} Symmetry would require $(-1)^{d(\pi)}/\binom{k-1}{d(\pi)}=(-1)^{d(\pi^{-1})}/\binom{k-1}{d(\pi^{-1})}$ for every $\pi$. At $k=4$, $\pi=2413$ has $d(\pi)=1$ and $d(\pi^{-1})=2$. Appending the remaining letters in increasing order preserves both counts at larger $k$. The symmetry stated before (38) in~\cite{Dukes:2013gea} therefore holds only for $k\le3$, consistent with the explicit matrix (51) there.

The entries distinguish $\Theta$ from other Lie idempotents. For example, the Dynkin idempotent $\tfrac{1}{k}[A_1,\ldots,A_k]$, (8.4.2) in~\cite{Reutenauer:1993}, has the same rank, trace and row and column sums but differs from $E_k$ already at $k=3$.

\vskip 3pt
The same combinatorics that underlies $\Theta$ and the cut formula also governs the logarithm of the time-evolution operator. Its tree-level matrix elements carry Murua coefficients~\cite{Brandhuber:2025igz}, which can be computed by edge contractions (equation~(3.1) in~\cite{Guo:2026xaw}). These coefficients are sums over ordered set partitions with weights $(-1)^{p+1}/p$. For acyclic graphs they can also be expressed as sums over permutations with descent coefficients (equations~(1.9), (1.11) and theorems 6.4 and 6.6 in~\cite{Guo:2026hopf}). They are numbers multiplying graph integrals that carry the kinematics (equation~(1.4) there), whereas $\omega_k$ is itself a kinematic function. In the classical limit of a massive scalar line the coefficients $(-1)^{d}/[k\binom{k-1}{d}]$ weight the orderings of proper times,~(1.3)--(1.4) and (3.6) in~\cite{Brandhuber:2026dkd}, as $\Phi_k$ in \eqref{omega-laplace} weights the positions along the Wilson line. For webs the replica trick gives $\Theta$ ((3.9)--(3.13) in~\cite{Gardi:2010rn} and (2.9)--(2.13) in~\cite{Gardi:2011wa}). In $\mathbf{K}_i$ the same matrix acts on insertions of off-shell Berends--Giele blocks.

\subsection{The infinitesimal character and the deformation of the cut sum}
\label{app-kernel-character}

We derive the shuffle properties of $\omega_k$ by showing that $\omega$ is an infinitesimal character of the shuffle algebra. A deformation of the cut sum, equation~\eqref{omega-deformation}, then gives access to the residues and limits of the weights.

\vskip 5pt
{\bf The infinitesimal character.} Read the ordered attachment weight \eqref{def-x-and-E} as a linear form $\mathcal{E}$ on the free algebra spanned by the words in the block letters. Equip that algebra with deconcatenation as coproduct, so that the dual convolution of two forms is $(f\star g)(w)=\sum f(w')g(w'')$ over the splittings of $w$ into a prefix and a suffix. Equation~\eqref{shuffle-general} says precisely that $\mathcal{E}$ is a {\it character} of the shuffle algebra: it is multiplicative for the shuffle product. Its convolution logarithm
\begin{align}\label{omega-log-star}
\omega \,=\, \log_{\star}\mathcal{E} \,=\, \sum_{p\ge1}\frac{(-1)^{p-1}}{p}\,
\big(\mathcal{E}-1_{\star}\big)^{\star p}\,,
\qquad 1_{\star}(w)=\delta_{w,\emptyset}\,,
\end{align}
is then an {\it infinitesimal} character: it annihilates every shuffle of two nonempty words. Evaluated on a word of length $k$, the $p$-th convolution power in \eqref{omega-log-star} is the sum of the products of $\mathcal{E}$ over the pieces of the $\binom{k-1}{p-1}$ cuts of the word into $p$ consecutive nonempty pieces. So \eqref{omega-log-star} {\it is} the cut formula~\eqref{cut-formula}. The annihilation of shuffles is the additivity of the logarithm of a multiplicative map, which on the shuffle of two nonempty words is \eqref{omega-shuffle}. Equivalently, $\omega$ is the coefficient function of the logarithm of the series $\sum_w\mathcal{E}(w)\,w$, which is a Lie series by Ree's theorem (appendix~\ref{app-shuffle}; condition (iii) of theorem 3.2 in~\cite{Reutenauer:1993} implying condition (i)).
Conversely, the inverse of the cut formula, which recovers the ordered attachment weights $\mathcal{E}$ from a table of the $\omega_k$, is the exponential in the same convolution,
\begin{align}\label{E-exp-omega}
\mathcal{E} \,=\, \exp_{\star}\omega\,.
\end{align}

The proofs below use the dual form of Ree's theorem~\cite{Ree:1958} for polynomials. Take the scalar product in which words are orthonormal. A homogeneous polynomial in the free algebra is a Lie polynomial if and only if it is orthogonal to every shuffle of two nonempty words (proposition 2.1 in~\cite{Frost:2019fjn}; condition (iv) of theorem 3.1 in~\cite{Reutenauer:1993} for series and section 3.5.1 there for polynomials). Dually, those shuffles span the annihilator of the multilinear part of the free Lie algebra, a subspace of dimension $k!-(k-1)!$ in degree $k$ (the remark following theorem 3.1 in~\cite{Reutenauer:1993} and, in the multilinear component, the second proof of theorem 8.3 there).

\vskip 3pt
The convolution logarithm and exponential use deconcatenation and are independent of the product for which $\mathcal{E}$ is a character. The eikonal identity alone, namely the weight-zero Rota--Baxter property in~\eqref{RB-axiom}, identifies this product as the shuffle~\eqref{shuffle-general}. At nonzero weight the product would be the mixable shuffle, a quasi-shuffle product~\cite{Hoffman:1999} (theorem 2.5 and the proof of corollary 2.6 in~\cite{EbrahimiFardGuo:2006}), with contraction terms in \eqref{omega-shuffle}.

\vskip 5pt
{\bf Rank and cyclic sums.} Section~\ref{sec-weights-family} derives four properties from~\eqref{omega-shuffle}. Reversal symmetry follows because the antipode of the shuffle algebra is signed word reversal (proposition 1.10 in~\cite{Reutenauer:1993} and section 1.5 there for the Hopf structure with the shuffle as product and the same antipode). The other three properties are vanishing on the diagonal, vanishing of the cyclic sums and the bound $(k-1)!$ on the rank of the permuted family. The last two results also use the chamber form~\eqref{omega-chamber}. Below we show that the rank attains its bound and derive the cyclic sums directly from the commutator subspace of the free algebra, without invoking the shuffle relation.

\vskip 5pt
{\bf The rank is saturated.} The span of the $k!$ permuted attachment weights is exactly $(k-1)!$-dimensional at every $k$, and the shuffles span the space of constant linear relations among the weights. The proof interprets the chamber form~\eqref{omega-chamber} as a projection in the basis of ordered weights and proceeds in three steps.

\vskip 3pt
(i) {\it The $k!$ ordered attachment weights are linearly independent.} By the simplex representation \eqref{simplex}, with the integration variables renamed so that the argument $y_j$ always multiplies $u_j$,
\begin{align}\label{chamber-laplace-pair}
\mathcal{E}\big(y_{\pi_1},\ldots,y_{\pi_k}\big) \,=\, \int_{[0,\infty)^{k}}\!\! d^{k}u\;
e^{-\sum_j y_ju_j}\;\mathbf{1}\big[u_{\pi_1}>\cdots>u_{\pi_k}>0\big]\,,
\end{align}
that is, $\mathcal{E}(y_\pi)$ is the Laplace transform of the indicator of the open chamber $u_{\pi_1}>\cdots>u_{\pi_k}>0$ of $(0,\infty)^{k}$. The $k!$ chambers are disjoint and each has positive measure, so their indicators are linearly independent as functions on $(0,\infty)^k$. Their Laplace transforms converge absolutely for $\mathrm{Re}\,y_j>0$. In this domain the transform determines a bounded measurable function almost everywhere. A linear combination of the indicators with zero transform thus vanishes almost everywhere and hence identically on the open chambers. The $k!$ functions $\mathcal{E}(y_\pi)$ are therefore linearly independent.

\vskip 3pt
(ii) {\it The coefficients form the columns of $\Theta$.} Permute the arguments in \eqref{omega-chamber} by $\sigma$. The ordering multiplying $\mathcal{E}$ becomes $\sigma'=\sigma\pi$, and the coefficient $\Theta_{\pi,\mathrm{id}}$ becomes $\Theta_{\sigma^{-1}\sigma',\mathrm{id}}$. By \eqref{theta-matrix} this depends on $\sigma$ and $\sigma'$ only through $d\big((\sigma^{-1}\sigma')^{-1}\big)=d({\sigma'}^{-1}\sigma)$ and is therefore the entry $\Theta_{\sigma'\sigma}$:
\begin{align}\label{omega-chamber-matrix}
\omega_k\big(y_{\sigma_1},\ldots,y_{\sigma_k}\big) \,=\, \sum_{\sigma'\in\mathfrak{S}_k}
\Theta_{\sigma'\sigma}\;\mathcal{E}\big(y_{\sigma'}\big)\,.
\end{align}
By (i) the $\mathcal{E}(y_{\sigma'})$ are a basis of their span, in which the coordinate vector of $\omega_k(y_\sigma)$ is the column $\sigma$ of $\Theta$. The span of the $k!$ permuted attachment weights is thus the column space of $\Theta$, of dimension $\mathrm{rank}\,\Theta=\operatorname{Tr}\,\Theta=(k-1)!$ because $\Theta$ is idempotent (appendix~\ref{app-theta-matrix}).

\vskip 3pt
(iii) {\it The relations are exactly the shuffles.} By \eqref{omega-chamber-matrix} and (i), a constant linear relation $\sum_\sigma c_\sigma\,\omega_k(y_\sigma)=0$ is a vector of $\ker\Theta$, so the relations form a space of dimension exactly $k!-\mathrm{rank}\,\Theta=k!-(k-1)!$. The shuffle relations~\eqref{omega-shuffle}, taken over every pair of complementary nonempty words in every internal order, lie in that space. They span the annihilator of the multilinear part of the free Lie algebra, which has the same dimension. Thus the shuffles exhaust the constant linear relations among these rational functions. $\square$

\vskip 3pt
The linear independence in step (i) uses the disjointness and positive measure of the $k!$ open chambers in $(0,\infty)^k$.

\vskip 5pt
{\bf Cyclic sums.} The cyclic sum vanishes as an identity of rational functions,
\begin{align}\label{omega-cyclic-sum}
\sum_{j=0}^{k-1}\omega_k\big(y_{1+j},y_{2+j},\ldots,y_{k+j}\big) \,=\, 0\,,
\qquad\qquad k\ge2\,,
\end{align}
the indices read modulo $k$. By \eqref{omega-chamber-matrix} the coordinate vector of $\omega_k(y_\sigma)$ in the basis $\{\mathcal{E}(y_{\sigma'})\}$ is the column $\sigma$ of $\Theta$. The cyclic sum is therefore $\sum_{\sigma'}\big[\sum_j\Theta_{\sigma',\zeta^{j}}\big]\mathcal{E}(y_{\sigma'})$, with $\zeta$ the cyclic shift $l\mapsto l+1$. By \eqref{theta-matrix}, $\Theta_{\sigma',\zeta^j}=c_{{\sigma'}^{-1}\zeta^j}$ with $c_\pi=\Theta_{\mathrm{id},\pi}=(-1)^{d(\pi)}/[k\binom{k-1}{d(\pi)}]$ the word-basis coefficients of $E_k$, and the words of ${\sigma'}^{-1}\zeta^{j}$, $j=0,\ldots,k-1$, are the $k$ cyclic rotations of the word of ${\sigma'}^{-1}$. It suffices that {\it the coefficients of a homogeneous Lie polynomial of degree at least two sum to zero over every cyclic class of words.} Such a polynomial lies in the commutator subspace of the free algebra, which is spanned by the elements $uv-vu$ with $u$ and $v$ words. The words $uv$ and $vu$ are cyclic rotations of one another, so every spanning element, and hence every element of the commutator subspace, has vanishing sums over every cyclic class. $\square$

\vskip 3pt
The cyclic sum is not an independent relation. The cyclic-sum vector $\sum_j\zeta^{j}\in\mathbb{Q}[\mathfrak{S}_k]$ pairs to zero with the coefficient function of {\it every} Lie polynomial, so it lies in the annihilator of the multilinear part of the free Lie algebra, which the shuffles of two nonempty words span. It is therefore a combination of shuffle relations at every $k$; at $k=3$, $(1\,\text{\rm shuffle}\,23)+(12\,\text{\rm shuffle}\,3)-(13\,\text{\rm shuffle}\,2)$ is the cyclic sum. The same follows from lemma 8.5 in~\cite{Reutenauer:1993}, which gives $\zeta_k^{\,p}\equiv(-1)^p\sum_{k>i_p>\cdots>i_1\ge1}\zeta_{i_p}\cdots \zeta_{i_1}$ modulo the span of the shuffles, with $\zeta_i$ the cycle $(1\,2\cdots i)$. Summed over $p=0,\ldots,k-1$, the left side is the cyclic-sum vector and the right side is $(1-\zeta_{k-1})\cdots(1-\zeta_2)(1-\zeta_1)$, which vanishes because $\zeta_1=1$.

\vskip 5pt
{\bf The deformation of the cut sum.}
Let $\mathsf{M}$ be the strictly upper-triangular $(k{+}1)\times(k{+}1)$ matrix of interval weights, $\mathsf{M}_{ab}=\mathcal{E}(y_{a+1},\ldots,y_b)$ for $0\le a<b\le k$ and zero otherwise, so that $(\mathsf{M}^p)_{0k}$ is the sum over the cuts of the word $y_1\cdots y_k$ into $p$ pieces. Then \eqref{cut-formula} is the $(0,k)$ entry of $\log(1+\mathsf{M})$. Resolving the logarithm into an integral,
\begin{align}\label{omega-deformation}
\omega_k \,=\, \int_0^1\! Q_k(x)\,dx\,,
\qquad
Q_k(x) \,=\, \big[\mathsf{M}(1+x\mathsf{M})^{-1}\big]_{0k} \,=\, \sum_{p=1}^{k}(-x)^{p-1}\,(\mathsf{M}^{p})_{0k}\,,
\end{align}
a polynomial in $x$ of degree exactly $k-1$ whose value at $x=1$ is the alternating cut sum and whose integral over the unit interval supplies the $1/p$. The same $\int_0^1$ device produces the Solomon coefficient \eqref{descent-coefficient}, applied there to a word coefficient rather than to the cut formula.

\vskip 5pt
{\bf The continuous cut form.}
An intermediate representation between the cut formula and the chamber form allows us to compare $\omega_k$ with the kernels of the Magnus expansion (\S\,\ref{sec-weights-family}). Insert the simplex representation \eqref{simplex} into every factor of the cut formula~\eqref{cut-formula}, and let $u_j$ be the position of the $j$-th insertion along the line. A cut orders positions within each piece but imposes no ordering between pieces. With $C\subseteq\{1,\ldots,k-1\}$ its set of cut positions and $\vartheta$ the step function, it contributes the $k-1-|C|$ step functions of the positions it does {\it not} cut, and
\begin{align}\label{omega-continuous-cut}
\omega_k(y_1,\ldots,y_k) \,=\, \int_{[0,\infty)^{k}}\!\! d^{k}u\;e^{-\sum_jy_ju_j}\;\Phi_k(u)\,,
\qquad
\Phi_k(u) \,=\!\!\!\sum_{C\subseteq\{1,\ldots,k-1\}}\!\!\!\frac{(-1)^{|C|}}{|C|+1}
\prod_{j\notin C}\vartheta\big(u_j-u_{j+1}\big)\,.
\end{align}
Here we have replaced the eikonal denominators in~\eqref{cut-formula} by their integral representations. The $p$ pieces of a cut correspond to the $p=|C|+1$ maximal chains of surviving constraints. The integral kernel $\Phi_k$, of which $\omega_k$ is the Laplace transform, appears as a sum over cuts, and on each chamber it collapses to the descent function in \eqref{omega-laplace}. On the region $u_{\pi_1}>\cdots>u_{\pi_k}$ a cut survives only if it cuts at every {\it ascent} of the sequence $(u_1,\ldots,u_k)$, where the step function would vanish; the descents may be cut or not. With $\alpha$ ascents that leaves $\sum_{p=\alpha+1}^{k}[(-1)^{p-1}/p]\binom{k-1-\alpha}{p-1-\alpha}$, which is \eqref{descent-coefficient} once again and equals $(-1)^{\alpha}/[k\binom{k-1}{\alpha}]$. Thus $\Phi_k$ takes this constant value throughout the corresponding region among the $k!$ possible orderings. Integrating region by region returns \eqref{omega-chamber} a second time, with no appeal to Solomon's descent formula~\eqref{theta-matrix}, only to the binomial identity~\eqref{descent-coefficient}.

\vskip 5pt
{\bf The deformation in chamber form.} The same $\int_0^1dx$ that produces \eqref{omega-deformation} from \eqref{cut-formula} deforms the chamber form \eqref{omega-chamber} and the Laplace form \eqref{omega-laplace}. Read \eqref{omega-continuous-cut} with $(-1)^{|C|}/(|C|+1)$ replaced by $(-x)^{|C|}$, which is what $Q_k(x)=\sum_p(-x)^{p-1}(\mathsf{M}^{p})_{0k}$ is, cut by cut. Collapsing on a chamber as there, a cut survives if and only if it cuts at every ascent, and the remaining $k-1-\alpha$ positions are free, each contributing $1$ or $-x$:
\begin{align}\label{G-chamber}
Q_k(x;y_1,\ldots,y_k) \,&=\, \sum_{\pi\in\mathfrak{S}_k}
(-x)^{d(\pi^{-1})}\,(1-x)^{k-1-d(\pi^{-1})}\;\mathcal{E}\big(y_\pi\big)
\nonumber\\*[0.3em]
\,&=\, \int_{[0,\infty)^k}\!\!d^ku\;e^{-\sum_jy_ju_j}\;
(-x)^{\alpha(u)}\,(1-x)^{k-1-\alpha(u)}\,,
\end{align}
with $\alpha(u)$ the number of ascents of $(u_1,\ldots,u_k)$. Averaging over $x\in[0,1]$ gives $\int_0^1(-x)^{\alpha}(1-x)^{k-1-\alpha}dx=(-1)^{\alpha}/[k\binom{k-1}{\alpha}]$ and returns \eqref{omega-chamber}. Reversing the order of the arguments relabels $u_j\mapsto u_{k+1-j}$ and turns ascents into descents, $\alpha\mapsto k-1-\alpha$, which is the exchange $x\leftrightarrow1-x$:
\begin{align}\label{G-reversal}
Q_k\big(x;y_k,\ldots,y_1\big) \,=\, (-1)^{k-1}\,Q_k\big(1-x;y_1,\ldots,y_k\big)\,,
\end{align}
the reversal symmetry refined to the deformation; averaging over $x\in[0,1]$ gives back the first of \eqref{omega-symmetries}. At equal arguments the two argument lists coincide, so $Q_k(x)=(-1)^{k-1}Q_k(1-x)$: for even $k$ the deformation is {\it odd} about $x=\tfrac12$.

\subsection{Residues and limits}
\label{A-appB-residues}

We study the residues of the attachment weights at the poles $Y_{a,b}=0$ and their behavior in three regimes. One argument may be much smaller or much larger than the others, the arguments may form a strict hierarchy, or all arguments may be nearly equal.
The deformation $Q_k$ defined in~\eqref{omega-deformation} gives the residues at the internal poles and the large-argument limit. The cut sum~\eqref{cut-formula} gives the soft and hierarchical limits. For nearly equal arguments, the shuffle relation~\eqref{omega-shuffle} determines the linear term up to a constant $\kappa_k$, which we obtain from the cut sum. A residue at $Y_{a,b}=0$ means the coefficient of $1/Y_{a,b}$ at a {\it generic} point of that hyperplane, where all the other pole factors are nonzero. The identities hold at generic arguments and are used as identities of rational functions, not as statements about a kinematic limit. In particular, the pole need not lie in the physical region. There the arguments are the $x_{iB}$, and no $Y_{a,b}$ vanishes unless every gluon of the blocks $B_a,\ldots,B_b$ becomes collinear to a massless hard line (\S\,\ref{sec-full-properties}).

\vskip 5pt
{\bf The flag residue.} An iterated residue taken in $y_k,y_{k-1},\ldots,y_1$, in that order, at the partial sums belonging to a fixed cut annihilates every cut term but one. With the integrality step that follows, this gives a second proof, which does not use the hierarchy limit, that the constant in \eqref{omega-denominator} is minimal; the first is the primitivity of $N_k$ (appendix~\ref{app-newton-polytope}). Index the denominator factors of a cut term by positions: let $C$ be a cut of the word $y_1\cdots y_k$ into $p$ consecutive nonempty pieces, and for a position $j$ let $s_C(j)$ be the first position of the piece of $C$ containing $j$. The cut term in \eqref{cut-formula} belonging to $C$ is then
\begin{align}\label{cut-term-by-position}
\frac{(-1)^{p-1}}{p}\;\prod_{j=1}^{k}\frac{1}{Y_{s_C(j),\,j}}\,,
\end{align}
one factor per position, and the map $C\mapsto s_C$ is injective because the positions at which $s_C(j)=j$ determine the cut.

\vskip 3pt
{\it One cut survives.} Fix a cut $C_0$, with $|C_0|$ cut points and hence $|C_0|+1$ pieces. Take the iterated residue in $y_k$, then $y_{k-1}$, and so on down to $y_1$, with the residue in $y_j$ taken at $Y_{s_{C_0}(j),\,j}=0$. Then every cut term other than the one belonging to $C_0$ is annihilated, and the flag returns
\begin{align}\label{flag-value}
\mathrm{Res}_{\,y_1}\cdots\mathrm{Res}_{\,y_k}\;\omega_k \,=\, \frac{(-1)^{|C_0|}}{|C_0|+1}\,.
\end{align}

\vskip 3pt
{\it Proof.} By \eqref{cut-term-by-position} the only denominator factor of the term of a cut $C$ that contains $y_k$ is $Y_{s_C(k),k}$. If $s_C(k)\neq s_{C_0}(k)$, that term is regular on the hyperplane $Y_{s_{C_0}(k),k}=0$, so its residue there vanishes. If $s_C(k)=s_{C_0}(k)$, the pole is simple with unit derivative, $\partial Y_{a,k}/\partial y_k=1$, so the residue removes that factor and substitutes $y_k=-(y_{s_{C_0}(k)}+\cdots+y_{k-1})$ into the others, which do not contain $y_k$ and are untouched. Repeating on $y_{k-1},\ldots,y_1$ leaves the terms with $s_C=s_{C_0}$, i.e.\ the term of $C_0$ alone, stripped of all $k$ of its factors, with the prefactor in \eqref{cut-term-by-position}. $\square$

\vskip 5pt
{\bf Integrality along the flag.} Equation~\eqref{flag-value} gives the {\it value} of the flag residue on the cut form \eqref{cut-term-by-position}. To prove minimality of the constant, we must show that the same flag, applied to $\omega_k$ written over the common denominator, returns an {\it integer} whenever the numerator is integral. The poles along the flag are simple. By the proof of \eqref{flag-value} the residue in $y_k$ leaves only the terms for cuts that agree with $C_0$ at position $k$, each with its $y_k$-dependent denominator factor removed. The remaining denominator of each term is a product of $k-1$ pairwise distinct consecutive partial sums. The same holds at every later step. Even so, iterated residues at simple poles can be fractional. For instance, $\mathrm{Res}_{x=0}\mathrm{Res}_{y=0}\,1/[y(2x{-}y)]=\tfrac12$, because the second factor carries its dominant variable with coefficient $2$, and it is that coefficient which must be controlled. 

Writing all terms over a common denominator can also obscure the pole order. At $k=3$ take the all-singleton cut, for which the flag variables are the arguments themselves. Then $\prod_{a\le b}Y_{a,b}$ in \eqref{omega-denominator} is $y_1y_2y_3(y_1{+}y_2)(y_2{+}y_3)(y_1{+}y_2{+}y_3)$, and after $\mathrm{Res}_{y_3=0}$ the surviving product $y_1y_2^{2}(y_1{+}y_2)^{2}$ is no longer square-free; the numerator supplies the cancellation down to $\mathrm{Res}_{y_3=0}\omega_3=(2y_1{-}y_2)/[6\,y_1y_2(y_1{+}y_2)]$, with its simple pole at $y_2=0$.

\vskip 3pt
A change of variables supplies the integrality. Take as coordinates the {\it flag variables}
\begin{align}\label{flag-variables}
\psi_j \,\equiv\, Y_{s_{C_0}(j),\,j} \,=\, y_{s_{C_0}(j)}+\cdots+y_j\,,
\qquad\qquad j=1,\ldots,k\,,
\end{align}
the $k$ partial sums at which the flag residues are taken, one per position. Since $\psi_j$ involves no argument of index above $j$ and carries $y_j$ with coefficient one, the substitution $y\mapsto\psi$ is triangular with unit diagonal: it is integral, has determinant one, and its inverse is integral. Two things follow. First, since $\partial\psi_j/\partial y_j=1$ and $\psi_j=0$ is the locus of the residue in $y_j$, that residue is the residue in $\psi_j$ at $\psi_j=0$: the flag is the iterated residue at $\psi_k=0$, then $\psi_{k-1}=0$, and so on to $\psi_1=0$. Second, every partial sum is a $\{0,\pm1\}$-combination of the $\psi_j$. Write $P_j=y_1+\cdots+y_j$ for the prefix sums, $e_t$ for the last position of the $t$-th piece of $C_0$, and $t$, $t'$ for the pieces containing the positions $b$ and $a-1$. Then $P_j=\psi_j+\sum_{u<t}\psi_{e_u}$ for $j$ in the $t$-th piece, hence
\begin{align}\label{flag-interval-form}
Y_{a,b} \,=\, P_b-P_{a-1} \,=\, \psi_b \,-\, \psi_{a-1} \,+\!\!\!\sum_{t'\le u<t}\!\!\! \psi_{e_u}\,,
\qquad\qquad \psi_0\equiv0\,,
\end{align}
with every coefficient $+1$, $-1$ or zero, the last only in the single case $a-1=e_{t'}$, where $-\psi_{a-1}$ cancels the term $u=t'$ of the sum. For $a=1$ read $t'=1$ and $\psi_0=0$, so that $Y_{1,b}=\psi_b+\sum_{u<t}\psi_{e_u}$.

\vskip 3pt
Now expand in the iterated Laurent series in which $\psi_k$ is infinitesimal with respect to $\psi_{k-1}$, and so on up to $\psi_1$, the order in which the flag takes its residues. Each form \eqref{flag-interval-form} is dominated there by its term of lowest index $j_0$, whose coefficient is $\pm1$ and which no other term of that form shares. Its inverse is therefore $\pm\psi_{j_0}^{-1}(1+\kappa)^{-1}$, with $\kappa$ a $\{0,\pm1\}$-combination of the ratios $\psi_{j'}/\psi_{j_0}$, $j'>j_0$, and $(1+\kappa)^{-1}=\sum_{n\ge0}(-\kappa)^{n}$ has integer coefficients throughout; a coefficient $2$ on the dominant variable would already spoil this, as the example above shows. The product of the $k(k+1)/2$ inverted factors with an integral numerator therefore has integer coefficients, and the iterated residue --- the coefficient of $(\psi_1\psi_2\cdots\psi_k)^{-1}$ --- is an integer. Hence if an integer $\mathcal{Q}$ clears the coefficients of $\big(\prod_{a\le b}Y_{a,b}\big)\omega_k$, the flag residue of $\mathcal{Q}\,\omega_k$ is, by \eqref{flag-value}, the integer $(-1)^{|C_0|}\mathcal{Q}/(|C_0|+1)$. Since $|C_0|+1$ takes every value from $1$ to $k$ as $C_0$ ranges over the cuts, $\mathrm{lcm}(1,\ldots,k)$ divides $\mathcal{Q}$: every $1/p$ with $p\le k$ genuinely survives in $\omega_k$, and the constant in \eqref{omega-denominator} is minimal. This gives a second proof of step (ii) in~\eqref{omega-denominator}, independent of the hierarchy limit. The residue factorization below supplies step (iii).

\begin{enumerate}[leftmargin=1.6em,itemsep=0.15em,topsep=0.2em]
\item {\it Residues at the internal poles.} At a partial sum $Y_{a,b}=0$ with $(a,b)\ne(1,k)$,
\begin{align}\label{omega-residue-internal}
\mathrm{Res}_{\,Y_{a,b}=0}\;\omega_k \,=\, \mathcal{E}(y_a,\ldots,y_{b-1})
\int_0^1\!(-x)^{[a>1]}\,(1-x)^{[b<k]}\;
Q_{a-1}\big(x;y_{<a}\big)\,Q_{k-b}\big(x;y_{>b}\big)\;dx\,,
\end{align}
evaluated on the locus, with $Q_0=1$ and $[P]=1$ if $P$ holds and $0$ otherwise: the residue factorizes into two deformations glued by the $x$-integral. In general this gives no simple product of lower-grade weights (see the $k=3$ example in \S\,\ref{sec-weights-properties}). Only the outermost pole collapses completely, $\mathrm{Res}_{\,Y_{1,k}=0}\,\omega_k=\mathcal{E}(y_1,\ldots,y_{k-1})$.

\end{enumerate}

\vskip 5pt
{\bf The residue factorization.} Equation~\eqref{omega-residue-internal} is read off the deformation \eqref{omega-deformation} rather than off the cut sum. Fix an internal partial sum $Y_{a,b}$, $(a,b)\neq(1,k)$, and set it to zero. The entries of the interval matrix $\mathsf{M}$ singular there are those $\mathsf{M}_{cd}=\mathcal{E}(y_{c+1},\ldots,y_d)$ whose interval $(c+1,d)$ contains the whole of $(a,b)$ and begins at $a$, i.e.\ $c=a-1$ and $d\ge b$: $\mathcal{E}(y_{c+1},\ldots,y_d)$ contains the factor $1/Y_{c+1,j}$ for each $j$ in the interval, and only $Y_{a,b}$ among these vanishes. The residue of $Q_k(x)=[\mathsf{M}(1+x\mathsf{M})^{-1}]_{0k}$ therefore cuts the matrix chain at that one entry. To its left stands the chain from $0$ to $a-1$, which is $Q_{a-1}(x)$ built from the arguments $y_{<a}$, up to the factor $(-x)$ supplied by one extra step of the resolvent when $a>1$. The residue of the singular entry $\mathsf{M}_{a-1,d}$ is $\mathcal{E}(y_a,\ldots,y_{b-1})\,\mathcal{E}(y_{b+1},\ldots,y_d)$ on the locus, whose second factor, present when $d>b$, is the first step of a chain from $b$ to $k$. To the right, the terms with $d=b$ and with $d>b$ together give $(1-x)\,Q_{k-b}(x)$ built from $y_{>b}$ when $b<k$, and $1$ when $b=k$. Integrating over $x$ gives \eqref{omega-residue-internal}. $\square$

\vskip 3pt
The shared integral need not split into a product of integrals. No partial sum cancels out of the denominator, which is step (iii) of the proof of \eqref{omega-denominator}. On the locus take two further residues, at the outermost partial sum $Y_{1,a-1}=0$ of the arguments to the left (when $a>1$) and at $Y_{b+1,k}=0$ of those to the right (when $b<k$). Only the one-piece cut of $Q_{a-1}$, respectively of $Q_{k-b}$, carries that pole, so these residues replace the two deformations by the $x$-independent factors $\mathcal{E}(y_1,\ldots,y_{a-2})$ and $\mathcal{E}(y_{b+1},\ldots,y_{k-1})$. The residues act on disjoint sets of arguments and commute with the $x$-integral. The remaining integral is nonzero, $\int_0^1(-x)^{[a>1]}(1-x)^{[b<k]}dx\in\{\tfrac12,-\tfrac12,-\tfrac16\}$. The outermost pole $Y_{1,k}$, excluded above, has the residue $\mathcal{E}(y_1,\ldots,y_{k-1})$, the case of the value $1$.

\begin{enumerate}[leftmargin=1.6em,itemsep=0.15em,topsep=0.2em,start=2]

\item {\it One gluon much softer.} For $k\ge2$, as the last argument vanishes, only the cuts whose last piece is the singleton $\{k\}$ are singular, and
\begin{align}\label{omega-soft-residue}
\lim_{y_k\to0}\;y_k\,\omega_k(y_1,\ldots,y_k) \,=\,
\sum_{p=1}^{k-1}\frac{(-1)^{p}}{p+1}\!\!\!\sum_{0=j_0<j_1<\cdots<j_p=k-1}\ \prod_{l=1}^{p}
\mathcal{E}\big(y_{j_{l-1}+1},\ldots,y_{j_l}\big)\,,
\end{align}
the same sum over cuts as \eqref{cut-formula}, one letter shorter, with the coefficient $(-1)^{p+1}/p$ replaced by $(-1)^{p}/(p+1)$. As a generating series, $\log(1+z)$ is replaced by $[\log(1+z)-z]/z$. For generic remaining arguments the residue is nonzero, so $\omega_k$ scales as $1/\tau$ when $y_k\propto\tau$. The residue in the first slot carries $(-1)^{p+1}/[p(p+1)]$, i.e.\ the series $(1+z^{-1})\log(1+z)-1$. The two residues are one statement, since the reversal symmetry \eqref{omega-symmetries} makes the first-slot residue $(-1)^{k+1}$ times the last-slot residue on the reversed word. For $k\ge3$ the ratios of the cut coefficients to those of $\omega_{k-1}$ depend on $p$, so by \eqref{flag-value} neither residue is proportional to $\omega_{k-1}$.
\item {\it One argument much larger.} The limit $\lim_{y_j\to\infty}y_j\,\omega_k$ is the same bilinear object as \eqref{omega-residue-internal} with the factors $-x$ and $1-x$ exchanged, \eqref{omega-large-weight-integrated}. In particular $\omega_k=O(1/y_j)$ in each argument separately, with a generically nonzero coefficient: its flag residue \eqref{large-weight-flag} is $(-1)^{k-1}/k$ for $j=1$ and $(-1)^{k}/[k(k-1)]$ otherwise. The falloff and the nonvanishing together fix the per-variable degrees \eqref{omega-degrees} and the leading coefficient \eqref{Nk-leading-coefficient} of $N_k$ in $y_j$; the Newton polytope gives a second route to the degrees (appendix~\ref{app-newton-polytope}).

\end{enumerate}

\vskip 5pt
{\bf The large-argument limit.} We use the deformation~\eqref{omega-deformation} to establish both parts of item 3.

\vskip 3pt
{\it The limit factorizes.} For every $j$ with $1\le j\le k$ and generic fixed values of the other arguments,
\begin{align}\label{omega-large-weight}
\lim_{y_j\to\infty}\;y_j\,Q_k\big(x;y_1,\ldots,y_k\big) \,=\,
(1-x)^{[j>1]}\,Q_{j-1}\big(x;y_{<j}\big)\;\newcdot\;(-x)^{[j<k]}\,Q_{k-j}\big(x;y_{>j}\big)\,,
\end{align}
with convergence coefficient by coefficient in $x$; consequently
\begin{align}\label{omega-large-weight-integrated}
\lim_{y_j\to\infty}\;y_j\,\omega_k \,=\, \int_0^1\!(1-x)^{[j>1]}\,(-x)^{[j<k]}\;
Q_{j-1}\big(x;y_{<j}\big)\,Q_{k-j}\big(x;y_{>j}\big)\;dx\,,
\end{align}
which is \eqref{omega-residue-internal} at $a=b=j$ with the factors $-x$ and $1-x$ exchanged.

\vskip 3pt
{\it Proof.} Expand $(\mathsf{M}^{p})_{0k}$ over the chains $0=i_0<i_1<\cdots<i_p=k$, $(\mathsf{M}^{p})_{0k}=\sum_{\rm chains}\prod_{t}\mathsf{M}_{i_{t-1},i_t}$ with $\mathsf{M}_{ab}=\prod_{i=a+1}^{b}1/Y_{a+1,i}$. The factors of $\mathsf{M}_{ab}$ that contain $y_j$ are the $Y_{a+1,i}$ with $a+1\le j\le i$. They are present only if $a+1\le j\le b$, and then there are $b-j+1$ of them, each asymptotic to $y_j$. So
\begin{align}\label{Muv-large-weight}
\mathsf{M}_{ab} \,=\, \mathcal{E}\big(y_{a+1},\ldots,y_{j-1}\big)\;y_j^{-(b-j+1)}\,
\big(1+O(1/y_j)\big)
\qquad (a+1\le j\le b)\,,
\end{align}
and $\mathsf{M}_{ab}$ does not depend on $y_j$ otherwise. The intervals $(i_{t-1}{+}1,i_t)$ of a chain partition $\{1,\ldots,k\}$, so exactly one step of a chain contains the position $j$, and it carries $y_j^{-(i_t-j+1)}$ with $i_t\ge j$. Every chain is therefore $O(1/y_j)$ --- which already gives $\omega_k=O(1/y_j)$, one cut term at a time --- and $y_j$ times it has a nonzero limit precisely when $i_t=j$, i.e.\ when the chain passes through the node $j$.

A chain through $j$ splits into a chain $0=i_0<\cdots<i_{p_1}=j$ and a chain $j=i_{p_1}<\cdots<i_p=k$, with $p_1\ge1$ and $p_2=p-p_1\ge0$. The first is built from the interval matrix $\mathsf{M}'$ of the arguments $y_1,\ldots,y_{j-1}$, except for its last step. By \eqref{Muv-large-weight} that step contributes $\mathcal{E}(y_{i_{p_1-1}+1},\ldots,y_{j-1})$, i.e.\ $\mathsf{M}'_{i_{p_1-1},j-1}$ when $i_{p_1-1}<j-1$ and $1$ when $i_{p_1-1}=j-1$. The second is built from the interval matrix $\mathsf{M}''$ of $y_{j+1},\ldots,y_k$. Summing over $i_{p_1-1}$,
\begin{align}
\lim_{y_j\to\infty}y_j\,(\mathsf{M}^{p})_{0k} \,=\!\!\sum_{p_1+p_2=p,\;p_1\ge1,\,p_2\ge0}\!\!
\Big[(\mathsf{M}'^{\,p_1})_{0,j-1}+(\mathsf{M}'^{\,p_1-1})_{0,j-1}\Big]\;(\mathsf{M}''^{\,p_2})_{jk}\,.
\end{align}
Now weight by $(-x)^{p-1}=(-x)^{p_1-1}(-x)^{p_2}$ and sum. For $j\ge2$ the two terms in the left bracket give
\[
\sum_{p_1\ge1}(-x)^{p_1-1}(\mathsf{M}'^{\,p_1})_{0,j-1}=Q_{j-1}(x)\quad\text{plus}\quad
\sum_{p_1\ge1}(-x)^{p_1-1}(\mathsf{M}'^{\,p_1-1})_{0,j-1}{=-x\,Q_{j-1}(x)}\,,
\]
with sum $(1-x)\,Q_{j-1}(x)$. At $j=1$ there is nothing to the left of the node: the only chain is $p_1=1$ with $i_0=0$, whose single step contributes the empty weight $1$ by \eqref{Muv-large-weight}, so the left factor is $1$. This is $(1-x)^{[j>1]}Q_{j-1}$ read with the convention $Q_0\equiv1$ in \eqref{omega-residue-internal}, a convention fixed here by the combinatorics rather than chosen. The right factor gives $\sum_{p_2\ge0}(-x)^{p_2}(\mathsf{M}''^{\,p_2})_{jk}=-x\,Q_{k-j}(x)$ for $j<k$ and $1$ for $j=k$. That is \eqref{omega-large-weight}. Both sides are polynomials in $x$ of degree at most $k-1$ with coefficients that converge, so the limit may be taken under $\int_0^1dx$, which gives \eqref{omega-large-weight-integrated}. $\square$

\vskip 3pt
{\it The limit does not vanish identically.} The right-hand side of \eqref{omega-large-weight-integrated} is a nonzero rational function of the $k-1$ remaining arguments, for every $k\ge2$ and every $j$.

\vskip 3pt
{\it Proof.} First, the flag residue applies to the deformation as it stands. $Q_n(x;z_1,\ldots,z_n)=\sum_C(-x)^{p(C)-1}\prod_{i}1/Y_{s_C(i),i}$ is the cut sum \eqref{cut-term-by-position} with $(-1)^{p-1}/p$ replaced by $(-x)^{p-1}$, and the proof of \eqref{flag-value} uses nothing about that prefactor. So the flag of the all-singleton cut --- the residue at $z_n=0$, then $z_{n-1}=0$, and so on to $z_1=0$ --- annihilates every cut term but the all-singleton one and returns its prefactor:
\begin{align}\label{flag-value-G}
\mathrm{Res}_{\,z_1}\cdots\mathrm{Res}_{\,z_n}\;Q_n(x;z_1,\ldots,z_n) \,=\, (-x)^{n-1}\,,
\qquad n\ge1\,,
\end{align}
and trivially $1$ for $n=0$. Second, the two factors in \eqref{omega-large-weight-integrated} depend on disjoint sets of arguments. The two flags, one in $y_{j-1},\ldots,y_1$ and one in $y_{k},\ldots,y_{j+1}$, therefore commute with each other and with the $x$-integral, and they reduce the integrand to a monomial in $x$. For $2\le j\le k-1$ it is $(1-x)(-x)\,(-x)^{j-2}(-x)^{k-j-1}=(1-x)(-x)^{k-2}$; for $j=k$ it is $(1-x)(-x)^{k-2}$ again; for $j=1$ it is $(-x)^{k-1}$. Hence
\begin{align}\label{large-weight-flag}
\mathrm{Res}\;\Big[\lim_{y_j\to\infty}y_j\,\omega_k\Big] \,=\,
\begin{cases}
\displaystyle\int_0^1(-x)^{k-1}dx \,=\, \frac{(-1)^{k-1}}{k}\,, & j=1\,,\\[1.1em]
\displaystyle\int_0^1(1-x)(-x)^{k-2}dx \,=\, \frac{(-1)^{k}}{k(k-1)}\,, & 2\le j\le k\,,
\end{cases}
\end{align}
which is nonzero for every allowed $j$. This nonzero iterated residue proves that the rational function does not vanish identically. $\square$

\vskip 3pt
{\it The degrees of \eqref{omega-degrees}.} For every $k$ and every $j$, $\deg_{y_j}N_k=j(k+1-j)-1$, and the coefficient of that top power is the polynomial
\begin{align}\label{Nk-leading-coefficient}
{\lim_{y_j\to\infty}\frac{N_k}{y_j^{j(k+1-j)-1}}} \,=\, \mathrm{lcm}(1,\ldots,k)\;
\Big[\lim_{y_j\to\infty}y_j\omega_k\Big]\;\prod_{\substack{1\le a\le b\le k\\ j\notin[a,b]}}Y_{a,b}\,.
\end{align}

\vskip 3pt
{\it Proof.} Write $\mathcal{Y}_k=\prod_{a\le b}Y_{a,b}$ and $d_j=\sharp\{(a,b):a\le j\le b\}=j(k+1-j)$. Each of the $d_j$ factors containing $y_j$ is monic of degree one in $y_j$, so $\mathcal{Y}_k=y_j^{d_j}\prod_{j\notin[a,b]}Y_{a,b}+(\text{lower order in }y_j)$. With $N_k=\mathrm{lcm}(1,\ldots,k)\,\omega_k\mathcal{Y}_k$, $\tilde d_j=\deg_{y_j}N_k$ and $N_k^{\rm top}$ the top coefficient, $y_j\,\omega_k\sim (N_k^{\rm top}/\mathrm{lcm})\,y_j^{\,\tilde d_j-d_j+1}/\prod_{j\notin[a,b]}Y_{a,b}$ as $y_j\to\infty$. By \eqref{omega-large-weight-integrated} the left side converges, so $\tilde d_j\le d_j-1$; by \eqref{large-weight-flag} the limit is a nonzero rational function of the remaining arguments, so $\tilde d_j=d_j-1$ and $N_k^{\rm top}$ is \eqref{Nk-leading-coefficient}. $\square$

\vskip 3pt
At $j=1$, \eqref{large-weight-flag} reproduces the leading coefficient $(-1)^{k-1}/k$ of the last-slot residue \eqref{omega-soft-residue}, as it must: the flag of the all-singleton cut sees only the all-singleton term of either, and both are the flag value \eqref{flag-value} of the all-singleton cut of $\omega_k$.

\begin{enumerate}[leftmargin=1.6em,itemsep=0.15em,topsep=0.2em,start=4]
\item {\it Any strict hierarchy.} Take $k$ positive arguments in a strict hierarchy, each much larger or much smaller than the next in a fixed pattern, and let $d=\sharp\{j<k:y_j\gg y_{j+1}\}$ be the number of descents of the resulting sequence. Then
\begin{align}\label{omega-strong-ordering}
\omega_k(y_1,\ldots,y_k) \,\longrightarrow\, \frac{(-1)^{d}}{k\,\binom{k-1}{d}}\;
\prod_{j=1}^{k}\frac{1}{y_j}\,,
\end{align}
{\it the same coefficient} as in \eqref{omega-chamber} and \eqref{omega-laplace}. The cut sum makes the origin of this coefficient transparent. A piece $[a,b]$ of a cut contributes $\prod_{j=a}^{b}1/Y_{a,j}$, which for positive arguments is at most $\prod_{j=a}^{b}1/y_j$. Equality holds at leading power exactly when every $Y_{a,j}$ degenerates to its last term, i.e.\ when each argument of the piece dominates all the earlier arguments of that piece. If all internal positions are ascents, the strict inequalities $y_a\ll y_{a+1}\ll\cdots\ll y_b$ ensure that each $y_j$ dominates the sum of the finitely many preceding arguments in the piece. No two arguments in such a piece share a scale. A descent at $j$, on the other hand, implies $Y_{a,j+1}\ge y_j\gg y_{j+1}$ and suppresses the piece by a power. Thus every cut term is at most $\prod_{j=1}^{k}1/y_j$, and it reaches that leading power exactly when none of its pieces contains a descent. Cuts are therefore mandatory at every descent and optional at the $k-1-d$ ascents. The surviving coefficients sum to
\begin{align}\label{hierarchy-cut-count}
\sum_{p=d+1}^{k}\frac{(-1)^{p-1}}{p}\,\binom{k-1-d}{p-1-d}
\,=\, \frac{(-1)^{d}}{k\,\binom{k-1}{d}}\,,
\end{align}
which is \eqref{descent-coefficient} for a word of length $k$: the same beta integral, counting cuts here where it counted words there.

The hypothesis constrains only adjacent ratios and does {\it not} impose a total order on the $k$ arguments. Nonadjacent arguments may share a scale, in which case several chambers in~\eqref{omega-chamber} contribute at leading power. At $k=3$ with $y=(L,1,L)$ and $L\to\infty$, we have $d=1$ and $\omega_3\,y_1y_2y_3\to-1/6$. The sum $y_1+y_2+y_3\sim2L$ is asymptotic to none of its terms. The two orderings $\pi=(2,1,3)$ and $\pi=(2,3,1)$ each contribute $-1/12$ to the limit of $\omega_3\,y_1y_2y_3$, and only their sum is $-1/6$. For the proof by cuts, it suffices that the arguments increase within each piece of a leading cut. The two monotone cases are $+1/k$ for $y_1\ll\cdots\ll y_k$, where all $2^{k-1}$ cut terms survive and $\sum_p\frac{(-1)^{p+1}}{p}\binom{k-1}{p-1}=\frac1k$, and $(-1)^{k+1}/k$ for $y_1\gg\cdots\gg y_k$, where only the all-singleton cut survives. Thus no strongly ordered limit suppresses the attachment weights. This generalizes the observation for $m=3$ in \S\,\ref{sec-sev-3}. We discuss the implications for energy hierarchies in \S\,\ref{sec-A6-hierarchy}.
\item {\it Comparable arguments inside a hierarchy.} The cut argument extends to neighboring arguments of the same scale. Put $y_j=c_jL^{h_j}$ with fixed $c_j>0$ and real $h_j$, let $L\to\infty$, and divide the word into its maximal runs $P$ of consecutive positions with equal $h_j$. Let $n_+$ and $n_-$ count the boundaries between runs at which $h_j$ increases and at which it decreases. Then, coefficient by coefficient in $x$,
\begin{align}\label{omega-tied-hierarchy}
\lim_{L\to\infty}L^{\sum_jh_j}\,Q_k(x;y) &\,=\, (1-x)^{n_+}(-x)^{n_-}\prod_{P}Q_{|P|}(x;c_P)\,,
\nonumber\\*
\lim_{L\to\infty}L^{\sum_jh_j}\,\omega_k(y) &\,=\, \int_0^1\!(1-x)^{n_+}(-x)^{n_-}\prod_{P}Q_{|P|}(x;c_P)\,dx\,,
\end{align}
where $Q_{|P|}(x;c_P)$ is the deformation \eqref{omega-deformation} of the coefficients $c_j$ of the run. The proof is the argument above with runs in place of single positions. Inside a piece of a cut a decrease of scale suppresses the term, so a leading cut separates the runs at every decreasing boundary, which supplies $-x$. At an increasing boundary the earlier, smaller arguments drop out of the later partial sums, so cutting there and not cutting give the same leading denominators, with weights $-x$ and $1$, which together supply $1-x$. Inside a run nothing degenerates, and the exact cut sum of the run, $Q_{|P|}$, survives. Integrating gives the second form. When every run is a single position, \eqref{omega-tied-hierarchy} is \eqref{omega-strong-ordering}, through $\int_0^1(1-x)^{k-1-d}(-x)^{d}dx=(-1)^{d}/[k\binom{k-1}{d}]$. For special values of the $c_j$ the integral can vanish; \eqref{omega-tied-hierarchy} then says only that the limit is zero, and not at which power the attachment weight first appears.
\item {\it Near-degenerate arguments.} For $k\ge2$, the vanishing $\omega_k(y,\ldots,y)=0$ is the first term of a pattern. Differentiating \eqref{omega-shuffle} on the diagonal fixes the gradient up to one constant,
\begin{align}\label{omega-diagonal-gradient}
\frac{\partial\omega_k}{\partial y_j}\bigg|_{y_1=\cdots=y_k=1} \,=\,
(-1)^{j-1}\binom{k-1}{j-1}\,\kappa_k\,,
\qquad
\sum_{k\ge1}\kappa_k\,z^{k} \,=\, -\,\mathrm{Ein}(z)\;\frac{z}{1-e^{-z}}\,,
\end{align}
with $\mathrm{Ein}(z)=\sum_{n\ge1}(-1)^{n-1}z^{n}/(n\,n!)$ and $z/(1-e^{-z})=\sum_\ell\beta_\ell z^{\ell}$ the generating function of the coefficients in \eqref{K-recursion}, which thus appears a second time, for an independent reason. By homogeneity the gradient at any diagonal point $y_1=\cdots=y_k=a\ne0$ follows: for $k\ge2$ and fixed $h_j$, as $t\to0$,
\begin{align}\label{new-diagonal-expansion}
\omega_k(a+t h_1,\ldots,a+t h_k)
\,=\, \frac{t\,\kappa_k}{a^{k+1}}\sum_{j=1}^{k}(-1)^{j-1}\binom{k-1}{j-1}\,h_j \,+\, O(t^2)\,.
\end{align}
The sum is, up to the sign $(-1)^{k-1}$, the $(k-1)$-st finite difference of the displacements $h_j$ read along the positions. So $\omega_k$ vanishes at least quadratically whenever the arguments are displaced from the diagonal along a polynomial of degree $\le k-2$ in their position; the equal-argument case is the constant polynomial. The binomial shape is a property of the first Eulerian idempotent $E_k$ alone, \eqref{rho-theta-rank-one} below.

The normalization $\kappa_k=\partial\omega_k/\partial y_1$ at $y_1=\cdots=y_k=1$ follows from the cut sum \eqref{cut-formula} at every order. At equal unit arguments a piece of length $s$ contributes $\mathcal{E}(1,\ldots,1)=1/s!$. The first piece is the only one that contains $y_1$, which enters all $s$ of its partial sums $Y_{1,j}=j$, so its derivative is $-H_s/s!$, with $H_s=\sum_{j=1}^{s}1/j$. Summing over the cuts with their weights $(-1)^{p+1}/p$, the first piece and the $p-1$ others factorize in the generating function, the others giving $(e^z-1)^{p-1}$:
\begin{align}
\sum_{k\ge1}\kappa_kz^k
\,=\, -\bigg(\sum_{s\ge1}\frac{H_s z^s}{s!}\bigg)\,
\frac{\log\big(1+(e^z-1)\big)}{e^z-1}
\,=\, -\,\mathrm{Ein}(z)\;\frac{z}{1-e^{-z}}\,,
\end{align}
because $\sum_{s\ge1}H_s z^s/s!=e^z\,\mathrm{Ein}(z)$: both $e^{-z}\sum_{s\ge1}H_sz^s/s!$ and $\mathrm{Ein}(z)$ vanish at $z=0$ and have the derivative $(1-e^{-z})/z$. That is the generating function of \eqref{omega-diagonal-gradient}. The first constants are $k!\,\kappa_k=-1,-\tfrac12,-\tfrac1{12},\tfrac1{12},\tfrac{13}{360},-\tfrac7{120},-\tfrac{47}{1260}$ for $k=1,\ldots,7$.
\end{enumerate}

\vskip 5pt
{\bf The rank-one property of $E_k$.} Let $\mathsf{R}$ be the natural permutation representation of $\mathfrak{S}_k$ on the $k$-dimensional space spanned by $\mathsf{e}_1,\ldots,\mathsf{e}_k$, with the convention
\begin{align}\label{permutation-convention}
\mathsf{R}(\sigma)\,\mathsf{e}_m \,=\, \mathsf{e}_{\sigma(m)}\,,
\end{align}
and write $\mathsf{R}(E_k)=\sum_{\pi}\Theta_{\mathrm{id},\pi}\,\mathsf{R}(\pi)$ for the image of the first Eulerian idempotent, with $\Theta_{\mathrm{id},\pi}=c_\pi$. Then $\mathsf{R}(E_k)$ has rank one, and each of its rows is proportional to the alternating binomial vector. Acting on a sequence $u=(u_1,\ldots,u_k)$, it returns a fixed vector times
\begin{align}\label{finite-difference-functional}
\sum_{m=1}^{k}(-1)^{m-1}\binom{k-1}{m-1}\,u_m\,,
\end{align}
$(-1)^{k-1}$ times the $(k-1)$-st forward difference of $u$ at $m=1$. For $k\ge2$ the kernel consists of the sequences $u_m=p(m)$ with $p$ a polynomial of degree at most $k-2$. Define
\begin{align}\label{finite-difference-vector}
\mathsf{f}_m \,=\, (-1)^{m-1}\binom{k-1}{m-1}\,,
\qquad\qquad
\mathsf{f}\newcdot u \,=\, \sum_{m=1}^{k}(-1)^{m-1}\binom{k-1}{m-1}u_m\,,
\end{align}
so that $\mathsf f\cdot u$ is the functional in \eqref{finite-difference-functional}. Then for every $k\ge2$
\begin{align}\label{rho-theta-rank-one}
\mathsf{R}(E_k) \,=\, \mathsf{h}\,\mathsf{f}^{\rm T}\,,
\qquad
\mathsf{h}_l \,=\, \sum_{j=0}^{k-l}\binom{k-l}{j}\,\mathrm{B}_{l-1+j}\,,
\qquad
\mathsf{f}\newcdot\mathsf{h} \,=\, \operatorname{Tr}\,\mathsf{R}(E_k) \,=\, 1\,,
\end{align}
where the Bernoulli numbers $\mathrm{B}_\ell=(-1)^{\ell}\,\ell!\,\beta_\ell$ are expressed through the coefficients $\beta_\ell$ in \eqref{K-recursion}. In particular $\mathsf{h}_1=(k-1)!\,\beta_{k-1}$ and $\mathsf{h}_k=(-1)^{k-1}(k-1)!\,\beta_{k-1}$. To recover \eqref{omega-diagonal-gradient}, let $u$ be the column gradient
of $\mathcal E(y_1,\ldots,y_k)$ at $y_1=\cdots=y_k=1$.
In \eqref{omega-chamber} the term $\mathcal E(y_\pi)$ has gradient
$\mathsf R(\pi)u$ and coefficient $c_{\pi^{-1}}$. Hence
$\nabla\omega_k=\mathsf R(E_k)^{\rm T}u=\mathsf f\,(\mathsf h\cdot u)$
there, since permutation matrices are orthogonal. We prove
\eqref{rho-theta-rank-one} in three steps.

\vskip 3pt
(i) {\it The null space contains the polynomial sequences.} Let $0\le s\le k-2$ and $u_m=\binom{m-1}{s}$. Since $\mathsf{R}(\pi)u=\sum_l u_{\pi^{-1}(l)}\mathsf{e}_l$ and $\pi^{-1}(l)-1$ is the number of letters preceding $l$ in the word $\pi$,
\begin{align}
\big(\mathsf{R}(E_k)u\big)_l \,=\, \sum_\pi c_\pi\binom{\pi^{-1}(l)-1}{s}
\,=\!\!\sum_{\substack{S\subseteq\{1,\ldots,k\}\setminus\{l\}\\ |S|=s}}\;
\sum_{\pi\,\in\,W(S,l)}\!\!c_\pi\,,
\end{align}
where $W(S,l)$ is the set of words in which every letter of $S$ precedes $l$. Let $T=\{1,\ldots,k\}\setminus(S\cup\{l\})$, of size $k-1-s\ge1$. A word $w$ lies in $W(S,l)$ exactly when its restriction $w'$ to $S\cup\{l\}$ ends in $l$. With $w''$ its restriction to $T$, the words with those two restrictions are precisely the terms of $w'\,\text{\rm shuffle}\,w''$, each occurring once. Summing over the pairs,
\begin{align}\label{W-as-shuffles}
\sum_{w\in W(S,l)}w \,=\, \sum_{w'}\;\sum_{w''}\;
\big(w'\,\text{\rm shuffle}\,w''\big)\,,
\end{align}
$w'$ running over the words on $S\cup\{l\}$ ending in $l$ and $w''$ over the words on $T$. This is a sum of shuffles of two {\it nonempty} words, $|w'|=s+1\ge1$ and $|w''|=k-1-s\ge1$; the second is nonempty precisely because $s\le k-2$. Since $E(A_1\cdots A_k)$ is a Lie polynomial, its coefficient function annihilates every proper shuffle (the dual form of Ree's theorem, appendix~\ref{app-kernel-character}), and every one of these sums vanishes. The $k-1$ sequences $\binom{m-1}{s}$, $s=0,\ldots,k-2$, are triangular in $m$ and span the sequences $u_m=p(m)$ with $\deg p\le k-2$. So the null space of $\mathsf{R}(E_k)$ has dimension at least $k-1$, and $\mathrm{rank}\,\mathsf{R}(E_k)\le1$. The functional annihilating exactly those sequences is, up to normalization, the $(k-1)$-st finite difference \eqref{finite-difference-vector}. This is where the index convention \eqref{permutation-convention} enters: the sequences are read along their positions.

\vskip 3pt
(ii) {\it The rank is one, and the normalization is $\operatorname{Tr}\,\mathsf{R}(E_k)=1$.} Since $E_k^2=E_k$, $\mathsf{R}(E_k)$ is a projection and its rank is its trace. For an idempotent $e\in\mathbb{Q}[\mathfrak{S}_k]$ and an irreducible $S^\lambda$, the multiplicity of $S^\lambda$ in the left module $\mathbb{Q}[\mathfrak{S}_k]e$ is $\mathrm{rank}\,\mathsf{R}_\lambda(e)=\operatorname{Tr}\,\mathsf{R}_\lambda(e)$. This follows from the Wedderburn decomposition~\cite{Wedderburn:1908} $\mathbb{Q}[\mathfrak{S}_k]=\bigoplus_\lambda S^\lambda\otimes(S^\lambda)^{*}$, in which right multiplication by $e$ acts on the second factor. (Over an algebraically closed field of characteristic zero, theorem 3.1(ii) in~\cite{Etingof:2011} gives the group algebra as $\bigoplus_\lambda\mathrm{End}\,S^\lambda$. By corollary 4.38 in~\cite{Etingof:2011}, every irreducible representation of $\mathfrak{S}_k$ admits a realization by rational matrices, so the decomposition holds over $\mathbb{Q}$.) Hence, for any module $V$, $\operatorname{Tr}\,\mathsf{R}_V(e)=\sum_\lambda m_\lambda(V)\,m_\lambda(\mathbb{Q}[\mathfrak{S}_k]e)=\langle\chi_V,\chi_{\mathbb{Q}[\mathfrak{S}_k]e}\rangle$. For $e=E_k$ the left module is $\mathcal{L}_k$, the multilinear part of the free Lie algebra. This is the defining property of a Lie idempotent $E_k$ in the sense of section 8.4 in~\cite{Reutenauer:1993}. In fact, $E_k$ is the second of the two Lie idempotents in theorem 8.16 in~\cite{Reutenauer:1993}, equation~(8.4.3). With $V$ the natural permutation module $\mathbb{Q}^{k}=\mathrm{Ind}_{\mathfrak{S}_{k-1}}^{\mathfrak{S}_k}\mathbf{1}$, Frobenius reciprocity~\cite{Frobenius:1898} (theorem 4.33 in~\cite{Etingof:2011}) gives
\begin{align}
\operatorname{Tr}\,\mathsf{R}(E_k) \,=\, \big\langle\chi_{\mathbb{Q}^k},\chi_{\mathcal{L}_k}\big\rangle
\,=\, \dim\big(\mathcal{L}_k\big)^{\mathfrak{S}_{k-1}}\,,
\end{align}
the invariants under the subgroup permuting the letters $A_1,\ldots,A_{k-1}$ and fixing $A_k$. That dimension is $1$. The $(k-1)!$ brackets $b_\sigma=\big[[\cdots[[A_k,A_{\sigma_1}],A_{\sigma_2}],\cdots],A_{\sigma_{k-1}}\big]$, with $A_k$ innermost, are a basis of $\mathcal{L}_k$. We have used the basis in~\eqref{K-minimal} with $A_k$ replacing $A_1$ as the innermost letter (section 5.6.2 in~\cite{Reutenauer:1993}, where the first letter is innermost). The same conclusion follows from the argument in \S\,\ref{sec-sev-exponent} before~\eqref{K-minimal} and the independence argument in appendix~\ref{app-lie-part}. $\mathfrak{S}_{k-1}$ permutes these brackets simply transitively, $\sigma'\cdot b_\sigma=b_{\sigma'\sigma}$, so $\mathcal{L}_k$ restricted to $\mathfrak{S}_{k-1}$ is its regular representation, whose invariant subspace is spanned by the sum of the basis vectors. Hence $\operatorname{Tr}\,\mathsf{R}(E_k)=1$, the rank is exactly one, and $\mathsf{R}(E_k)=\mathsf{h}\mathsf{f}^{\rm T}$ with $\mathsf{f}\cdot\mathsf{h}=1$.

\vskip 3pt
(iii) {\it The vector $\mathsf{h}$ in closed form.} Because $\mathsf{f}_1=1$, the entries of $\mathsf{h}$ are the first column of $\mathsf{R}(E_k)$: $\mathsf{h}_l=\sum_{\pi:\pi(1)=l}c_\pi$, the sum of the word-basis coefficients of $E_k$ over the words {\it beginning} with the letter $l$. Three elementary steps evaluate it. First, for $0\le d\le k-1$,
\begin{align}\label{c-as-q-linear}
\binom{k+q-1-d}{k} \,=\, \frac{1}{k!}\prod_{i=0}^{k-1}(q+i-d)
\quad\Longrightarrow\quad
{\left.\frac{d}{dq}\binom{k+q-1-d}{k}\right|_{q=0}} \,=\, \frac{(-1)^{d}\,d!\,(k-1-d)!}{k!}\,,
\end{align}
which is exactly $c_\pi$ for a word with $d(\pi)=d$ descents. The value at $q=0$ vanishes because the factor $i=d$ does, and the derivative at $q=0$ keeps only the term in which that vanishing factor is the one differentiated. Second, for a positive integer $q$, $\binom{k+q-1-d(\pi)}{k}$ counts the ways of writing the word $\pi$ as a concatenation of $q$ possibly empty increasing blocks: the cut must fall at each of the $d(\pi)$ descents, and the remaining $q-1-d$ cut positions are a multiset from the $k+1$ gaps. Such data is the same thing as a map $g:\{1,\ldots,k\}\to\{1,\ldots,q\}$: the word lists the letters sorted by $(g,\text{letter})$. The letter $l$ comes first exactly when $g(v)>g(l)$ for $v<l$ and $g(v)\ge g(l)$ for $v>l$, so
\begin{align}
\sum_{\pi:\pi(1)=l}\binom{k+q-1-d(\pi)}{k} \,=\,
\sum_{a=1}^{q}(q-a)^{l-1}(q-a+1)^{k-l} \,=\, \sum_{b=0}^{q-1}b^{\,l-1}(b+1)^{k-l}\,.
\end{align}
Both sides are polynomials in $q$ agreeing at every positive integer. Equating their linear coefficients and using \eqref{c-as-q-linear} on the left gives
\begin{align}\label{v-faulhaber}
{\mathsf{h}_l}
\,=\, \sum_{j=0}^{k-l}\binom{k-l}{j}\,\mathrm{B}_{l-1+j}\,,
\end{align}
where we expanded $(b+1)^{k-l}$ and used Faulhaber's formula~\cite{Faulhaber:1631,Knuth:1993}. In the polynomial $\sum_{b=0}^{q-1} b^n$ the coefficient of $q$ is the Bernoulli number $\mathrm{B}_n$~\cite{Bernoulli:1713,Worpitzky:1883}. In particular, $\mathsf{h}_1=(k-1)!\,\beta_{k-1}$ and $\mathsf{h}_k=\mathrm{B}_{k-1}=(-1)^{k-1}(k-1)!\,\beta_{k-1}$. $\square$

\vskip 3pt
Steps (i) and (ii) use only the Lie idempotent property $\mathbb Q[\mathfrak S_k]E_k=\mathcal L_k$ and the fixed-first basis. Step (iii) uses Solomon's coefficients and Faulhaber's formula to determine $\mathsf h$. For the description of the Lie representation by induction from a faithful one-dimensional representation of the cyclic group generated by a $k$-cycle, see Klyachko's theorem~\cite{Klyachko:1974} (corollary 8.7 in~\cite{Reutenauer:1993}). Under \eqref{permutation-convention} the binomial vector sits on the position index $m$, while the vector on the value index is $\mathsf{h}$ in \eqref{v-faulhaber}, a different object altogether: $\tfrac16(1,-2,1)$, $\tfrac16(0,-1,1,0)$, $\tfrac1{30}(-1,-1,4,-1,-1)$ and $\tfrac1{30}(0,1,2,-2,-1,0)$ at $k=3,4,5,6$, normalized by $\mathsf{f}\cdot\mathsf{h}=1$. With the opposite convention the statement is false as written.

\vskip 5pt

\subsection{The primitive numerator}
\label{app-newton-polytope}

The Newton polytope of the primitive numerator $N_k$ in \eqref{omega-denominator}, the convex hull of the exponent vectors of its monomials, is determined at every $k$ without expanding $N_k$. With it come the vertices of $N_k$ and their coefficients, the degree of $N_k$ in each variable, and its primitivity:
\begin{align}\label{newton-polytope}
\mathrm{Newt}(N_k) \,=\, \sum_{1\le a<b\le k}\Delta_{[a,b]}
\,=\, \mathrm{Newt}\Big(\prod_{1\le a\le b\le k}Y_{a,b}\Big)-(1,\ldots,1)\,,
\qquad
\Delta_{[a,b]}=\mathrm{conv}\{\mathbf{e}_a,\ldots,\mathbf{e}_b\}\,,
\end{align}
a Minkowski sum of simplices, with $\mathbf{e}_j$ the unit vectors of $\mathbb{R}^k$. Translated by $(1,\ldots,1)$ it is the Loday realization of the associahedron. The translated polytope is the Newton polytope of the product of all consecutive partial sums. Its vertices correspond to plane binary trees on $k$ nodes (section~8.2, proposition~8.1 and corollary~8.2 in~\cite{Postnikov:2009}). So $\mathrm{Newt}(N_k)$ has exactly $\mathrm{Cat}_k=\frac{1}{k+1}\binom{2k}{k}$ vertices, the Catalan number.

Fix a total order of the arguments, say $y_{\sigma_1}\ll\cdots\ll y_{\sigma_k}$. Let $t(a,b)$ be the position carrying the largest argument of the interval $[a,b]$, and let $d$ be the number of adjacent descents as in \eqref{omega-strong-ordering}. Then the monomial
\begin{align}\label{hierarchy-vertex}
m_\sigma \,=\, \prod_{1\le a\le b\le k}y_{t(a,b)}\;\Big/\;\prod_{j=1}^{k}y_j
\end{align}
occurs in $N_k$ with the coefficient $\mathrm{lcm}(1,\ldots,k)\,(-1)^{d}/\big[k\binom{k-1}{d}\big]$ and represents a {\it vertex} of the Newton polytope. The coefficient is a nonzero integer, as in~\eqref{omega-denominator} for this monomial. Both statements follow from the hierarchy limit~\eqref{omega-strong-ordering}. Put $y_j=L^{h_j}$ with $h$ in the open cone $h_{\sigma_1}<\cdots<h_{\sigma_k}$ and let $L\to\infty$. For generic $h$ in that full-dimensional cone the scalar products $\langle h,m\rangle$ are pairwise distinct as $m$ runs over the finitely many monomials of the fixed degree $k(k-1)/2$, while $m_\sigma$ and $d$ are constant on the cone. Every adjacent ratio degenerates, so \eqref{omega-strong-ordering} gives $\omega_k\to(-1)^{d}/[k\binom{k-1}{d}]\prod_jy_j^{-1}$ at leading power, while each $Y_{a,b}\to y_{t(a,b)}$. Hence $N_k=\mathrm{lcm}(1,\ldots,k)\,\omega_k\prod_{a\le b}Y_{a,b}$ behaves as the stated integer times $L^{\langle h,m_\sigma\rangle}$,
\begin{align}\label{new-numerator-leading}
N_k\big(L^{h_1},\ldots,L^{h_k}\big)
\,\sim\, \frac{\mathrm{lcm}(1,\ldots,k)\,(-1)^{d}}{k\binom{k-1}{d}}\;
L^{\sum_{a\le b}\max_{a\le j\le b}h_j-\sum_jh_j}\,.
\end{align}
On the other hand $N_k=\sum_mc_mL^{\langle h,m\rangle}$ is dominated by the monomial with the largest scalar product $\langle h,m\rangle$ among those present. By \eqref{new-numerator-leading} and the injectivity of $m\mapsto\langle h,m\rangle$, that monomial is $m_\sigma$, with the stated coefficient. So $m_\sigma$ occurs in $N_k$ and is the unique maximizer of a linear functional over its monomials, which is what it means to be a vertex. $\square$

For generic $h$, the support function of $\mathrm{Newt}(N_k)$ is the scalar product of $h$ with the exponent vector of $m_\sigma$. Each interval contributes its maximum, and the subtraction of $\sum_jh_j$ cancels the singleton intervals. The result $\sum_{a<b}\max_{j\in[a,b]}h_j$ is the support function of the Minkowski sum in \eqref{newton-polytope}. Continuity extends the equality to every $h$, and equality of support functions determines the polytope. The root of the binary tree of iterated maxima is the position of the largest argument, and its two subtrees are built the same way from the positions to its left and to its right. Both $m_\sigma$ and $d$ depend on the order only through this tree, because $t(a,b)$ is read off it and $d=\sharp\{j<k:t(j,j+1)=j\}$. The exponent of $y_j$ in $m_\sigma$ is
\begin{align}\label{new-numerator-vertex}
\sharp\big\{[a,b]:t(a,b)=j\big\}-1 \,=\, (\ell_j+1)(r_j+1)-1\,,
\end{align}
with $\ell_j,r_j$ the sizes of the left and right subtrees at $j$, which is corollary 8.2 in~\cite{Postnikov:2009} shifted by one. The $\mathrm{Cat}_k$ trees give the $\mathrm{Cat}_k$ vertices: $2,5,14,42,132$ at $k=2,\ldots,6$, from $2,6,24,120,720$ orders, and $429$ and $1430$ at $k=7$ and $8$. The degree of $N_k$ in $y_j$ is the support function at the unit vector $\mathbf{e}_j$, i.e.\ the number $\sharp\{(a,b):a<b,\ a\le j\le b\}=j(k+1-j)-1$ of the simplices in \eqref{newton-polytope} that contain $\mathbf{e}_j$. It is attained at the vertices whose tree is rooted at $j$, the orders in which $y_j$ is the largest argument. This is a second route to the per-variable degrees \eqref{omega-degrees}, and through them to both halves of the limit {\it One argument much larger} of appendix~\ref{A-appB-residues}. The degree is one less than the number $j(k+1-j)$ of denominator factors $Y_{a,b}$ that contain $y_j$, which is the falloff $\omega_k=O(1/y_j)$ with a generically nonzero coefficient, since the coefficient of the top power of $y_j$ in $N_k$ is a nonzero polynomial. On this route the nonvanishing relies on the Newton polytope; the flag residue \eqref{large-weight-flag} does not use it.

The same vertices make $N_k$ primitive. Every descent number $d=0,\ldots,k-1$ occurs for some order, so all the coefficients $\pm\mathrm{lcm}(1,\ldots,k)/[k\binom{k-1}{d}]$ occur in $N_k$, and
\begin{align}\label{new-numerator-primitive}
\gcd_{0\le d\le k-1}\,\frac{\mathrm{lcm}(1,\ldots,k)}{k\binom{k-1}{d}}
\,=\, \frac{\mathrm{lcm}(1,\ldots,k)}{\mathrm{lcm}_{0\le d\le k-1}\big\{k\binom{k-1}{d}\big\}} \,=\, 1
\end{align}
by the binomial identity recalled in \S\,\ref{sec-kernels} (theorem~1 in~\cite{Farhi:2009}). The content of $N_k$ is therefore $1$ at every $k$, which is step (ii) of the proof of \eqref{omega-denominator}.

The polytope does not settle irreducibility. $N_k$ is divisible by no partial sum, in particular by no $y_j=Y_{j,j}$, so it has no monomial factor. The Newton polytope of a product is the Minkowski sum of the Newton polytopes of its factors, a theorem of Ostrowski~\cite{Ostrowski:1921} (see also~\cite{Gao:2001}). A factorization $N_k=PQ$ into nonconstant factors therefore writes $\mathrm{Newt}(N_k)$ as a Minkowski sum of two lattice polytopes, neither a point. The converse route --- deducing irreducibility from the indecomposability of the Newton polytope --- is closed, because \eqref{newton-polytope} is itself a Minkowski sum of nontrivial lattice polytopes for every $k\ge3$. Irreducibility therefore rests on the exact factorizations at $3\le k\le8$ of table~\ref{tab-kernel-arith}, and is open for general $k$.

\vskip 5pt

\subsection{Evaluation}
\label{app-evaluation}

For numerical evaluation we compare the interval recurrence with a quadrature formula, derive a closed form for the matrix inverse and give two consistency checks.

\begin{enumerate}[leftmargin=1.6em,itemsep=0.15em,topsep=0.2em]
\item {\it The interval recurrence.} Numerical evaluation requires no explicit enumeration of cuts. With the interval matrix $\mathsf{M}$ in \eqref{omega-deformation}, $\omega_k=[\log(1+\mathsf{M})]_{0k}$, a logarithm that terminates at $p=k$. Only the first row of each power is needed, and it follows from the previous one by
\begin{align}\label{interval-recurrence}
(\mathsf{M}^{p})_{0j} \,=\, \sum_{t=p-1}^{j-1}\,(\mathsf{M}^{p-1})_{0t}\,\mathsf{M}_{tj}\,,
\qquad 1\le p\le j\le k\,,
\qquad (\mathsf{M}^{0})_{0j}=\delta_{0j}\,,
\end{align}
with $O(k^2)$ storage. Computing the powers requires $k(k+1)(k+2)/6$ multiply-adds, compared with about $k\,2^{k-1}$ multiplications for the enumerated cuts, and the expanded numerator (table~\ref{tab-kernel-arith}) is far larger still.
\item {\it The inverse in closed form.} The matrix $1+\mathsf{M}$ need not be inverted numerically either:
\begin{align}\label{interval-inverse}
\big[(1+\mathsf{M})^{-1}\big]_{ab} \,=\, (-1)^{b-a}\,\mathcal{E}\big(y_b,y_{b-1},\ldots,y_{a+1}{\big)\,,\qquad 0\le a\le b\le k\,,}
\end{align}
the signed reversed weight, with the empty weight equal to one and all entries below the diagonal zero. This is the antipode of the shuffle algebra, signed word reversal, evaluated on the character $\mathcal{E}$ and written as a matrix inverse; it gives the reversal symmetry in \eqref{omega-symmetries} in one line.

\end{enumerate}

\vskip 5pt
{\bf Proof of \eqref{interval-inverse}.} The identity is one of rational functions. The matrix $\widetilde{\mathsf{M}}_{ab}=(-1)^{b-a}\mathcal{E}(y_b,\ldots,y_{a+1})$ in \eqref{interval-inverse}, with $\widetilde{\mathsf{M}}_{aa}=1$ and $\widetilde{\mathsf{M}}_{ab}=0$ for $a>b$, is upper triangular with unit diagonal, as is $1+\mathsf{M}$. So $\big[\widetilde{\mathsf{M}}(1+\mathsf{M})\big]_{aa}=1$, and it suffices to check that $\big[\widetilde{\mathsf{M}}(1+\mathsf{M})\big]_{ab}=0$ for $a<b$. With $\mathsf{M}_{bb}=0$ that reads $\widetilde{\mathsf{M}}_{ab}+\sum_{c=a}^{b-1}\widetilde{\mathsf{M}}_{ac}\mathsf{M}_{cb}=0$, i.e., writing $z_i=y_{a+i}$ and $n=b-a\ge1$,
\begin{align}\label{antipode-identity}
\sum_{j=0}^{n}(-1)^{j}\;\mathcal{E}\big(z_j,z_{j-1},\ldots,z_1\big)\;
\mathcal{E}\big(z_{j+1},\ldots,z_n\big) \,=\, 0\,.
\end{align}
Use the simplex representation \eqref{simplex} on each factor, pairing $z_i$ with $u_i$ throughout. Then $\mathcal{E}(z_j,\ldots,z_1)$ is the Laplace transform of the indicator of $u_1<u_2<\cdots<u_j$, and $\mathcal{E}(z_{j+1},\ldots,z_n)$ that of the indicator of $u_{j+1}>\cdots>u_n$, on disjoint sets of variables. So \eqref{antipode-identity} is the Laplace transform of
\begin{align}
\Psi_n(u) \,=\, \sum_{j=0}^{n}(-1)^{j}\;
\mathbf{1}\big[u_1<\cdots<u_j\big]\;\mathbf{1}\big[u_{j+1}>\cdots>u_n\big]\,,
\end{align}
and it is enough that $\Psi_n$ vanish off a null set. Let $u$ have distinct coordinates, let $p\ge1$ be the length of the initial ascending run and $q\le n$ the first index of the final descending run. A $j$ contributes exactly when $j\le p$ and $j+1\ge q$, so the contributing $j$ fill the integer range $[q-1,p]$. Now $q<p$ is impossible, since it would give $u_q<u_{q+1}$ from the ascending run and $u_q>u_{q+1}$ from the descending one. And $q=p+1$ is impossible too: it gives $u_p<u_{p+1}$, which contradicts the maximality of the ascending run when $p<n$, while $p=n$ would put $q=n+1$ beyond the last index. So either $q>p+1$, the range is empty and no $j$ contributes, or $q=p$ and exactly the two consecutive values $j=p-1$ and $j=p$ do, with opposite signs: $\Psi_n\equiv0$. $\square$

\vskip 3pt
A sequence of distinct positions is counted twice, with opposite signs, exactly when it is unimodal. In the shuffle algebra \eqref{antipode-identity} reads $(\mathcal{E}\circ S)\star\mathcal{E}=1_{\star}$. It is $\mathcal{E}$ applied to the word identity $\sum_{w=uv}(-1)^{|u|}\,\tilde u\,\text{\rm shuffle}\,v=0$, for $w$ nonempty and $\tilde u$ the reversal of $u$, the first of the four identities of section 1.6.4 in~\cite{Reutenauer:1993}.

\begin{enumerate}[leftmargin=1.6em,itemsep=0.15em,topsep=0.2em,start=3]
\item {\it Gauss--Legendre quadrature.} $\lceil k/2\rceil$ Gauss--Legendre nodes~\cite{Gauss:1816} integrate $Q_k$ in \eqref{omega-deformation} {\it exactly}, one triangular solve per node, for all nonsingular arguments. For $k\ge3$ reducing the number of nodes by one always gives an error at odd $k$. At even $k$ the reduced rule is exact only on the hypersurface \eqref{gauss-degenerate-locus}, which contains the equal-argument diagonal.

\end{enumerate}

\vskip 5pt
{\bf Exactness of Gauss--Legendre quadrature.} $\mathsf{M}$ is strictly upper triangular on the indices $0,\ldots,k$, so $\mathsf{M}^{k+1}=0$ and $Q_k(x)=\sum_{p=1}^{k}(-x)^{p-1}(\mathsf{M}^{p})_{0k}$ is a polynomial in $x$. The only chain with $k$ steps is the all-singleton one, so $(\mathsf{M}^{k})_{0k}=\prod_j1/y_j\neq0$: the degree is exactly $k-1$, with leading coefficient $(-1)^{k-1}\prod_j1/y_j$. An $n$-node Gauss--Legendre rule on $[0,1]$ is exact on polynomials of degree $\le2n-1$ ((3.5.20\_1) in~\cite{Olver:2026}, stated there for a general weight function, here the unit weight on $(0,1)$). So $n=\lceil k/2\rceil$ nodes integrate $Q_k$ exactly, for every nonsingular vector of arguments.

With one fewer node we can compute the error explicitly. Let $n=\lceil k/2\rceil-1\ge1$, let $x_1,\ldots,x_n$ be the nodes and $\mathrm{Err}_n(f)=\int_0^1f-\sum_iw_if(x_i)$ the error functional, which vanishes on polynomials of degree $\le2n-1$ and satisfies
\begin{align}\label{gauss-error-moments}
\mathrm{Err}_n\big(x^{2n}\big) \,=\, \int_0^1\prod_i(x-x_i)^2dx \,>\,0\,,
\quad
\mathrm{Err}_n\big(x^{2n+1}\big) \,=\, \int_0^1\Big(x+2\sum_ix_i\Big)\prod_i(x-x_i)^2dx \,>\,0\,,
\end{align}
by dividing $x^{2n}$ and $x^{2n+1}$ by $\prod_i(x-x_i)^2$ and discarding the remainder, which the rule integrates exactly. Write $Q_k=\cdots+\mathrm{a}\,x^{k-2}+\mathrm{b}\,x^{k-1}$, so $\mathrm{b}=(-1)^{k-1}\prod_j1/y_j$ and $\mathrm{a}=(-1)^{k-2}(\mathsf{M}^{k-1})_{0k}$, whence
\begin{align}\label{gauss-ratio}
-\frac{\mathrm{a}}{\mathrm{b}} \,=\, \frac{(\mathsf{M}^{k-1})_{0k}}{(\mathsf{M}^{k})_{0k}}
\,=\, \sum_{j=1}^{k-1}\frac{y_{j+1}}{y_j+y_{j+1}}\,.
\end{align}
The middle equality holds because the cuts into $k-1$ pieces are the ones with a single doubleton $\{j,j+1\}$, each contributing $\mathcal{E}(y_j,y_{j+1})\prod_{i\ne j,j+1}y_i^{-1}$. Thus the ratio to $(\mathsf{M}^{k})_{0k}=\prod_iy_i^{-1}$ is $\sum_j y_jy_{j+1}/[y_j(y_j{+}y_{j+1})]$. We distinguish two cases.
\begin{itemize}[leftmargin=1.6em,itemsep=0.15em,topsep=0.2em]
\item {\it $k$ odd.} $2n=k-1$, so only the top coefficient survives and the error is
\[
\mathrm{b}\,\mathrm{Err}_n(x^{k-1}) \,=\, \prod_j y_j^{-1}\int_0^1\prod_i(x-x_i)^2dx\,,
\]
which is nonzero for all nonsingular arguments and positive when $\prod_j y_j>0$.
\item {\it $k$ even.} $2n=k-2$ and the error is $\mathrm{a}\,\mathrm{Err}_n(x^{k-2})+\mathrm{b}\,\mathrm{Err}_n(x^{k-1})$, which vanishes exactly on the hypersurface $-\mathrm{a}/\mathrm{b}=\mathrm{Err}_n(x^{k-1})/\mathrm{Err}_n(x^{k-2})$. The right-hand side depends only on the Gauss rule with $n=\lceil k/2\rceil-1$ nodes. To evaluate this constant we use~\eqref{gauss-ratio} on the diagonal. Indeed the diagonal $y_1=\cdots=y_k$ lies on the hypersurface: there $Q_k$ is odd about $x=\tfrac12$ by \eqref{G-reversal}, while the Gauss nodes and weights are symmetric about $\tfrac12$, so both the integral and the quadrature sum vanish; and \eqref{gauss-ratio} is $(k-1)/2$ there. Hence the rule with one fewer node is exact on the locus
\begin{align}\label{gauss-degenerate-locus}
\sum_{j=1}^{k-1}\frac{y_{j+1}}{y_j+y_{j+1}} \,=\, \frac{k-1}{2}\,,
\end{align}
and fails everywhere else. $\square$
\end{itemize}

\begin{enumerate}[leftmargin=1.6em,itemsep=0.15em,topsep=0.2em,start=4]

\item {\it Consistency identities.} Two relations test a computed table of attachment weights, the first across grades and the second within each grade. The first follows from the commutator identity for $\mathsf{M}$, $[\mathsf{M},\log(1+\mathsf{M})]=0$, whose $(0,k)$ entry reads
\begin{align}\label{omega-commutation}
\sum_{j=1}^{k-1}\mathcal{E}(y_1,\ldots,y_j)\;\omega_{k-j}(y_{j+1},\ldots,y_k)
\,=\, \sum_{j=1}^{k-1}\omega_j(y_1,\ldots,y_j)\;\mathcal{E}(y_{j+1},\ldots,y_k)\,;
\end{align}
the second is the vanishing of the shuffle sum in~\eqref{omega-shuffle}. Neither relation tests the definition~\eqref{cut-formula} itself.
\end{enumerate}

\section{Proof of the strong Ward identity}
\label{app-ward}

The proof of theorem~\ref{w1-thm-ward} uses two properties of the reduced current. It agrees with the Feynman-gauge current for transverse test vectors, and no soft momentum carries its own Lorentz index. Together these properties also imply the deletion rule of \S\,\ref{sec-feynman-rules} (corollary~\ref{w1-cor-proj}).

\subsection{Notation and the two settings}
\label{w1-app-notation}

To construct the reduced and Feynman-gauge forms $\bJ_\red$ and $\bJ_{\rm F}$ of \S\,\ref{sec-feynman-rules}, we follow \S\,\ref{sec-sev}, using $V_3^{\rm red}$ and $V_3$, respectively, at every cubic vertex. The same subscripts mark the blocks $\mathcal{A}(B)$ (the Berends--Giele currents $\mathcal{A}^{a\alpha}(B;e)$ with root color $a$ and root Lorentz index $\alpha$, including the root propagator when $|B|>1$), the insertions $\mathbf{H}_i(B)$, the single-line currents $\mathbf{J}_i(B)$ and the irreducible kernels $\bK_i(B)$. The open chain coefficients $\Gamma_i(w)$ of \S\,\ref{sec-sev-exponent} are those of $\bK_{i,{\rm F}}(B)$, and their contraction with the $e_s$ is $\gamma_i(w;e)$. For $\bK_{i,\red}(B)$ we denote the corresponding coefficients by $\widehat\Gamma_i(w)$. We derive their relation to $\Gamma_i(w)$ below without assuming the deletion rule. We suppress the open adjoint indices $a_1,\ldots,a_m$. The contraction with the test vectors $e_1,\ldots,e_m$ of \S\,\ref{sec-conventions} is
\begin{align}\label{w1-testvec}
\bJ(e_1,\ldots,e_m)\,=\,e_{1\mu_1}\cdots e_{m\mu_m}\,\bJ^{\mu_1\cdots\mu_m}\,,
\end{align}
which the construction computes with the leaves $\mathcal{A}^{a\alpha}(\{r\};e)=\delta^{aa_r}e_r^\alpha$. The physical contraction is $e_r=\varepsilon_r^*$. A configuration is {\it transverse} on a set $S$ of legs if $e_s\cdot q_s=0$ for all $s\in S$.

\vskip 5pt
Each hard momentum is contracted with a soft block in the insertion~\eqref{def-W}, so products $p_i\cdot p_k$ do not occur. The only denominators are the invariants $s_B$ and $x_{iB}$ of \S\,\ref{sec-conventions}. A {\it tensor monomial} (in this appendix simply `monomial') in the indices $\{\mu_s\}_{s\in S}$, built from a set of vectors $\mathcal{V}$, is a product in which every index occurs exactly once, either on a vector, $v^{\mu_s}$ with $v\in\mathcal{V}$, or on a metric, $g^{\mu_s\mu_t}$. A {\it formal tensor} over $\mathcal{V}$ and a field $\mathbb{K}$ is a finite sum $\sum_\alpha c_\alpha\,t_\alpha$ of distinct monomials with coefficients $c_\alpha$ that are color operators (or color vectors) with entries in $\mathbb{K}$. It {\it contains} the monomial $t_\alpha$ if $c_\alpha\neq0$. At tree level no trace $g^\mu{}_\mu$ occurs, so no coefficient depends on the dimension. For the proof, we assign explicit components to the vectors in a sufficiently high auxiliary integer dimension $D_{\rm aux}$, distinct from the formal dimension $D=4-2\epsilon$. The resulting identities of formal tensors hold in every $D_{\rm aux}$ and for formal $D$ (lemma~\ref{w1-prop-strong}). We distinguish two settings.
\begin{itemize}[leftmargin=2.4em, itemsep=0.1em, topsep=0.2em]
\item[(G)] {\it Generic hard kinematics.} We take $\mathcal{V}=\{p_i,q_s\}$ and let $\mathbb{K}$ be the field of rational functions of the {\it invariants} $p_i\cdot q_s$ and $q_s\cdot q_t$ ($s<t$), treated as independent variables. The construction produces all the objects above as formal tensors in this setting.
\item[(P)] {\it A fixed hard point.} At $p=(p_1,\ldots,p_n)$, the momenta $p_i\in\mathbb{C}^{D_0}$ are on shell and nonzero. We allow arbitrary masses and arbitrary linear relations among the $p_i$, such as $\sum_ip_i=0$. Let $U\subset\mathbb{C}^{D_0}$ be a subspace that contains every $p_i$ and on which the metric is nondegenerate. We take $U={\rm span}\{p_i\}$ if that span is nondegenerate, as it is for real momenta unless all $p_i$ are light-like and collinear. Otherwise we add one basis vector for each independent null direction orthogonal to the entire span. Let $b_1,\ldots,b_\rho$ be a basis of $U$, $\rho=\dim U$, and $p_i=\sum_aL_{ia}b_a$. Then $\mathcal{V}_p=\{b_a,q_s\}$, and $\mathbb{K}_p$ is the field of rational functions of the {\it soft invariants} $b_a\cdot q_s$ and $q_s\cdot q_t$ ($s<t$), the $b_a\cdot b_c$ being fixed numbers. Only $U$ enters. Being nondegenerate, it embeds isometrically in $\mathbb{C}^{D_{\rm aux}}$ for every $D_{\rm aux}\ge\rho$, so the dimensions used below may be smaller than $D_0$. The substitution $p_i^\mu\to\sum_aL_{ia}b_a^\mu$, $p_i\cdot q_s\to\sum_aL_{ia}\,b_a\cdot q_s$ turns every formal tensor of the construction into a formal tensor at the hard point. The denominators stay nonzero elements of $\mathbb{K}_p$ ($x_{iB}$ becomes a nonzero linear form in the $b_a\cdot q_s$, since $p_i\neq0$), and a monomial without a factor $q_s^{\mu_s}$ maps to a sum of monomials with the same property.
\end{itemize}
To evaluate a formal tensor at a hard point in dimension $D_{\rm aux}\ge\rho$, we embed $U$ isometrically in $\mathbb{C}^{D_{\rm aux}}$ and assign components there to the soft momenta ($q_s^2=0$) and the vectors $e_s$. In setting (G) we also assign components to the hard momenta. The contraction of such a tensor $\mathcal{X}$ with the $e_s$ is written $\mathcal{X}(e)$, and evaluation commutes with the substitution. Equivalently, $\bJ(e)$ is a multilinear polynomial in the {\it symbols} $e_s\cdot v$ and $e_s\cdot e_t$ with coefficients in $\mathbb{K}$ (or $\mathbb{K}_p$), with the dictionary $e_s\cdot v\leftrightarrow v^{\mu_s}$, $e_s\cdot e_t\leftrightarrow g^{\mu_s\mu_t}$.

\subsection{Four lemmas}
\label{w1-app-lemmas}

\begin{lemma}[reduced monomials]\label{w1-lem-monomials}
No monomial of $\bJ_\red^{\mu_1\cdots\mu_m}$ contains a factor $q_s^{\mu_s}$, $s=1,\ldots,m$, and the same holds for every $\mathbf{H}_{i,\red}(B)$, $\mathbf{J}_{i,\red}(B)$, $\bK_{i,\red}(B)$ and every reduced open chain coefficient $\widehat\Gamma_i(w)$, in the setting {\rm(G)} and at every hard point {\rm(P)}. Equivalently, in $\bJ_\red(e)$ every symbol that contains $e_s$ is $e_s\cdot p_i$ (or $e_s\cdot b_a$), $e_s\cdot e_t$ or $e_s\cdot q_t$ with $t\neq s$.
\end{lemma}

{\it Proof.} Assign $e_s$ and $q_s$ the label $s$ and leave $p_i$ unlabeled. We show by induction on $|B|$ that each term in the block $\mathcal{A}_\red^{a\alpha}(B;e)$ with root index $\alpha$ open is a product of a color factor, a rational function of the $q_s\cdot q_t$ with $s,t\in B$, scalar products $v\cdot v'$ of vectors with {\it different} labels in $B$ and one vector $v^{\alpha}$ with $v\in\{e_s,q_s\}_{s\in B}$. This is the labeled refinement, for $V_3^{\rm red}$, of the span statement \eqref{u-span}. For $B=\{s\}$, $\mathcal{A}^{a\alpha}(\{s\};e)=\delta^{aa_s}e_s^\alpha$. At a cubic vertex with children $B_1$, $B_2$, the reduced vertex \eqref{vertex-g3-reduced} contracted with the vectors $v_1$ and $v_2$ carried by the two children (labels in $B_1$ and in $B_2$) gives
\begin{align}\label{w1-v3red-contracted}
V_3^{{\rm red}\,\alpha\mu\nu}(q_{B_1},q_{B_2})\,v_{1\mu}v_{2\nu}
\,=\,2\,v_1^{\alpha}\,(v_2\newcdot q_{B_1})\,-\,2\,v_2^{\alpha}\,(v_1\newcdot q_{B_2})\,-\,(v_1\newcdot v_2)\,(q_{B_1}-q_{B_2})^{\alpha}\,.
\end{align}
Each new scalar product pairs a vector labeled in $B_1$ with one labeled in $B_2$, and the new free vector $v_1$, $v_2$ or $q_{B_1}-q_{B_2}$ is a combination of vectors labeled in $B=B_1\sqcup B_2$. The quartic vertex contracts the vectors $v_1$, $v_2$, $v_3$ of its three children pairwise, $(v_1\cdot v_2)\,v_3^{\alpha}$ and its relabelings, and the propagator $i/s_B$ contains no $e$. This proves the claim. Since $B_1\cap B_2=\emptyset$, the contraction cannot produce $e_s\cdot q_s$. The insertion $\mathbf{H}_i(B)=\bT_i^aH_i^a(B)$, $H_i^a(B;e)=p_{i\alpha}\mathcal{A}^{a\alpha}(B;e)$, \eqref{def-W}, adds only the scalar product $p_i\cdot v$. The subsequent steps introduce no further scalar products. The single-line current \eqref{sev-master} multiplies insertions of disjoint blocks and divides by the $x_{iB}$. As coefficients of the logarithm, the irreducible kernels $\bK_i(B)$ in \eqref{magnus-generating} are polynomials in single-line currents on disjoint subsets. Their reduced open chain coefficients $\widehat\Gamma_i(w)$ are rational linear combinations of the terms in these products, as in \eqref{gamma-word}. The full current \eqref{full-current-master} multiplies irreducible kernels of disjoint subsets. So none of the objects contains a symbol $e_s\cdot q_s$, and collecting terms can only remove monomials. At a hard point, the substitution $p_i=\sum_aL_{ia}b_a$ expresses the hard momenta in terms of the $b_a$ without introducing a factor $q_s^{\mu_s}$. \hfill$\square$

\vskip 3pt
For $\bJ_{\rm F}$ the lemma fails: $V_3$ contains $v_1^\alpha\,v_2\cdot(2q_{B_1}+q_{B_2})$, and $v_2\cdot q_{B_2}$ pairs a block with itself, which can produce $e_t\cdot q_t$. For external children the difference is \eqref{vertex-g3-difference}, $V_3^{\alpha\mu_1\mu_2}-V_3^{{\rm red}\,\alpha\mu_1\mu_2}=g^{\mu_1\alpha}q_2^{\mu_2}-g^{\mu_2\alpha}q_1^{\mu_1}$.

\begin{lemma}[the two forms on transverse configurations]\label{w1-lem-transverse}
If $e_s\cdot q_s=0$ for every $s=1,\ldots,m$, then $\mathcal{A}_\red(B;e)=\mathcal{A}_{\rm F}(B;e)$ for every block. Consequently, $\mathbf{H}_i(B)$, $\mathbf{J}_i(B)$, $\bK_i(B)$ and $\bJ(e)$ agree in the two forms. Contracting $\widehat\Gamma_i(w)$ with the $e_s$ gives the same result as contracting $\Gamma_i(w)$, namely $\gamma_i(w;e)$. These statements hold at every hard point and in every dimension. This includes the configurations with $e_r=q_r$ and $e_s\cdot q_s=0$ $(s\neq r)$, because $q_r^2=0$.
\end{lemma}

{\it Proof.} We proceed by induction on $|B|$. For $|B|=1$, both blocks reduce to the leaf $\delta^{aa_s}e_s^\alpha$. At a node $B$, the two recursions differ only through the contraction of $V_3-V_3^{\rm red}$ with the children, which coincide by the induction hypothesis. By \eqref{reduction-licence} this difference is $\mathcal{A}^{\alpha}(B_1)\,[q_{B_2}\cdot\mathcal{A}(B_2)]-\mathcal{A}^{\alpha}(B_2)\,[q_{B_1}\cdot\mathcal{A}(B_1)]$ (root colors suppressed). For a single gluon, $q_s\cdot e_s=0$. For a larger block, $q_{B}\cdot\mathcal{A}_{\rm F}(B)=0$ by conservation of the Berends--Giele current,~(2.26) in~\cite{Berends:1987me}. This conservation law holds for on-shell legs, $q_s^2=0$, with $e_s\cdot q_s=0$, including a pure-gauge leg $e_r=q_r$. The eikonal vertex, the ordered sum, the logarithm and the assembly are the same for both forms. \hfill$\square$

\begin{lemma}[linear independence]\label{w1-lem-independence}
Let $v_1,\ldots,v_{n_v}\in\mathbb{C}^{D_{\rm aux}}$ have a nondegenerate Gram matrix, and let $k$ be the number of indices. If $D_{\rm aux}\ge n_v+\lfloor k/2\rfloor$, the tensor monomials in $k$ indices built from $\{v_a\}$ and the metric are linearly independent as multilinear forms on $(\mathbb{C}^{D_{\rm aux}})^k$.
\end{lemma}

{\it Proof.} Let $V={\rm span}\{v_a\}$ and $W=V^{\perp}$. Since $V$ is nondegenerate, $\mathbb{C}^{D_{\rm aux}}=V\oplus W$ with $W$ nondegenerate of dimension $D_{\rm aux}-n_v\ge\lfloor k/2\rfloor$, so $W$ contains $u_1,\ldots,u_{\lfloor k/2\rfloor}$ with $u_j\cdot u_l=\delta_{jl}$. Let $v^a\in V$ be the dual basis, $v^a\cdot v_b=\delta^a_b$. A monomial $t_{\pi,\lambda}$ is labeled by the set $\pi$ of index pairs carried by metrics and by the vector labels $\lambda(c)$ of the other indices $c$. To evaluate each monomial on the test vectors $e^{(\pi,\lambda)}$, put $v^{\lambda(c)}$ on each unpaired index $c$ of $(\pi,\lambda)$ and $u_j$ on both indices of the $j$-th pair of $\pi$. A factor $v_{\lambda'(c)}\cdot e_c$ of $t_{\pi',\lambda'}$ vanishes if $e_c\in W$ and equals $\delta_{\lambda'(c)\lambda(c)}$ otherwise. A factor $e_c\cdot e_{c'}$ vanishes if one of the two vectors lies in $V$ and the other in $W$, or if both lie in $W$ but belong to different pairs of $\pi$. Hence $t_{\pi',\lambda'}(e^{(\pi,\lambda)})=0$ unless every pair of $\pi$ is a pair of $\pi'$, and for $\pi'=\pi$ it equals $\delta_{\lambda'\lambda}$. Ordering these values by decreasing $|\pi|$ gives a block triangular matrix with unit diagonal blocks. \hfill$\square$

\vskip 3pt
The bound is sharp. If $D_{\rm aux}<n_v+\lfloor k/2\rfloor$, then $d=\dim W<\lfloor k/2\rfloor$, and the metric projected on $W$, $g_W^{\mu\nu}=g^{\mu\nu}-\sum_a v_a^{\mu}v^{a\nu}$, obeys $\sum_{\sigma\in\mathfrak{S}_{d+1}}{\rm sgn}(\sigma)\prod_{j=1}^{d+1}g_W^{\mu_j\nu_{\sigma(j)}}=0$, since a tensor antisymmetric in $d+1$ indices with values in the $d$-dimensional $W$ vanishes. Expanding this identity and multiplying by a fixed monomial in the remaining $k-2(d+1)$ indices gives a linear relation among the monomials. Each monomial with the $d+1$ metrics $g^{\mu_j\nu_{\sigma(j)}}$ has coefficient ${\rm sgn}(\sigma)$. Below the bound, the monomials are thus linearly dependent.

\begin{lemma}[vanishing on transverse configurations, at a fixed hard point]\label{w1-lem-vanishing}
Let $p$, $U$ and $b_1,\ldots,b_\rho$ be as in {\rm(P)}, $S$ a set of gluon labels, and $\mathcal{X}$ a formal tensor at the hard point in the indices $\{\mu_s\}_{s\in S}$, built from $\{b_a,q_1,\ldots,q_m\}$ and the metric, with coefficients in $\mathbb{K}_p$. Suppose that in some dimension $D_{\rm aux}\ge\rho+m+1+\lfloor|S|/2\rfloor$, for all null soft momenta $q_1,\ldots,q_m\in\mathbb{C}^{D_{\rm aux}}$ outside a proper algebraic subset, $\mathcal{X}(e)=0$ for every configuration transverse on $S$. Then every monomial of $\mathcal{X}$ contains a factor $q_s^{\mu_s}$ for some $s\in S$.
\end{lemma}

{\it Proof.} Take soft momenta at which the hypothesis holds, the coefficients of $\mathcal{X}$ are defined and the Gram matrix of $b_1,\ldots,b_\rho,q_1,\ldots,q_m$ is nondegenerate. Also choose a vector $\eta$ with $\eta\cdot q_s\neq0$ ($s\in S$) such that the Gram matrix of $b_1,\ldots,b_\rho,q_1,\ldots,q_m,\eta$ is nondegenerate. Such a vector $\eta$ exists because $D_{\rm aux}>\rho+m$.

\vskip 3pt
{\it Step 1: decomposition along a reference vector.} With $\mathcal{P}_se\equiv e-\eta\,(q_s\cdot e)/(\eta\cdot q_s)$, which obeys $q_s\cdot\mathcal{P}_se=0$, write $e_s=\mathcal{P}_se_s+\eta\,(q_s\cdot e_s)/(\eta\cdot q_s)$ in every slot $s\in S$ and expand multilinearly:
\begin{align}\label{w1-decomp}
\mathcal{X}\,=\sum_{T\subseteq S}\ \Big(\prod_{s\in T}\frac{q_s^{\mu_s}}{\eta\newcdot q_s}\Big)\,Y_T\,,
\qquad
Y_T\,=\,\mathcal{X}\big|_{e_s\to\eta\ (s\in T),\ e_t\to\mathcal{P}_te_t\ (t\in S\setminus T)}\,,
\end{align}
an identity of formal tensors in the monomials built from $\{b_a,q_1,\ldots,q_m,\eta\}$ and the metric. The term $T=\emptyset$ is $\mathcal{X}$ evaluated on the transverse vectors $\mathcal{P}_te_t$ and vanishes by hypothesis. At this point the multilinear form $\mathcal{X}$ therefore equals the sum over $T\neq\emptyset$. Every monomial in this sum contains a factor $q_s^{\mu_s}$ with $s\in T$ because $Y_T$ carries no index $\mu_s$ with $s\in T$.

\vskip 3pt
{\it Step 2: independence.} By lemma~\ref{w1-lem-independence}, with $n_v=\rho+m+1$ and $k=|S|$, the monomials built from $\{b_a,q_1,\ldots,q_m,\eta\}$ and the metric are linearly independent at this point. A monomial of $\mathcal{X}$ without a factor $q_s^{\mu_s}$ does not occur on the right of \eqref{w1-decomp}, so its coefficient vanishes at this point. Such points are dense. For $D_{\rm aux}\ge\rho+m$, null vectors realize every choice of soft invariants. The $b_a\cdot q_s$ fix the component $q_s^\parallel\in U$ of $q_s$ because $U$ is nondegenerate. The remaining components $q_s^\perp\in U^\perp$ must have Gram matrix $q_s^\perp\cdot q_t^\perp=q_s\cdot q_t-q_s^\parallel\cdot q_t^\parallel$ ($s\neq t$), $(q_s^\perp)^2=-(q_s^\parallel)^2$. Such components exist because every complex symmetric $m\times m$ matrix is the Gram matrix of $m$ vectors in a nondegenerate space of dimension at least $m$. The conditions imposed above exclude a proper algebraic subset of the soft momenta, because the Gram determinant of $b_1,\ldots,b_\rho,q_1,\ldots,q_m$ is a polynomial in the soft invariants that does not vanish identically. Since $m$-tuples of null vectors form an irreducible variety, the admissible points are Zariski-dense in it, and their invariants are Zariski-dense in the space of the soft invariants. To see that the Gram determinant does not vanish identically on null momenta, take $q_s^\parallel=\bar b$ for every $s$, with $\bar b\in U$ and $\bar b^{\,2}\neq0$ (it exists because $U$ is nondegenerate), and $q_s^\perp\cdot q_t^\perp=-\bar b^{\,2}\delta_{st}$ (possible because $\dim U^\perp\ge m$). Then $q_s^2=0$, and since $\bar b$ is a combination of the $b_a$, the Gram determinant of $b_1,\ldots,b_\rho,q_1,\ldots,q_m$ equals that of $b_1,\ldots,b_\rho,q_1^\perp,\ldots,q_m^\perp$, which is $\det(b_a\cdot b_c)\,(-\bar b^{\,2})^m\neq0$. Thus the coefficient of every monomial of $\mathcal{X}$ containing no factor $q_s^{\mu_s}$ for any $s\in S$ vanishes identically in $\mathbb{K}_p$. \hfill$\square$

\subsection{From the weak to the strong Ward identity}
\label{w1-app-prop}

Let $p$ be a hard point with $U$ and $\rho$ as in (P), and $|\psi\rangle$ a color vector of the hard partons. We say that $|\psi\rangle$ obeys
\begin{itemize}[leftmargin=3.2em, itemsep=0.1em, topsep=0.2em]
\item[(W$_p$)] {\it the weak Ward identity at the hard point $p$} if, for every number $m$ of soft gluons and every $r=1,\ldots,m$, there is a dimension $D_{\rm aux}\ge\rho+m+1+\lfloor(m-1)/2\rfloor$ (which may depend on $m$) in which $\bJ_{\rm F}(e_1,\ldots,e_{r-1},q_r,e_{r+1},\ldots,e_m)|\psi\rangle=0$ for all null soft momenta $q_1,\ldots,q_m\in\mathbb{C}^{D_{\rm aux}}$ outside a proper algebraic subset, and all $e_s\in\mathbb{C}^{D_{\rm aux}}$ with $e_s\cdot q_s=0$ $(s\neq r)$.
\end{itemize}

\begin{lemma}[strong Ward identity at a fixed hard point]\label{w1-prop-strong}
Let $p$ be a hard point with massive or massless hard partons. We do not require $\sum_ip_i=0$ or impose any restriction on the Gram matrix of the $p_i$. Let the color vector $|\psi\rangle$ obey {\rm(W$_p$)}. Then for every $m$ and every $r=1,\ldots,m$
\begin{align}\label{w1-strong-psi}
q_{r\mu_r}\,\bJ_\red^{a_1\cdots a_m\,\mu_1\cdots\mu_m}(q_1,\ldots,q_m)\,|\psi\rangle\,=\,0
\end{align}
with the other $m-1$ Lorentz indices free, as an identity of formal tensors at the hard point. The coefficient of every tensor monomial vanishes as a rational function of the soft invariants. At nonsingular kinematics the identity thus holds in every integer dimension admitting the hard point. As a formal tensor identity it also applies in dimensional regularization, $D=4-2\epsilon$.
\end{lemma}

\vskip 3pt
{\it Proof.} Fix $r$ and let $P\equiv q_{r\mu_r}\bJ_\red^{\mu_1\cdots\mu_m}|\psi\rangle$, a formal tensor at the hard point in the indices $\mu_s$, $s\neq r$, with coefficients that are color vectors.

(a) {\it Weak Ward identity for $\bJ_\red$.} On a configuration transverse on the legs $s\neq r$, each of the $m$ legs of $(e_1,\ldots,q_r,\ldots,e_m)$ is transverse to its momentum, and lemma~\ref{w1-lem-transverse} and (W$_p$) give
\begin{align}\label{w1-weak-red}
P(e)\,=\,\bJ_\red(e_1,\ldots,q_r,\ldots,e_m)|\psi\rangle\,=\,\bJ_{\rm F}(e_1,\ldots,q_r,\ldots,e_m)|\psi\rangle\,=\,0
\end{align}
in the dimension of (W$_p$), for all soft momenta outside a proper algebraic subset.

(b) {\it No self-momentum monomials in $P$.} Contracting $q_r$ into the slot $r$ of a monomial of $\bJ_\red$ turns $v^{\mu_r}$ into the invariant $q_r\cdot v$ and $g^{\mu_r\mu_t}$ into $q_r^{\mu_t}$ with $t\neq r$, and leaves the other factors unchanged. By lemma~\ref{w1-lem-monomials}, no monomial of $P$ contains a factor $q_s^{\mu_s}$.

(c) By (a), lemma~\ref{w1-lem-vanishing} applies to $P$ with $S=\{1,\ldots,m\}\setminus\{r\}$ (component by component in color space): every monomial of $P$ contains a factor $q_s^{\mu_s}$. By (b) none does. Hence every coefficient of $P$ vanishes, and so does $P(e)$ in every dimension. \hfill$\square$

\vskip 3pt
{\it In coordinates.} For $D_{\rm aux}\ge\rho+2m-1$ and generic soft momenta the symbols of \S\,\ref{w1-app-notation} are algebraically independent as functions of the $e_s$, and (a) and (b) give $P=0$ directly: $P(e)$ vanishes where all the $e_s\cdot q_s$ ($s\neq r$) vanish and does not depend on them. Lemma~\ref{w1-lem-vanishing} needs instead the dimension of (W$_p$), which is lower for $m\ge4$.

\subsection{The weak Ward identity on color singlets}
\label{w1-app-amplitude}

\begin{lemma}[the weak Ward identity on color singlets]\label{w1-thm-ward-app}
Let $p$ be a hard point with massive or massless hard partons in arbitrary color representations, and $\ket{\psi}$ a color singlet of the hard partons, $\sum_i\bT_i^a\ket{\psi}=0$, that does not depend on the soft momenta. Then $\ket{\psi}$ obeys {\rm(W$_p$)}. Hence \eqref{w1-strong-psi} holds on $\ket{\psi}$ as an identity of formal tensors in the soft variables at that point, in every dimension. In particular, it holds on the color vector $\ket{\mathcal{M}_n(p)}$ of every spin component of any hard amplitude at $p$. This applies in $D$ or in four dimensions, at tree level or at any loop order, whether or not all hard particles are colored.
\end{lemma}

{\it Proof.} Consider the gauge theory in which the hard partons are complex scalar fields $\phi_i$ in their color representations, with masses $m_i^2=p_i^2$ and minimal coupling to the gluons. It also contains a color-neutral scalar source $\chi$ and the gauge-invariant, derivative-free contact term $\chi\,\bar\psi_{c_1\cdots c_n}\phi_1^{c_1}\cdots\phi_n^{c_n}+{\rm h.c.}$, where $\bar\psi$ is the conjugate of the singlet tensor $\psi$ (the conjugations chosen according to the crossing of each line). For on-shell scalar legs the tree form factor of this local operator is proportional to $\ket{\psi}$. The source supplies the total outgoing momentum, including any emitted soft momenta. Its virtuality is unrestricted, so the hard point stays fixed in the soft limit. Gauge invariance gives the same on-shell Ward identity for the emitted gluons, with no emission from the source or the derivative-free vertex. The soft current of the scalar lines is the current $\bJ$ of \S\,\ref{sec-sev}, which depends on the hard partons only through their momenta and color charges (the seagull vertices of the scalars are subleading in the simultaneous soft limit). The hard spins, on which it acts as the identity, are absent. (W$_p$) for $\ket{\psi}$ is then \eqref{full-ward} for this theory at the point $p$, in the following form.
\begin{itemize}[leftmargin=2.4em, itemsep=0.1em, topsep=0.2em]
\item[(i)] {\it Dimension.} Section~\ref{sec-full-properties} derives~\eqref{full-ward} from just two inputs. The first is the on-shell Ward identity for the tree form factor with $n+m$ external partons and transverse spectators. At tree level this is the Slavnov--Taylor identity~\cite{Taylor:1971ff,Slavnov:1972fg}, which holds in any gauge theory with matter. The second is the factorization formula \eqref{soft-factorization-general}. Neither depends on the dimension because the tree-level Feynman rules contain no explicit dimension dependence and we form only scalar products of the external vectors. Applied to the auxiliary theory, the derivation gives \eqref{full-ward} on $\ket{\psi}$ at the point $p$ for every $D_{\rm aux}$, in particular for $D_{\rm aux}\ge\rho+m+1+\lfloor(m-1)/2\rfloor$, with the soft momenta and the vectors $e_s$ in a $D_{\rm aux}$-dimensional Minkowski space that contains the hard momenta. The hard particles are scalars, so no spin state has to be continued to $D_{\rm aux}$ dimensions.
\item[(ii)] {\it Complex soft momenta.} At the fixed hard point, the left side of \eqref{full-ward} is a polynomial in the $e_s$ and a rational function of the $q_s$. Real null vectors are Zariski-dense in the complex null cone: $q=\lambda\,(1+t^2,\,2t,\,1-t^2)$, $\lambda\in\mathbb{C}\setminus\{0\}$, $t\in\mathbb{C}^{D_{\rm aux}-2}$, $t^2=\sum_kt_k^2$, is a rational parametrization with real coefficients whose image, the null vectors with $q^0+q^{D_{\rm aux}-1}\neq0$, is dense in the null cone. Real $\lambda>0$ and real $t$ give the physical momenta. Every $e$ with $e\cdot q=0$ is $e=f-\zeta\,(f\cdot q)/(\zeta\cdot q)$ for a fixed $\zeta$ with $\zeta\cdot q\neq0$ (take $f=e$). Composed with these parametrizations, the left side of \eqref{full-ward} is a rational function of the parameters that vanishes on an open set of real values (physical soft momenta, $\lambda>0$), hence identically. So \eqref{full-ward} holds for complex soft momenta outside a proper algebraic subset.
\item[(iii)] {\it Complex hard points.} Tree amplitudes are rational functions of the momenta, and the Ward identity and factorization formula are identities between these functions. The derivation is therefore algebraic and applies equally at complex hard points.
\end{itemize}
Lemma~\ref{w1-prop-strong}, applied at the point $p$, gives the rest. By color conservation, the color vector of a hard amplitude at a fixed point and for fixed external states is such a singlet, regardless of dimension, external spins or loop order. \hfill$\square$

\vskip 3pt
{\it Proof of theorem~\ref{w1-thm-ward}.} Combining lemmas~\ref{w1-thm-ward-app} and~\ref{w1-prop-strong} gives the theorem. The polarization sum then follows as shown after corollary~\ref{w1-cor-polsum} in \S\,\ref{sec-A6-strong}. \hfill$\square$

{\vskip 5pt
{\bf The auxiliary dimension.} The weak Ward identity \eqref{full-ward} applies directly
to a tree-level QCD amplitude with physical hard spins. The auxiliary scalar theory
keeps only the hard color vector, so it also covers four-dimensional external states
and loop-corrected hard amplitudes. The soft current remains at tree level.
Lemma~\ref{w1-lem-vanishing} uses \eqref{full-ward} in dimension
$D_{\rm aux}\ge\rho+m+1+\lfloor(m-1)/2\rfloor$. For four generic massless hard
momenta summing to zero ($\rho=3$) and $m=4$, this requires at least nine dimensions.
In lower dimensions Gram relations can mask a nonzero formal polynomial.
The dimension bound is needed only to prove the coefficient identities.
Once established, the strong Ward identity applies also in conventional dimensional regularization.}

\subsection{The deletion rule}
\label{w1-app-consequences}

\begin{corollary}[the reduced form is the transverse projection]\label{w1-cor-proj}
As a formal tensor, $\bJ_\red$ is obtained from $\bJ_{\rm F}$ by deleting every monomial that contains a factor $q_s^{\mu_s}$ for some $s$. Equivalently, $\bJ_\red(e)=\bJ_{\rm F}(e)\big|_{e_s\cdot q_s\to0}$, and
\begin{align}\label{w1-proj}
\bJ_{\rm F}^{\mu_1\cdots\mu_m}-\bJ_\red^{\mu_1\cdots\mu_m}\,=\,\sum_{s=1}^{m}q_s^{\mu_s}\,Y_s^{\mu_1\cdots\widehat{\mu_s}\cdots\mu_m}
\end{align}
for some formal tensors $Y_s$ (the hat marks the omitted index $\mu_s$), in the setting {\rm(G)} and at every hard point. The same holds for $\mathbf{H}_i(B)$, $\mathbf{J}_i(B)$, $\bK_i(B)$ and for the chain coefficients. To obtain the open chain coefficient $\widehat\Gamma_i(w)$ of $\bK_{i,\red}(B)$ from the open chain coefficient $\Gamma_i(w)$ of $\bK_{i,{\rm F}}(B)$, delete every monomial in which a soft momentum carries its own Lorentz index. Equivalently, its contraction with the $e_s$ is obtained from $\gamma_i(w;e)$ by deleting every monomial containing a factor $q_s\cdot e_s$. This gives the reduced open chain coefficient as defined in~\eqref{K-from-gamma}, where we set $q_s\cdot e_s=0$ at the end.
\end{corollary}

{\it Proof.} Let $\mathcal{X}$ be any of these objects and $\Delta=\mathcal{X}_{\rm F}-\mathcal{X}_\red$. By lemma~\ref{w1-lem-transverse}, $\Delta(e)=0$ on every configuration transverse on all its legs, at every hard point and in every dimension. Lemma~\ref{w1-lem-vanishing}, applied with $S$ the set of all legs of $\mathcal{X}$ in a dimension $D_{\rm aux}\ge\rho+m+1+\lfloor m/2\rfloor$, then shows that every monomial of $\Delta$ at a hard point contains some $q_s^{\mu_s}$. This dimension suffices for every $\mathcal{X}$, which has at most $m$ legs, and may be chosen because lemma~\ref{w1-lem-transverse} holds in every dimension. At a hard point whose momenta are linearly independent with a nondegenerate Gram matrix, one may take $b_a=p_a$. Then $\mathbb{K}_p$ is the field $\mathbb{K}$ of the setting (G), whose invariants are independent variables, so the statement holds in the setting (G) as well. Split $\mathcal{X}_{\rm F}=\mathcal{X}_0+\mathcal{X}_1$, with $\mathcal{X}_1$ the monomials that contain some $q_s^{\mu_s}$. Then $\mathcal{X}_0-\mathcal{X}_\red=\Delta-\mathcal{X}_1$. The left side contains no such monomial (lemma~\ref{w1-lem-monomials}), while the right side contains only such monomials. Both sides therefore vanish. \hfill$\square$

\vskip 5pt
{\bf The Feynman-gauge form.} Step (a) of the proof of lemma~\ref{w1-prop-strong} holds for $\bJ_{\rm F}$ by (W$_p$). Applying lemma~\ref{w1-lem-vanishing} to $q_{r\mu_r}\bJ_{\rm F}|\psi\rangle$ shows that every monomial contains some $q_s^{\mu_s}$, $s\neq r$. Step (b) fails. From \eqref{w1-proj} and \eqref{w1-strong-psi}, omitting the term $s=r$ because $q_r^2=0$, we obtain
\begin{align}\label{w1-feynman}
q_{r\mu_r}\bJ_{\rm F}^{\mu_1\cdots\mu_m}|\psi\rangle\,=\,\sum_{s\neq r}q_s^{\mu_s}\;q_{r\mu_r}Y_s^{\mu_1\cdots\widehat{\mu_s}\cdots\mu_m}|\psi\rangle\,,
\end{align}
which vanishes for transverse $e_s$ as required by the weak Ward identity. It need not vanish in general because the Feynman vertex contracts a block with its own momentum (lemma~\ref{w1-lem-monomials} and the paragraph after its proof), and nothing removes the resulting monomials $q_s^{\mu_s}$. At $m=2$, with $\Gamma_i^{\mu_1\mu_2}(12)-\widehat\Gamma_i^{\mu_1\mu_2}(12)=(p_i^{\mu_1}q_2^{\mu_2}-p_i^{\mu_2}q_1^{\mu_1})/(x_{i,12}\,s_{12})$,
\begin{align}\label{w1-feynman-m2}
q_{1\mu_1}\bJ_{\rm F}^{a_1a_2\,\mu_1\mu_2}|\psi\rangle\,=\,if^{a_1a_2c}\,\frac{q_2^{\mu_2}}{s_{12}}\,\sum_i\frac{x_{i1}}{x_{i,12}}\,\bT_i^c\,|\psi\rangle\,,
\end{align}
which vanishes against a transverse $e_2$, as the weak Ward identity requires, but need not vanish with the index $\mu_2$ free, since the weight $x_{i1}/x_{i,12}$ can depend on the line. For two hard partons it is $if^{a_1a_2c}(q_2^{\mu_2}/s_{12})\big[x_{1,1}/x_{1,12}-x_{2,1}/x_{2,12}\big]\bT_1^c|\psi\rangle$. Even on color singlets, the physical and $-g$ polarization sums for $\bJ_{\rm F}$ can therefore differ ((\paperref{C2-feynman-square}{2.13}) in~\cite{SoftGluons:III}).

\vskip 5pt
{\bf Two gluons, explicitly.} For the reduced current, with $\bJ(12)=\operatorname{Sym}(\bK(1),\bK(2))+\bK(12)$ and $\bK(r)=\sum_i\bT_i^{a_r}\,\mathcal{S}_i^{\mu_r}(q_r)$, the contraction $q_{1\mu_1}\bK(1)=\sum_i\bT_i^{a_1}$ is the total charge, so on a color singlet
\begin{align}
q_{1\mu_1}\bJ(12)|\psi\rangle
\,&=\,\tfrac12\Big[\sum_i\bT_i^{a_1},\bK(2)\Big]|\psi\rangle+q_{1\mu_1}\bK(12)|\psi\rangle
\nonumber\\*
&=\,if^{a_1a_2c}\sum_i\bT_i^c\,\Big[\tfrac12\mathcal{S}_i^{\mu_2}(q_2)+q_{1\mu_1}\widehat\Gamma_i^{\mu_1\mu_2}(12)\Big]|\psi\rangle\,,
\label{w1-m2}
\end{align}
and the two-gluon kernel~\eqref{K2}, whose first square bracket is $\widehat\Gamma_i^{\mu_1\mu_2}(12)$, gives $\tfrac12\mathcal{S}_i^{\mu_2}(q_2)+q_{1\mu_1}\widehat\Gamma_i^{\mu_1\mu_2}(12)=q_1^{\mu_2}/(2q_1\cdot q_2)$. This contribution is the same on every line and cancels by color conservation. With $V_3$, the bracket acquires the line-dependent term $x_{i1}\,q_2^{\mu_2}/(x_{i,12}\,s_{12})$ in~\eqref{w1-feynman-m2}.

\subsection{Remarks}
\label{w1-app-remarks}

{\bf The setting (G).} On a color singlet $\ket{\psi}$ that does not depend on the kinematics, \eqref{w1-strong-psi} holds at every hard point by lemma~\ref{w1-thm-ward-app}, and hence in the setting (G), as in the proof of corollary~\ref{w1-cor-proj}: every coefficient of $q_{r\mu_r}\bJ_\red\ket{\psi}$ vanishes identically as a rational function of the invariants.

\vskip 5pt
{\bf Role of the reduced vertex.} The vertex $V_3^{\rm red}$ avoids contractions of a block with its own momentum. Consequently no soft momentum carries its own index. The proof of strong conservation on the color vectors of lemma~\ref{w1-prop-strong} applies to any current with this property that agrees with $\bJ_{\rm F}$ on transverse configurations. Corollary~\ref{w1-cor-proj} identifies any such current with $\bJ_\red$. The projection (A.1) in~\cite{Catani:2019nqv} applies the physical polarization tensor $d^{\mu\nu}(q_\ell,n_\ell)$ of corollary~\ref{w1-cor-polsum}, denoted $\tilde d(q_\ell;n_\ell)$ there, to each index. This introduces terms proportional to $q_\ell^{\mu_\ell}$. The projected current therefore falls outside this uniqueness argument.

\section{Proof of the collinear merging}\label{app-collinear}

We first bound the pole of each ordered tree and then derive \eqref{collinear-factorization} by summing the trees that saturate the bound in lemma~\ref{lem-blocks-merge}. Finally, we exhibit open tensor components that attain the bound before contraction with physical polarizations.

\vskip 3pt
{\it Proof of lemma~\ref{lem-blocks-merge}.} Iterating \eqref{u-recursion} down to the leaves writes $u^{\alpha}_w(e)$ as a sum over the
ordered trees over the word $w$, the $k=1$ case of the ordered-forest expansion of
appendix~\ref{app-forest}. These are rooted plane trees with two or three ordered daughters per
internal vertex and the letters of $w$, in order, as leaves. A tree $T$ contributes one factor
$1/s_{L(\mathsf{v})}$ per internal vertex $\mathsf{v}$, the root line included, where $L(\mathsf{v})$
is the set of leaves below $\mathsf{v}$. Each cubic vertex contributes a factor $V_3$, linear in the momenta $q_{L(\cdot)}$ of its
two daughters, and each quartic vertex a momentum-independent factor $V_4$. By
\eqref{collinear-kinematics}, every vertex factor is regular at $\delta=0$. Equations~\eqref{collinear-sigma}--\eqref{collinear-s-limit} and (G3) also guarantee regularity for all
propagators, including those with mixed leaf sets, except those with $L(\mathsf{v})\subseteq B$, which carry
$1/(\delta^2\sigma_{L(\mathsf{v})})$.
Hence the contribution of $T$ is $O(\delta^{-2\mathsf{n}(T)})$ with
\begin{align}\label{collinear-tree-count}
\mathsf{n}(T) \,=\, \sharp\big\{\mathsf{v}\in V(T)\ :\ L(\mathsf{v})\subseteq B\big\}\,.
\end{align}
The set $V_B(T)$ of vertices with $L(\mathsf{v})\subseteq B$ is closed downwards: if
$\mathsf{v}\in V_B(T)$, then so is every vertex below it. It is thus the disjoint union of the full
subtrees $T_1,\ldots,T_{\mathsf{d}}$ below its maximal elements, whose leaf sets $L_1,\ldots,L_{\mathsf{d}}$ are disjoint
subsets of $B$ with $|L_a|\ge2$ and $\sum_a|L_a|\le c$. By the tree condition
\eqref{soft-tree-power-count} a rooted tree with leaf set $L$ whose internal vertices have two or
three daughters has $v_3+v_4$ internal vertices with $|L|-1=v_3+2v_4$, hence at most $|L|-1$ of
them, with equality if and only if it is purely cubic. Therefore
\begin{align}\label{collinear-tree-bound}
\mathsf{n}(T) \,=\, \sum_{a=1}^{\mathsf{d}}\sharp V(T_a)
\,\le\, \sum_{a=1}^{\mathsf{d}}\big(|L_a|-1\big)
\,\le\, c \,-\, \mathsf{d} \,\le\, c-1\,,
\end{align}
where the last inequality assumes $\mathsf{d}\ge1$. If $\mathsf{d}=0$, then $\mathsf{n}(T)=0$, which also gives the bound for $c\ge1$. For $c=0$ all invariants are independent of $\delta$, completing (i). For (ii), a single cluster letter is always consecutive. When $c\ge2$, equality in \eqref{collinear-tree-bound} requires $\mathsf{d}=1$, $|L_1|=c$ and a purely cubic $T_1$. All $c$ cluster letters must therefore be the leaves of a single subtree rooted at $\mathsf{v}^{\star}$. These leaves form a consecutive subword in an ordered tree, proving (ii), and the absence of quartic vertices within this subtree proves the last assertion of (iv).

For (iii) and the rest of (iv), let $c=b$ and $w=w'vw''$. The trees saturating the bound are
in bijection with pairs consisting of an ordered tree $\check T$ over the merged word $w'\,\check r\,w''$
and a purely cubic ordered tree $T^{\star}$ over $v$. Contracting the subtree below
$\mathsf{v}^{\star}$ to a single leaf $\check r$ gives $\check T$. Grafting $T^\star$ back onto that leaf recovers the original tree. The
bijection matches the factors. On the $T^{\star}$ side, the $b-1$ propagators are
$1/(\delta^{2}\sigma_{L(\cdot)})$ and the momenta entering the cubic vertices are
$q_{L(\cdot)}=z_{L(\cdot)}P+O(\delta)$, so that $\delta^{2(b-1)}T^{\star}$ tends to the expression
generated by \eqref{collinear-merge-recursion}--\eqref{collinear-merge-vertex}, which is (iv).
The root propagator $1/(\delta^2\sigma_v)$ of $T^{\star}$ contributes to the merging vector after the powers of the collinear parameter are factored out,
so the merged leaf $\check r$
of $\check T$ carries none. On the $\check T$ side every propagator has
$L(\mathsf{v})\not\subseteq B$ and every momentum $q_{L(\mathsf{v})}$ contains the whole cluster or
none of it, so by \eqref{collinear-sigma}--\eqref{collinear-x-limit} each tends to its value on the merged label set,
$q_{L(\mathsf{v})}\to \check q_{\check L(\mathsf{v})}$ and $s_{L(\mathsf{v})}\to\check s_{\check L(\mathsf{v})}$,
with the limiting propagator denominators nonzero by (G3). Summing over all such pairs of trees gives \eqref{collinear-block-merge}.
Contracting the root index with $p_i$ gives the statement for $h_i(w;e)$, and collecting the words of
$S$ gives it for $\mathbf{H}_i(S)$. Finally, since its denominators are nonzero by (G2), the recursion
\eqref{collinear-merge-recursion} has a unique solution, so
the limit \eqref{collinear-merge} exists and is $\delta$-independent. $\square$

\vskip 3pt
{\it Proof of \eqref{collinear-factorization}.} Take $X\supseteq B$ and read \eqref{sev-master} and
\eqref{K-master}, both sums over the ordered set partitions $(B_1,\ldots,B_k)\in\operatorname{OP}(X)$. Let $h$ be
the number of these $k$ blocks that meet $B$, and set $c_{B_l}=|B_l\cap B|$. By part (i) of lemma~\ref{lem-blocks-merge} the product of blocks in either
formula is of order
\begin{align}\label{collinear-partition-count}
\prod_{l=1}^{k}\mathbf{H}_i(B_l) \,=\, O\big(\delta^{-2\sum_l (c_{B_l}-1)^{+}}\big)
\,=\, O\big(\delta^{-2(b-{h})}\big)\,,
\qquad (c-1)^{+}\equiv\max(c-1,0)\,,
\end{align}
since the $c_{B_l}$ of the ${h}$ blocks that meet $B$ sum to $b$. The first Eulerian idempotent $E$ combines
products of the same $k$ blocks with fixed coefficients and hence preserves this upper bound. The weight
$\mathcal{E}_i$ is $O(\delta^{0})$ by \eqref{collinear-x-limit} and (G1). The strongest possible singularity occurs for ${h}=1$, and every term with ${h}\ge2$ is suppressed by
$\delta^{2(h-1)}$ relative to this bound. Thus only terms in which the cluster is emitted at a single
eikonal insertion can contribute to the coefficient of $\delta^{-2(b-1)}$.

Only ordered partitions with exactly one block $B_{l}\supseteq B$ survive, with every
other block disjoint from $B$. The map $(B_1,\ldots,B_k)\mapsto(\check B_1,\ldots,\check B_k)$ is a bijection
from that set onto the ordered set partitions of $\check X$, preserving $k$ and the order of the
blocks. The weights tend to the merged weights by \eqref{collinear-weights}, and the
blocks disjoint from $B$ are $\delta$-independent and equal to their merged counterparts. By part (iii) of lemma~\ref{lem-blocks-merge},
$\delta^{2(b-1)}\mathbf{H}_i(B_l)$ tends to $\sum_{v}\check{\mathbf{H}}_i(\check B_l)$ with the merged
letter replaced as in \eqref{collinear-factorization}. Every term
is multilinear in the blocks and contains the merged letter exactly once, so the sum over the $b!$ words
$v$ factors out of the whole expression. Term by term, \eqref{sev-master} and \eqref{K-master} therefore reduce to the same formulas on the merged label set, which is
\eqref{collinear-factorization} for $\mathbf{J}_i$ and for $\mathbf{K}_i$. In the word
form \eqref{j-word}--\eqref{gamma-word} the same bijection, now between the divisions of the word
$w=w'vw''$ whose cluster letters lie in one piece and the divisions of
$\check w=w'\check r w''$, gives it coefficient by coefficient. By part (ii), the coefficients of the
words in which the letters of $B$ are not consecutive vanish at this order. For
the full current and its exponent, the argument is unchanged. The exponent $\mathbf{K}(X)$ in \eqref{full-current-master} is a sum of
terms each already covered. In \eqref{full-current-assign} an assignment that splits the cluster
over $\mathsf{j}$ hard lines carries $\prod_i\mathbf{J}_i(X_i)=O(\delta^{-2(b-\mathsf{j})})$ by
\eqref{collinear-partition-count} applied line by line. At leading power the whole cluster thus
goes to one line, and the assignments of $X$ that survive are in bijection with the assignments of
$\check X$. $\square$

\vskip 3pt
{\it Proof that the maximal pole is attained.} Fix a word $v=v_1\cdots v_b$ and take every $e_{v_j}=n$, with $n^2=0$ and
$P\cdot n>0$. Choose
\begin{align}\label{merging-positive-witness}
 z_{v_j}=\frac{2^{b-j}}{2^b-1}.
\end{align}
These fractions sum to one, and every fraction exceeds the sum of the later ones. In the space-like subspace orthogonal to $P$ and $n$, choose
pairwise distinct transverse velocities $k_{\perp v_j}/z_{v_j}$ and subtract their
$z$-weighted mean. This ensures $\sum_j k_{\perp v_j}=0$ and preserves their
differences, so by the second form of \eqref{collinear-sigma} all $\sigma_S$ with $|S|\ge2$ are strictly positive.
By \eqref{collinear-merge-vertex} and $n^2=0$, the frozen vertex satisfies
\begin{align}\label{merging-common-null-vector}
 V_3^{\alpha\mu\nu}(z_CP,z_DP)n_\mu n_\nu
 =(z_C-z_D)(P\newcdot n)n^\alpha.
\end{align}
Consequently $M_B(v)=a(v)\,n$, where $a(r)=1$ for a single letter $r$ and, by \eqref{collinear-merge-recursion},
\begin{align}\label{merging-positive-recursion}
 a(v)=\frac{P\newcdot n}{\sigma_v}
       \sum_{v=CD}(z_C-z_D)a(C)a(D)>0.
\end{align}
The same recursion determines $a$ on every consecutive subword of $v$. For each consecutive split, the first fraction in $C$ already exceeds
$z_D$, so induction on the word length gives positivity term by term. Thus no merging
vector vanishes identically. Each component of $M_B(v)$ is a rational function on the configuration space and is regular wherever (G2) holds. For fixed collinear direction and auxiliary vector, the fractions, transverse momenta and test vectors vary in a nonempty Zariski-open subset of the affine space defined by their linear constraints. This subset is irreducible. At least one component does not vanish at the witness, which satisfies (G2), so the zero set of $M_B(v)$ is contained in a proper algebraic subset. Relabeling gives a witness for every
word, and the common complement of their finitely many zero sets is
dense and open. For $\mathbf{J}_{\rm red}$, the reduced vertex \eqref{vertex-g3-reduced} at the frozen momenta, contracted with $n$ twice, gives $2(z_C-z_D)(P\cdot n)\,n^{\alpha}$, so the same witness gives $M_B(v)=2^{\,b-1}a(v)\,n$. $\square$

\vskip 3pt
{\it Several clusters.} To prove \eqref{collinear-several} for several disjoint clusters, we apply the proofs of lemma~\ref{lem-blocks-merge} and \eqref{collinear-factorization} to each cluster separately. The bound \eqref{collinear-tree-bound} holds for each cluster separately, with $c$ replaced by $|S\cap B_d|$. A tree term multiplied by $\prod_d\delta_d^{2(b_d-1)}$ is therefore a rational function of the $\delta_d$ with no denominator vanishing at the origin: every invariant that vanishes there is exactly $\delta_d^2\sigma_S$ with $S\subseteq B_d$, and every other one has a nonzero limit. Its value at the origin vanishes unless every bound is saturated. The saturating trees are in bijection with the pairs formed by a merged tree and one purely cubic subtree for each cluster. The attachment weights see each cluster only through $P_d$, since every surviving block and every prefix contains all or none of it. Regularity at the origin bounds the remainder by $O(\sum_d|\delta_d|)$.

\section{Proof of the hierarchy factorization}
\label{app-hierarchy}

To prove theorem~\ref{thm-hierarchy} under hypotheses (H1)--(H3), we expand the tree-level representation~\eqref{sev-master}--\eqref{full-current-assign} in powers of $\tau$ and factor out the softest group at each step. Two power-counting arguments identify the diagrams that can contribute at leading power. The cubic vertex produces eikonal insertions and longitudinal terms. The latter cancel by the Ward identity~\eqref{full-ward}, derived independently of the hierarchy limit in \S\,\ref{sec-full-properties} from the on-shell Ward identity and~\eqref{soft-factorization-general}.

For $N=1$, $G_1=X$ and $\mathsf{E}_1$ is the set of the hard partons, so $\mathbf{J}(G_1;\mathsf{E}_1)$ is $\mathbf{J}(X)$ itself, \eqref{J-emitters}. For $N\ge2$, we first consider the equally spaced scaling powers $\alpha_t=t$ in \eqref{hierarchy-scaling}, for
which $\Delta=1$. The last step of the proof extends the result to arbitrary gaps. The soft momenta of
$X=G_1\sqcup\cdots\sqcup G_N$ are thus $q_s=\tau^{g(s)}\,\widehat q_s$ with $g(s)=t$ for $s\in G_t$, and
the $\widehat q_s$, the hard momenta and the external vectors $e_s$ are held fixed.

\vskip 5pt
{\bf Orders and three statistics of a set of labels.} For a function $\phi$ of $\tau$ let
$\mathrm{ord}\,\phi$ be the exponent of the leading term of its Laurent expansion at $\tau=0$, with
$\mathrm{ord}\,0=+\infty$. Orders add on products, $\mathrm{ord}(\phi_1\phi_2)=\mathrm{ord}\,\phi_1+\mathrm{ord}\,\phi_2$,
while on sums $\mathrm{ord}(\phi_1{+}\phi_2)\ge\min(\mathrm{ord}\,\phi_1,\mathrm{ord}\,\phi_2)$, with equality
unless the leading terms cancel. For a tensor we take the minimum order over
its components. Multiplication followed by contraction therefore gives only a
lower bound on the order, as does summation over diagrams. For a nonempty
set $S$ of soft labels put
\begin{align}\label{hier-statistics}
\Sigma(S) \,=\, \sum_{s\in S} g(s)\,,
\qquad
g_{(1)}(S) \,=\, \min_{s\in S} g(s)\,,
\qquad
g_{(2)}(S) \,=\, \text{second smallest value of } g \text{ on } S
\end{align}
($g_{(2)}$ for $|S|\ge2$, the values counted with multiplicity, so that $g_{(2)}(S)=g_{(1)}(S)$ when the
smallest value occurs twice). By (H3),
\begin{align}\label{hier-orders-xs}
\mathrm{ord}\;x_S \,=\, g_{(1)}(S)\,,
\qquad
\mathrm{ord}\;s_S \,=\, g_{(1)}(S)+g_{(2)}(S)\qquad(|S|\ge2)\,,
\end{align}
since $x_S=\sum_{s\in S}\tau^{g(s)}\,p_i\cdot\widehat q_s$ is dominated by the hardest gluons of
$S$ and $s_S=q_S^2=\sum_{r\ne r'\in S}q_r\cdot q_{r'}$ by the hardest pair. The expression for $s_S$ uses the
massless on-shell condition $q_s^2=0$. For a soft emitter momentum $P_{\iota}=q_{s'}$ in place of
$p_i$ the first statement holds with $g_{(1)}(S)$ replaced by $g(s')+g_{(1)}(S)$, by the part of (H3) with
$\widehat q_{s'}$, $s'\notin S$, in place of $p_i$. This is why (H3) covers the soft directions as well as
the hard momenta.
Step B uses the first statement for hard emitters. Step D and the proof of \eqref{hier-peel} use it
for soft emitters. In both cases we need the exact order.

\vskip 5pt
{\bf Diagrams.} A {\it diagram} $\mathcal{G}$ for $(X;\mathsf{E})$ is specified by the data of \eqref{J-emitters} together
with the trees in \eqref{BG-recursion}: (i) an assignment $X=\bigsqcup_{\iota} X_{\iota}$; (ii) for each emitter an
ordered set partition $(B^{\iota}_1,\ldots,B^{\iota}_{k_{\iota}})$ of $X_{\iota}$; (iii) for each block $B$ a rooted tree
$T_B$ with leaf set $B$ in which every internal node has two or three children. Each tree corresponds to one term of
\eqref{BG-recursion}, which generates each tree exactly once. The numbers of trees per block are thus
$\mathcal{T}_{|B|}=1,1,4,25,220,2485$ of table~\ref{tab-shapes} for $|B|=1,\ldots,6$.
Identify an internal node with the set
$S\subseteq B$ of leaves below it; $\mathcal{N}(T_B)$ is the set of internal nodes, so $|\mathcal{N}(T_B)|\le|B|-1$ and, for $|B|\ge2$, the root
is $B\in \mathcal{N}(T_B)$. The node $S$ carries the propagator $1/s_S$ and one vertex: $V_3$
with momenta $q_{S_1},q_{S_2}$ if $S$ has two children, the momentum-free $V_4$ if it has three.
Then $\mathbf{J}(X;\mathsf{E})=\sum_{\mathcal{G}}\mathcal{V}(\mathcal{G})$, and, by \eqref{hier-orders-xs}, {\it for hard
emitters}, whose momenta do not scale with $\tau$,
\begin{align}\label{hier-order-bound}
\mathrm{ord}\,\mathcal{V}(\mathcal{G}) \;\ge\; \Lambda(\mathcal{G}) \,\equiv\,
\sum_{\iota\in\mathsf{E}}\bigg[-\sum_{l=1}^{k_{\iota}}\min_{u\le l}g_{(1)}\big(B^{\iota}_u\big)\bigg]
\;+\; \sum_{B}\sum_{S\in \mathcal{N}(T_B)}\Big[o_V(S)-g_{(1)}(S)-g_{(2)}(S)\Big]\,,
\end{align}
with $o_V(S)=g_{(1)}(S)$ at a two-child node --- the momenta $q_{S_1}$ and $q_{S_2}$ entering $V_3$ are of
orders $g_{(1)}(S_1)$ and $g_{(1)}(S_2)$, whose minimum is $g_{(1)}(S)$ --- and $o_V(S)=0$ at a
three-child node. Contracting the root index of a block with the hard momentum $p_{\iota}$ introduces
no power of $\tau$. (For a gluon emitter $s$ each eikonal denominator and each
$\mathbf{H}_{(s)}(B)=\mathbf{T}_{(s)}^{a}\,q_s\cdot\mathcal{A}^{a}(B)$ acquires a factor $\tau^{g(s)}$, one per
insertion, so the two changes cancel.) Here $\mathsf{E}$ denotes the set of
hard partons. The bound \eqref{hier-order-bound} excludes diagrams with $\Lambda(\mathcal G)>-\Sigma(X)$ from the leading power. For the remaining diagrams we must still evaluate the leading coefficient.

\vskip 5pt
{\bf Step A (the block count).} {\it Let $T$ be a tree as above with leaf set $B$. Then}
\begin{align}\label{hier-lemmaA}
\Xi(T)\,\equiv\!\!\sum_{S\in \mathcal{N}(T)}\!\!\big[g_{(1)}(S)+g_{(2)}(S)-o_V(S)\big] \;\le\; \Sigma(B)-g_{(1)}(B)\,,
\end{align}
{\it with equality if and only if every internal node $S$ of $T$ satisfies}
\begin{itemize}
\item[(a)] {\it two children $S_1,S_2$: $\{g_{(1)}(S_1),g_{(1)}(S_2)\}$ is the multiset of the two smallest
values of $g$ on $S$;}
\item[(b)] {\it three children $S_1,S_2,S_3$: $\{g_{(1)}(S_1),g_{(1)}(S_2),g_{(1)}(S_3)\}$ is the multiset of
the three smallest values of $g$ on $S$, and the third smallest equals the smallest.}
\end{itemize}
{\it Consequently $\mathrm{ord}\,\mathcal{A}^{a\alpha}(B)\ge g_{(1)}(B)-\Sigma(B)$, and a tree term of
$\mathcal{A}(B)$ can reach that order only if $T$ satisfies} (a)--(b).

\vskip 3pt
{\it Proof.} We proceed by induction on $|B|$. For $|B|=1$, both sides vanish. Let the root have two children
$S_1,S_2$. Then $\Xi(T)=g_{(2)}(B)+\Xi(T_1)+\Xi(T_2)$ and, by induction and
$\Sigma(S_1)+\Sigma(S_2)=\Sigma(B)$,
\begin{align}
\Xi(T)\;\le\;g_{(2)}(B)+\Sigma(B)-g_{(1)}(S_1)-g_{(1)}(S_2)\,,
\end{align}
so \eqref{hier-lemmaA} holds as soon as $g_{(1)}(S_1)+g_{(1)}(S_2)\ge g_{(1)}(B)+g_{(2)}(B)$. But $g_{(1)}(S_1)$ and
$g_{(1)}(S_2)$ are the values of $g$ at two {\it distinct} elements of $B$, one in each child. The sum
of $g$ over any two distinct elements is at least the sum of the two smallest values, with equality
exactly when those two values are the two smallest, which is (a). For a root with three children,
$\Xi(T)=g_{(1)}(B)+g_{(2)}(B)+\sum_u\Xi(T_u)\le g_{(1)}(B)+g_{(2)}(B)+\Sigma(B)-\sum_u g_{(1)}(S_u)$, and \eqref{hier-lemmaA}
holds as soon as $\sum_u g_{(1)}(S_u)\ge2g_{(1)}(B)+g_{(2)}(B)$. The three $g_{(1)}(S_u)$ are values of $g$ at
three distinct elements, so their sum is at least the sum of the three smallest values, which is
$g_{(1)}(B)+g_{(2)}(B)$ plus the third smallest, itself at least $g_{(1)}(B)$. Equality requires both bounds to be saturated, giving
(b). In either case, equality also requires equality in every subtree, as claimed.
The order statement follows from \eqref{hier-order-bound} restricted to one block. $\square$

\vskip 5pt
{\bf Step B (the ordering count).} {\it For a hard emitter $\iota$ and an ordered set partition $(B_1,\ldots,B_k)$ of $X_{\iota}$,}
\begin{align}\label{hier-lemmaB}
\mathrm{ord}\,\mathcal{E}_{\iota}(B_1,\ldots,B_k) \,=\, -\sum_{l=1}^{k}\min_{u\le l}g_{(1)}(B_u)
\;\ge\; -\sum_{l=1}^{k}g_{(1)}(B_l)\,,
\end{align}
{\it with equality if and only if $g_{(1)}(B_1)\ge g_{(1)}(B_2)\ge\cdots\ge g_{(1)}(B_k)$, i.e.\
the blocks are ordered from the softest to the hardest, the softest at the external end.}

\vskip 3pt
{\it Proof.} The $l$-th factor of $\mathcal{E}_{\iota}$ is $1/(x_{B_1}+\cdots+x_{B_l})=1/x_{B_1\cup\cdots\cup B_l}$,
of order $-g_{(1)}(B_1\cup\cdots\cup B_l)=-\min_{u\le l}g_{(1)}(B_u)$ by \eqref{hier-orders-xs}. Each term of
the sum obeys $\min_{u\le l}g_{(1)}(B_u)\le g_{(1)}(B_l)$, with equality for every $l$ exactly when the
sequence $g_{(1)}(B_l)$ is weakly decreasing. $\square$

\vskip 5pt
{\bf The leading power.} {\it $\mathrm{ord}\,\mathbf{J}(X;\mathsf{E})\ge-\Sigma(X)$; in
particular $\mathbf{J}(X)=O(\tau^{-\Sigma(X)})$. A diagram can reach that order only if, on every
emitter, the blocks are ordered by weakly decreasing $g_{(1)}$, and every block tree satisfies}
(a)--(b) {\it of step A.}

\vskip 3pt
{\it Proof.} Insert \eqref{hier-lemmaA} and \eqref{hier-lemmaB} in \eqref{hier-order-bound}:
\begin{align}
\Lambda(\mathcal{G})\;\ge\;\sum_{\iota}\Big[-\sum_l g_{(1)}(B^{\iota}_l)\Big]+\sum_B\big[g_{(1)}(B)-\Sigma(B)\big]
\;=\;-\sum_B\Sigma(B)\;=\;-\Sigma(X)\,,
\end{align}
the blocks $B$ running over all blocks of all emitters. Equality in $\Lambda(\mathcal{G})=-\Sigma(X)$ requires
equality in both bounds. $\square$

\vskip 3pt
This proves the power counting in \eqref{hier-theorem}. The current is no more singular than
the product of the group currents, $\tau^{-\Sigma(X)}$. We now identify the coefficient of this power
without assuming that it is nonzero on any particular hard state $\ket{\mathcal{M}_n}$.

\vskip 5pt
{\bf The induction step.} Write $S=G_N$ for the softest group, all of whose gluons carry $g=N$, and
${\bar S}=G_1\cup\cdots\cup G_{N-1}$, so $X={\bar S}\sqcup S$; every gluon of ${\bar S}$ has $g<N$, and $\mathsf{E}$ is the
set of hard partons. We prove
\begin{align}\label{hier-peel}
\mathbf{J}({\bar S}\sqcup S;\mathsf{E})\ket{\mathcal{M}_n}
\,=\, \Big[\mathbf{J}\big(S;\mathsf{E}\mathbin{\sqcup} {\bar S}\big)\,\mathbf{J}({\bar S};\mathsf{E})
\,+\,O\big(\tau^{-\Sigma(X)+1}\big)\Big]\ket{\mathcal{M}_n}\,.
\end{align}
We can iterate \eqref{hier-peel}. The factor $\mathbf{J}(S;\mathsf{E}\mathbin{\sqcup} {\bar S})$ requires no expansion of
its own. It is homogeneous of degree $-|S|$ in the $S$-momenta and of degree $0$ in {\it each} emitter
momentum separately: on an emitter with $k$ insertions the $k$ eikonal denominators give $-k$ and
the $k$ blocks $\mathbf{H}_{\iota}$ give $+k$. It is thus {\it exactly} $\tau^{-N|S|}$ times a
$\tau$-independent quantity. Applying \eqref{hier-peel} to $X$, then to ${\bar S}$, and so on down to
$G_1$, and multiplying the error of each step by the exact powers of $\tau$ carried by the factors
already peeled off, gives \eqref{hier-theorem} for $\alpha_t=t$, with the absolute error
$O(\tau^{-\Sigma(X)+1})$.

\vskip 5pt
{\bf Step C (structure of the leading diagrams).} {\it Let $\mathcal{G}$ be a diagram of
$\mathbf{J}({\bar S}\sqcup S;\mathsf{E})$ with $\Lambda(\mathcal{G})=-\Sigma(X)$. Then}
\begin{itemize}
\item[(i)] {\it on every emitter, every block contained in $S$ precedes every block meeting ${\bar S}$;}
\item[(ii)] {\it in the tree of a block $B$ meeting ${\bar S}$, an internal node $S'$ with
$|S'\cap {\bar S}|\ge2$ has all its children meeting ${\bar S}$, and an internal node $S'$ with $|S'\cap {\bar S}|=1$ has
two children, one containing the unique element $s$ of $S'\cap {\bar S}$ and the other contained in $S$;
a node with $S'\cap {\bar S}=\emptyset$ is unconstrained;}
\item[(iii)] {\it hence the $S$-content of $B$ is partitioned into blocks, each attached to one leaf
$s\in B\cap {\bar S}$. The blocks on each leaf form a chain of two-child nodes, an ordered ladder
along that leg. After contraction of the ladders, the nodes with $|S'\cap {\bar S}|\ge2$ form a
tree on $B\cap {\bar S}$ which satisfies} (a)--(b) {\it of step A for the labels of ${\bar S}$ alone. No $S$-gluon
attaches to an internal line of the ${\bar S}$-tree, and no vertex joining an $S$-part to an ${\bar S}$-part is
quartic.}
\end{itemize}

\vskip 3pt
{\it Proof.} (i) follows from step B. A block contained in $S$ has $g_{(1)}=N$, whereas a block meeting ${\bar S}$ has
$g_{(1)}<N$. The leading orderings are weakly decreasing in $g_{(1)}$. For (ii), apply (a)--(b) of step A to
a node $S'$ of a block tree. If $|S'\cap {\bar S}|\ge2$, the two smallest values of $g$ on $S'$ are the two
smallest on $S'\cap {\bar S}$, both $<N$, so at a two-child node both children have $g_{(1)}<N$ and hence meet
${\bar S}$. At a three-child node the three smallest values of $g$ on $S'$ must be attained by the three
children and the third smallest must equal the smallest, which forces $|S'\cap {\bar S}|\ge3$ and again every
child to meet ${\bar S}$. A node with $|S'\cap {\bar S}|=2$ therefore cannot have three children: its third
smallest value is $N$ and its smallest $<N$. If $S'\cap {\bar S}=\{s\}$, the two smallest values of $g$ on
$S'$ are $g(s)$ and $N$. A three-child node would need the third smallest, $N$, to equal the smallest,
$g(s)<N$, and is excluded. A two-child node needs $\{g_{(1)}(S_1),g_{(1)}(S_2)\}=\{g(s),N\}$, i.e.\ one
child contains $s$ and the other is contained in $S$. If $S'\cap {\bar S}=\emptyset$ every value of $g$ on
$S'$ equals $N$ and (a), (b) hold automatically.
To deduce (iii) from (ii), observe that every $S$-gluon of $B$ lies in a {\it maximal} subtree of $T_B$ whose leaf
set is contained in $S$. Such a subtree exists because the leaf itself qualifies. The maximal subtree is a
child of the node we denote by $S'$. Since $B$ meets ${\bar S}$, $S'$ exists and $|S'\cap {\bar S}|\ge1$. By (ii) a node
with $|S'\cap {\bar S}|\ge2$ has no child contained in $S$, whence $|S'\cap {\bar S}|=1$: every $S$-gluon hangs,
inside a block of $S$, on a node attached to a single ${\bar S}$-leaf $s$. The nodes with $S'\cap {\bar S}=\{s\}$
form a ladder running up from the leaf $s$. The ladder ends at the first node with
$|S'\cap {\bar S}|\ge2$, or at the root. The nodes with $|S'\cap {\bar S}|\ge2$ split $B\cap {\bar S}$ into two or three
nonempty parts and therefore assemble, once the ladders are contracted, into a tree on $B\cap {\bar S}$. The
conditions (a)--(b) on $S'$ involve only values of $g$ on ${\bar S}$ and hence coincide with
the conditions (a)--(b) for the set $S'\cap {\bar S}$. $\square$

\vskip 5pt
{\bf Step D (the dressed leg).} {\it Let $s$ be a leaf with $g(s)<N$, carrying a ladder of
blocks $C_1,\ldots,C_p\subseteq S$, numbered from the on-shell end inward, and let $v$ be the vector
in the slot $\mu_s$ at the on-shell end, with $v\cdot q_s=0$. Then, at leading order in
$\tau$, the value of the dressed leg with its inner Lorentz index $\alpha$ open is}
\begin{align}\label{hier-dressed-leg}
\Big[\mathcal{E}_{(s)}\big(C_1,\ldots,C_p\big)\
\mathbf{H}_{(s)}(C_1)\cdots\mathbf{H}_{(s)}(C_p)\Big]\;v^{\alpha}
\;+\;\mathbb{B}\;q_s^{\,\alpha}\,,
\end{align}
{\it where $\mathcal{E}_{(s)}$ and $\mathbf{H}_{(s)}$ are \eqref{def-x-and-E} and \eqref{def-W}
built with the emitter momentum $q_s$ and the adjoint charge $\mathbf{T}_{(s)}$, with the leftmost
factor attached closest to the on-shell end, and where $\mathbb{B}$ is a scalar (times a color
operator) whose form we shall not need. In particular the dressed leg is again of the form
$(\text{scalar})\,v^\alpha+(\text{scalar})\,q_s^{\,\alpha}$, and the eikonal part carries the vector $v$
through unchanged.}

\vskip 3pt
{\it Proof.} At step $j$ the children in \eqref{BG-recursion} are the leg $L$
of momentum $q_L=q_s+\sum_{a<j}q_{C_a}$ and the block $C=C_j$ with current
$\mathcal A(C)$. To leading order we may set $q_L=q_s$ in the numerator.
The cubic vertex \eqref{vertex-g3-full} at these momenta gives
\begin{align}
V_3^{\alpha\nu_1\nu_2}(q_s,q_{C})\,v^{\nu_1}\,\mathcal{A}^{\nu_2}(C)
\,=\, v^{\alpha}\,(2q_s{+}q_{C})\newcdot\mathcal{A}(C)
\,-\, \mathcal{A}^{\alpha}(C)\,(2q_{C}{+}q_s)\newcdot v
\,-\, v\newcdot\mathcal{A}(C)\,(q_s{-}q_{C})^{\alpha}\,.
\end{align}
Now $q_{C}\cdot\mathcal{A}(C)=0$ --- current conservation of the Berends--Giele block,
(2.26) in~\cite{Berends:1987me}, which for
a single gluon is (H1) --- and $v\cdot q_s=0$, so the right-hand side is
\begin{align}\label{hier-vertex-reduced}
2\,\big(q_s\newcdot\mathcal{A}(C)\big)\,v^{\alpha}
\;-\; 2\,\mathcal{A}^{\alpha}(C)\,\big(q_{C}\newcdot v\big)
\;-\; \big(v\newcdot\mathcal{A}(C)\big)\,\big(q_s-q_{C}\big)^{\alpha}\,.
\end{align}
The momenta $q_C$ and $q_L-q_s$ are both $O(\tau^N)$.
Vertex terms containing either momentum are suppressed by at least $\tau^{N-g(s)}$
relative to the nominal leading power. In the propagator, however, $q_s^2=0$, so
the leading denominator is $2q_s\cdot(q_{C_1}+\cdots+q_{C_j})$, nonzero at this
order by (H3). The factor of two cancels that of the first term of
\eqref{hier-vertex-reduced}. For outer and inner leg colors $a,b$ and block color $c$,
the propagator and cubic vertex in \eqref{BG-recursion} supply the adjoint
generator $i f^{bac}=(\mathbf{T}_{(s)}^c)_{ab}$ by \eqref{color-Lie-algebra}.
Suppressing this generator, we obtain
\begin{align}
\frac{q_s\newcdot\mathcal{A}(C_j)}{x_{(s)C_1}+\cdots+x_{(s)C_j}}\;v^{\alpha}
\;-\;\frac{v\newcdot\mathcal{A}(C_j)}
{2\big(x_{(s)C_1}+\cdots+x_{(s)C_j}\big)}\;q_s^{\,\alpha}\,,
\qquad x_{(s)B}=q_s\newcdot q_B\,.
\end{align}
The first term carries $v$ through unchanged and inserts the block
\eqref{def-W} with $p_i\to q_s$ and the prefix denominator of \eqref{def-x-and-E}.
The second is longitudinal. Applying the same step to $v=q_s$ again gives a multiple
of $q_s^\alpha$, since $q_s^2=0$. Thus the form \eqref{hier-dressed-leg} is preserved. As we follow the ladder
from the on-shell end inward, the prefix sums accumulate and the color factors
multiply with the outermost factor on the left, as in \eqref{def-x-and-E} and
\eqref{sev-master}. The eikonal part of the dressed leg is therefore
$\mathcal{E}_{(s)}(C_1,\ldots,C_p)\,\mathbf{H}_{(s)}(C_1)\cdots\mathbf{H}_{(s)}(C_p)$
times $v^\alpha$. $\square$

\vskip 3pt
Both terms in \eqref{hier-dressed-leg} must be kept. In a single step the ratio of
the longitudinal coefficient to the eikonal one is
$-(v\cdot\mathcal{A})/[2(q_s\cdot\mathcal{A})]$, generically of order $\tau^{-g(s)}$.
The factor $q_s=\tau^{g(s)}\widehat q_s$ compensates this power.

\vskip 5pt
{\it Proof of \eqref{hier-peel}.} Let $\mathbf{J}_0$ denote the coefficient of $\tau^{-\Sigma({\bar S})}$ in
$\mathbf{J}({\bar S};\mathsf{E})$, a tensor in the color indices $a_s$ and Lorentz indices $\mu_s$ of
the gluons $s\in\bar S$. By steps A--C, each diagram with $\Lambda(\mathcal G)=-\Sigma(X)$
consists of a diagram for $\bar S$ saturating the bounds of steps A and B, together with a
distribution $\mathcal D$ of the gluons of $S$ over $\mathsf E\sqcup\bar S$.
For each emitter, $\mathcal D$ specifies the ordered blocks of $S$ and a tree for each block.
On hard lines these blocks precede all blocks meeting $\bar S$.
In the latter blocks and their prefixes the leading momenta and denominators are found
by keeping only the $\bar S$ labels, except on the ladders of step D.
This correspondence is bijective. In the combined diagram we can distinguish ladder
nodes from ${\bar S}$-nodes using the criterion $|S'\cap {\bar S}|=1$ or $\ge2$ of step C(ii). Thus we can recover the
${\bar S}$-diagram and the distribution uniquely. Conversely, any ${\bar S}$-diagram admits
any distribution, since any leaf may carry any ladder and any hard line may carry any $S$-blocks in
front of its $\bar S$-blocks. Sum the trees within each $S$-block before applying step D,
so that $q_C\cdot\mathcal A(C)=0$ holds for the whole block.
On a hard line the prefix sums for the initial $S$-blocks involve only $S$, and the
remaining ones are dominated by their $\bar S$ content. Thus
$\mathcal E\to\mathcal E_S\mathcal E_{\bar S}$ at leading power.
Each $S$-block $C$ contributes an overall factor $\tau^{-N|C|}$.
Its current carries $\tau^{N(1-|C|)}$ by homogeneity, and an eikonal insertion
supplies $\tau^{-N}$ on either kind of emitter because the emitter momentum
scales out. The longitudinal term has the same power when written along
$\widehat q_s$. After extracting $\tau^{-N|S|}$, we evaluate the insertions of gluons
$r\in S$ at $q_r=\widehat q_r$ and the gluon emitters at $q_s=\widehat q_s$.
The leading coefficient is then
\begin{align}\label{hier-multilinear}
\Big[\tau^{\Sigma(X)}\,\mathbf{J}({\bar S}\sqcup S;\mathsf{E})\Big]_{\tau=0}
{\,=\,\sum_{\mathcal{D}}\ \Big(\prod_{i\in\mathsf{E}}\mathbb{A}_i(\mathcal{D})\Big)\ }
\mathbf{J}_0\Big[\ e_s \,\longrightarrow\, \mathbb{A}_s(\mathcal{D})\,e_s
\,+\, \mathbb{B}_s(\mathcal{D})\,\widehat q_s \ \Big]\,,
\end{align}
where the sum now runs over assignments and ordered blocks.
For any emitter $\iota$, $\mathbb A_\iota(\mathcal D)$ denotes the corresponding
$\mathcal E_\iota\mathbf H_\iota\cdots\mathbf H_\iota$ in \eqref{J-emitters}
evaluated at these fixed momenta. For $s\in\bar S$,
$\mathbb B_s(\mathcal D)$ is the longitudinal coefficient in \eqref{hier-dressed-leg}
at the same momenta and with $v=e_s$. On an empty line $\mathbb A=\mathbf 1$ and $\mathbb B=0$.

Selecting $\mathbb A_s e_s$ for every $s\in\bar S$ and summing over $\mathcal D$ gives
$\tau^{N|S|}\mathbf J(S;\mathsf E\sqcup\bar S)\,\mathbf J_0$ by \eqref{J-emitters}.
The hard-line insertions act on the left, while each adjoint generator acts on
the corresponding free color index $a_s$ of $\mathbf J_0$.
Every remaining term replaces at least one $e_s$ by $\widehat q_s$. Each spectator
vector is either transverse by (H1) or proportional to its own null momentum.
The weak Ward identity \eqref{full-ward} on the singlet (H2) therefore gives
\begin{align}\label{hier-ward-step}
\widehat q_s^{\,\mu_s}\Big(\prod_{s'\in {\bar S},\,s'\ne s}\!\!v_{s'}^{\,\mu_{s'}}\Big)\,
\mathbf{J}({\bar S};\mathsf{E})^{\,\vec a\,\vec\mu}\ket{\mathcal{M}_n} \,=\, 0\,,
\qquad v_{s'}\in\{e_{s'},\,\widehat q_{s'}\}\,,
\end{align}
where we have removed the powers of $\tau$ from the momenta. These powers factor out of
\eqref{full-ward}, so the vectors used in the contraction are $\tau$-independent. Equation
\eqref{hier-ward-step} holds identically in $\tau$, so every Laurent coefficient of its left-hand
side vanishes, in particular the corresponding contraction of $\mathbf{J}_0$. The color operators
$\mathbb{A}_{s'},\mathbb{B}_{s'}$ are linear maps on the free color indices $\vec a$, which
\eqref{hier-ward-step} leaves untouched, and the vanishing survives their action. Every term of
\eqref{hier-multilinear} other than the all-$\mathbb{A}$ one therefore annihilates
$\ket{\mathcal{M}_n}$. Since $\mathbf{J}(S;\mathsf{E}\mathbin{\sqcup} {\bar S})$ is exactly $\tau^{-N|S|}$ times a
constant and $\Sigma(X)=\Sigma({\bar S})+N|S|$, the coefficient of $\tau^{-\Sigma(X)}$ in the product
$\mathbf{J}(S;\mathsf{E}\mathbin{\sqcup} {\bar S})\mathbf{J}({\bar S};\mathsf{E})$ is the all-$\mathbb{A}$ term, and
\eqref{hier-peel} follows. $\square$

\vskip 3pt
{\it General gaps.} The proof uses the values of $g$ only through their order and their sums. For
general scaling powers $0<\alpha_1<\cdots<\alpha_N$ as in \eqref{hierarchy-scaling}, set $g(s)=\alpha_t$ for
$s\in G_t$. The same proof applies if we interpret the
label $N$ of the softest group as its scaling power $\alpha_N$ wherever it denotes a power of
$\tau$ and use $\Sigma(X)=\sum_t\alpha_t|G_t|$. Only the degree of suppression changes. The suppression associated with each strict
inequality in steps A and B and each subleading term in the expansion of a leading denominator or
vertex is a sum of nonnegative differences between scaling powers. These losses are the excess of
the child minima over the two smallest values of $g$ at a node, of a block's smallest value over the
running minimum in a prefix, and of each pair sum in an $s_S$ over the smallest such sum. When positive,
such a loss is at least $\Delta=\min_t(\alpha_{t+1}-\alpha_t)$. Each \lq\lq one power of $\tau$'' above
becomes a factor $\tau^{\Delta}$, and \eqref{hier-theorem} holds with the error
$O(\tau^{-\Sigma(X)+\Delta})$. This completes the proof.

\vskip 5pt
{\bf Role of the hypotheses (H1) and (H2).} Hypothesis (H1) is used in two places: in step D, for
$v\cdot q_s=0$ at the on-shell end of every dressed leg and for the Berends--Giele conservation
$q_B\cdot\mathcal{A}(B)=0$~\cite{Berends:1987me} of the attached blocks; and in the spectator
condition of \eqref{full-ward}. For non-transverse $e_s$, an extra leading term $(e_s\cdot q_s)$
can survive the vertex reduction \eqref{hier-vertex-reduced}, so the argument no longer applies. Hypothesis (H2)
enters only at \eqref{hier-ward-step}, which removes the {\it longitudinal} part of the dressed leg of a
harder soft gluon. In emission from a hard gluon the corresponding term drops out by the
on-shell Ward identity for the hard amplitude. Here the role of that amplitude is played by
$\mathbf{J}({\bar S};\mathsf{E})\ket{\mathcal{M}_n}$. For a color-singlet hard state,
\eqref{full-ward} guarantees transversality in each gluon of $\bar S$ and hence
the cancellation required by \eqref{hierarchy-factorization}.

\vskip 5pt
{\bf The non-singlet deviation.} On a non-singlet, longitudinal terms can violate the factorization in~\eqref{hierarchy-factorization} (\S\,\ref{sec-A6-hierarchy}). For $m=2$ with $G_1=\{1\}$, $G_2=\{2\}$, the single ladder step in \eqref{hier-dressed-leg} has $v=e_1$,
$\mathcal{A}(C)=e_2$ and $x_{(1)2}=q_1\cdot q_2=\tfrac12 s_{12}$. The longitudinal term multiplies
$q_1\cdot\mathbf{J}(1)=\sum_i\mathbf{T}_i$ by \eqref{single-soft-ward}, giving the deviation
\eqref{hierarchy-m2-deviation}, phase included.

\vskip 5pt
{\bf Longitudinal terms on a single hard line.} Steps A--D apply to each emitter separately. Using \eqref{hier-multilinear} on line $i$ for $N\ge2$ and general gaps gives
\begin{align}\label{hier-single-line}
\mathbf{J}_i({\bar S}\sqcup S) \,=\,
\mathbf{J}\big(S;\{i\}\mathbin{\sqcup} {\bar S}\big)\,\mathbf{J}_i({\bar S})
\;+\;\text{(longitudinal terms)}\;+\;O(\tau^{-\Sigma(X)+{\Delta}})\,,
\end{align}
where the longitudinal terms contain $q_s\cdot\mathbf{J}_i({\bar S})$ and need not vanish on a single line (\S\,\ref{sec-A6-hierarchy}).

\section{Notation}\label{app-notation}

Table~\ref{tab-symbols} collects the main definitions. Symbols local to a single proof or appendix subsection are omitted.

{\small
\renewcommand{\arraystretch}{1.05}
\setlength{\LTcapwidth}{\textwidth}
\begin{longtable}{@{}>{\raggedright\arraybackslash}p{0.19\textwidth}>{\raggedright\arraybackslash}p{0.60\textwidth}>{\raggedright\arraybackslash}p{0.15\textwidth}@{}}
symbol & meaning & defined in \\[2pt]
\hline
\endfirsthead
symbol & meaning & defined in \\[2pt]
\hline
\endhead
\hline
\endfoot
\hline
\caption{Conventions and notation used throughout the paper.}\label{tab-symbols}
\endlastfoot
$n$, $m$ & numbers of hard partons and soft gluons & \S\,\ref{sec-conventions}\\
$X$, $B$; $k$ & set of the soft gluons; block, a nonempty subset of $X$ emitted at one eikonal insertion; grade, the number of blocks & \eqref{A1-master}\\
$p_i$, $m_i$ & momentum and mass of the hard parton $i$ & \S\S\,\ref{sec-conventions}, \ref{sec-soft-current}\\
$q_r$, $q_B$ & momentum of the soft gluon $r$; $\sum_{r\in B}q_r$ & \S\,\ref{sec-conventions}\\
$x_{iB}$, $s_B$ & $p_i\cdot q_B$ (written $x_B$ for a fixed line $i$) and $q_B^2$ & \S\,\ref{sec-conventions}\\
$D=4-2\epsilon$ & space-time dimension & \S\,\ref{sec-conventions}\\
$g^{\mu\nu}$ & metric, signature $(+,-,\ldots,-)$ & \S\,\ref{sec-conventions}\\
$a_r$, $\mu_r$ & color and Lorentz indices of the soft gluon $r$ & \S\,\ref{sec-conventions}\\
$\varepsilon_r^*$, $\lambda_r$ & physical polarization vector of the soft gluon $r$; its helicity & \S\,\ref{sec-conventions}\\
$e_r$ & test vector in the Lorentz slot of the gluon $r$ & \S\,\ref{sec-conventions}\\
$\tau$, $\widehat q_r$ & soft scaling, $q_r=\tau\widehat q_r$ & \S\,\ref{sec-soft-current}, \eqref{hierarchy-scaling}\\
$\ket{\mathcal{M}_n}$ & hard amplitude, a vector in color $\otimes$ spin space & \eqref{def-color-spin-space}\\
$\ket{\psi}$ & color-singlet hard state & theorem~\ref{w1-thm-ward}\\
$\mathbf{T}_i^a$ & color charge of the hard parton $i$ & \eqref{color-Lie-algebra}\\
$f^{abc}$; $t^a$, $F_A^a$ & structure constants; fundamental and adjoint generators & \S\,\ref{sec-color-space}\\
$N_c$, $N_A$ & number of colors; $N_c^2-1$ & \S\,\ref{sec-color-space}\\
$C_i$, $C_A$, $C_F$ & quadratic Casimirs of parton $i$ and of the adjoint and fundamental representations & \S\,\ref{sec-color-space}\\
$[\mathbf{A}_1,\ldots,\mathbf{A}_k]$ & left-nested commutator $[[\ldots[\mathbf{A}_1,\mathbf{A}_2],\ldots],\mathbf{A}_k]$ & \S\,\ref{sec-color-space}\\
$w$ & word: an ordering of the labels of a block & \S\,\ref{sec-color-space}\\
$\mathbf{c}_i(w)$, $\varphi_w^{c}$ & formal color chain $[\mathbf{T}_i^{a_{w_1}},\mathbf{T}_i^{a_{w_2}},\ldots]=i^{|w|-1}\varphi_w^{c}\,\mathbf{T}_i^{c}$ of a word $w$, and its real structure-constant chain & \eqref{color-chain-collapse}\\
$\operatorname{Sym}(A_1,\ldots,A_k)$ & symmetrized product, normalized by $1/k!$ & \eqref{def-Sym}\\
$\{A_1,\ldots,A_k\}$ & sum over the $k!$ orderings & \eqref{def-Sym}\\
$\mathfrak{S}_X$ & permutations of the set $X$ & \S\,\ref{sec-conventions}\\
$\Pi(X)$, $\Pi_k(X)$ & set partitions of $X$; those with $k$ blocks & \eqref{A1-master}, \S\,\ref{sec-sev-structure}\\
$\operatorname{OP}(X)$ & ordered set partitions of $X$ & \eqref{A1-master}\\
$S(m,k)$ & Stirling numbers of the second kind & \S\,\ref{sec-sev-exponent}\\
$\mathrm{B}_\ell$ & Bernoulli numbers, $\mathrm{B}_1=-\tfrac12$ & \S\,\ref{sec-sev-exponent}\\
$V_3$, $V_4$, $V_3^{\rm red}$; $\alpha$ & cubic and quartic vertices, reduced cubic vertex; parent index & \eqref{vertex-g3-full}--\eqref{vertex-g3-reduced}\\
$\mathbf{J}_{\rm F}$, $\mathbf{J}_{\rm red}$ & Feynman-gauge and reduced forms of the current & \S\,\ref{sec-feynman-rules}\\
$\mathcal{S}_i^\mu(q)$ & eikonal vector $p_i^\mu/(p_i\cdot q)$ & \eqref{eikonal-vertex}\\
$\mathcal{A}^{a\alpha}(B;e)$ & Berends--Giele current~\cite{Berends:1987me} of the soft gluons in $B$ in full color: external legs contracted with the vectors $e_r$, root color $a$ and Lorentz index $\alpha$ open, root propagator included for $|B|>1$ & \eqref{BG-recursion}\\
$H_i^{a}(B;e)$, $\mathbf{H}_i(B)$ & the block contracted with $p_i$, $p_{i\alpha}\mathcal{A}^{a\alpha}(B;e)$, an adjoint component; the insertion operator $\mathbf{T}_i^{a}H_i^{a}(B;e)$, without the eikonal denominator & \eqref{def-W}\\
$\mathcal{E}_i(B_1,\ldots,B_k)$, $\mathcal{E}(y_1,\ldots,y_k)$ & ordered attachment weight on line $i$ and its general form $\prod_{l}(y_1+\cdots+y_l)^{-1}$ & \eqref{def-x-and-E}, \eqref{E-notation}\\
$\mathbf{J}_i(X)$, $\mathbf{K}_i(X)$ & single-line current for the gluons of $X$ (every eikonal insertion on the line $i$, in every order), and its irreducible kernel & \eqref{sev-master}, \eqref{magnus-generating}\\
$\mathcal{H}_i$, $F_i$, $\mathcal{K}_i$ & generating series of the blocks, the currents and the kernels of all subsets in the nilpotent markers $\xi_r$; $\mathcal{K}_i=\log F_i$ & \eqref{magnus-generating}\\
$E$, $E_k$ & the first Eulerian idempotent, which projects a product of charges onto its commutator part; $E_k$ on words of length $k$ & \eqref{eulerian-idempotent}\\
$\boldsymbol{\Omega}_{i,\ell}(X)$, $\beta_\ell$ & the sum of $\ell$-fold nested commutators of the recursion for $\mathbf{K}_i(X)$, and its coefficient & \eqref{K-recursion}\\
$K_i^{c}(X)$ & the coefficient of the single charge in the kernel, $\mathbf{K}_i(X)=\mathbf{T}_i^{c}K_i^{c}(X)$, homogeneous of degree $|X|-1$ in the structure constants & \eqref{K-is-linear}\\
$U^{\alpha;\ldots}(w)$, $u_w^{\alpha}(e)$ & color-ordered block of the word $w$, open tensor and root vector: the coefficient of $\mathbf{T}_i^{a_{w_1}}\cdots\mathbf{T}_i^{a_{w_{|B|}}}$ in $\mathbf{T}_i^{a}\mathcal{A}^{a\alpha}(B;e)$ & \eqref{u-word}\\
$h_i(w;e)$, $j_i(w;e)$ & ordered-word coefficients of $\mathbf{H}_i$ and of $\mathbf{J}_i$; $h_i(w;e)=p_i\cdot u_w(e)$ & \eqref{h-word}, \eqref{j-word}\\
$\gamma_i(w;e)$ & coefficient of the word $w$ in $\mathbf{K}_i$, also the coefficient of $\mathbf{c}_i(w)$ when $w_1=\min X$ & \eqref{gamma-word}, \eqref{K-from-gamma}\\
$\Gamma_i(w)$, $\widehat\Gamma_i(w)$ & open Feynman-gauge coefficient, which contracts to $\gamma_i(w;e)$, and its reduced form with all terms proportional to any $q_r^{\mu_r}$ deleted & \eqref{K-from-gamma}\\
$\mathbf{J}(X)$, $\mathbf{K}(X)$ & full current and kernel $\mathbf{K}(X)=\sum_i\mathbf{K}_i(X)$. For $|X|>1$, emissions from different lines also contribute to $\mathbf{J}(X)$ & \eqref{full-current-master}\\
$\omega_k(y_1,\ldots,y_k)$ & universal attachment weight of grade $k$: the coefficient of a fixed-first bracket of $k$ blocks & \eqref{cut-formula};\newline \S\,\ref{sec-kernels}\\
$Y_{a,b}$ & partial sum $y_a+\cdots+y_b$ & \eqref{E-notation}\\
$N_k$ & numerator of $\omega_k$ & \eqref{omega-denominator}\\
$\mathsf{M}$, $Q_k$, $\kappa_k$ & interval matrix; deformed cut sum; diagonal constants & \eqref{omega-deformation}, \eqref{omega-diagonal-gradient}\\
$\eta_3$, $G(rs|t)$ & weight in the Bose-symmetric grade-three sum; coefficient of $\varphi^{a}_{a_ra_sa_t}$ in $K_i^{a}(123)$ & \eqref{kernel-A}, \eqref{K3-G}\\
$d^{\mu\nu}(q_r,n_r)$, $n_r$ & physical polarization sum; its reference vector & corollary~\ref{w1-cor-polsum}\\
$P$, $n$, $\delta$ & collinear direction, auxiliary light-like vector, scaling & \eqref{collinear-kinematics}\\
$z_r$, $k_{\perp r}$ & momentum fraction and transverse momentum in the cluster & \eqref{collinear-kinematics}\\
$\check X$, $\check r$; $M^{\alpha}_B(w)$; $\sigma_S$ & merged label set and gluon; merging vector; $s_S/\delta^2$ & \eqref{collinear-kinematics}--\eqref{collinear-sigma}\\
$G_t$, $N$; $\alpha_t$ & energy groups, their number; scaling powers, $q_s=\tau^{\alpha_t}\widehat q_s$ & \eqref{hierarchy-scaling}\\
$\mathsf{E}$, $\mathsf{E}_t$ & emitter set; emitters of the group $G_t$ & \eqref{J-emitters}, \eqref{J-group}\\
$\iota$, $P_\iota$, $\mathbf{T}_\iota$ & emitter, its momentum and charge & \S\,\ref{sec-A6-hierarchy}\\
$\mathbf{T}_{(s)}$ & adjoint charge of the soft gluon $s$ as an emitter & \S\,\ref{sec-A6-hierarchy}\\
$\Sigma(X)$, $\Delta$ & total power $\sum_t\alpha_t|G_t|$ and minimum gap $\min_t(\alpha_{t+1}-\alpha_t)$ & theorem~\ref{thm-hierarchy}\\
\end{longtable}
}

\newpage
\phantomsection
\addcontentsline{toc}{section}{References}

\providecommand{\href}[2]{#2}\begingroup\raggedright\endgroup

\end{document}